\documentclass[printer, longauth]{aa}

\usepackage{txfonts}
\usepackage{amsfonts}
\usepackage{placeins}
\usepackage{tablefootnote}
\usepackage{graphicx}
\usepackage{pdflscape}
\usepackage{array}
\usepackage{caption}
\usepackage{multirow}
\usepackage{dirtytalk}
\usepackage[export]{adjustbox}
\usepackage[nopostdot,acronym,xindy,indexonlyfirst=true,stylemods=longbooktabs,automake]{glossaries-extra}
\usepackage{subcaption}
\usepackage{makecell}

\makeglossaries
\newacronym{ac}{AC}{across scan}
\newacronym{aen}{AEN}{astrometric excess noise}
\newacronym{al}{AL}{along scan}
\newacronym{bd}{BD}{brown dwarf}
\newacronym{cu8}{CU8}{Coordination unit 8}
\newacronym{dec}{DEC}{declination}
\newacronym{dof}{DOF}{degree of freedom}
\newacronym{dpac}{DPAC}{Data processing and analysis consortium}
\newacronym{dr}{DR}{data release}
\newacronym{flame}{FLAME}{final luminosity age and mass estimate}
\newacronym{fov}{FoV}{field of view}
\newacronym{fp}{FP}{false-positives}
\newacronym{gaston}{GASTON}{Gaia astrometric noise simulation to derive orbital inclination}
\newacronym{gost}{GOST}{Gaia observation forecast tool}
\newacronym{g3}{G3}{Gaia DR3}
\newacronym{hg}{HG}{Hipparcos--Gaia}
\newacronym{hg3}{HG}{Hipparcos -- Gaia DR3}
\newacronym{iads}{IADs}{intermediate astrometric data}
\newacronym{icrs}{ICRS}{International celestial reference system}
\newacronym{ipd}{IPD}{Image parameter determination}
\newacronym{lr}{LR}{likelihood ratio}
\newacronym{lsf}{LSF}{line spread function}
\newacronym{mad}{MAD}{median absolute deviation}
\newacronym{mcmc}{MCMC}{Markov-chains Monte-Carlo}
\newacronym{ms}{MS}{main-sequence}
\newacronym{mse}{UEVA}{unbiased estimator of variance a posteriori}
\newacronym{pa}{PA}{position angle}
\newacronym{pdf}{PDF}{probability density function}
\newacronym{pma}{PMa}{proper motion anomaly}
\newacronym{pmex}{GaiaPMEX}{Gaia DR3 proper motion anomaly and astrometric noise excess}
\newacronym{psf}{PSF}{point spread function}
\newacronym{ra}{RA}{right ascension}
\newacronym{rse}{RSE}{regression standard error}
\newacronym{rms}{RMS}{root mean square}
\newacronym{rss}{RSS}{residuals sum of square}
\newacronym{ruwe}{\texttt{ruwe}}{renormalised unit weight error}
\newacronym{rv}{RV}{radial velocity}
\newacronym{sma}{sma}{semi major axis}
\newacronym{snr}{S/N}{signal-to-noise ratio}
\newacronym{uwe}{UWE}{unit weight error}
\newacronym{wc}{WC}{window class}
\newacronym{wfs}{WFS}{wavefront sensor}
\newacronym{5p}{5p}{5-parameters}
\newacronym{6p}{6p}{6-parameters}

\usepackage[breaklinks,pdfencoding=auto,psdextra]{hyperref}

\graphicspath{{figures/}}

\makeatletter
\renewcommand*\aa@pageof{, page \thepage{} of \pageref*{LastPage}}
\makeatother

\begin{document}

\title{The SOPHIE search for northern extrasolar planets}
\subtitle{XX. 70 companions characterised around 65 stars: new giant planets, brown-dwarfs and binaries, four stellar triples and a two-planet system}
\author{
F. Kiefer\inst{1} \and 
G. H\'ebrard\inst{2,3} \and
S. Sousa\inst{4,5}  \and 
A.-M. Lagrange\inst{1} \and
N. Heidari\inst{2} \and  
P. Rubini\inst{6} \and 
E. Shaji\inst{1}  \and 
F. Destriez\inst{1,2} \and 
T. Forveille\inst{7} \and 
X. Delfosse\inst{7} \and 
I. Boisse\inst{3,8} \and 
L. Arnold\inst{9} \and  
X. Bonfils\inst{7} \and 
V. Bourrier\inst{10} \and
S. Dalal \and
M. Deleuil\inst{8} \and
O. Demangeon\inst{4} \and 
R. Diaz\inst{11,12}  \and 
E. Martioli\inst{13} \and
C. Moutou\inst{14}  \and
C. Ranc\inst{2}  \and
J. Serrano Bell\inst{15,16} \and 
P. A. Strom  
}

\institute{
\label{inst:1}LIRA, Observatoire de Paris, Universit\'e PSL, CNRS, Sorbonne Universit\'e, Universit\'e de Paris, 5 place Jules Janssen, 92195 Meudon, France\thanks{Please send any request to flavien.kiefer@obspm.fr} \and
\label{inst:2} Sorbonne Université, CNRS, UMR 7095, Institut d’Astrophysique de Paris, 98 bis bd Arago, 75014 Paris, France \and
\label{inst:3} Observatoire de Haute-Provence, CNRS, Universit\'e d’Aix-Marseille, 04870 Saint-Michel-l’Observatoire, France \and
\label{inst:4} Instituto de Astrofísica e Ciências do Espaço, Universidade do Porto, CAUP, Rua das Estrelas, 4150-762 Porto, Portugal \and 
\label{inst:5} Departamento de Física e Astronomia, Faculdade de Ciências, Universidade do Porto, Rua Campo Alegre, 4169-007 Porto, Portugal \and
\label{inst:6} Pixyl, 5 av du Grand Sablon 38700 La Tronche \and
\label{inst:7} Univ. Grenoble Alpes, CNRS, IPAG, F-38000 Grenoble, France \and
\label{inst:8} Aix Marseille Univ, CNRS, CNES, LAM, Marseille, France \and
\label{inst:9} Canada France Hawai‘i Telescope Corporation (CFHT), CNRS UAR2208, 65-1238 Mamalahoa Hwy, Kamuela, HI 96743, USA \and
\label{inst:10} Observatoire de Genève, Université de Genève, 51 Chemin des Maillettes, 1290 Sauverny, Switzerland \and
\label{inst:11} Universidad de Buenos Aires, Facultad de Ciencias Exactas y Naturales. Buenos Aires, Argentina \and 
\label{inst:12} CONICET - Universidad de Buenos Aires. Instituto de Astronomía y Física del Espacio (IAFE). Buenos Aires, Argentina \and 
\label{inst:13} Laboratório Nacional de Astrofisica, Rua Estados Unidos 154, 37504-364, Itajubá - MG, Brazil \and 
\label{inst:14} Université de Toulouse, CNRS, IRAP, 14 avenue Belin, 31400 Toulouse, France \and 
\label{inst:15} Instituto de Ciencias Físicas (ICIFI-CONICET), ECyT-UNSAM, Campus Miguelete, 25 de Mayo y Francia, (1650) Buenos Aires, Argentina \and
\label{inst:16} Instituto Tecnológico de Buenos Aires (ITBA), Buenos Aires C1437, Argentina
}
        
   \date{Received ; accepted }
  
   \abstract{The search for new planets in the solar neighborhood is strongly motivated by the collection of solid exoplanet samples for statistical purposes. The characterisation of exoplanet populations, linked to exosystems formation and evolution processes, is affected by observational and instrumental biases; the gathering of the most complete samples of exoplanets in defined volumes allows overcoming such limitations. With the time baselines of radial velocity monitoring, numerous companions, including Jovian worlds, beyond 10-yr orbital period can be found.}
   {We aim at characterizing the populations of giant exoplanets and brown dwarfs (BD) around solar-type stars, with a specific interest in completing the populations of companions on the shores and possibly within the BD desert.}
   {The monitoring of stars with radial velocity at high spectral resolution using the SOPHIE spectrograph from the Observatoire de Haute-Provence, celebrating in 2026 its 20-yr on sky, added to previously published RV from instruments such as ELODIE, allows a 20-yr monitoring of RV variations to be reached on some stars. Using Gaia DR3, the combination of RV, astrometry and broadband photometry allow us to fully characterize companions, most importantly their orbital inclination and true mass, in many systems, including systems with two companions.}
   {We report the discovery of three cold super-Jupiter planets, BD+700503\,b, HD17820\,b and HD224016\,b and one planet or brown-dwarf, BD+304633\,b. We moreover identify an additional exoplanet candidate in the HD224016 system, HD224016 c. We also report new constraints on two already published planets and BDs, HD57625\,b and BD-004475\,B. We determine the orbital parameters and masses of one BD or very low mass star (VLMS ; $<$150\,M$_{\rm J}$), HD220498\,B; four VLMS, HD27642\,B, HD153915\,B, BD+124499\,B and HD203473\,B, including a new triple system, BD+124499, finding an additional VLMS or M-type companion; and 16 M-to-G-type stellar companions among 13 systems, including three stellar triples. Five additional systems have stellar companions whose true mass and orbital model cannot fully fit the astrometry. We also report the orbital parameters of 35 other stellar companions whose $M\sin i > 150$\,M$_{\rm J}$.}
   {This study enable us to determine orbital parameters and mass of companions on a wide variety of scales, from few days up to several tens of years periods, and from Earth to K-dwarf masses. With the discovery of new systems with two companions beyond 10-yr period, we may be starting to uncover new planetary systems architectures. Gaia will likely continue to uncover such systems in the coming years. }

   
   \maketitle
   %\nolinenumber
%
%________________________________________________________________
%
\section{Introduction}

Among the many objectives of exoplanet search, one of them is to understand the formation of planetary systems and how their formation history differs from that of stellar binary systems. In particular, are there upper limits in mass and orbital separation of a putative planet beyond which planet formation becomes ineffective? Conversely, what is the lowest component mass at which the fragmentation of a rotating molecular cloud can produce a gravitationally bound multiple stellar (or substellar) system, and how does such multiplicity affect planet/BD formation around each stellar component? The populations of companions formed either in the stellar-like or the planetary-like regime appear to overlap in the brown dwarf domain (BD, hereafter), within 13.6--85\,M$_{\rm J}$\footnote{Those are not exact limits, they may depend on several stellar and protoplanetary disk properties~(deuterium-burning: \citealt{Spiegel2011,Bodenheimer2013}; hydrogen-burning:~\citealt{Chabrier2000})}. Incidentally, this overlap region corresponds to a deficit in the population of companions with orbits smaller than 5\,au, that is 10-yr period, around solar-like stars, and initially called "brown dwarf desert" ~\citep{Udry2001,Grether2006}. An even stronger depletion occurs for orbital periods $P<100$\,d \citep{Ma2014,Kiefer2019a,Shahaf2019,Kiefer2021}, whose orbital period upper-bound  seems to depend on the stellar mass~\citep{Shahaf2019}. It is suspected that the deficit originates from tidal interactions with the star, which for solar-type stars may be particularly strong on BD companions close to the star~\citep{Guillot2014}. On the other hand, the wider depression  up to large separation (5\,au) may instead be due to a lower efficiency of both formation processes, stellar-like~\citep{Bate2012} or planet-like~\citep{Mordasini2012}, in the BD regime. Furthermore, the effect of multiplicity on the formation of such distant substellar companions remains elusive. Recent work showed that protoplanetary disks are largely unaffected by the presence of a binary companion at separations larger than 140\,au~\citep{Ricciardi2025}. Pushing the detection of substellar companions beyond 5 au and identifying new multi-companion systems may thus provide complementary constraints on the radial distribution of massive giant planets and BDs.
Gathering more detection in the BD regime and beyond, and up to 5\,au, would enable 
improving exoplanet and BD statistics with respect to the separation with the central star ~\citep{Janson2012,Lagrange2023}, the planet mass (\citealt{Dalal2021} and references therein), the metallicity \citep{Mayor2011}, and the dynamical setup, such as multiple stellar systems~\citep{Martin2016,Thebault2021}. 

One of the biggest issue with radial-velocity(RV)-based exoplanet characterization is that they only provide a minimum mass for the companion, the $M\sin i$, and thus leave possible solutions more massive than planets at non edge-on inclinations. RVs face another fierce problems: the  time baseline  of the observing campaigns are limited by the date of first light of high-accuracy spectrographs. For example, the first lights of the late ELODIE~\citep{Baranne1996}, and the SOPHIE~\citep{Perruchot2008} instruments at Observatoire de Haute-Provence (France) were respectively 1993 and 2006. Thus, for a companion on an orbit at a period longer than a few tens of years, and with a mass as low as $\sim$1\,M$_{\rm J}$, the RV collected from modern high-resolution spectrograph will only partially cover the full range of mean anomaly, leaving serious degeneracies on period, as well as eccentricity, semi-amplitude and thus $M\sin i$ ~\citep{Feng2022,Philipot2023a,Xiao2023,Philipot2023b}. Moreover, since RV, as many other techniques, is limited by its sensitivity and lower-mass, longer-periods companion become harder to detect, leading to instrumental bias. This has a major impact on population statistics~\citep{Lagrange2023}, that is the main observational data used to train and test planet formation models~\citep{Emsenhuber2025}. 

The ESA Gaia astrometric data~\citep{Gaia2016,Gaia2023} has the potential to enable overcoming many of these limitations. Astrometry brings a complementary sky view of systems, with an exquisite astrometric precision of a few tens of $\mu$-arcsec and a baseline of several years: 3 years for the third Gaia Data Release (DR3), 6 years available soon with the fourth one (DR4), and close to 10 years when the DR5 will be published~\citep{Lammers2026}. For planets and companions on orbits with a period of up to 10 years and fully covered by RV, the coupling of Gaia and Hipparcos data allows measuring the inclination, the true mass, and in some cases its orientation on the sky, the longitude of the ascending node $\Omega$~(e.g. \citealt{Kiefer2019a,Kiefer2019b,Brandt2019,Feng2021,Brandt2021,Xiao2023,Philipot2023a,Philipot2023b,Kiefer2025a,Kiefer2025b}). It is also determinant for confirming the multiplicity of systems, with long-period candidates detected as drifts in RV but for which the Gaia--Hipparcos 25-yr baseline astrometry allows a detection. The combination of Gaia and Hipparcos data on top of RV timeseries is crucial for the full characterisation of multi-companion systems.

Since the installation of the SOPHIE spectrograph, we have accumulated more than 20 years of data in observation programs dedicated to the search of giant planets and brown dwarfs. These programs are focused on main-sequence FGK stars of the northern hemisphere at less than 60\,pc. The main sample gathers about 3200 stars identified from the Hipparcos-2 catalog~\citep{Hebrard2016,Dalal2021}. All of them were, and are still, continuously monitored since the start of SOPHIE's operation in 2006. They form a complete volume-limited sample, out of which statistical study might be formulated, at the end of the survey, without the need to require correcting selection bias. The present study is based on the data collected in these programs as well as using publicly available data from other instruments. 

We adopt the following organization in this paper. The definition of the parent sample and the current target selection are presented in Section~\ref{sec:sample}. The observations collected and used in this study are described in Section~\ref{sec:obs} together with their reduction. The spectroscopic analysis performed to determine the masses of the primary stars is presented in Section~\ref{sec:spectro}. The radial velocity (RV) analysis is described in Section~\ref{sec:RVs}. The various uses of astrometry, together with the corresponding datasets used to complement the RV analysis, are presented in Section~\ref{sec:astrometry}. We discuss the individual systems in Section~\ref{sec:individual}, followed by a broader discussion in Section~\ref{sec:general_discussion}. Finally, our conclusions are presented in Section~\ref{sec:conclusion}.

\section{Initial sample and targets selection}
\label{sec:sample}

We report here the analysis of RV and astrometric data for 65 systems among the parent sample of targets of two observing programs focusing on giant exoplanets and brown dwarfs around FGK stars in the solar
neighborhood, on SOPHIE \citep{Hebrard2016, Dalal2021}. This parent sample was composed of $\sim$2300 FGK stars, that is with a $0.35<B-V<1$ and along the main sequence, determined to be located in the solar neighborhood, that is with a distance $<60$\,pc according to Hipparcos parallaxes, accounting for uncertainties, and observable from the northern hemisphere, that is with $\delta>0^\circ$. Adding known stellar multiple and planetary systems from the same limited volume was intended to yield a complete sample of northern solar-type systems within 60 pc by the end of the survey.
These 65 targets were selected on the basis of the higher quality of their orbital solution if the $M\sin i$ of the companions was below 150\,M$_{\rm J}$, or if the orbital modeling, even if degenerate, could exclude an $M\sin i < 150$\,M$_\text{J}$. The companions in this sample could thus be planet, BD or very low mass star (VLMS) candidates. Our program is still on-going and continues observing several tens of systems. The list of the 65 targets reported here is given in Table~\ref{tab:main_info_65}. 

\begin{figure}[hbt]
\centering
\includegraphics[width=68mm]{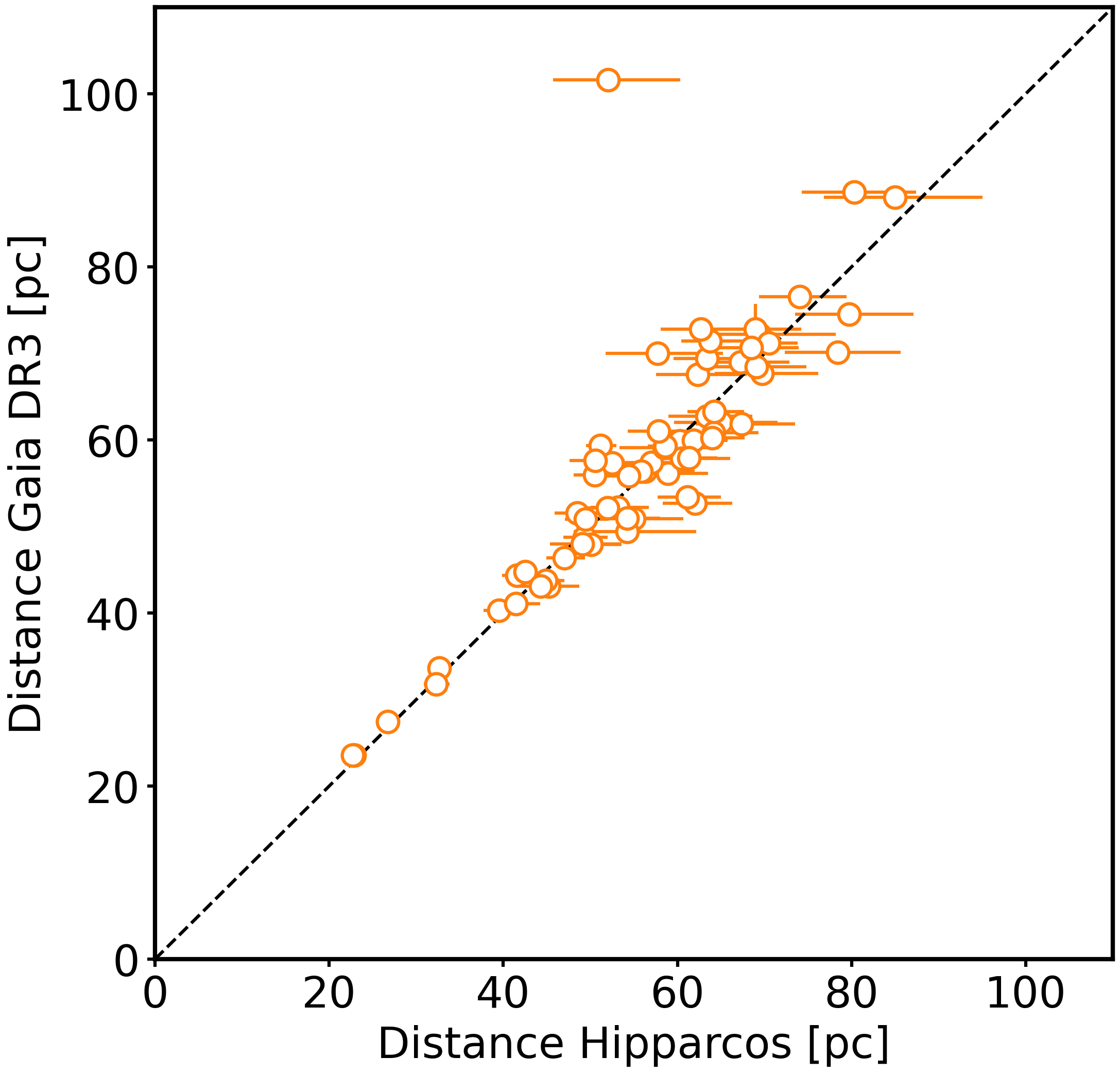}
\includegraphics[width=70mm]{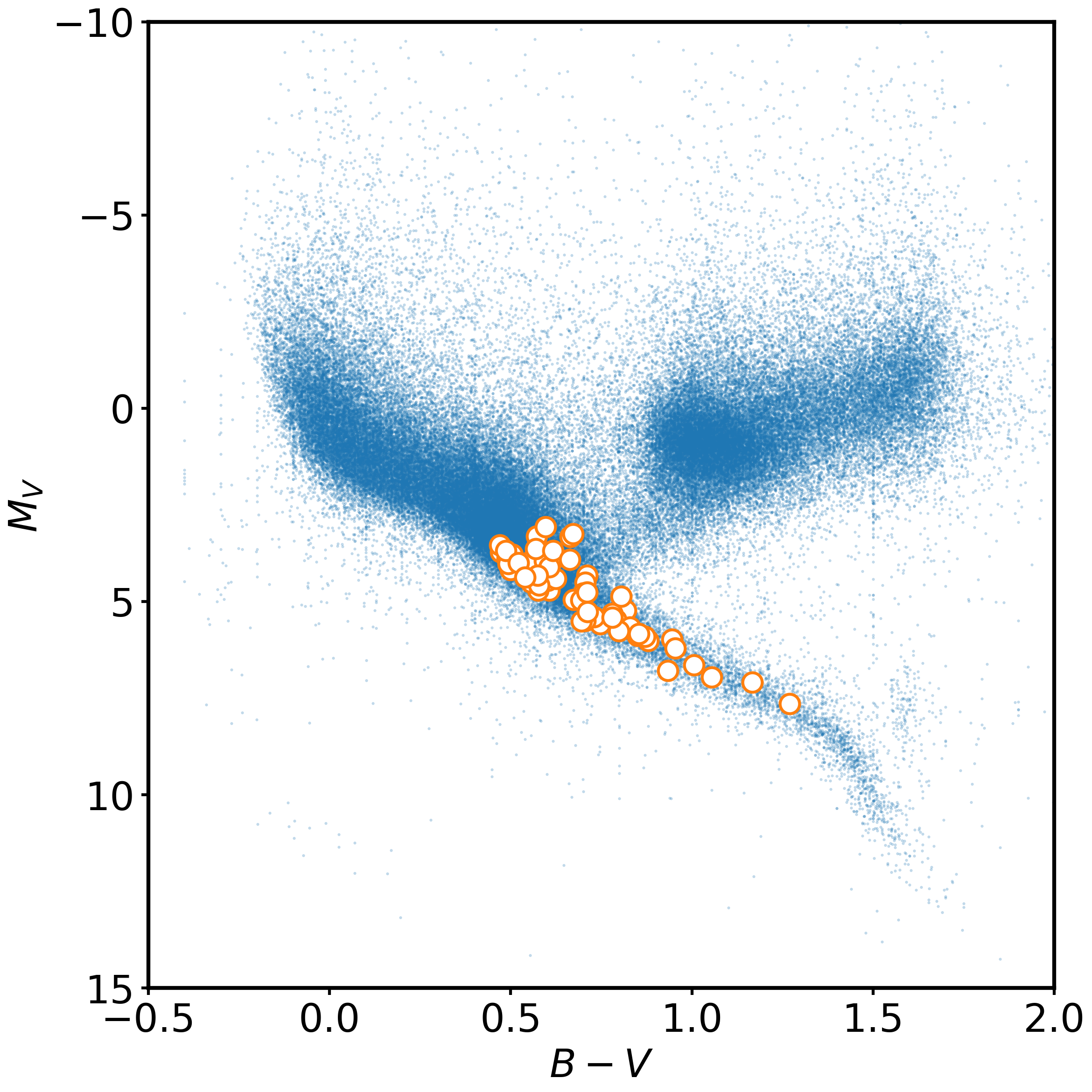}
\caption{General informations on the 65 studied systems. Top panel: distances determined from Hipparcos parallaxes compared to distances determined from Gaia DR4 parallaxes. Bottom panel: color--magnitude Hertzprung-Russell diagram with Hipparcos (blue) and our current list of targets (orange).}
\label{fig:general_info}
\end{figure}

We show in Fig.~\ref{fig:general_info} (top), the distribution of distances to the Sun in the present sample, determined from Gaia DR3 parallaxes and from Hipparcos parallaxes. One system, HD285973, with a distance of 102 pc, as determined from Gaia's parallax, has a revised distance well beyond the 60-pc threshold. Fig.~\ref{fig:general_info} (bottom) shows their Hertzsprung-Russell diagram, and indicating the initially adopted selection window. We calculated the absolute $M_V$ using the $V$-mag from Hipparcos and the distance established from Gaia DR3 parallaxes. 

\section{Radial velocity observations}
\label{sec:obs}

Since 2006, we regularly collected high-resolution spectra of the 65 stars in our selection using the SOPHIE spectrograph installed on the 1.93-m telescope at the Observatoire de Haute-Provence.
The raw spectra collected in the science fiber (A) are extracted and reduced using the SOPHIE pipeline, presented by~\citet{Bouchy2009} and refined by~\cite{Heidari2024,Heidari2025}, that is including, dark subtraction, flat-field normalization, 2D trace extraction, wavelength calibration from two calibration units involving a Thorium-Argon lamp used for pre-night calibration and a Fabry-Perot for regular follow-up of drifts along observations nights, instrument transmission function (blaze) and sky emission that is acquired simultaneously in another fiber (B). Then, radial velocities were measured on the spectra using cross-correlation functions and a further correction of the barycentric Earth radial velocity. The number of spectra collected per star is indicated in Table~\ref{tab:main_info_65}. We separate the observations taken before June 2011, when a major instrumental update was done~\citep{Bouchy2013}. We define two different datasets: those collected before June 2011 are called "SOPHIE", and those collected after June 2011 are called "SOPHIE+". We carefully checked for epochs at which the RV measurements could be unambiguously identified as resulting from observations of the wrong star, as indicated by an anomalous FWHM, as well as for measurements affected by moonlight contamination or deviating from the best-fit model by at least $5\times$ the residual dispersion computed after excluding the measurement in question. This concerned only two RV measurements of two stars, HD17820 and HD7747. For HD\,17820, we removed a single measurement showing an offset of $\sim$100\,m\,s$^{-1}$ compared to uncertainties of 6\,m\,s$^{1}$ and residual dispersion of 13\,m\,s${-1}$. For HD7747, we removed a single measurement showing an offset of $\sim$1\,km\,s$^{-1}$ compared to uncertainties of 9\,m\,s$^{-1}$ and residuals dispersion of 30\,m\,s$^{-1}$.

Other RV measurements were found in the literature and the DACE\footnote{\url{https://dace.unige.ch}} online database~\citep{Delisle2016} for 25 of the targets (Table~\ref{tab:pub}), including RVs from the northern-hemisphere high-resolution instruments ELODIE, HIRES, VUES, HERMES, and different CORAVEL instruments (Maidanak/RVM \& Vilnius/Molėtai, \citealt{Sperauskas2019}; Cambridge, \citealt{Diego1990}; OHP, \citealt{Baranne1979}). For some stars, only one ELODIE point was collected. We nevertheless kept them for record. Moreover, they  allowed constraining the solutions, or at least assessing their quality, by keeping the relative offsets with SOPHIE $<$300\,m\,s$^{-1}$~\citep{Boisse2012, Diaz2016}.

\section{Spectroscopic analysis}
\label{sec:spectro}
Following~\citet{Sousa2021}, we used ARES and MOOG to analyse the averaged high-resolution spectra, together with photometric flux measurements, of the 65 targets and determine the effective temperature $T_{\rm eff}$, surface gravity $\log g$, and metallicity [Fe/H] of the primary component or central star. From these parameters, we then derived the stellar mass and radius, $M_\star$ and $R_\star$, using the empirical relations of \citet{Torres2010}~\citep{Sousa2015,Sousa2021}. The $\log g$ was obtained by considering the photometric measurements and the parallax measured by Gaia in the DR3 as explained in~\citet{Sousa2021}. These stellar parameters are summarized in Table~\ref{tab:star_info_65} for the 65 stars of our sample. 

For the cool stars BD+031552, BD+141353, HD131582, the dispersion of abundances is quite high, perhaps related with the lower SNR of the spectra. We had to be more selective on the lines, and used a selection of lines from the normal line list, as seen in the $N_{\rm FeI}$ and $N_{\rm FeII}$ column of Table~\ref{tab:star_info_65}.

\section{Radial velocity analysis}
\label{sec:RVs}
We present the orbital solutions derived from the SOPHIE radial velocities of our targets, supplemented with previously published measurements from other instruments. We also examine correlations between stellar activity indicators and radial velocities.

In Table~\ref{tab:activity}, we show the average activity index $\log R'_{\rm HK}$ for each star and the Spearman correlation coefficient, $R_s$, for the $\log R'_{\rm HK}$ and the RVs, as well as for the bisector span, the FWHM and the $S_{H\alpha}$ index~\citep{Gomes2022} with the RVs. The Spearman coefficient $p$-value was calculated by bootstrapping 10,000 samples from the original data. We first identified outliers deviating from the median by more than five standard deviations in any of the activity indicators and excluded the corresponding epochs from the stellar activity analysis\footnote{We retained their RV measurements for the subsequent determination of the orbital solution.}. Spearman correlation coefficients were only calculated from at least 5 points.
40\% of the systems were active with a measured activity index  $\log R'_{\rm HK}>-4.75$ at 1$\sigma$. Only two stars, HD\,95516 and HD\,100069, were very active,  with a $\log R'_{\rm HK}>-4.3$. None of them however seemed to show significant correlation between RV and activity indicator ($|R_s|<0.5$ and $p>0.01$). On the other hand, we found 9 stars with a highly significant $R_s$ among all activity indicators at $p<0.001$. They included five stars, HD160506, BD+190641, BD+393362, HD120065, and HD195872, that were likely blended SB2. Indeed, those showed a significant and strong $|R_s|>0.5$ in the bissector span, as well as for some of them, in the FWHM. Finally, BD+700503 showed significant, although relatively modest, correlation ($|R_s|$<0.5; $p<10^{-4}$)  between $S_{H\alpha}$ and RV. The RV range of the variations, on the order of a few 100\,m\,s$^{-1}$, may match with an activity-related signal; we thus explored this possibility further in Section~\ref{sec:individual}. Other targets showed a moderate correlation $R_s \sim 0.5$ among all activity indicators but with p-value within 0.001--0.01. Notably, their RVs spanned a range as high as a few to several\,km\,s$^{-1}$: we could thus safely exclude in these cases that the main, large, RV variations were explained by stellar activity or binary components blending.

Then, to fit Keplerian models, with one or more components, we used the genetic algorithm of the code \verb+yorbit+~\citep{Segransan2011}. As a first iteration on all systems, we fitted only one component. When more signals seemed present, we added additional Keplerians in the model. We give details concerning  these refinements when discussing individual systems in Section~\ref{sec:individual}. Once converging to a solution, we used an MCMC on 10,000 iterations to obtain the posterior distributions on the orbital parameters. Those are shown on Table~\ref{tab:solutions}. We are counting: 
\begin{itemize}
\item 5 systems with exoplanet candidates whose $M\sin i<13.6$\,M$_{\rm J}$, that is BD+304633, BD+700503, HD17820, HD57625, and HD224016, \\
\item 4 systems with BD candidates whose $M\sin i$ was within 13.6--85\,M$_{\rm J}$, BD-004475, BD+124499, HD203473, and HD220498, \\
\item 20 systems with a VLMS whose mass $<$150\,M$_{\rm J}$. \\
\item 36 stellar binaries $>$150\,M$_{\rm J}$, including 3 with undetermined period.
\end{itemize}

\begin{figure}
    \centering
    \includegraphics[width=0.48\linewidth,valign=c,clip=true,trim=0 0 0 0]{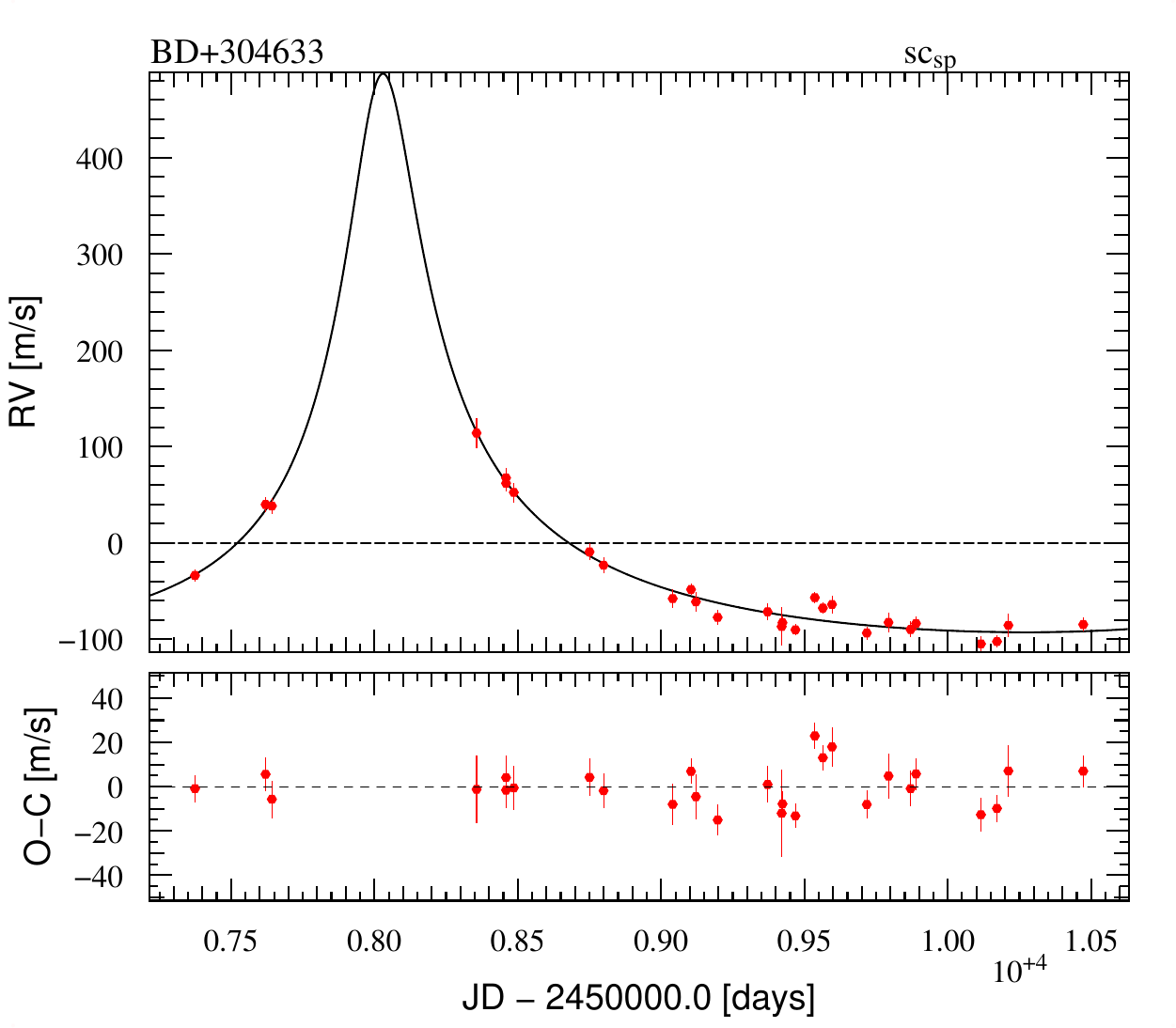}
    \includegraphics[width=0.48\linewidth,valign=c,clip=true,trim=0 0 0 0]{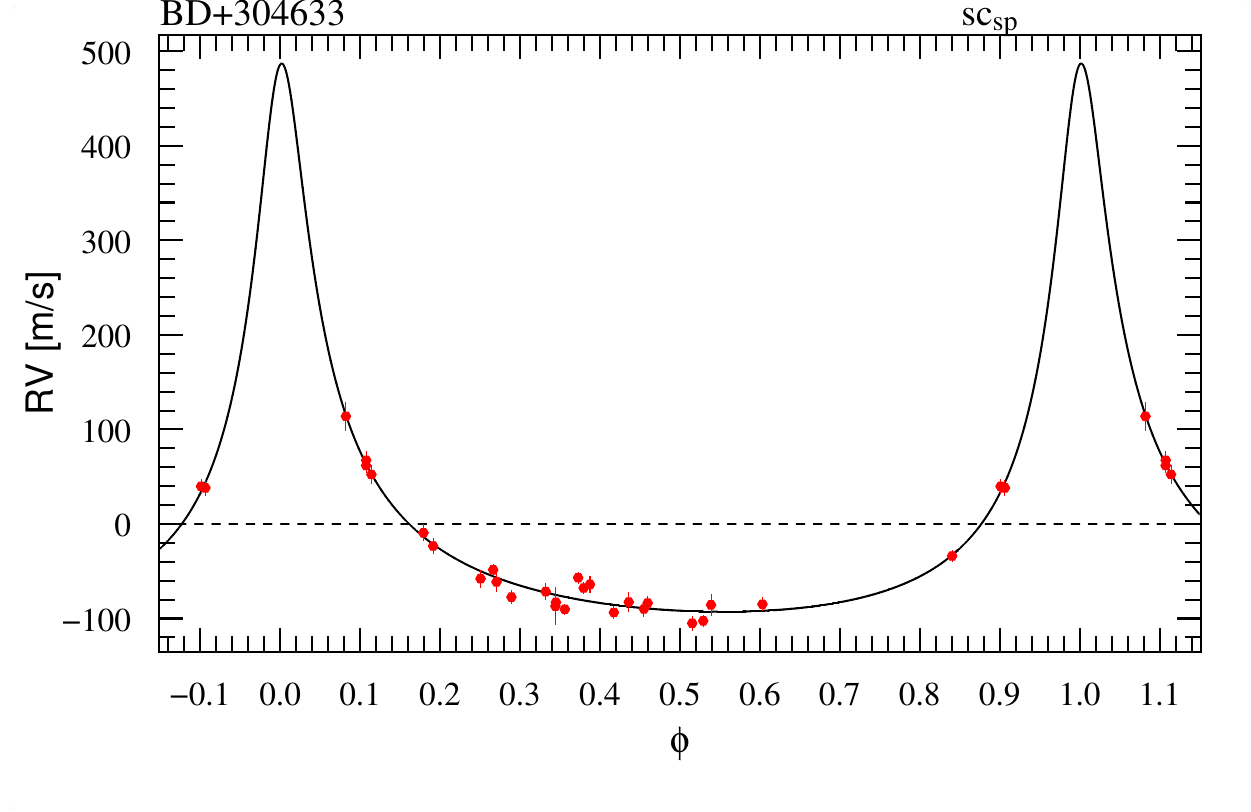}
    \includegraphics[width=0.48\linewidth,valign=c,clip=true,trim=0 0 0 0]{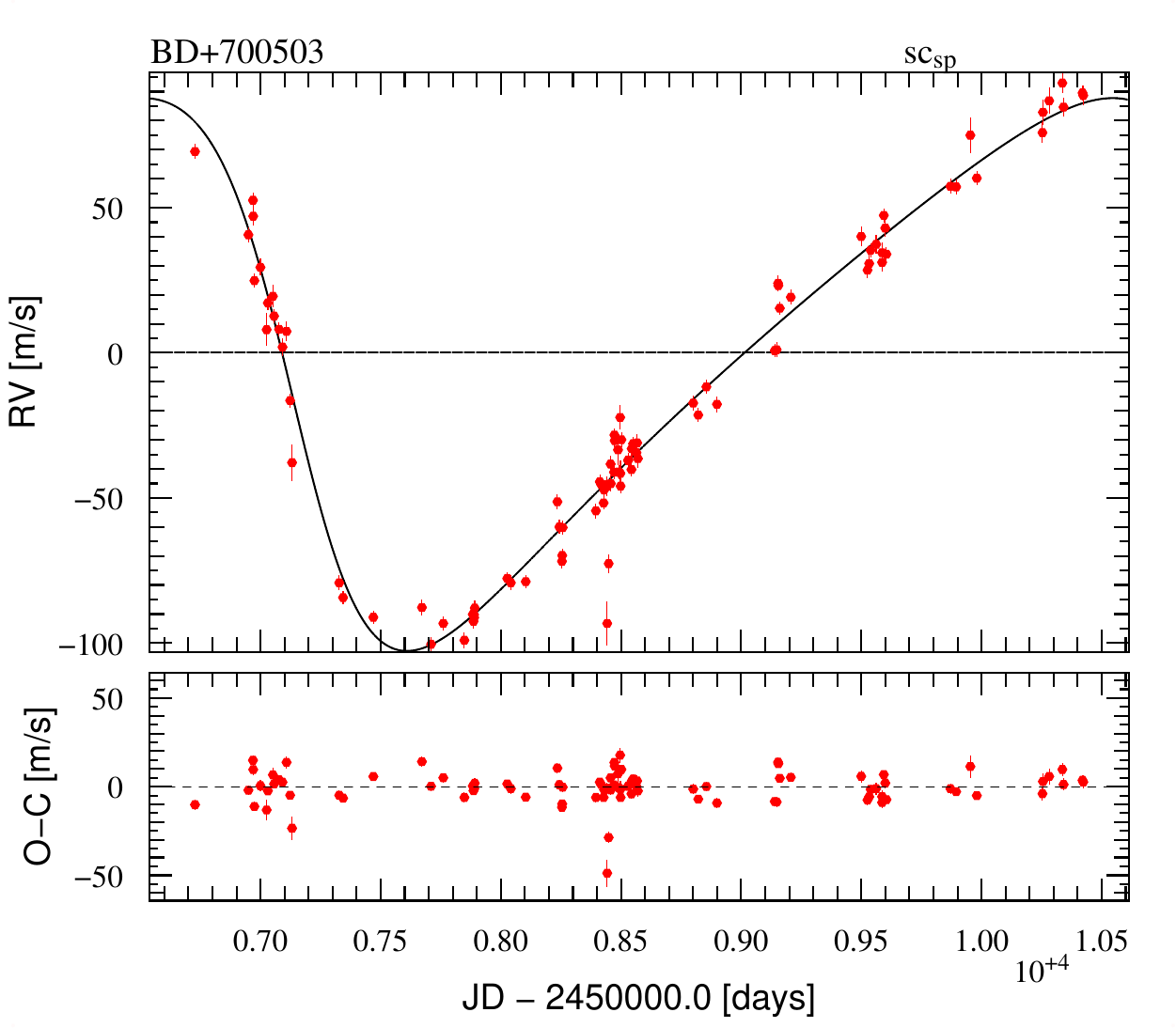}
    \includegraphics[width=0.48\linewidth,valign=c,clip=true,trim=0 0 0 0]{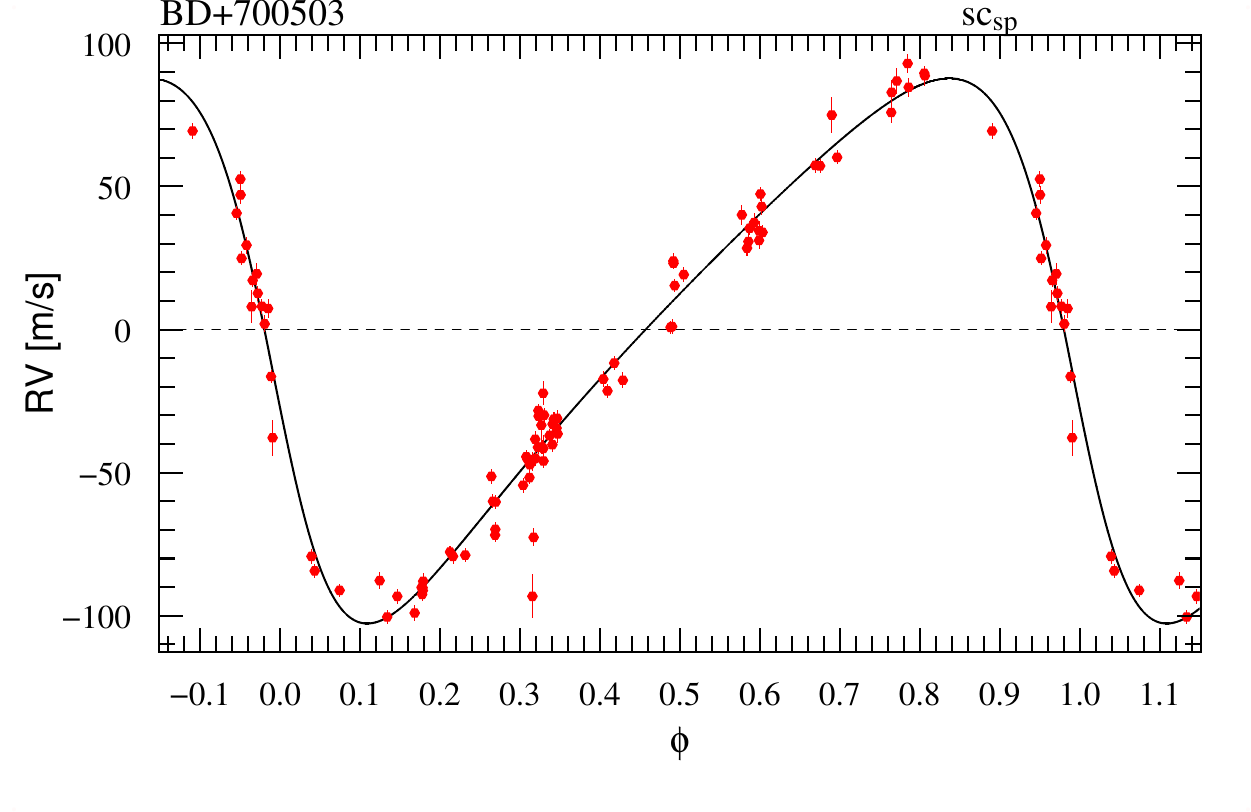}
    \includegraphics[width=0.48\linewidth,valign=c,clip=true,trim=0 0 0 0]{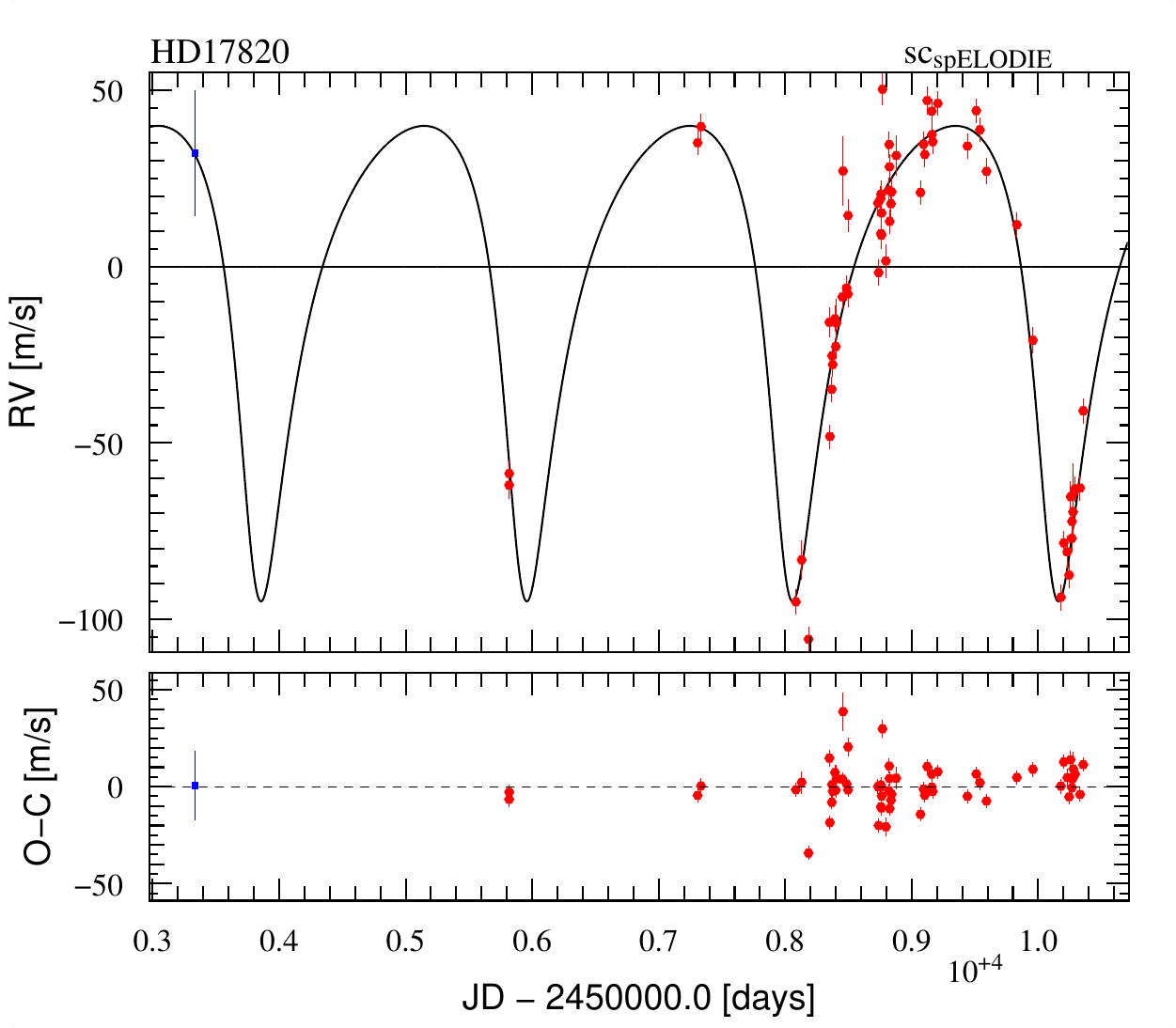}
    \includegraphics[width=0.48\linewidth,valign=c,clip=true,trim=0 0 0 0]{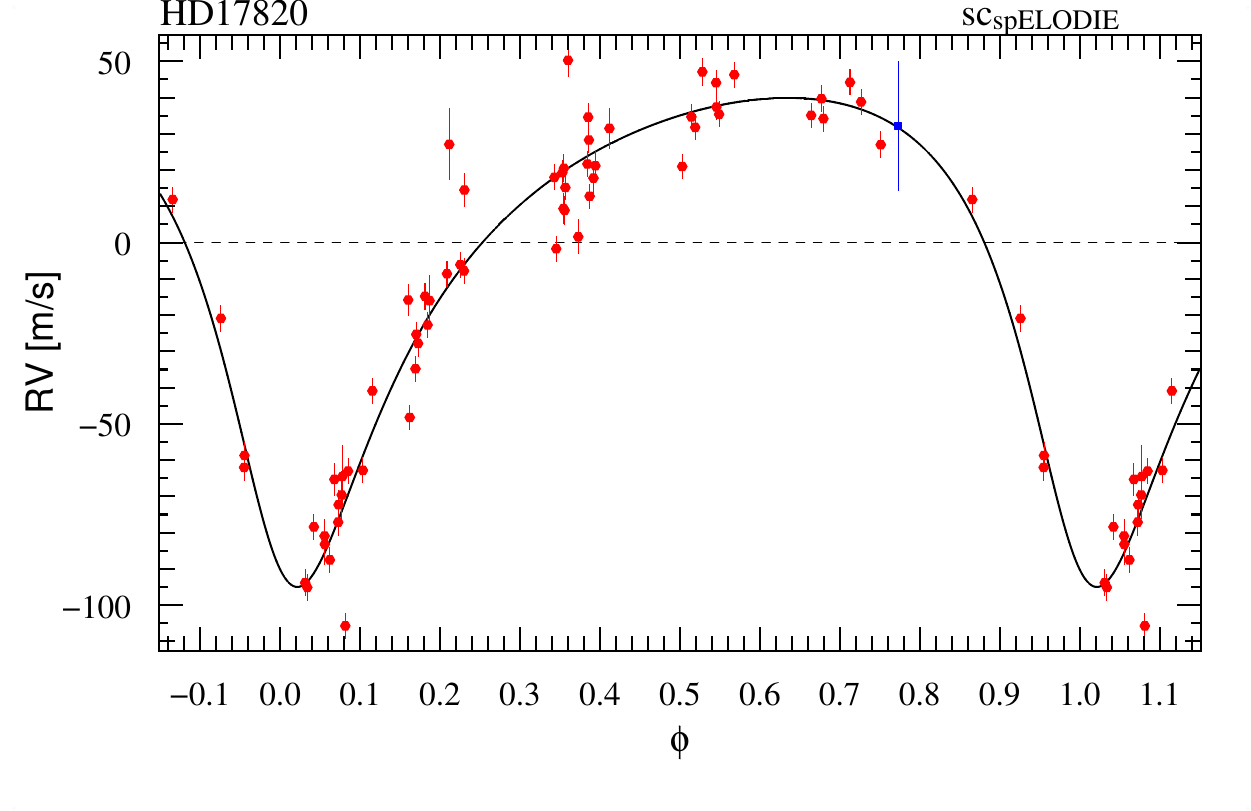}
    \includegraphics[width=0.48\linewidth,valign=c,clip=true,trim=0 0 0 0]{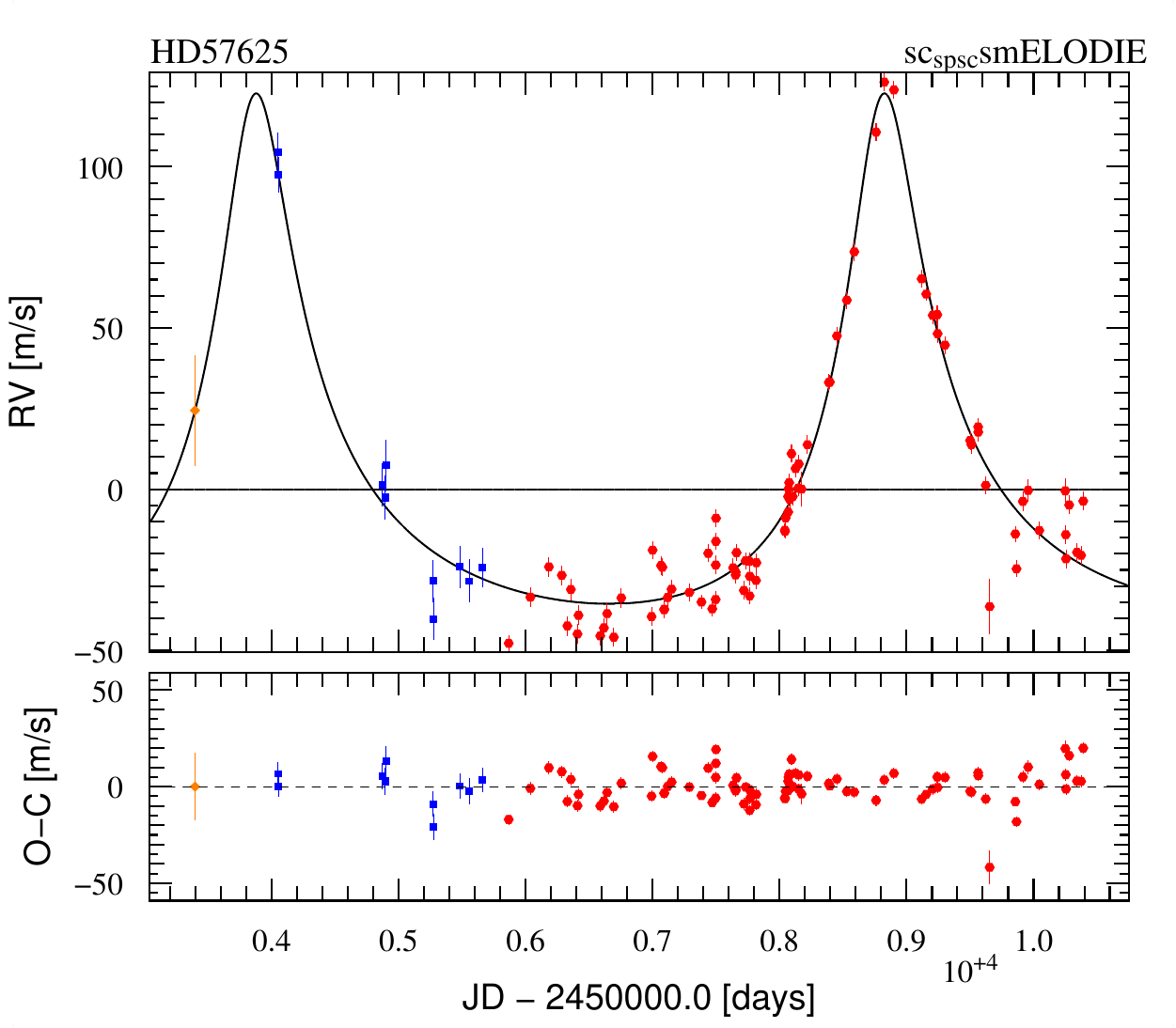}
    \includegraphics[width=0.48\linewidth,valign=c,clip=true,trim=0 0 0 0]{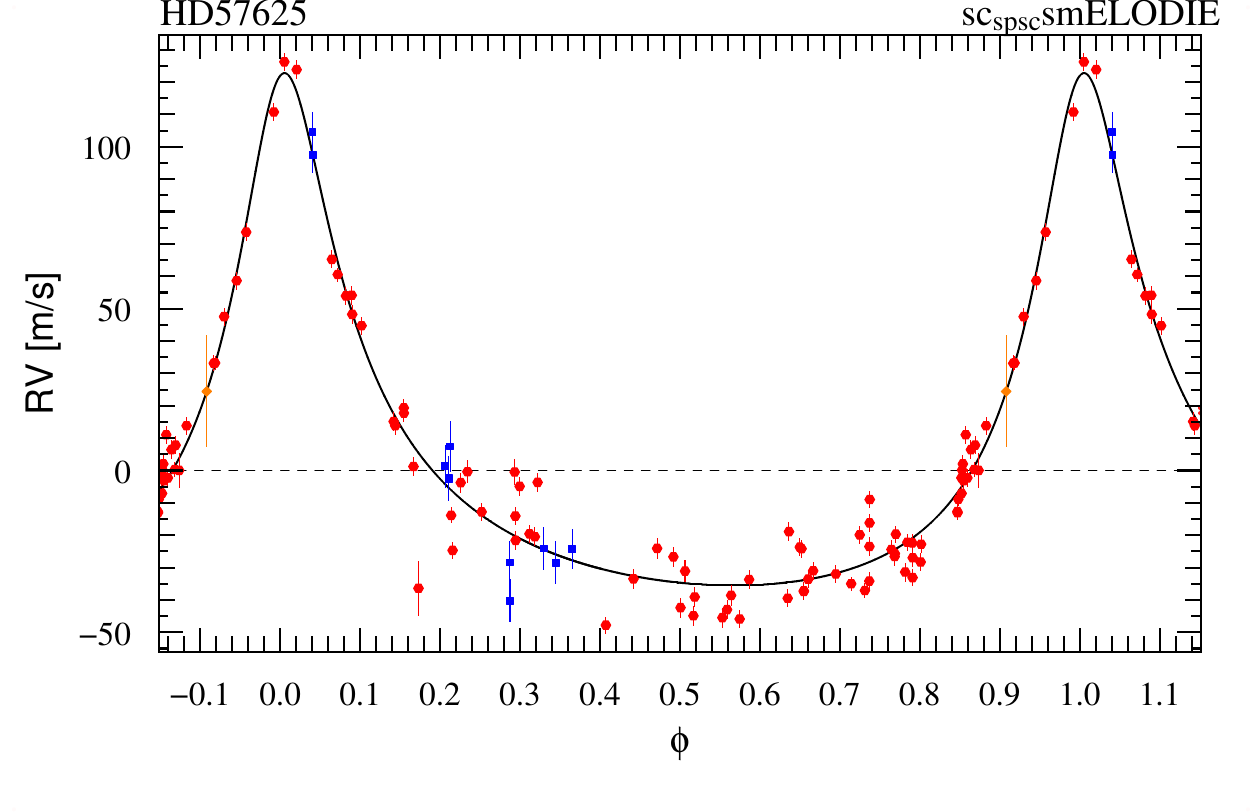}
    \caption{RV best fitting solutions with 1 single companion compared to observations for 4 planet candidates (excluding HD224016 which is shown in Figure~\ref{fig:hd224016_rv}) with respect to time (left column) and phase (right column). In this and subsequent figures, symbol colours are assigned sequentially (red, blue, orange, pink, and purple) to the available instruments, considered in the following order: SOPHIE+, SOPHIE, ELODIE, HIRES, and CORAVEL, skipping any instrument not used.}
    \label{fig:RVsolution_main_planet}
\end{figure}

\begin{figure}[hbt]
\centering
\includegraphics[width=0.48\linewidth,valign=c,clip=true,trim=0 0 0 0]{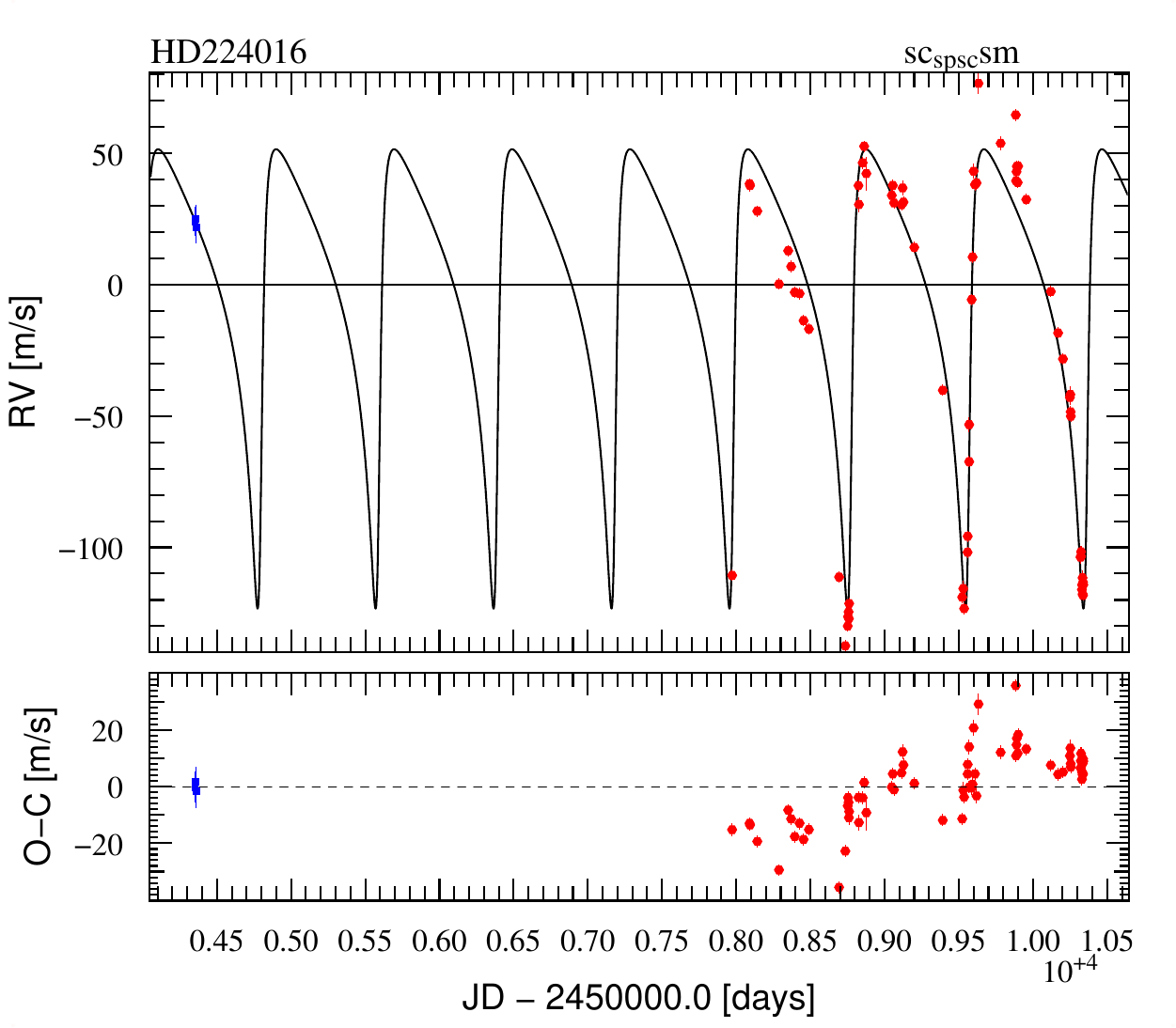}
    \includegraphics[width=0.48\linewidth,valign=c,clip=true,trim=0 0 0 0]{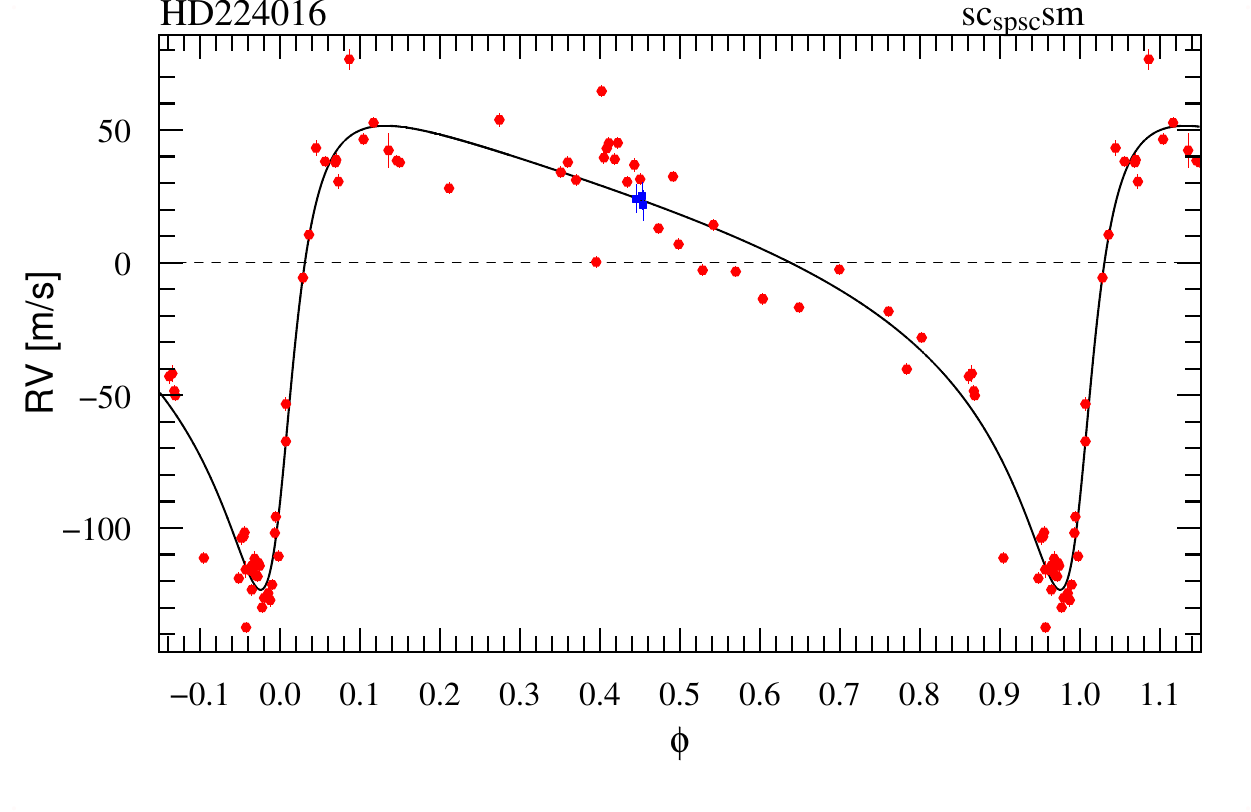}
    \includegraphics[width=0.65\linewidth,valign=c,clip=true,trim=0 0 0 0]{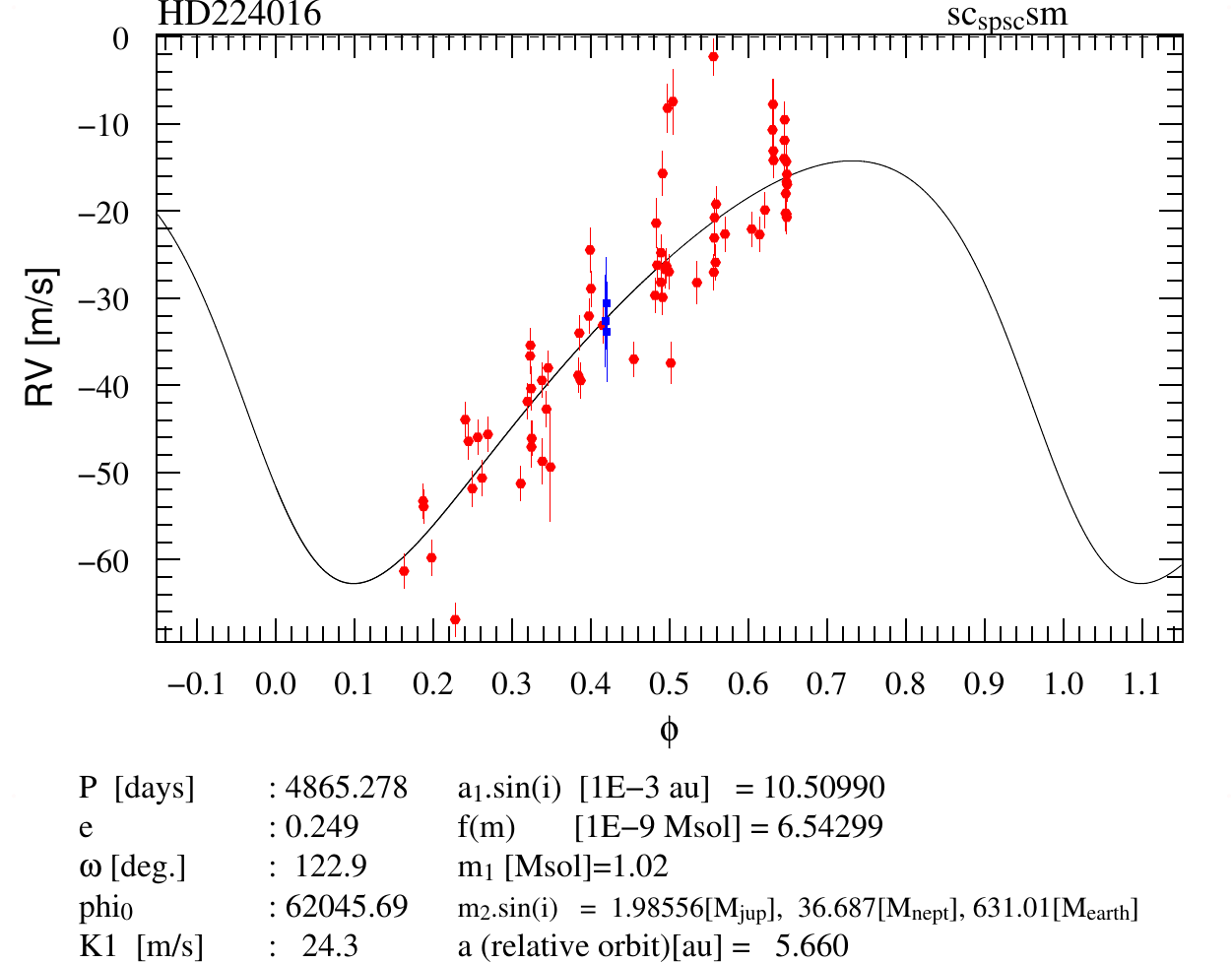}
    \caption{RV best fitting solutions compared to observations for HD224016. Top: 1 single companion, with respect to time (left column) and phase (right column). Bottom: the phase-folded diagram of the supplementary signal modeled by a well-fitting Keplerian. Symbol colours are assigned following the convention described in Fig.~\ref{fig:RVsolution_main_planet}. }
    \label{fig:hd224016_rv}
    \end{figure}

\begin{figure}
    \centering
    \includegraphics[width=0.48\linewidth,valign=c,clip=true,trim=0 0 0 0]{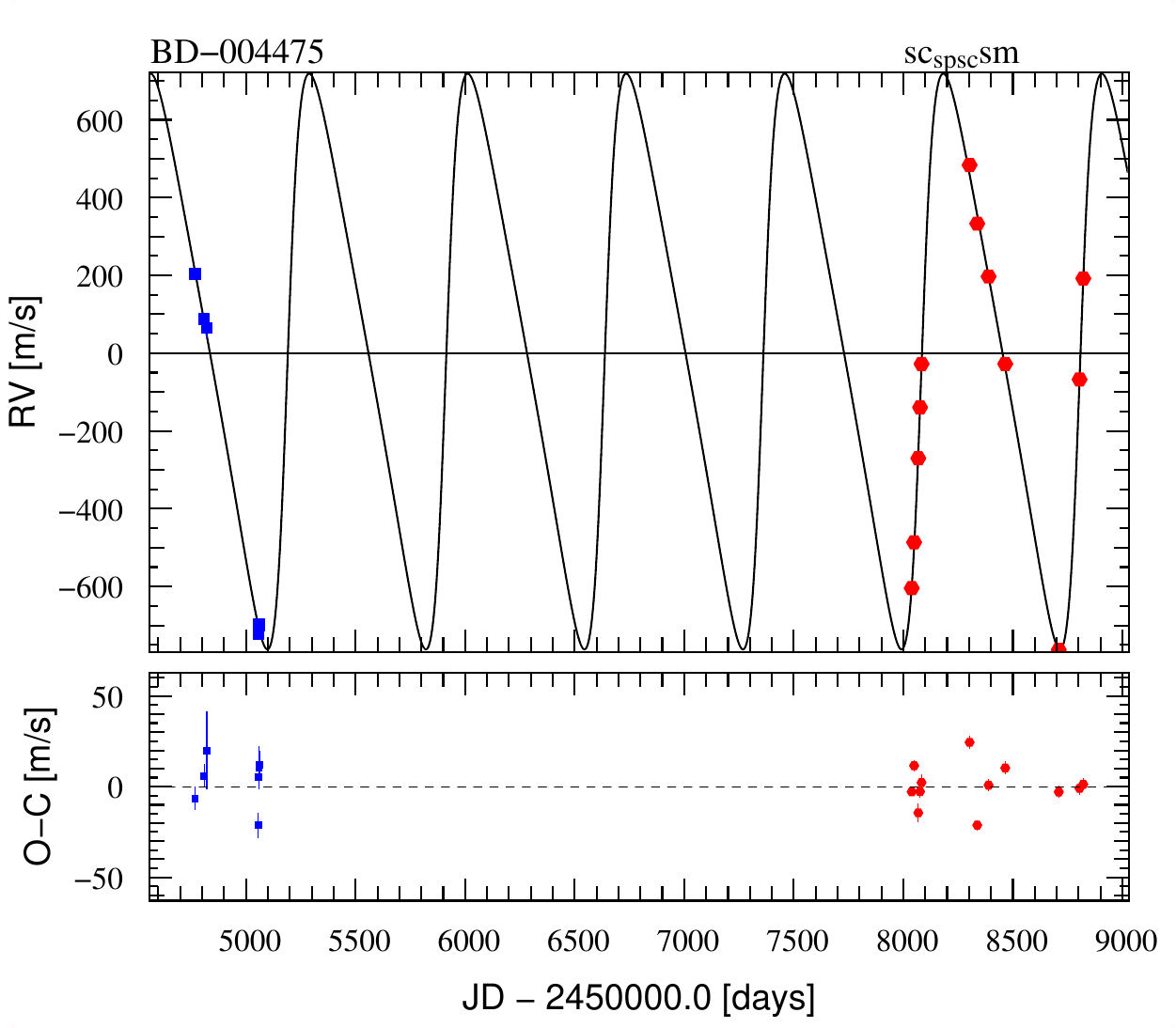}
    \includegraphics[width=0.48\linewidth,valign=c,clip=true,trim=0 0 0 0]{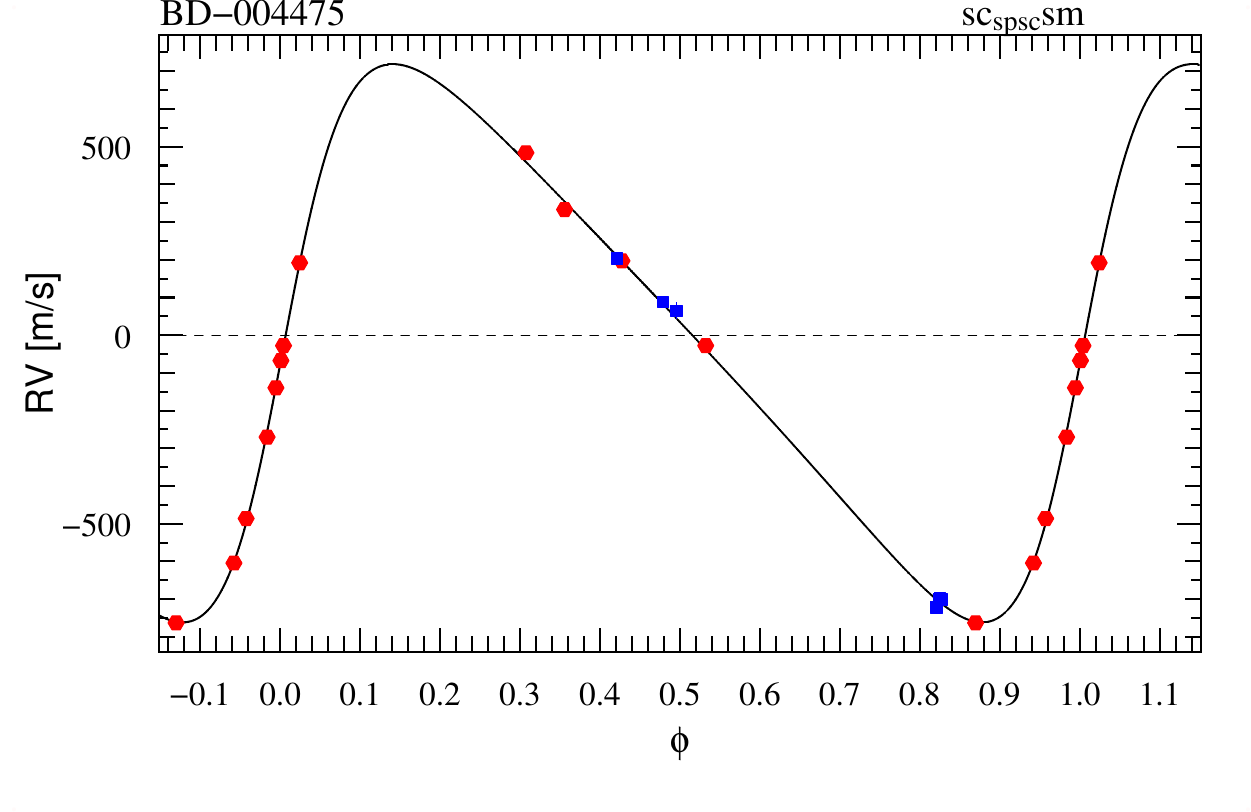}
    \includegraphics[width=0.48\linewidth,valign=c,clip=true,trim=0 0 0 0]{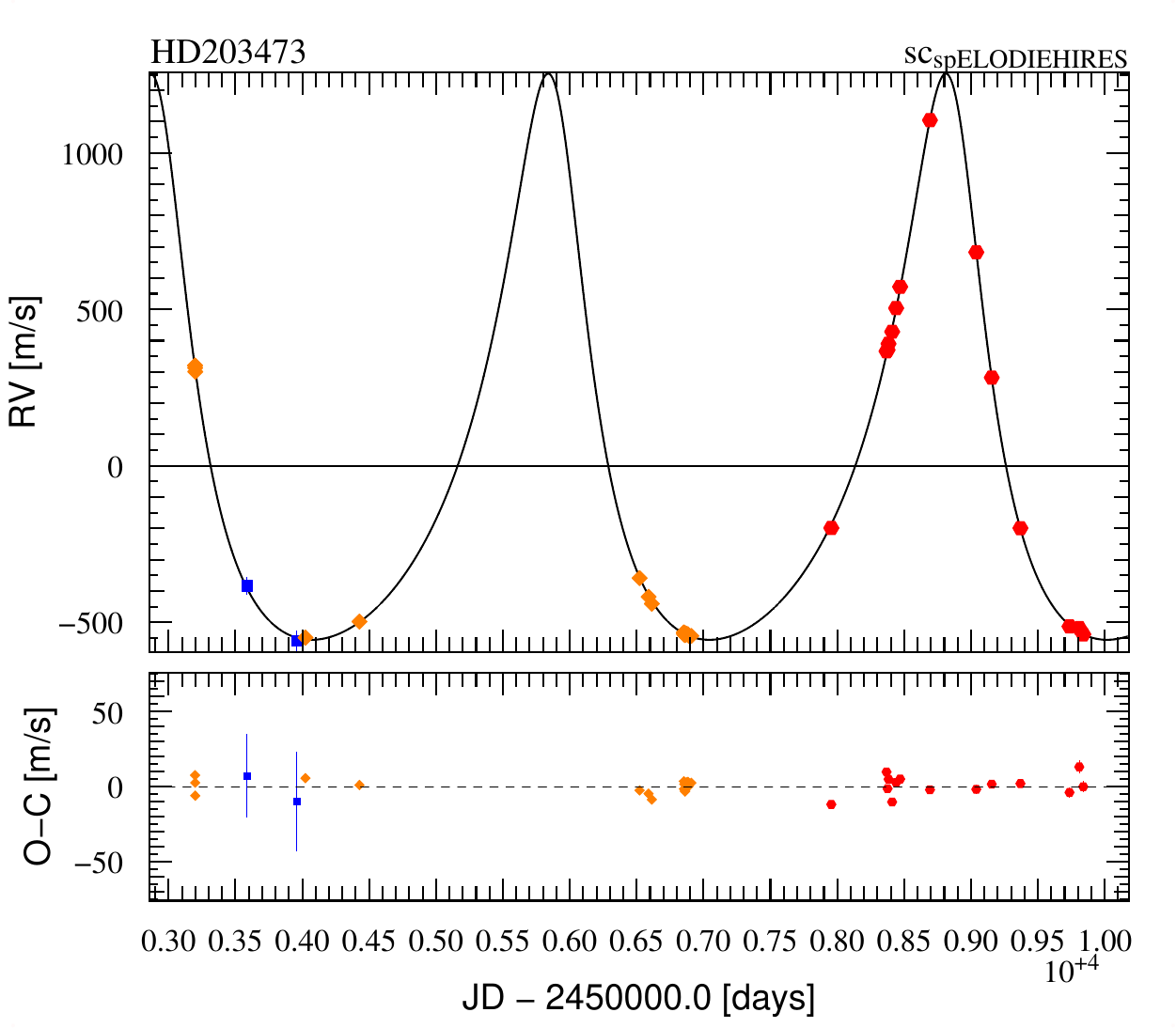}
    \includegraphics[width=0.48\linewidth,valign=c,clip=true,trim=0 0 0 0]{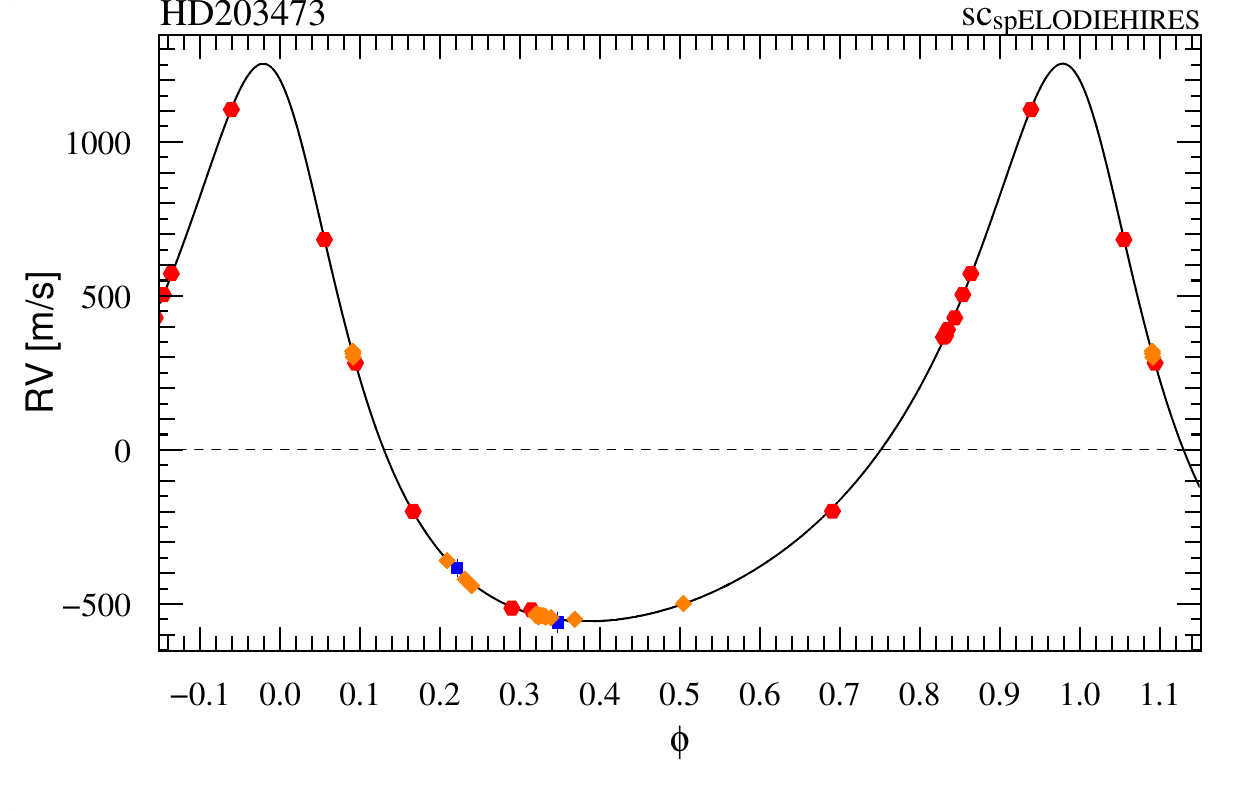}
    \includegraphics[width=0.48\linewidth,valign=c,clip=true,trim=0 0 180 0]{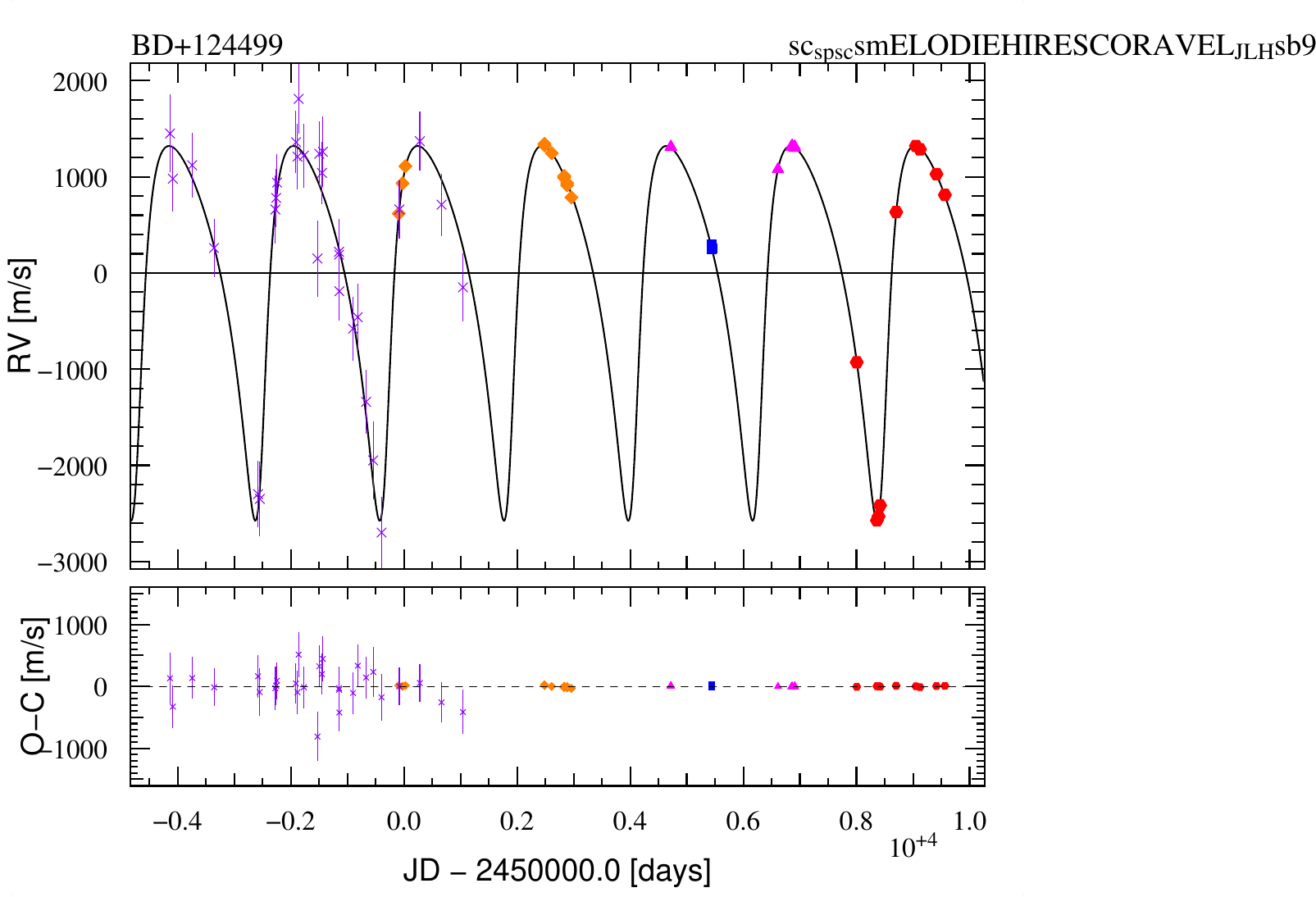}
    \includegraphics[width=0.48\linewidth,valign=c,clip=true,trim=0 0 180 0]{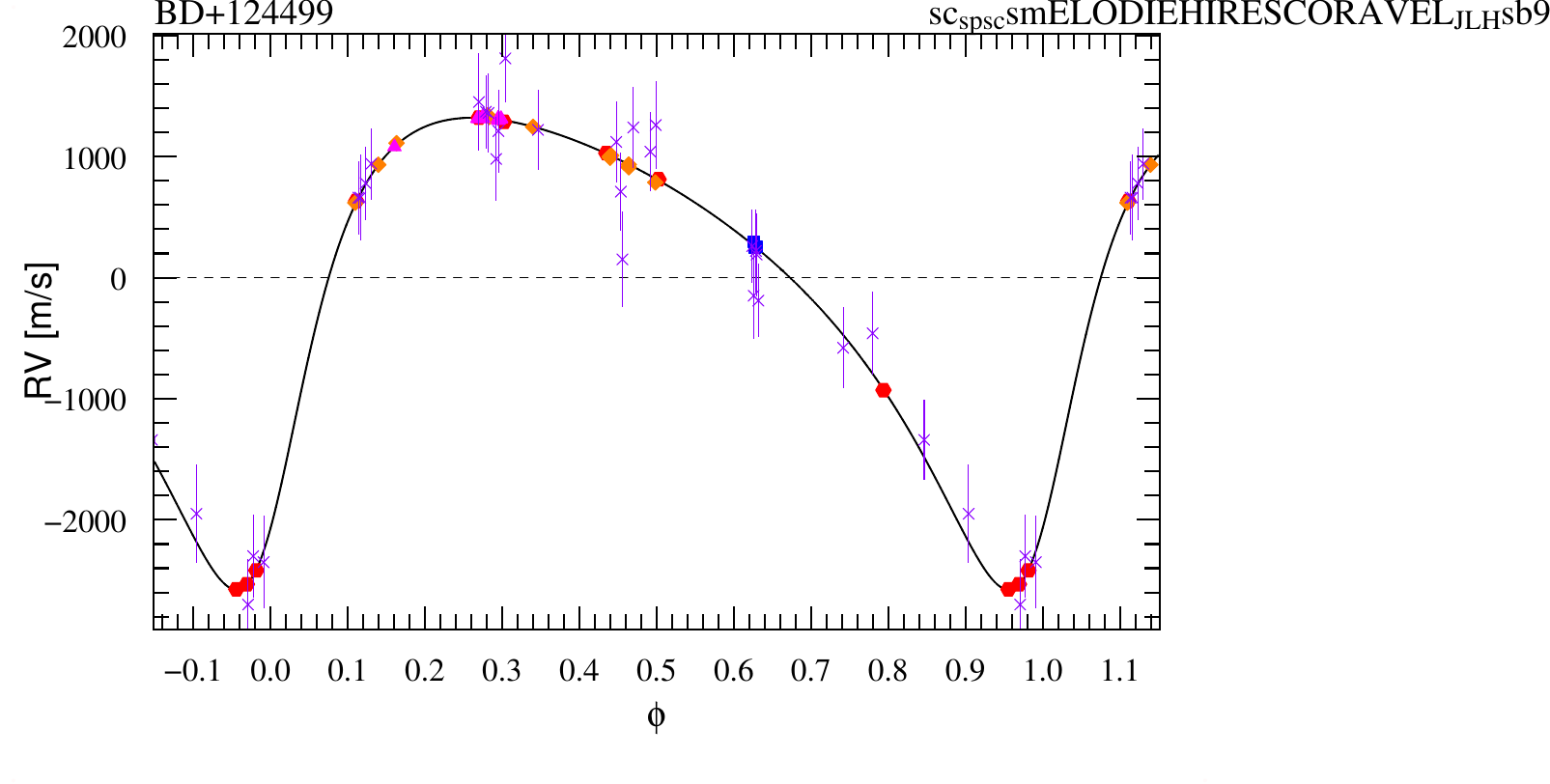}
    \includegraphics[width=0.48\linewidth,valign=c,clip=true,trim=0 0 0 0]{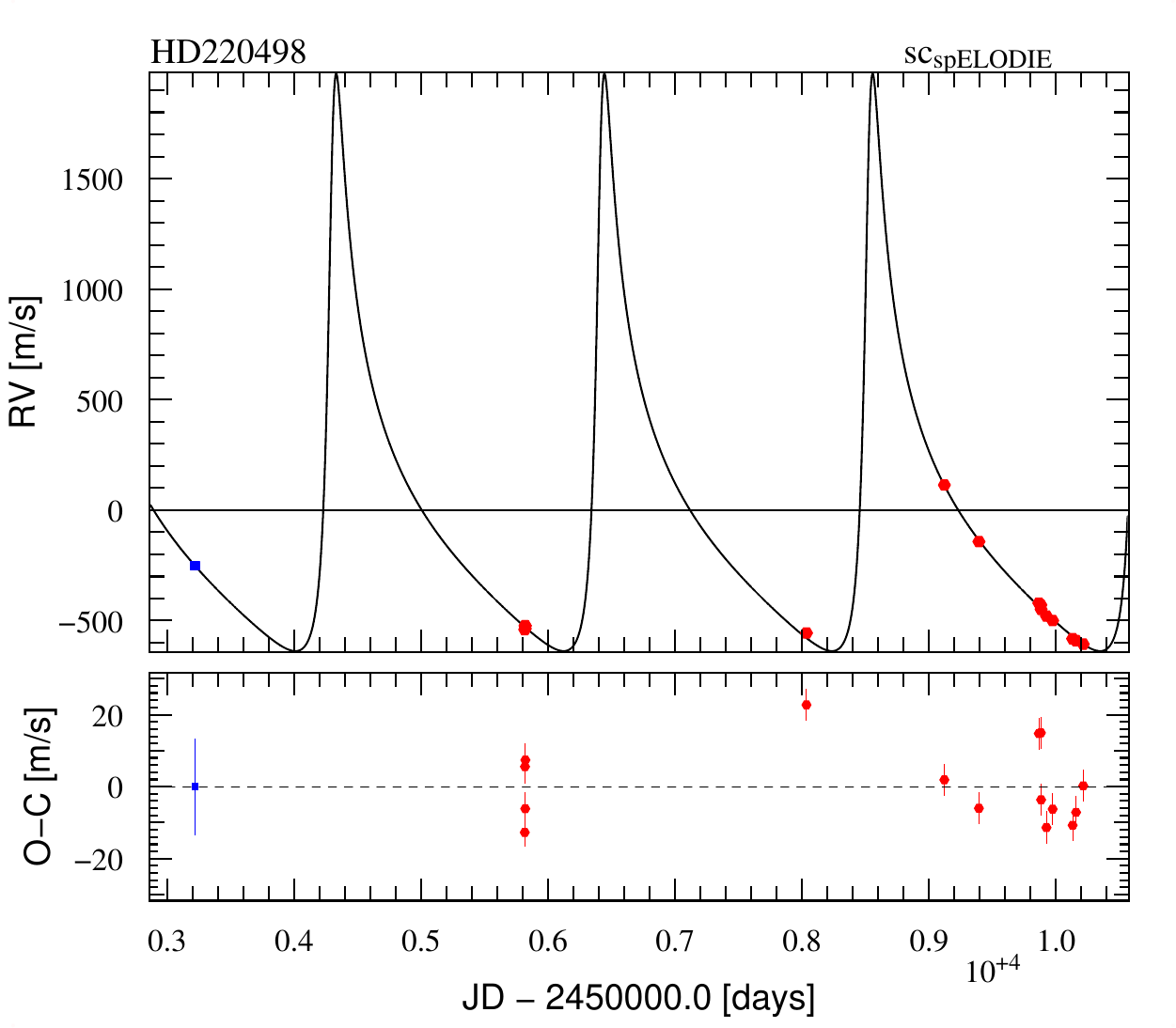}
    \includegraphics[width=0.48\linewidth,valign=c,clip=true,trim=0 0 0 0]{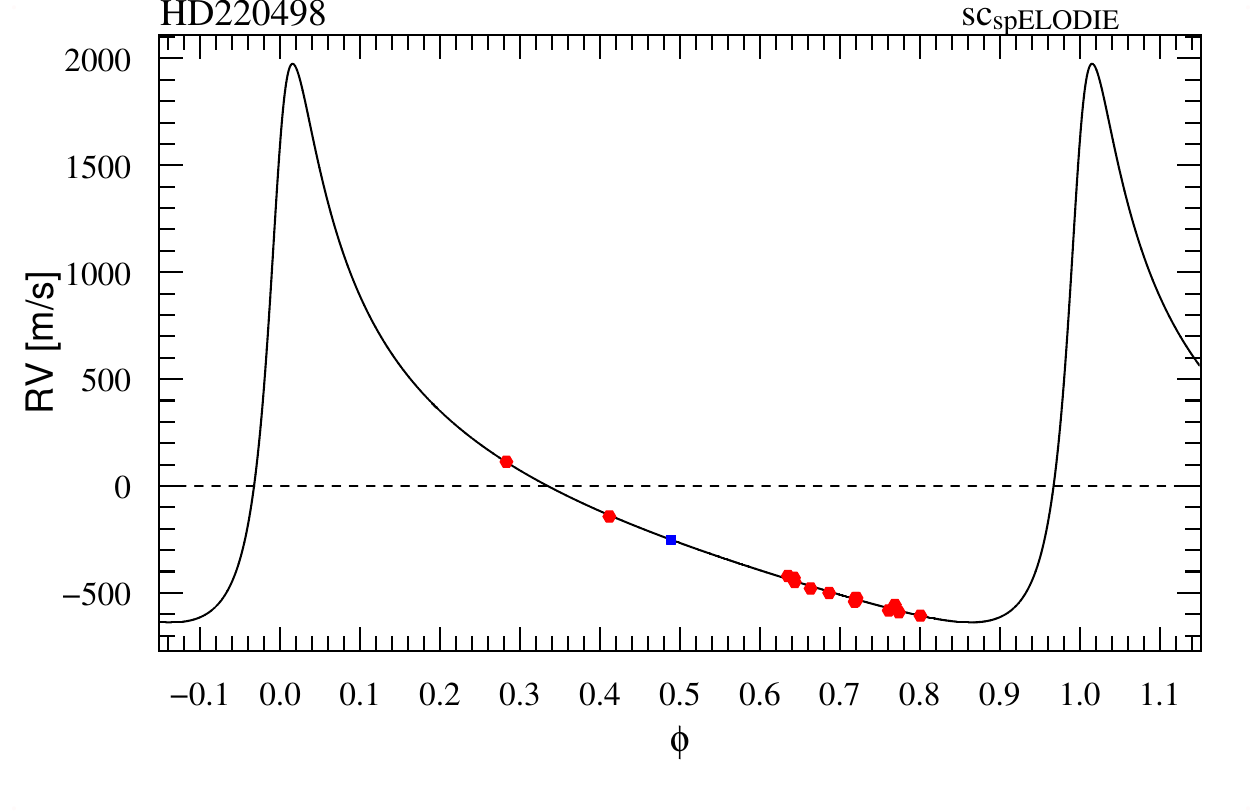}
    \caption{RV best fitting solutions with 1 single companion compared to observations for the 4 BD candidates, with respect to time (left column) and phase (right column). Symbol colours are assigned following the convention described in Fig.~\ref{fig:RVsolution_main_planet}.}
    \label{fig:RVsolution_main_BD}
\end{figure}

The RV models and data of the 65 systems are shown altogether in Fig.~\ref{fig:rvplots}.
We moreover show the RV data compared to their best fitting model for the 5 exoplanet candidates in Figs.~\ref{fig:RVsolution_main_planet} and ~\ref{fig:hd224016_rv} , and for the four BD candidates in Fig.~\ref{fig:RVsolution_main_BD}.   
We identified two systems with clear supplementary RV signal, HD160216 and HD224016,  both of which suggesting, a priori, the presence of another companion in the planet/BD domain. They are further discussed in Section~\ref{sec:triples}.

\begin{figure}
    \centering
    \includegraphics[width=0.48\linewidth,valign=c,clip=true,trim=0 0 0 0]{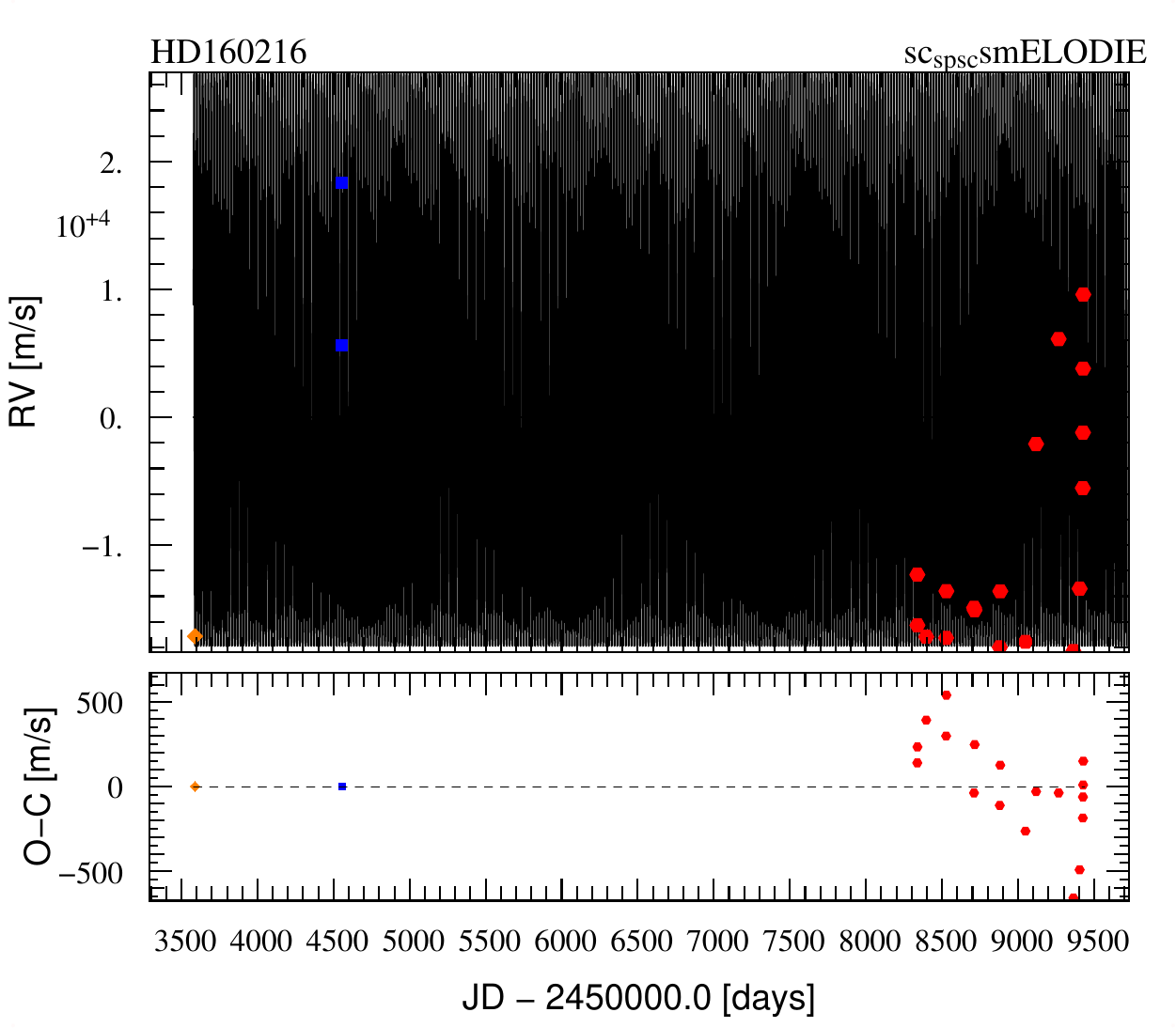}
    \includegraphics[width=0.48\linewidth,valign=c,clip=true,trim=0 0 0 0]{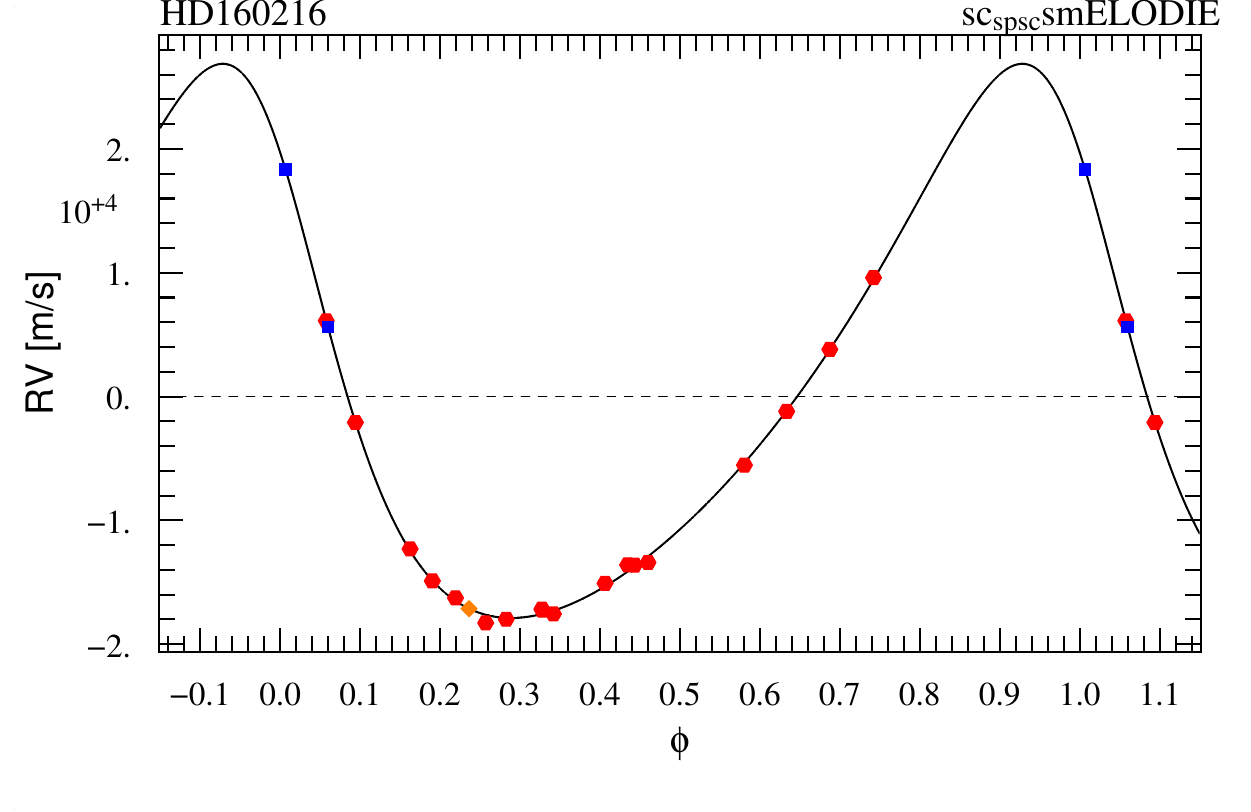}
    \includegraphics[width=0.65\linewidth,valign=c,clip=true,trim=0 0 0 0]{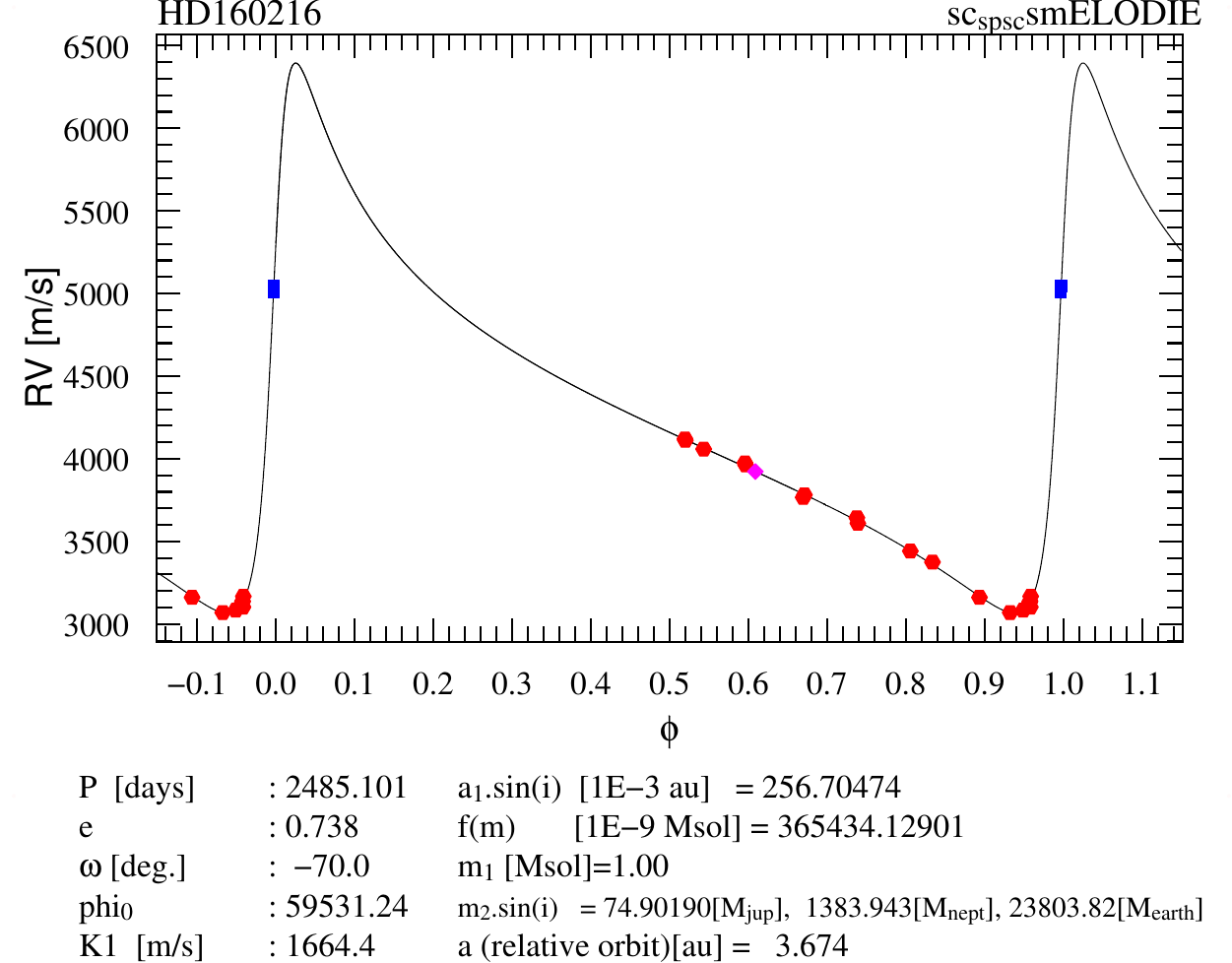}
    \caption{RV best fitting solutions with 1 single companion compared to observations for HD160216, with respect to time (left column) and phase (right column). As for HD224016, it shows evidence of another long-period signal, which tentative fit and deduced parameters are shown in the bottom panel. Symbol colours are assigned following the convention described in Fig.~\ref{fig:RVsolution_main_planet}. }
    \label{fig:HD160216_RV}
\end{figure}

At this stage, we did not investigate whether stellar activity or blending could account for part of the RV variations. Instead, we relied on the Gaia–Hipparcos astrometry presented in Section~\ref{sec:pmex} to confirm the presence of the candidates. In most cases, the astrometric signal was consistent with a massive companion, yielding a mass close to the $M\sin i$ inferred from the RV measurements. In Section~\ref{sec:individual}, we individually discussed, for few systems, the possible origin of RV variations, informed by the stellar activity indicators and astrometric signals. 

The  $M\sin i$ of five companions, BD+031552 B, BD+124499 B, BD+345002 B, HD77191 B and HD182274 B, were already published in other publications, as presented in  Table~\ref{tab:pub}. The $M\sin i$ that we obtained in this work are comparable, but for two systems, HD182274 and BD+031552, we found a discrepancy larger than 3$\sigma$. For  HD182274\,B, the $M\sin i$  was previously underestimated (327$\pm$24\,M$_{\rm J}$) due to an unconstrained orbital period and underestimated semi-amplitude, initially estimated to $8231\pm 54$\,days and $2.99\pm 0.16$\,km\,s$^{-1}$ assuming an eccentricity of 0.0~\citep{Escorza2019}. Here we obtained full completion of the orbit as shown in Fig.~\ref{fig:rvplots}, with a corrected period of 7705$^{+374}_{-345}$\,d, a semi-amplitude of $4.20\pm 0.47$\,km\,s$^{-1}$, an eccentricity of $0.21\pm 0.08$ and an $M\sin i$ of 438$\pm$40\,M$_{\rm J}$. For BD+031552\,B, the $M\sin i$ was previously overestimated (145$\pm$10\,M$_{\rm J}$) due to a lower precision of CORAVEL/VUES RV compared to SOPHIE's with an overestimation of the semi-amplitude, here $3.470^{+0.018}_{-0.017}$\,km\,s$^{-1}$ while~\citet{Sperauskas2019} published $4.56\pm 0.28$\,km\,s$^{-1}$. This led us to find a lower $M\sin i$ of 113$\pm$4\,M$_{\rm J}$ of BD+031552\,B.

\section{Astrometric analysis}
\label{sec:astrometry}
We used the astrometric data of Gaia DR3~\citep{Gaia2016,Gaia2023}  and Hipparcos~\citep{HIPPARCOS1997,HIPPARCOS2007} to better constrain the Keplerian solutions derived from RV in Section~\ref{sec:RVs}. We took advantage of a recently developed method, called GaiaPMEX for Gaia DR3 Proper Motion and Excess Noise analysis~\citep{Kiefer2025a,Kiefer2025b,Lagrange2025}. We describe the methodology and summarize the results in the following sections.

\subsection{Gaia-Hipparcos: using GaiaPMEX}
\label{sec:pmex}

The \verb+ruwe+ and the proper motion published in the Gaia DR3 for each of the 65 stars of our sample  are precious indicators of supplementary real accelerated motion beyond the single-star 5-parameter (5p, hereafter) model used to analyse the astrometric data of the main Gaia DR3 catalog. The \verb+ruwe+ is a rescaled version of the $\chi^2$ so that to be, in theory, centered on 1, if residuals were not to carry an excess beyond the single-star model: 

\begin{equation}
\textrm{\texttt{ruwe}} = \frac{1}{u_0\left(\textrm{G, Bp-Rp}\right)} \, \sqrt{\frac{\chi^2}{N_p-5}}
\end{equation}

with $u_0\left(\textrm{G, Bp-Rp}\right)$ a renormalisation factor introduced in~\citet{Lindegren2018DOC}. 
Values of \verb+ruwe+ different from 1 may not always indicate an alternative scenario to the single-star hypothesis. Uncertainties in the rescaling process employed by the Gaia DR3 reduction software and/or non-zero non-modeled calibration errors may indeed help explaining the abnormal \verb+ruwe+~\citep{Kiefer2025a}. The proper motion anomaly (PMa, hereafter; ~\citealt{Kervella2019,Kervella2022}\footnote{See also~\citet{Brandt2019,Brandt2021,BrandtMirek2021} for a different implementation}) is a more direct indicator of astrometric acceleration as it measures the change in linear motion (direction, speed) between the observations of Gaia (3-year baseline in the DR3) and the rate of change in sky position between the observations of Hipparcos and Gaia (25-year baseline).

Our code GaiaPMEX~\citep{Kiefer2025a} makes an analysis of the \verb+ruwe+, and PMa when the source is also observed with Hipparcos. GaiaPMEX accounts for the effects of source-specific astrometric noises and of a single additional companion of unknown mass and orbital parameters on the observed indicators. It produces maps with predictions of allowed mass and semi-major axis for the companion within confidence regions (68, 95 and 99.7\%) from using \verb+ruwe+, PMa or both together, that is if both may be explained by a single companion. The GaiaPMEX maps are shown in Fig.~\ref{fig:pmexmaps}. The key data used to run GaiaPMEX on the individual sources discussed in Section~\ref{sec:individual} are shown in Table~\ref{tab:pmexdata}. A larger table including the same data for all targets listed in Table~\ref{tab:main_info_65} will be published on public repository. 

For all of our targets, we found both Gaia DR3 and Hipparcos data. The GaiaPMEX maps using constraints from both \verb+ruwe+ and PMa are shown in Fig.~\ref{fig:pmexmaps}. 
On every maps, we added the RV companions reported in Table~\ref{tab:solutions} for the corresponding systems. We found that 51 RV companion felt within the 95\% confidence regions, among which 30 within the 68\% region. Other 14 RV companions felt outside the 95\% regions. The identified targets that belonged to these three categories are listed below divided in three categories:

\begin{itemize}
    \item[A.] RV companion whose $M\sin i$ felt within the 68\% confidence regions (30 systems): BD+031552, BD+183265, BD+304633, BD+345002, BD+700503, BD+820688, HD3412, HD7747, HD11638, HD17290, HD17820, HD27642, HD31464, HD41598, HD55578, HD57625, HD77191, HD94835, HD95516, HD100069, HD109033, HD110802, HD128799, HD153915, HD182274, HD183162, HD203473, HD211961, HD220498, HD285973. \\
    \item[B.] RV companion which $M\sin i$ felt outside the 68\%, but inside the 95\%, confidence regions (21 systems): BD-004475, BD+124499, BD+141353, BD+423577, HD16663, HD26421, HD31949, HD35147, HD94979, HD120065, HD126170, HD126453, HD131582, HD142006, HD160506, HD182335, HD184979, HD195872, HD196218, HD206315, HD238135. \\
    \item[C.] Companions which $M\sin i$ felt outside the 95\% confidence regions (14 systems): BD+190541, BD+362517, BD+392408, BD+393362, BD+483755, HD12536, HD14070, HD15851, HD99176, HD115557, HD134043, HD160216, HD160933, HD224016.
\end{itemize}

Thus, we found that the vast majority of systems, 51 out of 65, were compatible with the astrometric observations analyzed using GaiaPMEX. This agreement supports the interpretation that the same companions are detected in both radial velocity (RV) and astrometry. These joint detections would allow tighter constraints on the systems’ properties (see below).

Of the remaining 14 systems, 12 hosted companions whose RV-derived minimum masses, $M\sin i$, lay below the astrometric confidence regions. So for these 12 compagnons, the agreement between RV and astrometry might be good if a nearly face-on configuration is assumed for the orbital inclination: a low sini would thus imply a high true mass.

In the two remaining systems, HD224016 and HD160216 (planet candidate and binary, respectively, see Table~\ref{tab:solutions}), the RV variations exhibited two distinct signals. In both cases, the well-constrained, shorter-period RV companion was incompatible with the astrometric confidence maps. An additional companion is therefore required to reconcile the RV and astrometric observations.

To conclude, based on the GaiaPMEX analysis presented here, the astrometric Gaia–Hipparcos signals of 63 of the 65 systems studied appeared broadly consistent with the existence of the companions and with the estimated orbital periods, while providing constraints on their true masses.

\subsection{Joined RV and astrometry analyses with GaiaMCMC}
\label{sec:gaiaMCMC}

Here, we aimed to determine the true masses and orbital inclinations of the RV companions whose minimum masses, $M\sin i$, were below $150,M_{\rm J}$ within their uncertainties. This sample comprised among the 65 systems reported in Table~\ref{tab:solutions}, 28 a priori single systems with a companion mass $<$150\,M$_{\rm J}$, and 2 two-companion systems, HD160216 and HD224016. 

We used a home-made code, called GaiaMCMC, based on \verb+emcee+~\citep{ForemanMackey2013}, to perform an MCMC sampling of an 11-parameters model of the astrometric photocenter's orbit corresponding to the Gaia and Hipparcos observations. They included the Keplerian parameters ($P$, $e$, $\omega$, $I$, $\Omega$, $T_p$),  the mass of the companion $M_b$, the parallax $\varpi$, the star mass M$_\star$, radius R$_\star$, and age. The log-likelihood of the problem determined the probability of GaiaDR3 RUWE, Gaia--Hipparcos PMa, observed GaiaDR3 parallax, GaiaDR3 $G$-band magnitude, given the model of the photocenter's orbit. All parameters are varied within priors determined from the RV solutions, that are shown in Table~\ref{tab:priors}. According to the typical dispersion around  the~\citet{Torres2010} relationships, we quadratically added a 6\% and 3\% uncertainty to the $M_\star$ and $R_\star$ errors indicated in Table~\ref{tab:star_info_65}. The log-likelihood was defined as: 

\begin{align}
\ln \mathcal L = \ln \mathcal L_{\rm ruwe} + \ln \mathcal L_{\rm PMa} + \ln \mathcal L_{\rm \varpi} + \ln \mathcal L_{G}
\end{align}

where: 
{\small
\begin{align}\label{eq:linelihoods}
\ln \mathcal L_{\rm ruwe} &= -0.5 \, \left( \frac{\left(\left<{\rm UEVA}^{1/3}\right>-{\rm UEVA}_{\rm ruwe}^{1/3}\right)^2}{\sigma_{\rm UEVA}^2} +  \ln \sigma_{\rm UEVA}^2 \right)  \nonumber \\ 
\ln \mathcal L_{\rm PMa} &= -0.5 \sum_{i \in \{ra,dec\}} \left( \frac{\left(\left<{\rm PMa}_i\right>-{\rm PMa}_{i,{\rm HG3}}\right)^2}{\sigma_{{\rm PMa}, i}^2+\sigma_{{\rm PMa},i,{\rm HG3}}^2} +  \ln \left(\sigma_{{\rm PMa}, i}^2+\sigma_{{\rm PMa},i,{\rm HG3}}^2\right) \right) \nonumber \\ 
\ln \mathcal L_{\rm \varpi} &= -0.5 \, \left( \frac{\left(\varpi+\left<\delta\varpi\right>-\varpi_{\rm G3}\right)^2}{\sigma_{\varpi,DR3}^2+\sigma_{\delta\varpi}^2} +  \ln \left(\sigma_{\varpi,DR3}^2+\sigma_{\delta\varpi}^2\right) \right) \nonumber \\ 
\ln \mathcal L_{G} &= -0.5 \, \left( \frac{\left(\left<G\right>-G_{G3}\right)^2}{\sigma_{G}^2 + 0.1^2} +  \ln \left(\sigma_{G}^2 + 0.1^2\right) \right) 
\end{align}
}

The UEVA (unbiased estimator of variance aposterior) of the astrometric residuals of the single-star model fit was properly defined with respect to \texttt{ruwe} in~\citet{Kiefer2025a}. The use of the Gaussianised UEVA$^{1/3}$ instead of \texttt{ruwe} was also thoroughly explained in~\citet{Kiefer2025a}. The uncertainties, $\sigma_D$, and the average model values, $\langle D \rangle$, for each observable ($D$) were estimated using bootstrap resampling of the Gaia DR3 \texttt{ruwe}, PMa, parallax  $\varpi$, and $G$ measurements along the photocenter orbit model. The photocenter orbit was uniquely defined for each walker at every MCMC iteration. Random realizations of astrometric noise were added to the photocenter orbit model during the bootstrap procedure.
 
The mass-luminosity relationships that were used to determine the luminosities of the companion and the host star in order to calculate the photocenter position \citep{Kiefer2021}, as well as the total $G$-magnitude of the system, were taken assuming a ZAMS age uniformly distributed within 1--10\,Gyr using the ATMO-CEQ modeled isochrones~\citep{Phillips2020} from 1\,M$_{\rm J}$ to 0.07\,M$_\odot$, BHAC2015 modeled isochrones~\citep{Baraffe2015} from 0.07 to 0.9\,M$_\odot$ and \citet{Malkov2007} empirical model from 0.9 to 30\,M$_\odot$. Constant luminosities are assumed below 1\,M$_{\rm J}$ since planets with a lower mass have a negligible luminosity compared to the star. The magnitude is corrected for a stellar radius difference compared to the ZAMS star model by an offset $+5 \log R_\star/R_{\rm ZAMS}$. The total modeled $G$ magnitude was compared to the observed Gaia $G$ magnitude in the likelihood, assuming an error of 0.1 corresponding to a luminosity error of 10\%.

\begin{table}[hbt]
    \centering
    \caption{Prior distributions of sampled parameters in the MCMC. }
    \label{tab:priors}
    \begin{tabular}{lcc}
        Parameter &  type & bounds or law \\
        \hline 
        $M_b$ & log-uniform & 0.01 M$_{\rm J}$ -- M$_\star$   \\
        Age & log-uniform & 1 -- 10\,Gyr \\
        $\Omega$ & uniform &  $0$ -- $2\pi$ \\
        $I$ & uniform &  $0$ -- $\pi/2$ \\
        $\varpi$ & uniform & 0 -- $\infty$ mas \\
        $P$ & gamma & $\mathcal N$($P_{\rm rv}$,$\sigma_{P}^2$)   \\ 
        $e$ & gamma &  $\mathcal N$($e_{\rm rv}$,$\sigma_{e}^2$) \\
        $\omega$ & normal &  $\mathcal N$($\omega_{\rm rv}$,$\sigma_{\omega, }^2$)  \\
        $T_p$ & normal &  $\mathcal N$($T_{p,\rm rv}$,$\sigma_{Tp}^2$)  \\
        $M_{\rm star}$ & normal & $\mathcal N$($M_\star$,$\sigma_{M_\star}^2$)  \\
        $R_{\rm star}$ & normal & $\mathcal N$($R_\star$,$\sigma_{R_\star}^2$)  \\
        \hline
    \end{tabular}
\end{table}

We ran 22 walkers, twice the number of free parameters, for a maximum of 100,000 steps and applied a burn-in rate of 50\%. The results of the MCMC runs applied on the 29 systems identified above are summarized in Table~\ref{tab:mcmc_results}. When applicable, we  distinguished prograde ($I<90^\circ$; counter-clockwise on sky) and retrograde ($I>90^\circ$; clockwise on sky) orbits, both of which, in some cases, leading to equally good solutions. We imposed an upper limit of 0.6 on the mass ratio when the RV cross-correlation function showed neither a double peak nor evidence of strong blending.
Among single-companion systems: 
\begin{itemize}
\item We could fully confirm that the four planet candidates, BD+304633\,b, BD+700503\,b, HD17820\,b and HD57625\,b were indeed planets; the only exception was BD+304633\,b whose true mass straddles the planet-BD boundary at 14.4$^{+5.5}_{-3.8}$\,M$_{\rm J}$. The fifth star hosting a planet candidate, HD224016, actually hosts two compagnons: a planet and a planet or a BD (see discussion below and Section \ref{sec:hd224016_indiv}). \\

\item We could fully confirm one BD around BD-004475; and reject HD203473\,B, a stellar companion, instead, with a true mass $\sim$100--120\,M$_{\rm J}$; the companion of HD220498 is still undetermined with solutions in the BD, as well as in the stellar, regime. BD+124499 is a likely triple system ; it is discussed further below and in Section~\ref{sec:bd+124499_indiv}. \\ 

\item Among the 20 systems hosting a companion with $M\sin i$ between $85$ and $150,M_{\rm J}$, we confirmed that HD27642 B had a true mass below $150,M_{\rm J}$. The true mass of HD153915 B remained uncertain at $145^{+33}{-29},M{\rm J}$, while eleven companions were found to have true masses above $150,M_{\rm J}$. The seven remaining systems, BD+031552, BD+393362, HD15851, HD26421, HD115557, HD126453, and HD131582, showed inconsistencies between their RV solutions and the astrometric data and are further discussed below.
\end{itemize}

In total, we identified ten systems for which at least one astrometric observable differed from the model prediction by more than 3$\sigma$, that is having $\|Z{\rm-score}\|>3$. They are divided into two categories: 
\begin{itemize} 
\item $Z$-score within $3$–$5\sigma$: BD+031552, BD+393362, HD15851, HD126453, and HD131582. Except for HD15851 and HD126453, these systems are candidates for hosting additional companions, although the evidence is insufficient to draw a firm conclusion. For HD15851 and HD126453, RV modeling alone did not constrain the orbital parameters precisely enough. A more robust characterization of these systems would require a joint fit to the RV time series and astrometric data. We did not investigate these cases further because the companions are almost certainly of stellar mass ($>150\,M_{\rm J}$), placing them outside the scope of this paper. \\

\item $Z$-score $>$5$\sigma$: BD+124499, HD26421, HD115557, HD160216, and HD224016. These discrepancies provided strong evidence for at least one additional companion in each system. For HD160216 and HD224016, the astrometry corroborated the astrophysical origin of the additional signal detected in the RV data.
\end{itemize}

We discuss individually the single systems with either a planet mass (BD+304633\,b, BD+700503\,b, HD17820\,b, HD57625\,b), a brown dwarf mass (BD-004475\,B, HD220498\,B), or a  substellar mass rejected (HD203473\,B),  in Appendix~\ref{sec:individual}. Furthermore, the five systems with most compeling evidence for additional companions (BD+124499, HD26421, HD115557, HD160216, HD224016) are discussed individually in Section~\ref{sec:multi} and Appendix~\ref{sec:triples}. A summary of the results is given in Section~\ref{sec:summary}, Table~\ref{tab:final}.

\subsection{Joint RV and astrometry fit for two-companions systems}
    \label{sec:multi}
 For systems with a single companion, using the RV-derived Keplerian solution to define the priors was sufficient to fit the astrometric data and derive posterior distributions for the orbital inclination, true companion mass, and longitude of the ascending node, $\Omega$. In contrast, for systems hosting additional companions with highly degenerate orbital solutions, a joint fit of the RV time series and the Gaia–Hipparcos data was required. For the analysis of all two-companion systems presented in this section, we therefore used the Python software \verb+emcee-fit+ \citep{Lagrange2025}, which enabled the joint fitting of the RV time series and the Gaia–Hipparcos data.   
 
    We moreover enhanced \verb+emcee-fit+ to employ the GaiaMCMC likelihood -- accounting for RV, Hipparcos--Gaia astrometry "à la GaiaPMEX", and the $G$-mag photometry. We also used the Hipparcos PMa obtained from subtracting Hipparcos-Gaia PM from the Hipparcos-2 proper motion, with a log-likelihood similar to the one defined for the PMa of GaiaDR3 in eq.~\ref{eq:linelihoods}. We ran full two-component MCMC sampling of the two-orbit models with 100 walkers and enough iterations beyond 300,000 to reach convergence, and showed the results after burning a sufficient number of iterations, and selecting walkers whose log-likelihoods reached at least beyond $\ln {\mathcal L}_{\rm max}-25$, to allow focusing on the converged posteriors. A factor 10 thinning was applied to display the posterior distributions. The prior considered for the different parameters sampled in the MCMC are detailed in Table~\ref{tab:emcee_priors}. We always assume that companion C is exterior to companion B, and thus its period must be larger.

 \begin{table}[hbt]
    \centering
    \caption{Prior distributions of sampled parameters in \texttt{emcee-fit}. }
    \label{tab:emcee_priors}
    \begin{tabular}{lcc}
        Parameter &  type & bounds or law \\
        \hline 
        \multicolumn{3}{c}{For each companion} \\
        mass & uniform & 1 M$_{\rm J}$ -- M$_\star$   \\
        $e$ & uniform &  0 -- 0.99 \\
        $\omega$ & uniform &  0 -- $2\pi$  \\
        $I$ & uniform &  $0$ -- $\pi$ \\
        $\tau_0$ & uniform &  0 -- $2\pi$  \\
        $\Omega$ & uniform &  $0$ -- $2\pi$ \\
        \hline
        \multicolumn{3}{c}{For companion B\tablefootmark{a}} \\
        $P_B$ & uniform &  $P_{\rm rv, B} \pm 5\,\sigma_P$ \\ 
        \hline 
        \multicolumn{3}{c}{For companion C\tablefootmark{b}} \\
        $P_C$ & log-uniform &  $>$\,\!$P_B$ -- 1000 years \\ 
        \hline
        \multicolumn{3}{c}{For the central star} \\
        $M_{\rm star}$ & normal & $\mathcal N$($M_\star$,$\sigma_{M_\star}^2$)  \\
        $R_{\rm star}$ & normal & $\mathcal N$($R_\star$,$\sigma_{R_\star}^2$)  \\
        Age & uniform & 1 -- 10\,Gyr \\
        $\varpi$ & uniform & $\varpi_{\rm DR3} \pm 5\,\sigma_{\varpi}$ \\
        \hline
        \multicolumn{3}{c}{For each RV instrument} \\
        $V_0$ & uniform & \tablefootmark{c}$V_{\rm ref}$ $\pm$ 2 \,km\,s$^{-1}$ \\
        \hline
    \end{tabular}
    \tablefoot{\\
    \tablefoottext{a}{The period of companion B is uniformly sampled within the extended range determined from the RV analysis. } \\
    \tablefoottext{b}{The period of companion C, assumed to be exterior to the orbit of companion b, is uniformly sampled from above the period of $b$ up to 1000 years.} \\
    \tablefoottext{c}{The reference value $V_{\rm ref}$ is fixed either to the average measured RV of the instrument timeseries or the $V_0$ of another instrument.}
    }
\end{table}
    
    When combining SOPHIE+, SOPHIE and ELODIE data, we adopted SOPHIE+ as the reference instrument offset and defined a uniform prior on relative offsets of respectively $\pm$100\,m\,s$^{-1}$ and $\pm$300\,m\,s$^{-1}$ for SOPHIE and ELODIE. This would avoid exploring unrealistic values of relative offsets (typical offsets can be found in \citealt{Boisse2012}, \citealt{Diaz2016}, or \citealt{Kiefer2019a}). Other instruments had freely varying offsets.
  
  The results of these joint fit are discussed individually for the five systems in Section~\ref{sec:triples}. They are added to Table~\ref{tab:final} in Section~\ref{sec:summary}.
	   
\section{General discussion}
    \label{sec:general_discussion}
    
\subsection{A summary of characterised companions}    
    \label{sec:summary}
    
We summarized our results on the 70 companions reported in this study in Table~\ref{tab:final} and compared them to already published results if available. The 70 companions belong to 55 single-companion systems, five two-companion systems (BD+124499, HD26421, HD115557, HD160216, and HD224016), and five other candidate multiple stellar systems whose nature remains elusive. The latter are likely massive stellar systems and therefore fall outside the scope of the present paper. We found three new exoplanets, BD+700503\,b, HD17820\,b, and HD224016\,b; two new exoplanets or BDs, BD+304633\,b and HD224016\,c; one new BD or VLMS, HD220498\,B. For two VLMS/M companions, HD153915\,B and BD+124499\,C, the allowed true-mass ranges extend both below and above \(150\,M_{\rm J}\). Moreover, we firmly constrained the true masses of 14 new stellar companions previously unknown to our knowledge. We also report the detection of 40 stellar companions in 40 a priori binary systems with true masses that remain undetermined. These 40 systems include the five systems showing hints of multiplicity.

Our analysis led to determine the true masses of eight already known stellar companions, HD27642\,B, BD+362517\,B, BD+124499\,B, BD+345002\,B, HD100069\,B, HD153915\,B, HD203473\,B, and HD211961\,B, as well as three known planet/BD companions.  We confirmed the previous estimations of the mass of HD57625\,b and HD203473\,B, and we updated the mass of BD-004475\,B to 36$^{+6}_{-3}$\,M$_{\rm J}$. The mass of HD153915\,B was here determined to 145$^{+33}_{-29}$\,M$_{\rm J}$, while~\citep{Dalal2021} reported only an upper-limit using Gaia DR1 data $<808$\.M$_{\rm J}$. We found more precise masses for three companions reported in loose mass-ranges in~\citet{Holl2023}, that are HD27642\,B, BD+362517\,B and HD100069\,B, all in the M-dwarf domain. Notably, \citet{Holl2023} reported HD27642\,B as within 20--120\,M$_{\rm J}$. Here we found it had a mass of 123$^{+9}_{-6}$\,M$_{\rm J}$. 

Our determination thus refined, sometimes significantly, previous knowledge on the properties of several of the reported companions. More details are discussed on systems with substellar companions and on the validated two-companion systems in Section~\ref{sec:individual}.

\begin{table*}
\caption{\label{tab:final}A summary table of the 70 companions reported in this study. Confidence intervals (C.I.) considered for expressing the mass and period ranges are indicated as 1$\sigma$ for narrow constraints and 2$\sigma$ for degenerate solutions. Companions discussed individually in Section~\ref{sec:individual} are flagged with an asterisk (*). The “type” column provides a qualitative classification of the body based on its mass range (planet, BD, VLMS, or M- to G-type star).}

\resizebox{1\linewidth}{!}{%
\begin{tabular}{l@{~~}c@{~~}c@{~~}c@{~~}c@{~~}c@{~~}|c@{~~}c>{\raggedright\arraybackslash}p{3.5cm}}
System & Companion & Type  & P (yr) & Mass (M$_{\rm J}$) & C.I. &  \multicolumn{3}{c}{Published result} \\ 
           &      &          &        &                    &      &  P(yr) & Mass (M$_{\rm J}$) & Reference \\
\hline
\multicolumn{9}{c}{\bf 30 companions in 25 systems with a determined true mass} \\

*BD-004475 & B & BD & 1.982$\pm$0.025 & 37$^{+5.5}_{-3.7}$  & 1$\sigma$ & 1.980$\pm$0.002 & 50.9$^{+0.5}_{-0.7}$ & \citet{Unger2023}\\
\hline *BD+124499 & B & VLMS  &  6.0195$\pm$0.0018 & 103$^{+5}_{-4}$ & 1$\sigma$ & 5.95$\pm$0.10 & 90--99 & \citet{Halbwachs2018} \citet{Hirsch2021} \\
 & C & VLMS/M  & 20--22 & 130--350 & 2$\sigma$ & & & \\
\hline *BD+304633 & b & planet/BD  &  12.7$^{+3.0}_{-1.1}$ & 14.4$^{+5.5}_{-3.8}$  & 1$\sigma$ & \\
\hline BD+345002 & B & M  &  4.7816$\pm$0.0016 & 178.6$^{+5.4}_{-5.3}$ & 1$\sigma$ & 1756.0$\pm$7.1 & \tablefootmark{$a$}154$\pm$6 & \citet{Latham2002}  \\ 
\hline BD+362517 & B & M  &  0.34295$\pm$1E-5 & 175.2$^{+7.5}_{-7.6}$ & 1$\sigma$ & 0.3433$\pm$0.0001 & $>$120 & \citet{Holl2023} \\ 
\hline *BD+700503 & b & planet  &  10.96$^{+0.55}_{-0.41}$ & 6.12$^{+0.42}_{-0.30}$ & 1$\sigma$ & \\
\hline HD12536 & B & M  &  12.87$\pm$0.09 & 398$^{+40}_{-34}$ & 1$\sigma$ & &  \\
\hline HD14070 & B & K  &  13.01$\pm$0.09 & 566$^{+33}_{-35}$ & 1$\sigma$ &  &  \\ 
\hline *HD17820 & b & planet  &  5.75$^{+0.05}_{-0.04}$ & 4.15$^{+1.11}_{-0.53}$ & 1$\sigma$ & \\
\hline *HD26421 & B & M  &  13.27$\pm$0.20 & 175$^{+17}_{-16}$  & 1$\sigma$ & &  \\
 & C & M--G  &  90--240 & 300--1000 & 2$\sigma$ & &  \\
\hline HD27642 & B & VLMS  &  1.9256$\pm$0.0004 & 123$^{+9}_{-6}$ & 1$\sigma$ & 1.94$\pm$0.02  & 20--120 & \citet{Holl2023} \\
\hline *HD57625 & b & planet  &  13.55$\pm$0.18 & 8.9$^{+1.1}_{-1.3}$ & 1$\sigma$ &  13.6$\pm$1.0   & 8.4$\pm$1.0 & \citet{Barbato2025} \\
\hline HD94835 & B & M  &  30.5$^{+1.5}_{-1.8}$ & 289$^{+69}_{-67}$ & 1$\sigma$ & &  \\ 
\hline HD100069 & B & M  &  0.0661634$\pm$2E-7 & 174$^{+18}_{-11}$ & 1$\sigma$ & 0.0659$\pm$0.0001 &  $>$120 & \citet{Holl2023}  \\
\hline *HD115557 & B & M  &  6.65$^{+0.10}_{-0.28}$ & 205$^{+66}_{-30}$ & 1$\sigma$ & &  \\
 & C & M/K  &  30--130 & 290--670 & 2$\sigma$ & &  \\
\hline HD120065 & B  & K  &  9.11$\pm$0.13 & 633$^{+224}_{-83}$ & 1$\sigma$ & &  \\ 
\hline HD134043 & B & M  &  7.951$\pm$0.025 & 258.2$^{+8.7}_{-8.3}$ & 1$\sigma$ & &  \\
\hline HD142006 & B & M  &  7.28$\pm$0.01 & 268.5$^{+9.3}_{-8.5}$ & 1$\sigma$ & &  \\
\hline HD153915 & B & VLMS/M  &  0.0824943$\pm$3E-7 & 145$^{+33}_{-29}$ & 1$\sigma$ & 0.0824950$\pm$1E-7 & $<$800 & \citet{Dalal2021} \\
\hline *HD160216 & B & K  &  0.0509922$\pm$1E-7 & 500--800 & 2$\sigma$ & &  \\
 & C & K  &  59--243 & 500--800 & 2$\sigma$ & &  \\
\hline *HD203473 & B & VLMS  &  8.1406$\pm$0.0027 & 99--116 & 1$\sigma$ & 8.111$\pm$0.009 & 106$\pm$13 & \citet{Xiao2023} \\
\hline HD211961 & B &  M  &  2.1576$\pm$0.0004 & 156.9$^{+7.2}_{-4.8}$ & 1$\sigma$ & 2.1557$\pm$0.0008 & $>$135.8$\pm$8.2 & \citet{Dalal2021}  \\
\hline *HD220498 & B & BD/VLMS  &  5.782$\pm$0.025 & 47--150 & 1$\sigma$ & &  \\
\hline *HD224016 & b & planet  &  2.183$\pm$0.001 & 5.25$\pm$1.25 & 1$\sigma$ & & \\
 & c & planet/BD  &  43--240 & 11--110  & 2$\sigma$ & &  \\
\hline HD285973 & B & M  &  5.502$\pm$0.052 & 163.4$^{+6.4}_{-6.0}$ & 1$\sigma$ & &  \\
\hline\hline
\multicolumn{9}{c}{\bf 32 companions in 32 systems with $M\sin i>150$\,M$_{\rm J}$ and unknown true mass } \\
\multicolumn{9}{>{\centering\arraybackslash}m{\dimexpr\linewidth-2\tabcolsep\relax}}{BD+141353\,B,
BD+183265\,B,
BD+190641\,B,
BD+392408\,B,
BD+423577\,B,
BD+483755\,B,
BD+820688\,B,
HD7747\,B,
HD11638\,B,
HD16663\,B,
HD17290\,B,
HD31464\,B,
HD31949\,B,
HD35147\,B,
HD41598\,B,
HD55578\,B,
HD77191\,B,
HD94979\,B,
HD95516\,B,
HD99176\,B,
HD109033\,B,
HD110802\,B,
HD128799\,B,
HD160506\,B,
HD160933\,B,
HD182274\,B,
HD183162\,B,
HD184979\,B,
HD195872\,B,
HD196218\,B,
HD206315\,B,
HD238135\,B } \\
\hline\hline
\multicolumn{9}{c}{\bf 3 companions in 3 systems with $M\sin i>150$\,M$_{\rm J}$, an unknown true mass and an undetermined period} \\
\multicolumn{9}{>{\centering\arraybackslash}m{\dimexpr\linewidth-2\tabcolsep\relax}}{HD3412\,B,
HD126170\,B,
HD182335\,B } \\
\hline\hline
\multicolumn{9}{c}{\bf Five candidate two-companion stellar systems} \\
\multicolumn{9}{>{\centering\arraybackslash}m{\dimexpr\linewidth-2\tabcolsep\relax}}{BD+031552, BD+393363, HD15851, HD126453, HD131582}  \\ 
\hline
\end{tabular}}
\tablefoot{
\tablefoottext{$a$}{Minimum mass, $M \sin i$, calculated by using the mass-function $f(M)$ from ref. and assuming a primary mass of 0.82\,$M_\odot$  (Table~\ref{tab:star_info_65}).}
}
\end{table*}
    
\subsection{Mass-period distribution and  BD desert}
\begin{figure}
    \centering
    \includegraphics[width=89.3mm]{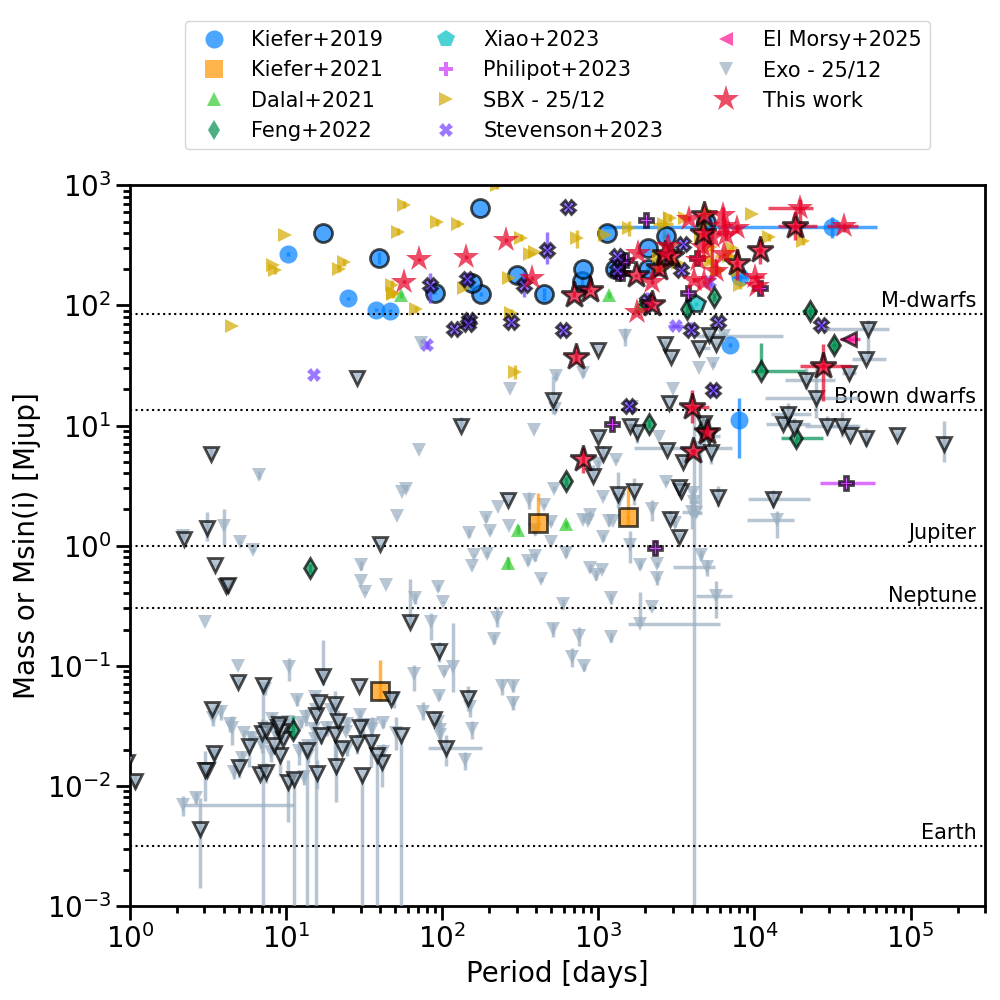}
    \caption{True mass (black-surrounded symbols), or $M\sin i$ (plain symbols) if mass was undetermined, against orbital period for the detections reported in this work (pink stars). They were compared to other published planets, BD and low-mass M-stars coming from diverse database and publications. The horizontal dotted lines mark the brown dwarf (BD) mass range (13.6–85\,M$_{\rm J}$).}
    \label{fig:mass_period}
\end{figure}

We combined the true mass (or $M\sin i$) and sma (or period) of the companions detected in this study to the already known planets up to brown dwarfs companions listed in~\citet{Stevenson2023} and in Exoplanet.eu, as well as VLMS reported in previous papers of the same series~\citep{Kiefer2019a,Kiefer2021,Dalal2021} and those reported in the literature~\citep{Feng2022,Philipot2023a,Xiao2023,Elmorsy2025} and in the SB9 catalog~\citep{Pourbaix2004} now accessed from the SBX web-interface\footnote{\url{https://astro.ulb.ac.be/sbx}}. Whenever the host-star mass was not reported in the literature, we retrieved it from the Gaia DR3 CU8 catalogue\footnote{\url{Vizier:I/355/paramp}}. For the SBX targets, we used this mass to derive $M\sin i$ from the RV orbital parameters, following Eq.~14 of \citet{Lovis2010}. Since our primary interest was in companions with masses $<150,M_{\rm J}$, we excluded SB2 systems from the SBX sample. This exclusion may underpopulate the mass range above $250,M_{\rm J}$ by removing binaries composed of a K-type or early-M-type primary and a lower-mass secondary. Then, we applied a selection criterion based on
%the B-V within 0.35--1.0, 
the mass of the host-star within 0.5--1.5\,M$_\odot$, the distance to Sun $<$60\,pc, and the declination $>$0$^\circ$ to comply with the adopted definition of the input sample, as explained in Section~\ref{sec:sample}. This leads to the mass--period diagram shown in Fig.~\ref{fig:mass_period}. 

\begin{figure}
    \centering
    \includegraphics[width=79.3mm]{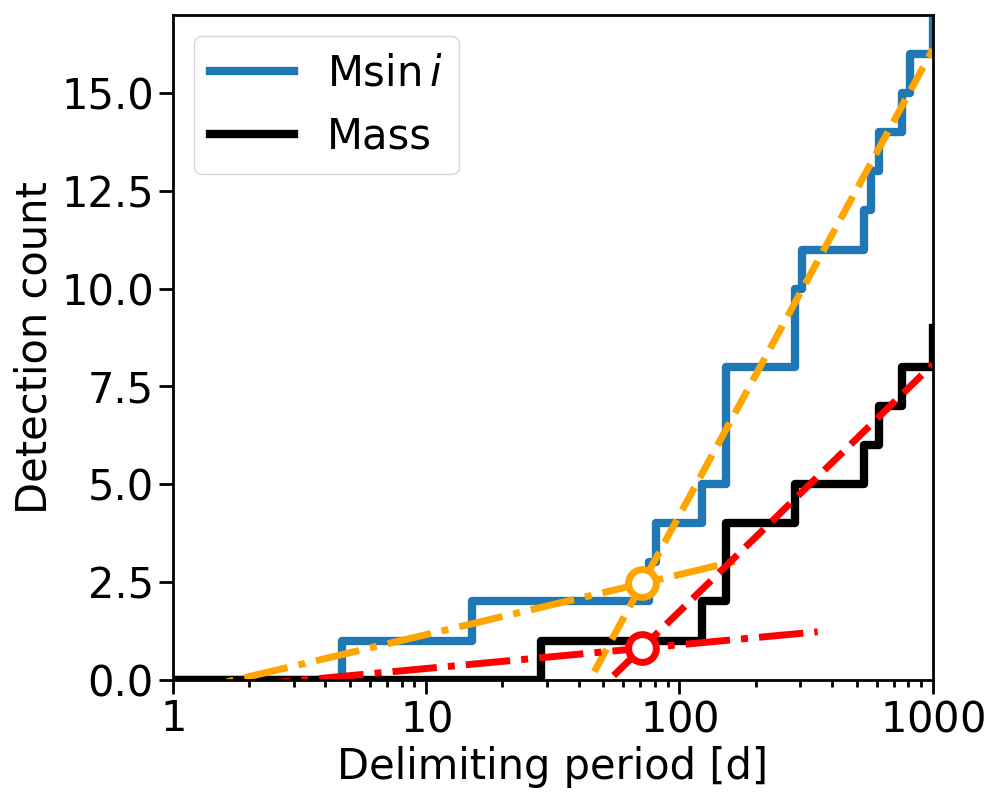}
    \caption{Cumulative distribution with respect to $\log$-period within the BD domain, 13.6--85\,M$_{\rm J}$, for detections with an $M\sin i$ determined from RV (blue) and those with a known true mass (black). Broken linear laws fit well these distributions, with a break $\sim$70 days in both cases. }
    \label{fig:cumulative_period}
\end{figure}

A depletion in the BD regime was known to be observed when considering all periods from 1 to 10,000\,days, especially within 10--40\,M$_{\rm J}$. This depletion was reported to be the strongest at shorter period, possibly about 80\,days~\citep{Kiefer2019a}. Fig.~\ref{fig:mass_period} tends to confirm this. We analysed the cumulative distribution of detections within the BD domain, that is 13.6--85\,M$_{\rm J}$, with respect to varying $\log$-period ($\log P$) upper-bounds corresponding to periods ranging from 1 to 1000\,days, as shown in Fig.~\ref{fig:cumulative_period}. We considered separately detections with $M\sin i$ and those with a true mass. We found that both cumulative distributions had a two-slope broken linear law with respect to $\log P$, with a break at  $P \sim 70$\,day. Below 70 day, we found a low level of detection, slowly rising from 0 at 1-day period up to 1--2 detections at 70-day period. Beyond that limit, the rise is significantly (8 to 12 times) stronger rising from 1 to 10 detections considering mass, and 2 to 17 detection considering $M\sin i$, from 70 to 1000-day period. This tends to confirm the previously estimated location of the BD desert shore line (80\,d published in ~\citealt{Kiefer2019a}), with an update to 70 days. Observational biases remain in these distributions. In the $M\sin i$ sample, objects classified as brown dwarfs may have true masses in the stellar regime if their orbits are not viewed edge-on. Conversely, the true-mass sample may be missing brown dwarfs whose measured $M\sin i$ values lie in the planetary regime and whose orbital inclinations remain unknown. 

\subsection{Eccentricity and [Fe/H] in planetary and stellar systems}
\begin{figure}
    \centering
    \includegraphics[width=89.3mm]{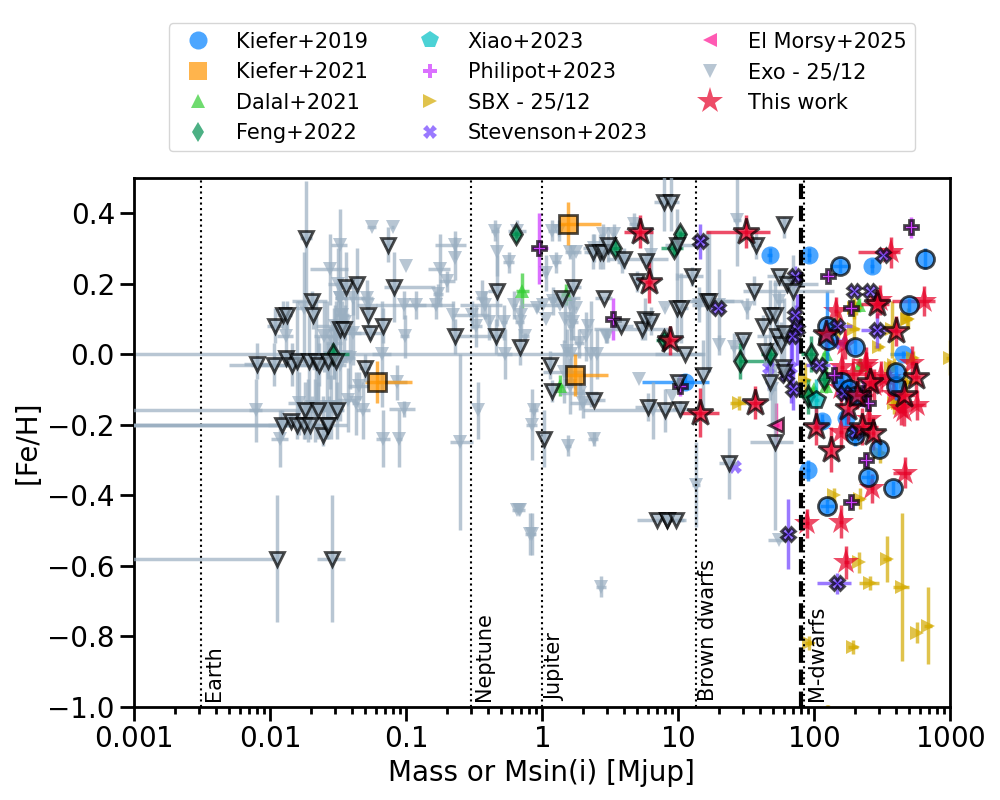}
    \caption{True mass or $M\sin i$ (plain symbols), against [Fe/H]. The color code and symbols are as defined in Figure.~\ref{fig:mass_period}. When missing in the reference papers, the metallicity measurements shown here were found instead in the PASTEL catalog~\citep{Soubiran2020}.}
    \label{fig:mass_feh}
\end{figure}

We also show in appendix (Fig.~\ref{fig:mass_eccentricity}) period--eccentricity diagrams, distinguishing moreover companions in the planetary, BD and stellar regime. It exhibits the well-known trend of companions of smaller periods being rather found on less eccentric orbits (\citealt{Winn2015} and reference therein). The eccentricity damping is more pronounced for planets than for stars, but mainly because, as far as we know, there were no binaries with a period $<$10 day reported in the northern hemisphere. The eccentricity distribution of BD is uniform, but with detections mainly located beyond 70-day period (see above). 
Moreover, we retrieved the primary star metallicity from the respective papers, or, when the value of metallicity was not published in the reference paper, we used instead, if available, metallicites collected in the PASTEL catalog~\citep{Soubiran2020} with typical uncertainty of 0.1 dex~\citep{Soubiran2022}. We plot the mass of companions against the star metallicity in Fig.~\ref{fig:mass_feh}. The distribution of metallicity among planets, BD and binary stars, showed a typical bow-shaped distribution exhibiting the known metallicity difference between low-mass ($<$0.1\,M$_{\rm J}$) and Jupiter-mass planets~(see e.g. \citealt{Turrini2022} and ref. therein, notably \citealt{Sousa2008,Mayor2011}). It seemed nonetheless that stars in binary with mass beyond about 80\,M$_{\rm J}$ could reach even lower metallicities, typical for stars of the thin disk~\citep{Haywood2002,Recio2014,Cerqui2025}. This dichotomy was an argument to separate star-like from planet-like BD. A previously identified threshold was found to be located about 42.5\,M$_{\rm J}$~\citep{Ma2014}, but here it was found standing much closer to the hydrogen-burning limit, beyond which [Fe/H] extended more uniformly within -0.8--0.4 dex. 
Following the approach of ~\citet{Winn2015}, we performed a comparative analysis of the period--eccentricity distribution of companions around low-metallicity ([Fe/H] $< 0$; red) and high-metallicity ([Fe/H] $> 0$; blue) host stars. This comparison is performed in Fig.~\ref{fig:mass_eccentricity}. We recovered a deficiency of eccentric RV-detected giant planets around metal-poor stars with $P \sim 10-100$ day, as initially reported in~\citet{Dawson2013}. 

\begin{figure*}[hbt]
    \centering
    \includegraphics[width=0.49\linewidth]{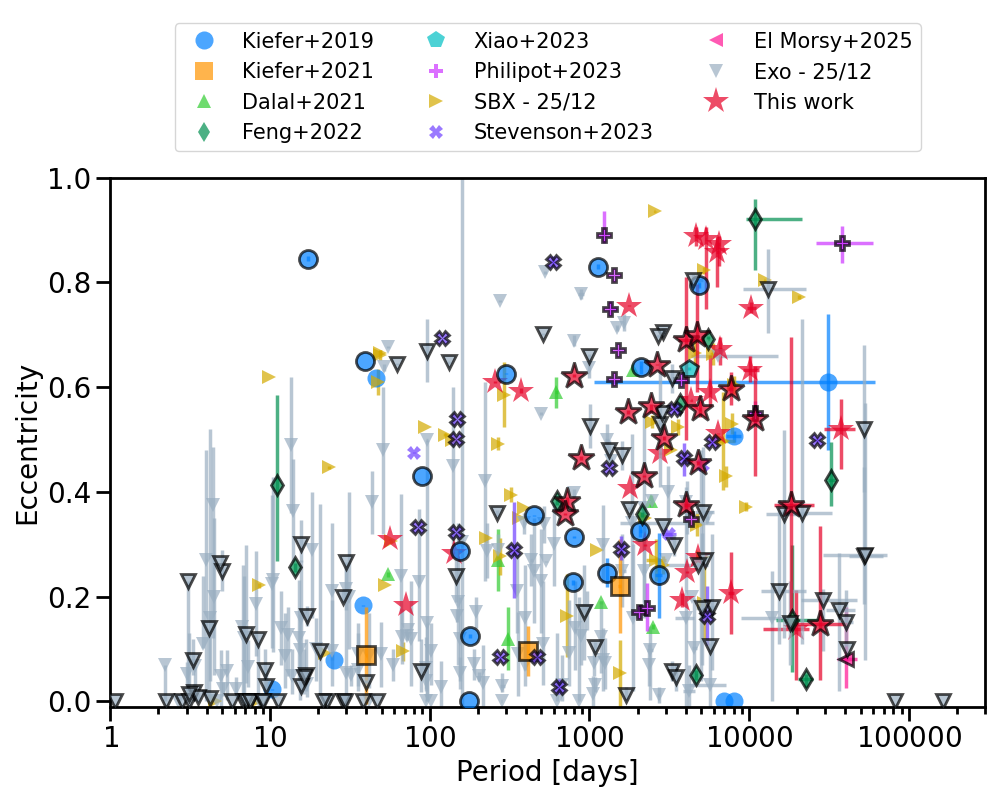}
    \includegraphics[width=0.49\linewidth,clip=true,trim=0 0 0 0]{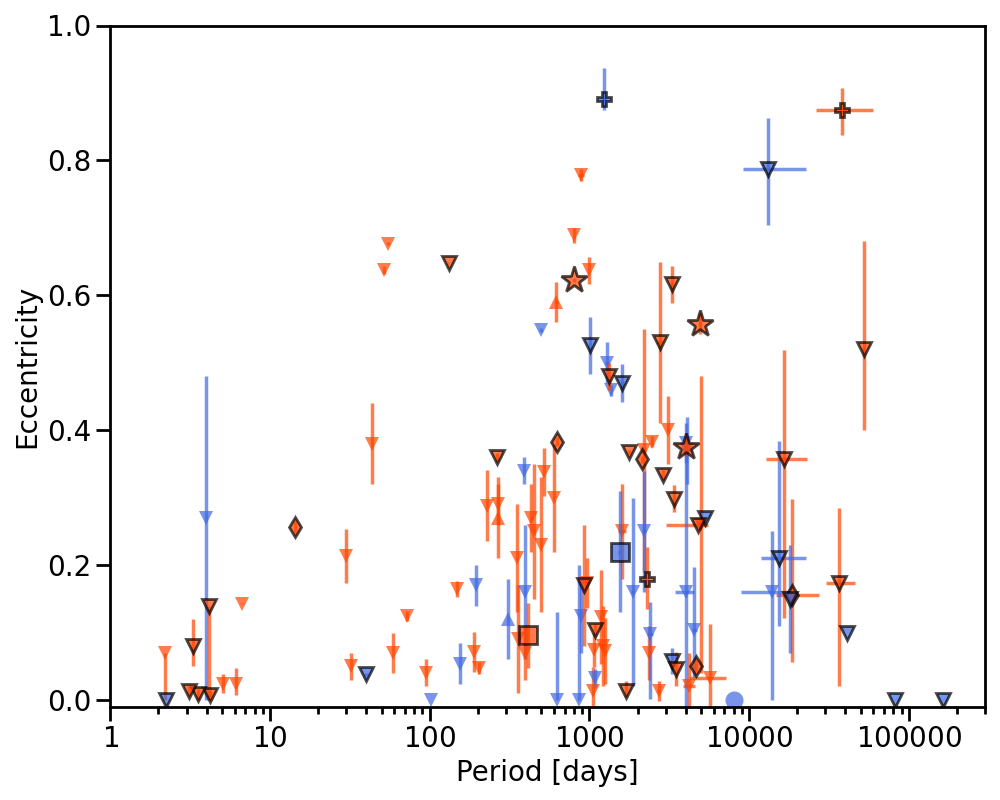}
    \includegraphics[width=0.49\linewidth,clip=true,trim=0 0 0 0]{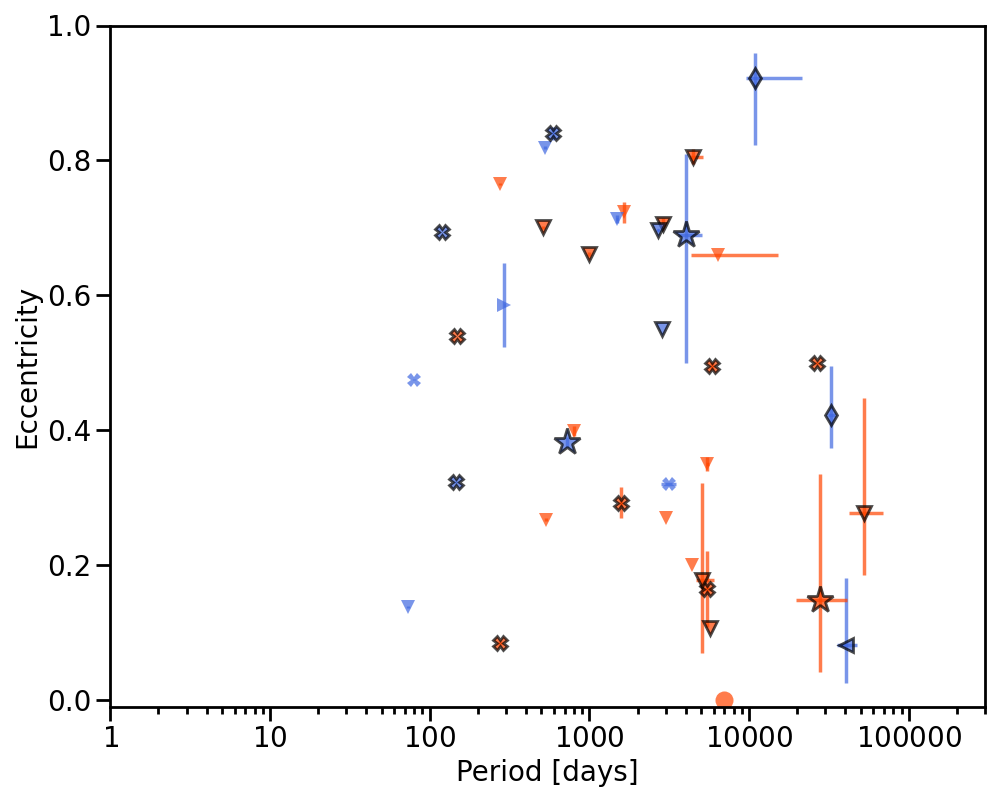}
    \includegraphics[width=0.49\linewidth,clip=true,trim=0 0 0 0]{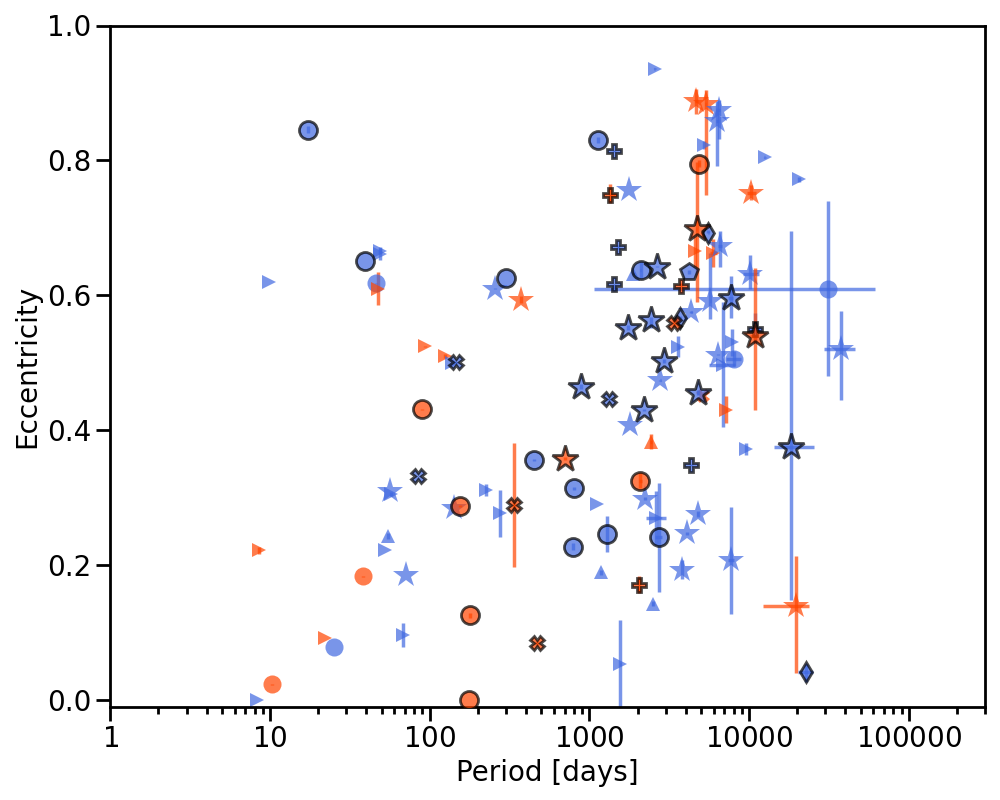}
    \caption{Eccentricity against period and metallicity. Top-left: the colors and symbols are as defined in Figure.~\ref{fig:mass_period}. Top-right and bottom figures: we distinguish [Fe/H]$>$0 (red) and [Fe/H]$<$0 (blue) stellar hosts and focus on giants planets $0.3 < M_p < 13.6$\,M$_{\rm J}$ (top-right), BD (bottom-left) and stars (bottom-right).}
    \label{fig:mass_eccentricity}
\end{figure*}

    \section{Conclusion}
    \label{sec:conclusion}
   
   After 20 years of monitoring of radial velocity variations of solar-type stars in the solar neighborhood, we here reported the detection of planetary and brown-dwarf companions on long orbital period beyond 10 years, as well as stellar companions. We combined radial velocities with astrometry as well as broadband photometry to fully characterize the orbital parameters and masses of the companions, for which RV determined an $M\sin i$ within 5 to 150\,M$_{\rm J}$, that were either planets, BD or VLMS candidates. The use of Gaia, through determining the orbital inclination and true mass, enabled us to the validate the nature of some exoplanets, brown dwarfs, and VLMS candidates that were initially identified with RV, but moreover led us to reconsider the nature of some other candidates:
   
  \begin{itemize}
  \item We reported the discovery of three new exoplanets, BD+700503\,b, HD17820\,b, and HD224016\,b. We discovered one new planet candidate, BD+304633\,b, for which Gaia--Hipparcos data confirmed a mass across the planet-BD threshold. We also identified a new BD candidate, HD220498\,B, whose classification from the Gaia–Hipparcos data remained ambiguous because it was depending on the direction of its orbital motion on the sky: consistent with a BD for a prograde orbit, but with a VLMS for a retrograde orbit. \\
  \item We independently re-determined the true masses of the planet HD57625\,b and the brown dwarf BD-004475\,B. We obtained an updated mass of $37^{+5.5}_{-3.7}$\,M$_{\rm J}$ for BD-004475 B. 
  \item We measured the true masses of 20 stellar companions in 14 binary systems and three triple stellar systems. For eight of these companions, our results agree with previously published mass ranges, while providing significantly improved confidence intervals for seven of them.\\
  \item We identified and characterised, thanks to the joint fit of RV and Gaia--Hipparcos data, five systems with at least two companions, BD+124499, HD26421, HD115557, HD160216, and HD224016, both of which exhibiting an additional signal in the Gaia–Hipparcos astrometry, as well as, in the cases of HD160216 and HD224016, in their RV variations. \\
  \item Finally, we reported the $M\sin i$ of companions in 40 systems that are a priori binaries, including five systems showing hints of higher-order multiplicity.
  \end{itemize}
   
   Notably, HD224016 was a newly discovered multiple system with one confirmed planet, HD\,224016\,b with a true mass of 5.25$\pm$1.25\,M$_{\rm J}$ at $P_b$=2.1825$\pm$0.0010\,yr, and possibly a second long-period planet at $P_c$ of 43--240\,yr which true mass was nevertheless unconfirmed within 11--110\,M$_{\rm J}$. Both companions stood around the Gaia sweetspot, that is with an sma within 1--5 au and a mass $>$1\,M$_{\rm J}$~\citep{Kiefer2025a,Lammers2026}, where Gaia is the most  sensitive to exoplanet detection. It led us to predict that their astrometry signal could be detected in the soon-to-be-published Gaia DR4 astrometric timeseries. Although it cannot be excluded that HD224016\,c is a BD or a VLMS, such architecture is nonetheless typical of the population of systems with long-period planetary/substellar companions that Gaia will help discover. 
   
Our volume-limited survey conducted on solar-like targets in the northern hemisphere is aimed at gathering a complete sample of giant planets, BD and low-mass stellar companions, below about 1000-day periods. The distribution of true mass, stellar hosts metallicity, orbital periods and eccentricities among  exoplanet, BD and star, that we collected up-to-now, confirmed previously reported statistics. Using the most up-to-date volume-limited sample of brown dwarf detections, spanning orbital periods from a few days to ten years, we reaffirmed the presence of a short-period brown dwarf desert and refined the estimated location of its shoreline to around 70 days. We recovered the usual period-eccentricity distribution and confirmed a depletion of eccentric giant planets below 100-day period around metal-poor stars. The mass-metallicity distribution exhibited a bow-shape relationship with a pronounced star-metallicity shift above 0.0 dex for giant planets (0.1--10\,M$_{\rm J}$). We also found a much broader metallicity distribution beyond the H-burning limits, about 80\,M$_{\rm J}$, with [Fe/H] extending more uniformly within -0.8--0.4 dex. 

\section*{Data availability}
Appendices~\ref{sec:large_tables} and
\ref{sec:large_figures}, containing the supplementary
tables and figures associated with this article, are
available on Zenodo at
\url{https://doi.org/10.5281/zenodo.25382914}.
    
\begin{acknowledgements}
We are grateful to the anonymous referee for their careful, thoughtful, and constructive review of our manuscript. We thank J.-B. Delisle, P. Kervella, F. Arenou, P. Panuzzo and J. Sahlmann for fruitful discussions around the use of Gaia data. We acknowledge the use of SOPHIE data and archive. This publication makes use of The Data \& Analysis Center for Exoplanets (DACE), which is a facility based at the University of Geneva (CH) dedicated to extrasolar planets data visualisation, exchange and analysis. DACE is a platform of the Swiss National Centre of Competence in Research (NCCR) PlanetS, federating the Swiss expertise in Exoplanet research. The DACE platform is available at \url{https://dace.unige.ch}. This work has made use of data from the European Space Agency (ESA) mission {\it Gaia} (\url{https://www.cosmos.esa.int/gaia}), processed by the {\it Gaia} Data Processing and Analysis Consortium (DPAC, \url{https://www.cosmos.esa.int/web/gaia/dpac/consortium}). Funding for the DPAC has been provided by national institutions, in particular the institutions participating in the {\it Gaia} Multilateral Agreement. Our work was funded by ERC Cobrex, CNRS, and Observatoire de Paris "API Exoplanètes".    
\end{acknowledgements}

\bibliographystyle{aa}
\bibliography{Sophie_XX_Kiefer_2026_biblio}

\begin{appendix}
\clearpage

\section{Discussions on individual systems}
\label{sec:individual}

\subsection{Confirmed planets and/or brown-dwarfs  from RV and astrometry}
\label{sec:confirmed_low}
    \subsubsection{BD+700503} 
    \label{sec:BD+700503_indiv}
    The fit of the SOPHIE RV variations of BD+700503, a K2V star, led us to discover, in this system, an exoplanet candidate on an 11--yr orbit with an $M\sin i$ of 6\,M$_{\rm J}$.  It felt well within the predictions of GaiaPMEX at the 68.3\% confidence level, thus confirming the planetary nature of BD+705003\,b if indeed edge-on. 
    
\begin{figure}[hbt]
    \centering
    \includegraphics[width=1\linewidth,clip=true, trim=30 0 0 0]{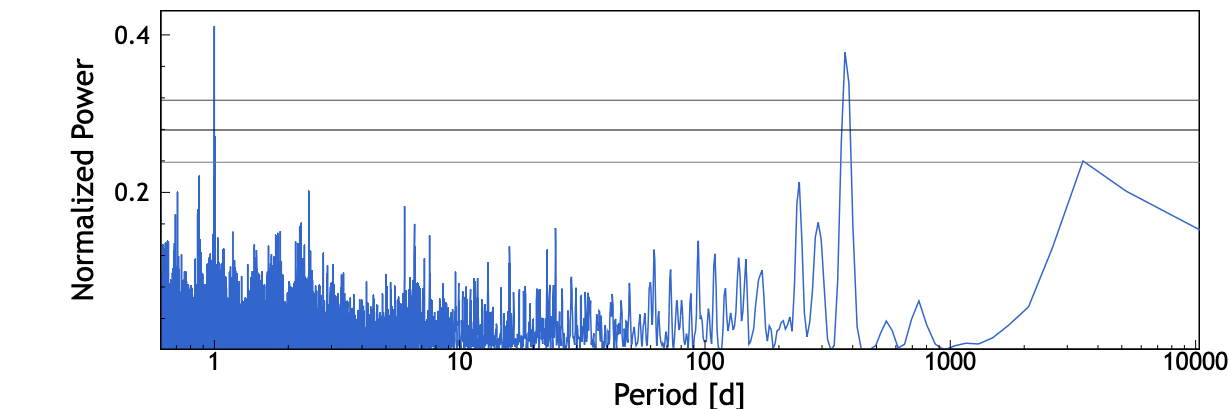}
    \caption{Periodogram of the H$\alpha$ index variations of BD+700503, with FAP levels corresponding to 10\%, 1\% and 0.1\% indicated with horizontal lines of increasing offset. A clear peak at  365-d period is identified. The peak at 1\,d is an alias.}
    \label{fig:BD+700503_hal_periodo}
\end{figure}

    We detected an apparent correlation ($R \approx 0.42$; $p\approx 2\times10^{-5}$) of the RV with those of the H-$\alpha$ index at long period. A careful study of the H-$\alpha$ periodogram (Fig.~\ref{fig:BD+700503_hal_periodo}) showed a clear peak around 365\,days, implying telluric lines pollution within the H-$\alpha$ line, as already observed for other stars~\citep{Heidari2024}. Modeling out a 365.25-day sinusoidal periodic signal from the H$\alpha$ time series removed a large part of the RV--H$\alpha$ correlation noted in Section~\ref{sec:RVs} and Table~\ref{tab:activity}. The RV and residual H$\alpha$ have a Pearson correlation coefficient $R$=0.29 with a $p$-value of 0.0024, thus explaining at most 9\% of the RV variations.
    It confirmed a spurious effect rather than genuine activity-related RV variation. Neither FWHM, $\log R'_{\rm HK}$, nor bissector span, showed similar long-trend features correlated to the RV variations. Given the large amplitude of RV variations ($\sim$200\,m\,s$^{-1}$) compared to the largest signal expected from stellar activity ($\sim$25\,m\,s$^{-1}$;~\citealt{Lovis2011}) we excluded any stellar effects to explain the 11--yr RV signal. 
    
\begin{figure}[hbt]
        \centering
        \includegraphics[width=89.3mm,clip=true]{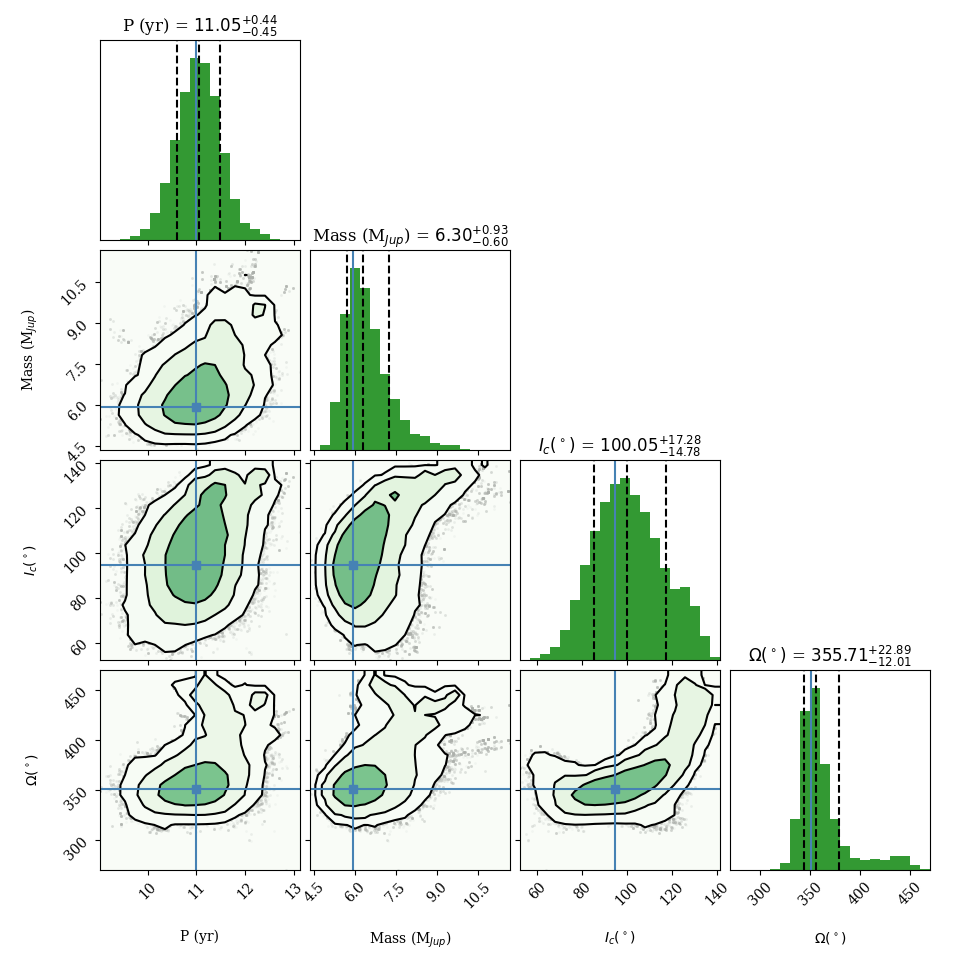}
        \includegraphics[width=89.3mm,clip=true,trim=10 0 10 0]{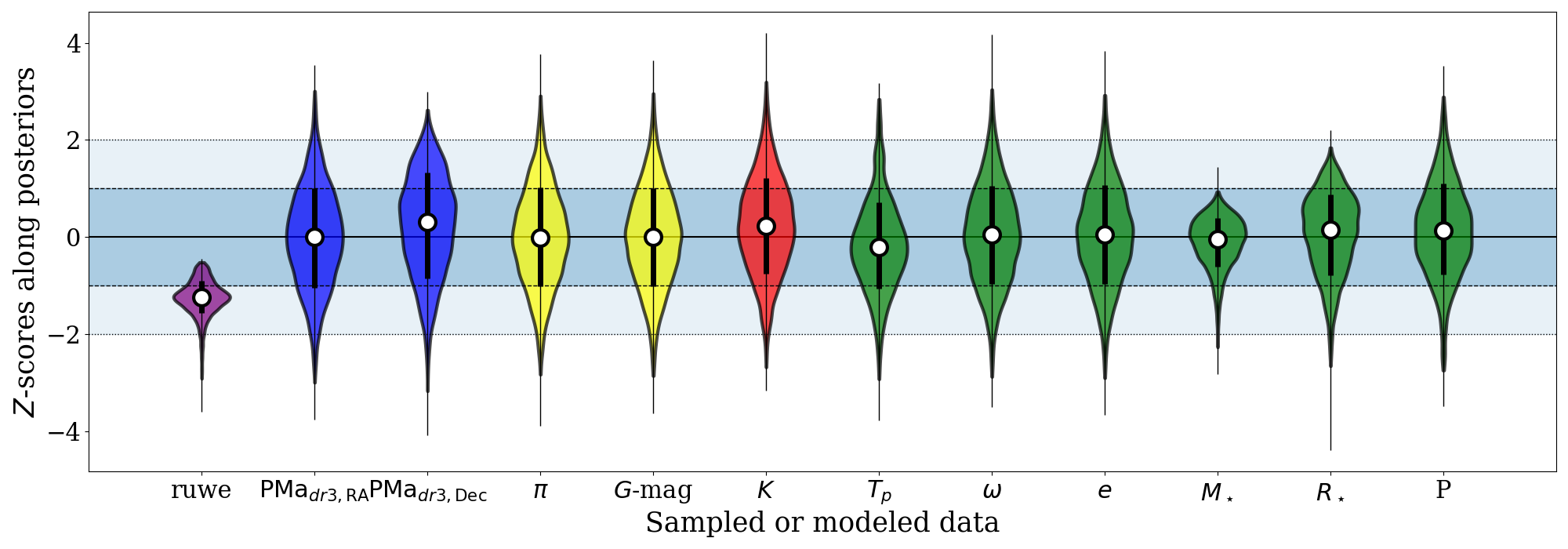}
        \caption{GaiaMCMC solution for BD+700503. Top: corner plot of posteriors of mass, period, inclination and $\Omega$. Bottom: O-C residuals of fitted data compared to the models taken accross the posteriors distributions.}
        \label{fig:BD+700503_mcmc_solution}
    \end{figure}

    Running GaiaMCMC then led us to measure an inclination of 93$\pm$20$^\circ$ with $Z$-scores of the data compared to the sampled models centered within $\pm1$, leading to a true mass of 6.2$^{+0.7}_{-0.3}$\,M$_{\rm J}$ at an orbital period of 11.1$\pm$0.5\,yr in this system. This corresponded to a planet at a semi-major axis (sma) of 4.6\,au. The solution corner plots and data $Z$-scores are shown in Fig.~\ref{fig:BD+700503_mcmc_solution}. At 3$\sigma$, the true mass of the planet was $<$8.1\,M$_{\rm J}$. 
    
\begin{figure}[hbt]
    \centering
    \includegraphics[width=0.8\linewidth]{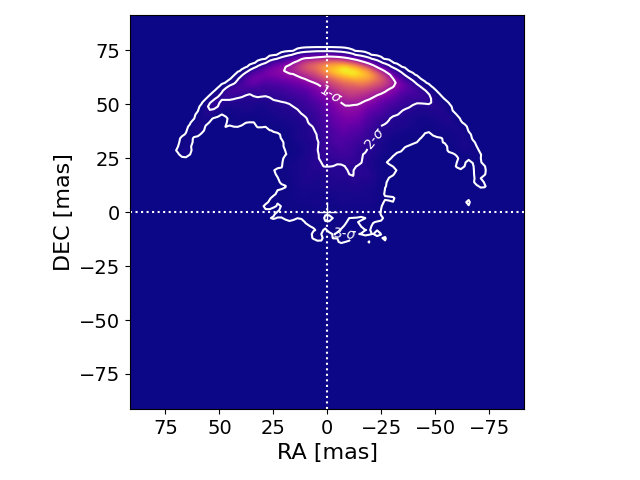}
    \caption{Position of the BD+700503 companion on 1 January 2028.}
    \label{fig:BD+700503_position}
\end{figure}

   We thus confirmed BD+700503\,b as a newly discovered exoplanet. The nearly edge-on orbital configuration allowed us to constrain the longitude of the ascending node to $350\pm50^\circ$, enabling predictions of the planet’s sky position to guide future direct imaging observations. Figure~\ref{fig:BD+700503_position} shows its predicted position in March 2025. The maximum projected separation of approximately 80 mas, combined with the low luminosity expected for this old giant planet, makes direct detection particularly challenging. Future ELT instruments may offer more favorable prospects.

 \subsubsection{HD17820}
 \label{sec:HD17820_indiv}
    The RV analysis of SOPHIE data led to detect a planetary-mass candidate companion with an $M\sin i$ of 3.5\,M$_{\rm J}$ at an orbital period of 5.75$\pm$0.05\,years around this G5 star. The companion was not detected by GaiaPMEX, since the \texttt{ruwe} and PMa significances are $<$2$\sigma$. They implied a priori an upper-limit on the true mass $<$20\,M$_{\rm J}$ with 99.73\% confidence. 
    
\begin{figure}[hbt]
        \centering
        \includegraphics[width=75.mm,clip=true]{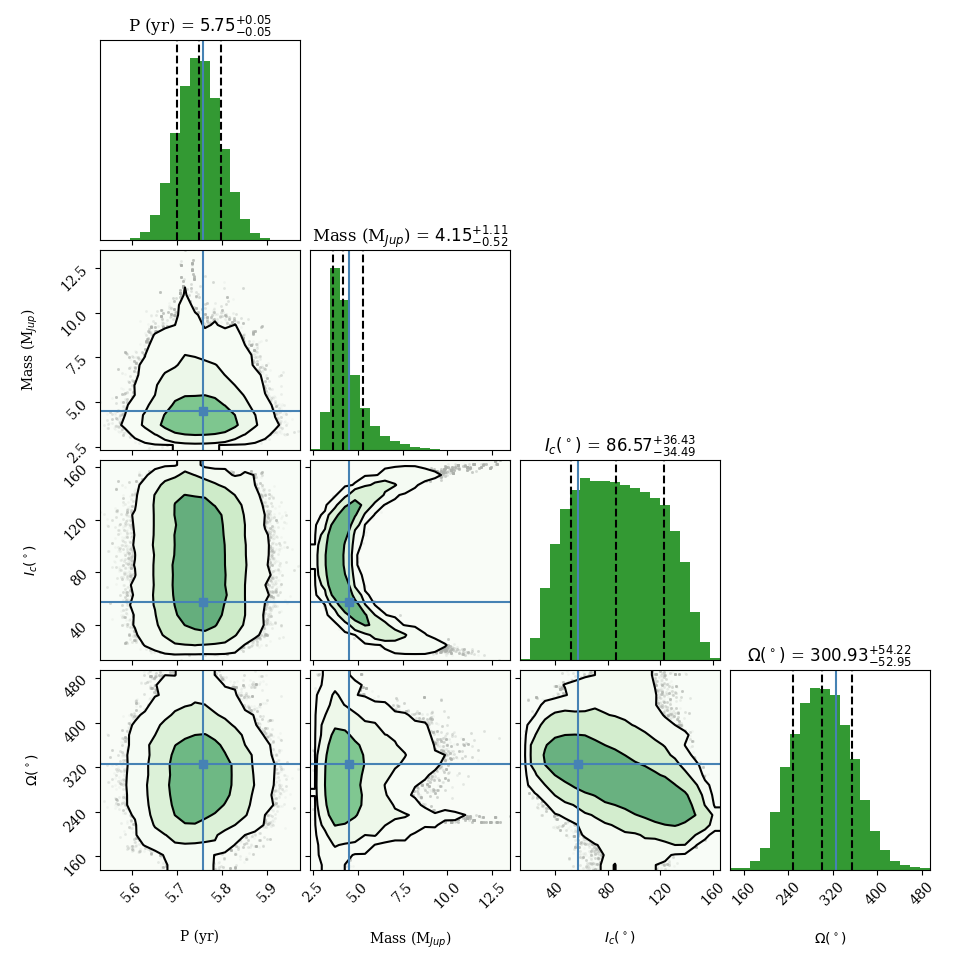}
        \includegraphics[width=75.mm,clip=true,trim=10 0 10 0]{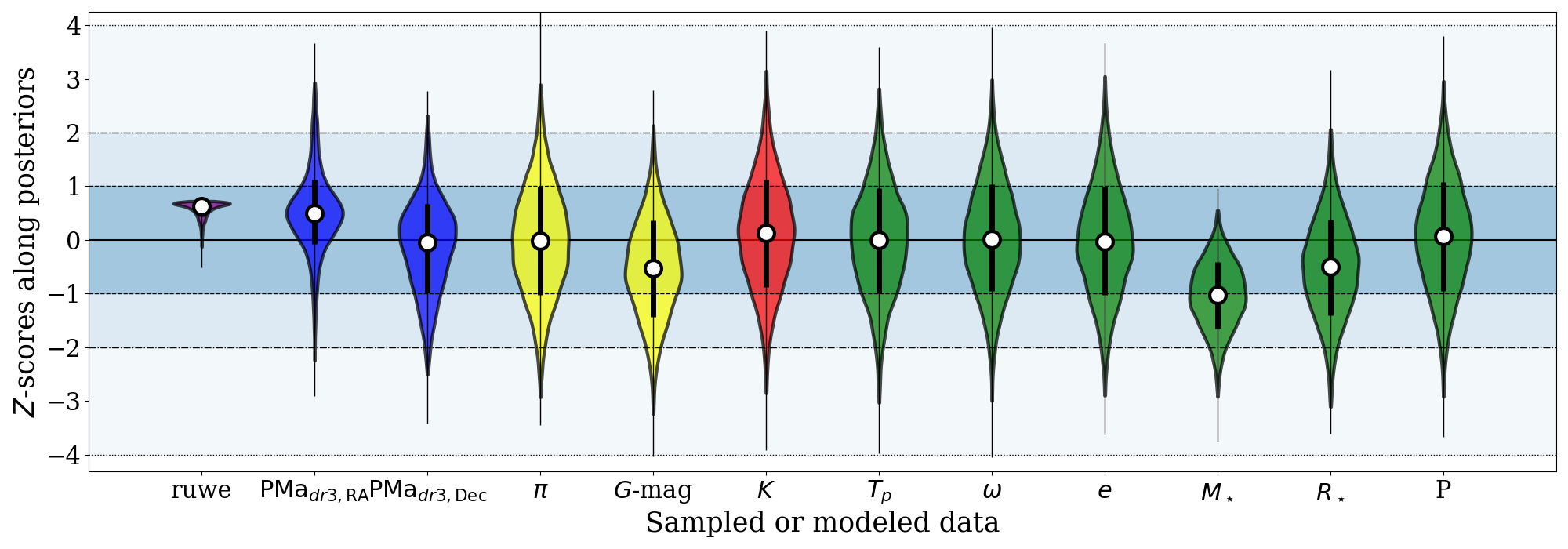}
        \caption{GaiaMCMC solution for HD17820, as in Fig.\ref{fig:BD+700503_mcmc_solution}.}
        \label{fig:HD17820_mcmc_solution}
    \end{figure}

    We ran GaiaMCMC to combine all data together to fully constrain this system. 
    GaiaMCMC led to find a true mass of 4.15$^{+1.1}_{-0.5}$\,M$_{\rm J}$ with an inclination within 87$\pm$36$^\circ$. This corresponded to an sma of the companion of $\sim$3.1\,au. The solution corner plots and data $Z$-scores are shown in Fig.~\ref{fig:HD17820_mcmc_solution}. 
    The agreement between the model and the data was overall excellent, with all $Z$-scores  within $\pm$1.  At 3$\sigma$, the true mass of the planet was $<$9.7\,M$_{\rm J}$.
    
    We could thus confirm that HD17820\,b was a newly discovered giant planet with a true mass $<$11\,M$_{\rm J}$. Unfortunately,  the relatively large uncertainty on the inclination did not enable a precise prediction of the location of the planet around the star at any given date.

    \subsubsection{HD57625}
    \label{sec:HD57625_indiv}
    A planet was already reported in this system by~\citet{Barbato2025} with a true mass 8.4$\pm$1.0\,M$_{\rm J}$, a period of 13.6$\pm$1\,yr, an eccentricity 0.52$^{+0.04}_{-0.03}$ and an inclination of 43.82$^{+14.30}_{-7.22}$\,\!$^\circ$, using the publicly available data from SOPHIE and the~\citet{Brandt2021}'s PMa. They only reported a prograde solution. Here, adding more RV data, completing the turnoff after reaching the maximum RV, we could confirm a planet of 9.0$\pm$1.5\,M$_{\rm J}$ at a period of 13.6$\pm$0.2\,yr around this F8 star. The GaiaPMEX map predicted a true mass greater than the RV-derived $M\sin i$ at the same period, implying a non edge-on configuration. 
    
We noted an apparent correlation of the RV variations with those of FWHM in Table~\ref{tab:activity}. This would actually be due to instrument-related drifts in the long-run (Heidari, private communication): given the long period of the RV signal, they appear correlated, but only because they are both correlated with time.     
    
\begin{figure}[hbt]
    \centering
    \includegraphics[width=0.8\linewidth]{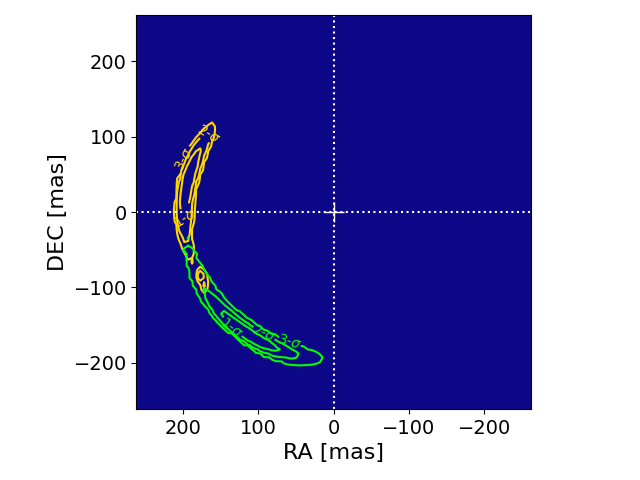}
    \caption{Prediction of position of the HD57625 companion on 1 January 2028.}
    \label{fig:HD57625_position}
\end{figure}

\begin{figure}[hbt]
        \centering
        \includegraphics[width=75.mm,clip=true]{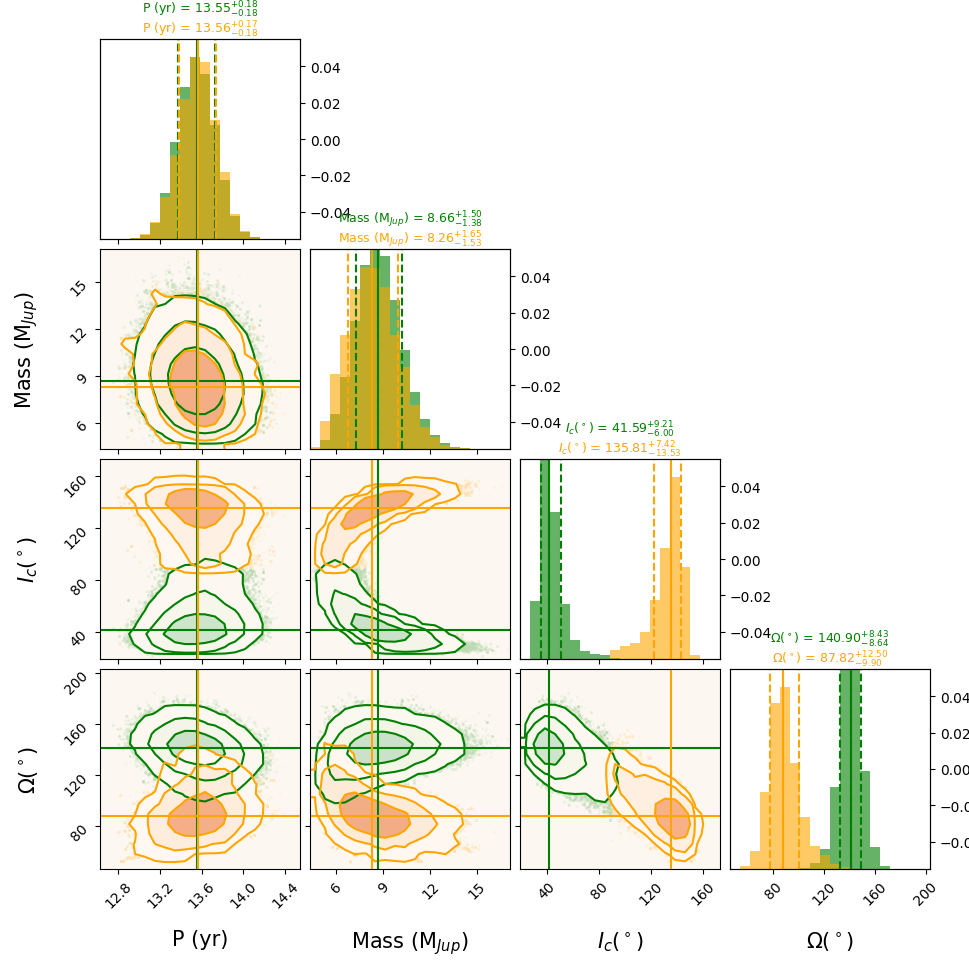}
        \includegraphics[width=75.mm,clip=true,trim=10 0 10 0]{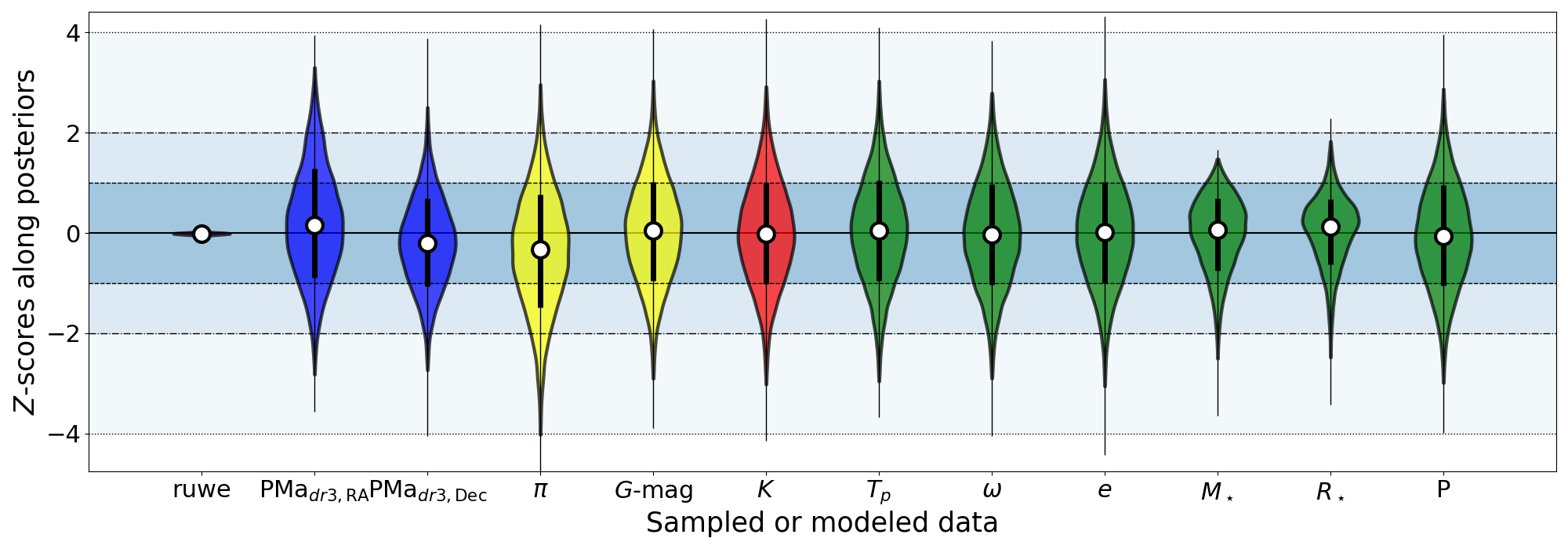}
        \caption{GaiaMCMC solution for HD57625, as in Fig.\ref{fig:BD+700503_mcmc_solution}. In the top panel, we discrimated between prograde (green) and retrograde (orange) orbits. In the bottom panel, prograde and retrograde solutions are merged together.}
        \label{fig:HD57625_mcmc_solution}
    \end{figure}

    Running GaiaMCMC led to distinguish two solutions, with an inclination of either 41$^{+10}_{-7}$\!\,$^\circ$ (prograde) or 140$^{+7}_{-11}$\!\,$^\circ$ (retrograde), as shown in Fig.~\ref{fig:HD57625_mcmc_solution}. The sma of the planet was estimated to $\sim$5.8\,au, and the eccentricity was found to be 0.558$^{+0.015}_{-0.015}$. The prograde inclination and the eccentricity agreed with the results of~\citet{Barbato2025}. The agreement between the model and the data was moreover excellent, with $Z$-scores all within $\pm$1. The prograde-retrograde degeneracy led to predict two possible positions of the planet at future epochs, as shown in Fig.~\ref{fig:HD57625_position}. The direct imaging search performed by~\citet{Barbato2025} led to no detection, excluding a stellar nature for the companion.    
    
    \subsubsection{BD-004475}
    \label{sec:BD-004475_indiv}
    Previous studies using the same SOPHIE data~\citep{Dalal2021,Unger2023} discovered and characterised a BD companion around this K2V star. \citet{Dalal2021} found a period of 1.980$\pm$0.002,yr, an $M\sin i$ of 25.05$\pm$2.23\,M$_{\rm J}$ and an eccentricity of 0.3803. \citet{Unger2023} found it with the same period but with an $M\sin i$ of 31.4$\pm$2.2\,M$_{\rm J}$. This latter value of $M\sin i$ was obtained considering a stellar mass of 1.07\,M$_\odot$, while \citet{Dalal2021} considered 0.81$\pm$0.10\,M$_\odot$. \citet{Unger2023} moreover determined a true mass of 50.93$^{+0.47}_{-0.71}$\,M$_{\rm J}$ given an inclination of 139.63$^{+0.63}_{-0.79}$\!\,$^\circ$. However, based on a high-resolution spectral modeling of the lines (Section~\ref{sec:spectro}), we  found a stellar mass of 0.77$\pm$0.01\,M$_\odot$. This was moreover compatible with the FLAME's mass of 0.806$\pm$0.040\,M$_\odot$ obtained by the DPAC CU8\footnote{Catalog \texttt{Vizier/I/355/paramp}} considering the Gaia (GSP-phot) broadband photometry~\citep{Creevey2023}. We found for this K2V star a radius about 15\% larger (0.85\,R$_\odot$) than expected on the main sequence ($\sim$0.75\,R$_\odot$, e.g. BHAC15 models~\citealt{Baraffe2015}). We attributed this inflated radius to the strong activity level measured for this star ($\log R'_{\rm HK}\sim -4.52$; Table~\ref{tab:activity}). The radius inflation led to a luminosity about 30\% higher and thus had a significant effect on the modeled magnitude and stellar mass. 
    
\begin{figure}[hbt]
        \centering
        \includegraphics[width=75.mm,clip=true]{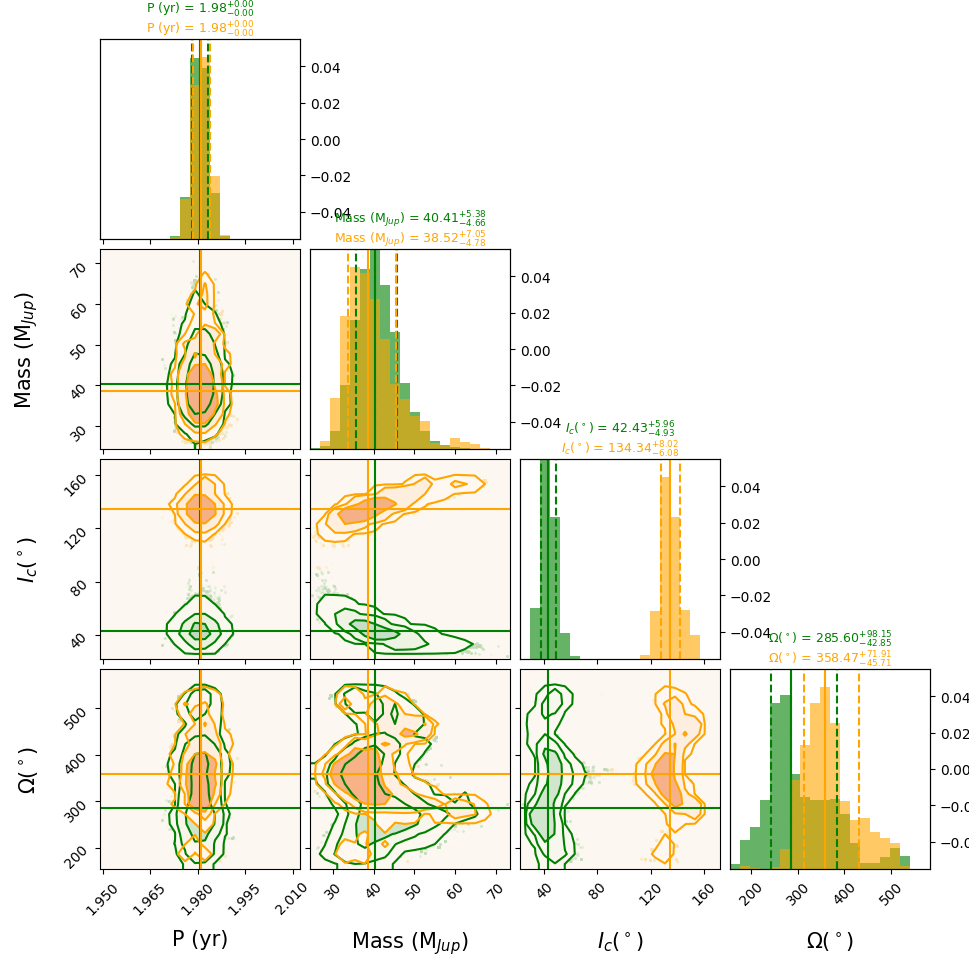}
        \includegraphics[width=75.mm,clip=true,trim=10 0 10 0]{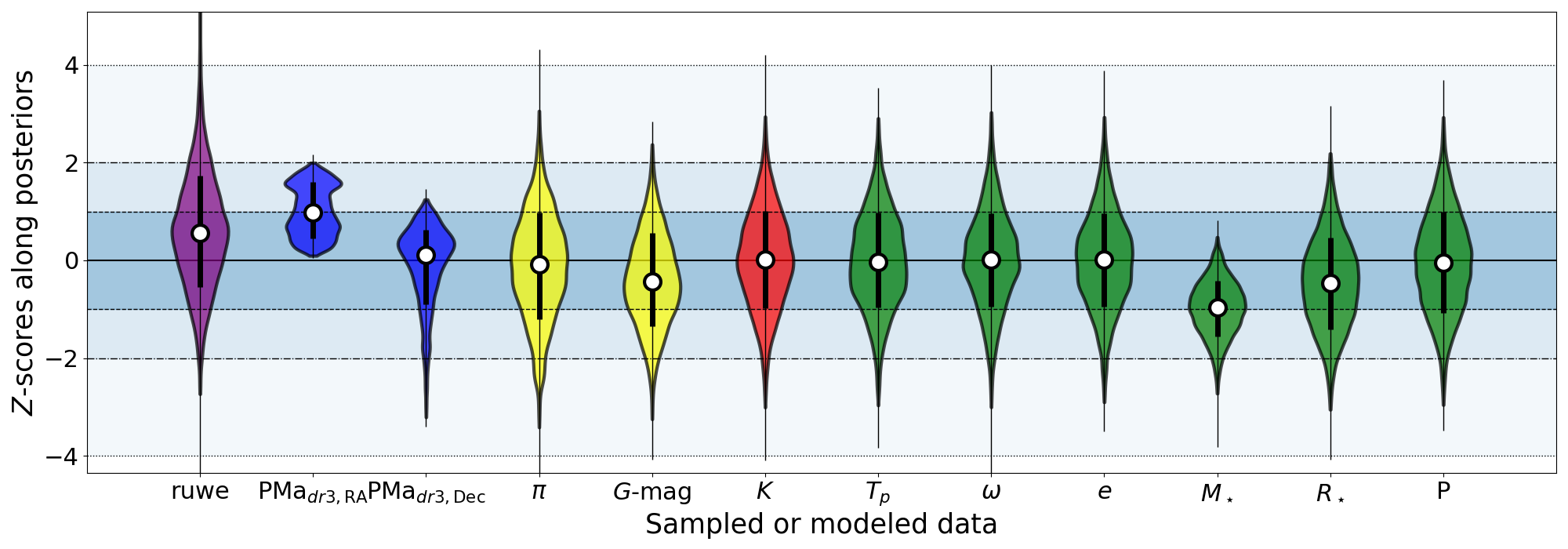}
        \caption{GaiaMCMC solution for BD-004475, as in Fig.\ref{fig:HD57625_mcmc_solution}. }
        \label{fig:BD-004475_mcmc_solution}
    \end{figure}

    With GaiaMCMC, we sampled the parameters of BD-004475\,B accounting for the RV solution, \texttt{ruwe}, PMa, as well as the $G$-mag measured by GaiaDR3. We determined a true mass for BD-004475\,B of 36$^{+6}_{-3}$\,M$_{\rm J}$ at inclinations of 45$\pm$6$^\circ$ (prograde) and 132$^{+9}_{-4}$\,\!$^\circ$ (retrograde), as is shown in Fig.~\ref{fig:BD-004475_mcmc_solution}. The predicted magnitude of the system $G_{\rm G+BD}$ agreed well with the measured magnitude $G_{\rm mes}$=8.8 in the Gaia DR3 at a precision of $\pm$0.1\,dex, as well as all other fitted data with $Z$-scores all within $\pm$1. \citet{Unger2023} ignored the prograde solution, while they are both statistically acceptable. The position of the companion on the sky was undetermined around the star, with an axi-symetric posterior at a separation of 34\,mas. 
    
    We thus confirmed that BD-004475\,B was a BD but with a true mass smaller (36$^{+6}_{-3}$\,M$_{\rm J}$) than initially published by \citet{Unger2023}, mostly owing to a new estimation of the stellar mass.

\subsection{A planet candidate: BD+304633}
    \label{sec:BD+304633_indiv}
    The analysis of the RV variation of this K5 star led us to discover a companion with an orbital period of 13.2$\pm$2.0\,years, and at the planet--BD boundary with an $M\sin i$ of 13$^{+8}_{-4}$\,M$_{\rm J}$.  There was a supplementary RV signal at short period $\sim$27\,days. In addition, we found a signal about 25-27\,days in the $\log R'_{HK}$ as well as the bissector span (see figures). We explored the photometric data from TESS and apart from shallow but single transit signals, we could not identify any transit signal with a period of 25-27\,days in the PDCSAP flux timeseries. Given that the possible signal present in both RV and activity is neither significant, we cannot firmly conclude on its origin, requiring more observations. 
    
\begin{figure}[hbt]
        \centering
        \includegraphics[width=75.mm,clip=true]{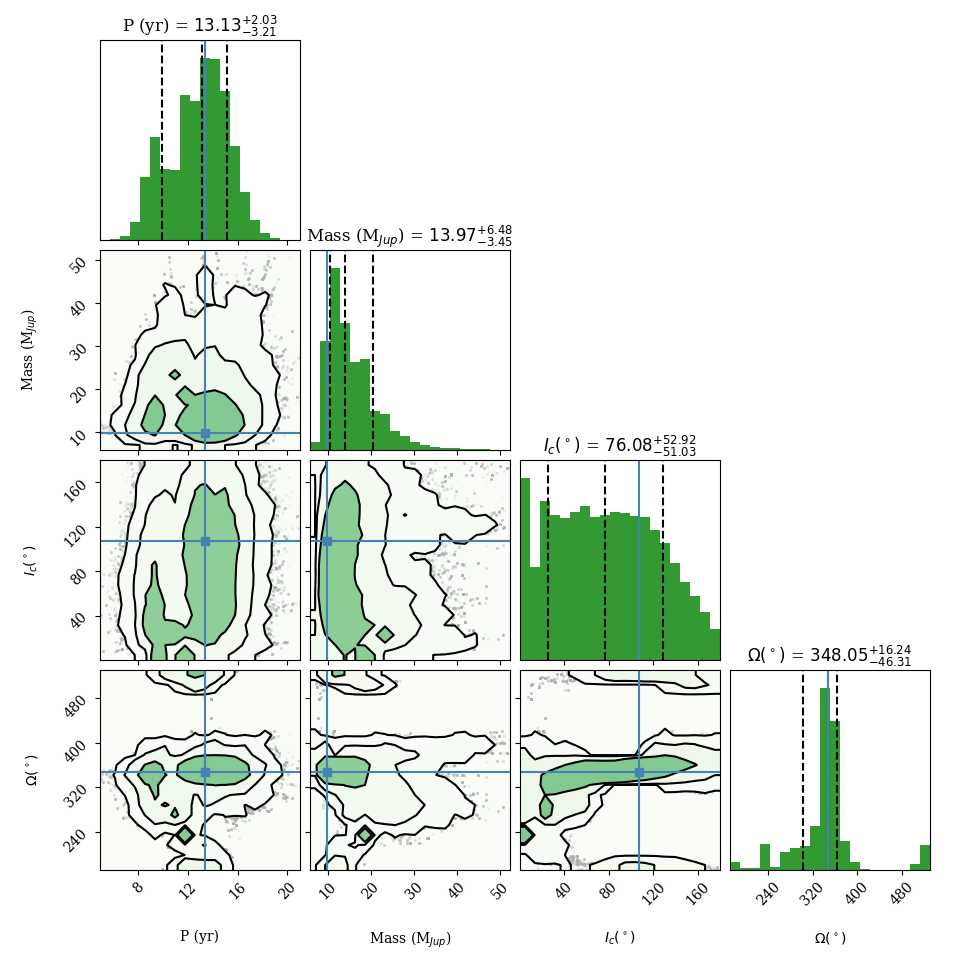}
        \includegraphics[width=75.mm,clip=true,trim=10 0 10 0]{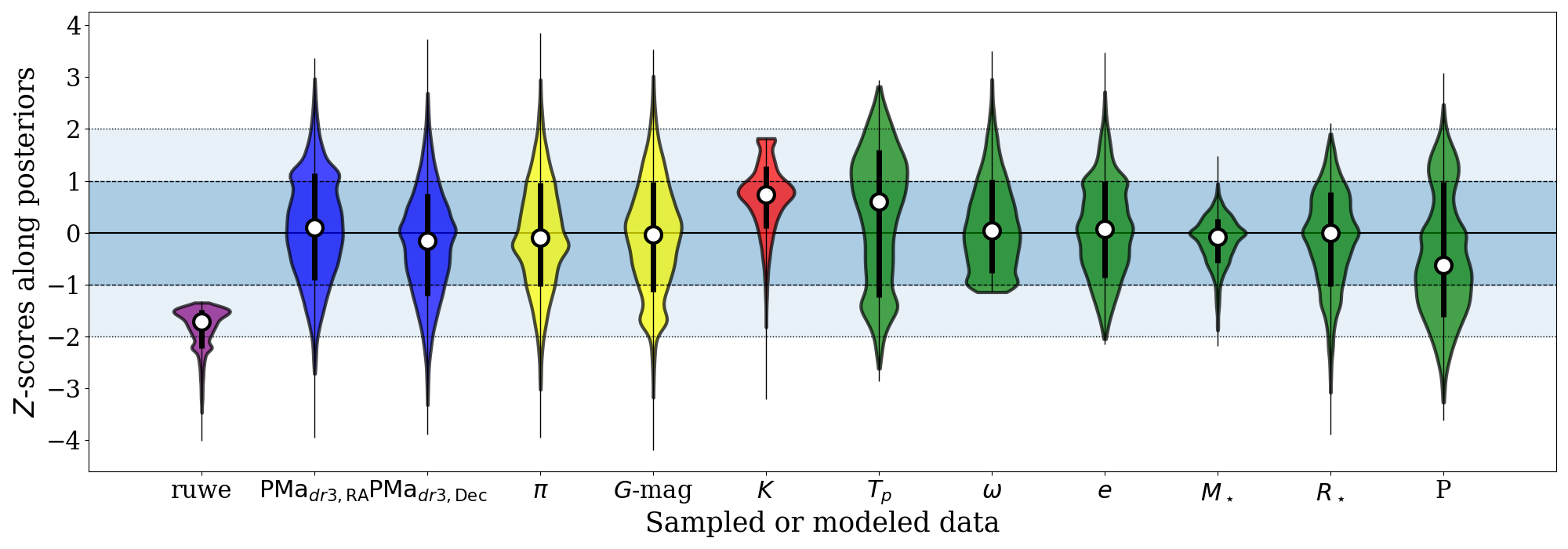}
        \caption{GaiaMCMC solution for BD+304633, as in Fig.\ref{fig:BD+700503_mcmc_solution}}
        \label{fig:BD+304633_mcmc_solution}
    \end{figure}

    Discarding the supplemetary signal, and considering the BD+304633\,b's RV solution, we used GaiaMCMC to determine a true mass of 15$^{+7}_{-4}$\,M$_{\rm J}$, and $<$37\,M$_{\rm J}$ at 3$\sigma$, with an inclination mostly unconstrained (77$^{+55}_{-47}$\,\!$^\circ$). The corner plot and the $Z$-scores of data are shown on Fig.~\ref{fig:BD+304633_mcmc_solution}. All data were in  good agreement with the best models with $Z$-scores within $\pm1$, except \texttt{ruwe} with $Z_{\rm ruwe}\sim-2.0$, but thus within the 2$\sigma$ limits. The sma of the companion was found $\sim$4.9\,au, corresponding to a separation in angular units of 120\,mas. 
   
    We thus confirmed the discovery in the system of BD+304633 of a new BD companion, yet still possibly an exoplanet, at a period $>$10\,yr. Unfortunately, the large uncertainties on the orbital parameters did not allow us to predict the position of the planet around the star at any future epoch, for a future direct detection.

\subsection{A brown-dwarf  candidate: HD220498\,B}    
    \label{sec:HD220498_indiv}
    Radial velocities analysis on this F8V star, slightly more massive than the Sun (1.08\,M$_\odot$), led to identify a BD candidate with an $M\sin i$ of 50\,M$_{\rm J}$ on a 5.8-yr orbit. This identification was  complicated by the existence of another good solution, considering only RV, at an 11.6-yr period with an M$\sin i$ of 131\,M$_{\rm J}$. However, a comparison with the GaiaPMEX map for this star (Fig.~\ref{fig:pmexmaps}) led to favor the first 5.8-yr solution in better agreement with the astrometric predictions. Moreover, the SOPHIE and ELODIE RV offsets agreed much more closely for the 5.8-yr solution, differing by $<10,\mathrm{m,s^{-1}}$, whereas they differed by about $1,\mathrm{km,s^{-1}}$ for the 11.6-yr solution, far exceeding the typical offsets of $<50,\mathrm{m,s^{-1}}$ \citep{Boisse2012,Diaz2016,Kiefer2019a}.
    
\begin{figure}[hbt]
        \centering
        \includegraphics[width=75.mm,clip=true]{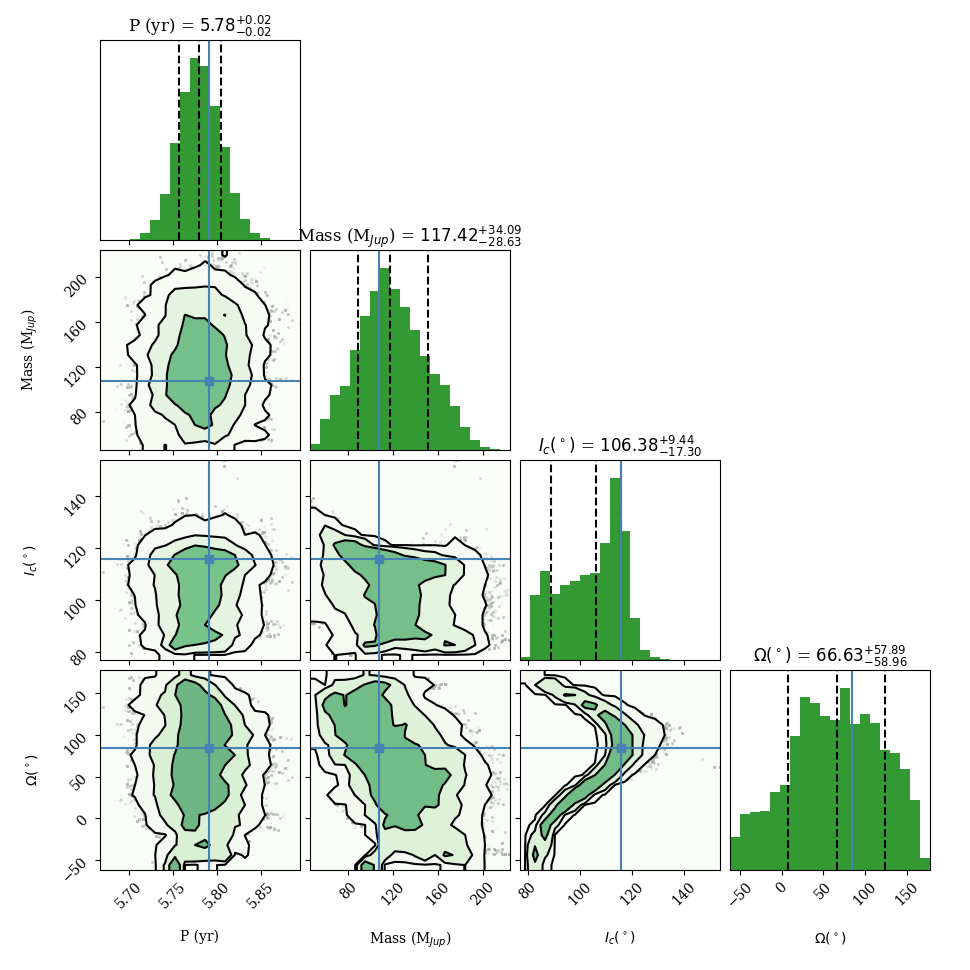}
        \includegraphics[width=75.mm,clip=true,trim=10 0 10 0]{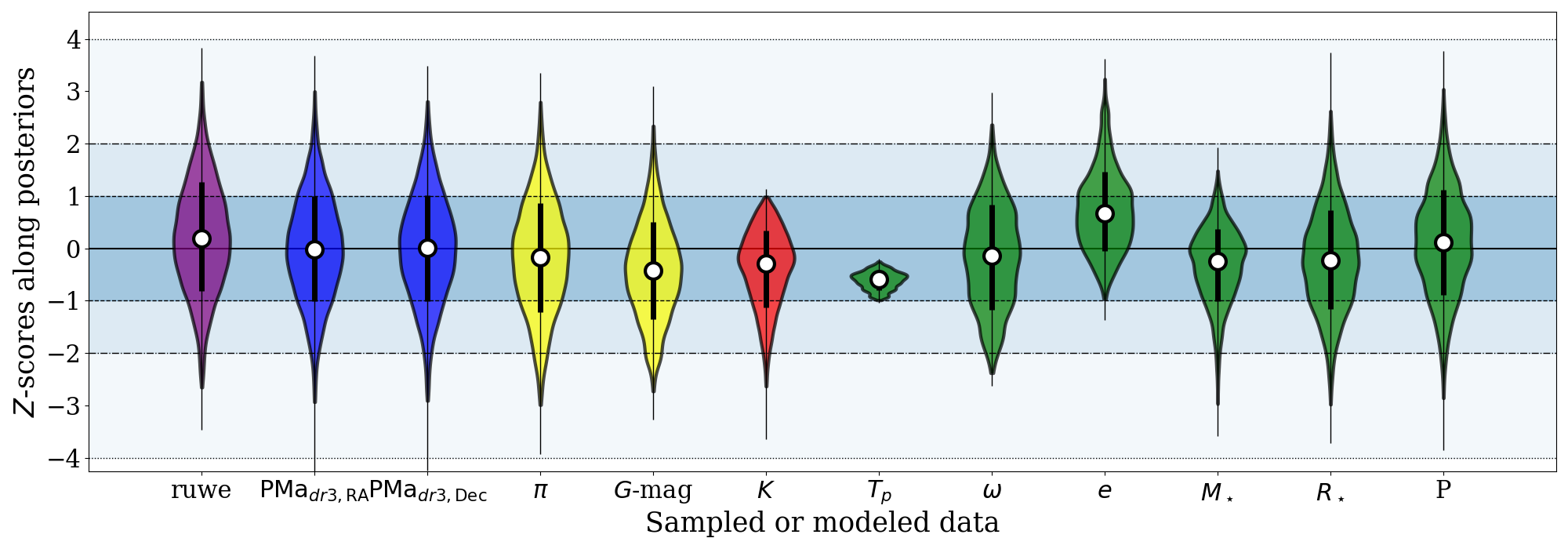}
        \caption{GaiaMCMC solution for HD220498, as in Fig.\ref{fig:BD+700503_mcmc_solution}. }
        \label{fig:HD220498_mcmc_solution}
    \end{figure}

    Eventually, we combined the 5.8-yr RV solution with the Gaia-Hipparcos astrometry, and found a true mass of 117$^{+34}_{-29}$\,M$_{\rm J}$ with an inclination of 106$^{+9}_{-17}$\,\!$^\circ$. The posterior of the solutions and the corresponding Z-scores are shown in Fig.~\ref{fig:HD220498_mcmc_solution}. The agreement with data and priors was excellent with $Z$-scores all within $0\pm 1$. This system is therefore likely to be a long-period binary viewed nearly edge-on, although the companion may still lie within the brown-dwarf mass regime.

\subsection{A confirmation of planet rejection: HD203473\,B}

\label{sec:HD203473_indiv}
    The companion discovered around this G6V star was previously reported as a VLMS of $106 \pm 13$\,M$_{\rm J}$ on an 8.11-yr orbit with an inclination of $36.1$\,\!$^{+1.4}_{-1.3}$ or $143$\,\!$^{+1.3}_{-1.4}$ by~\citet{Feng2022} and \citet{Xiao2023}. Interestingly, it was first considered as an exoplanet candidate based on an $M\sin i$ as low as 8\,M$_{\rm J}$ and a shorter period of 4.8\,yr when only HIRES data were considered~\citep{Ment2018}. The HIRES data did not cover well the full RV variations, and included a residual linear trend and an acceleration that was not recovered after a more uniform reduction of the data~\citep{Xiao2023}. Indeed,~\citet{Feng2022} and \citet{Xiao2023} showed that a longer 8-year period and an $M\sin i$ of 62.3$^{+8.0}_{-7.8}$\,M$_{\rm J}$ explained better the data after correcting the HIRES data reduction. Here, adding SOPHIE data, we confirmed an orbital period of 8.14\,yr and $M\sin i = 65 \pm 2$\,M$_{\rm J}$, that is, in the BD domain. 
    
\begin{figure}[hbt]
        \centering
        \includegraphics[width=75.mm,clip=true]{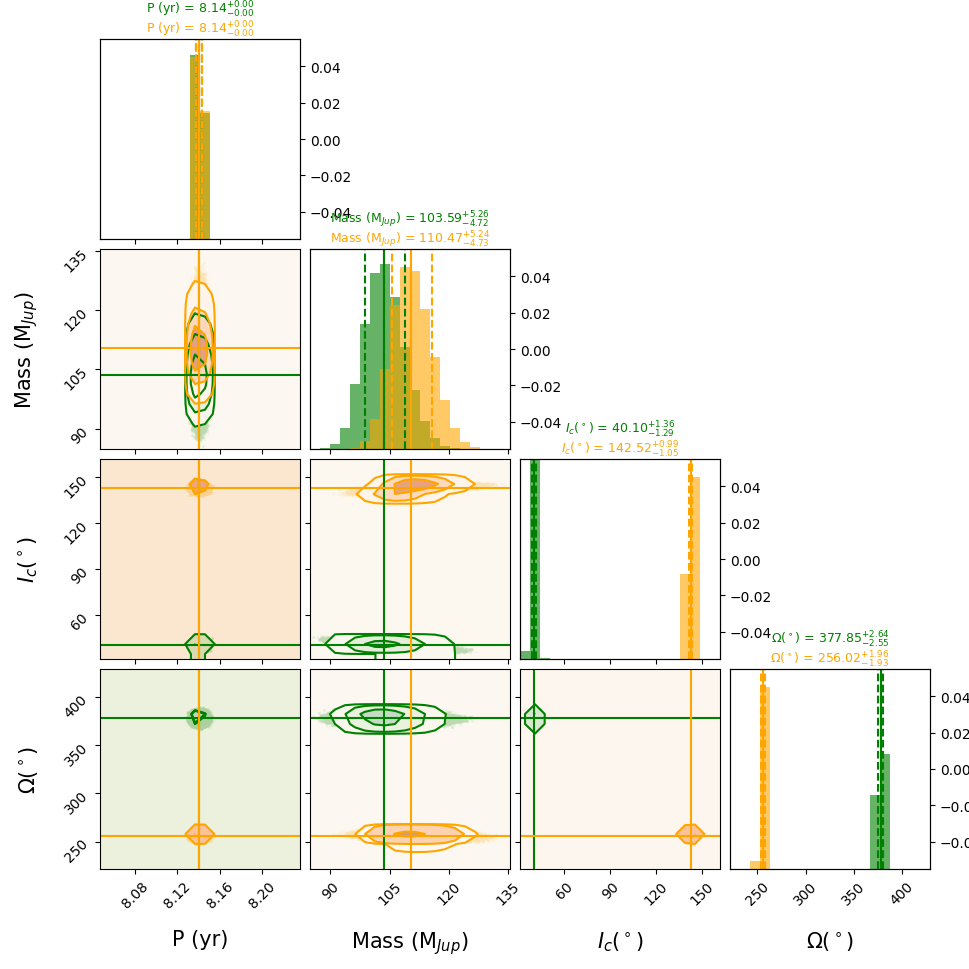}
        \includegraphics[width=75.mm,clip=true,trim=10 0 10 0]{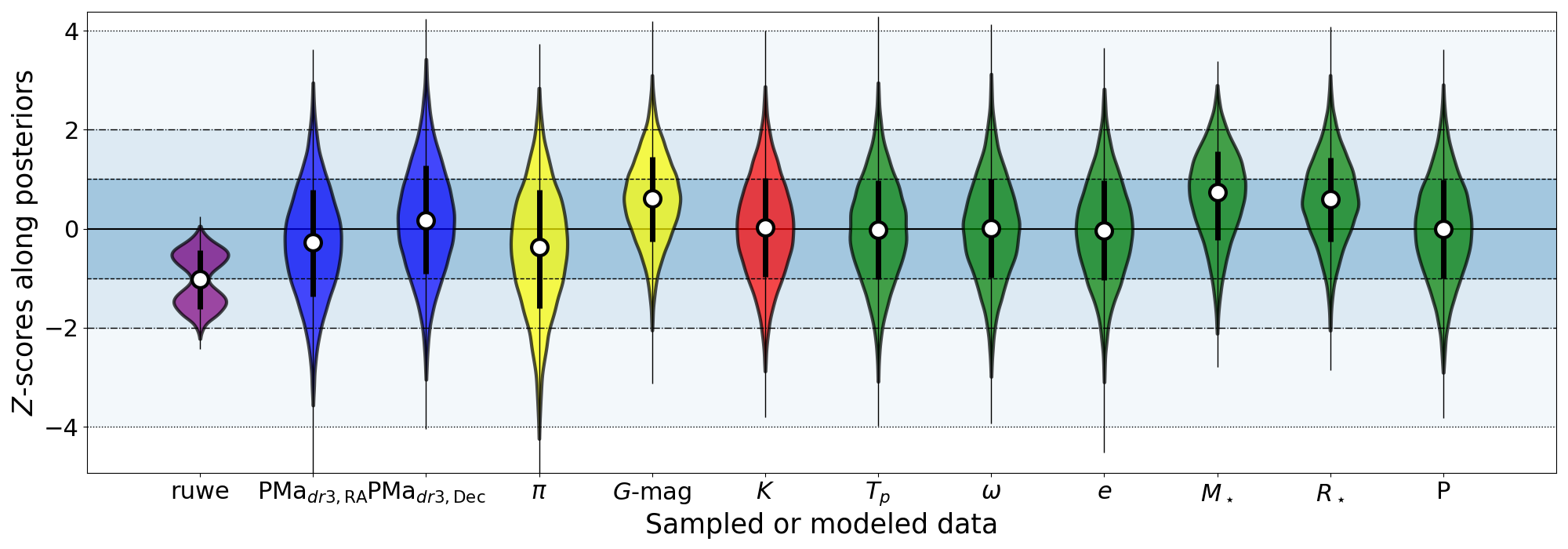}
        \caption{GaiaMCMC solution for HD203473, as in Fig.\ref{fig:HD57625_mcmc_solution}. }
        \label{fig:HD203473_mcmc_solution}
    \end{figure}

    Combining with Gaia-Hipparcos astrometry, including now the \texttt{ruwe}, we found, in agreement with \citet{Xiao2023} that its true mass was indeed in the VLMS regime at 105$\pm$3\,M$_{\rm J}$ with an inclination of 41$\pm$1$^\circ$ if prograde, or 113$\pm$3\,M$_{\rm J}$ with an inclination of 142$\pm$1$^\circ$ if retrograde. These masses are in slight tension with~\citet{Xiao2023}'s results but definitely different from those of~\citet{Feng2022} that predicted a true mass rather about $96 \pm 9$\,M$_{\rm J}$. The posterior of our solutions and the corresponding Z-scores are shown in Fig.~\ref{fig:HD203473_mcmc_solution}. The agreement with the data and priors was excellent with $Z$-scores all within $0\pm 1$. We thus confirmed excluding HD203473\,b as a planet or a BD, being rather a VLMS companion.

\subsection{Systems with two companions}
\label{sec:triples}
    
    In Section~\ref{sec:gaiaMCMC}, we have identified five systems with two companions, using RV (Table~\ref{tab:solutions}) and/or astrometry (Table~\ref{tab:mcmc_results}), that are HD224016, HD160216, BD+124499, HD26421, and HD115557. They showcased the most significant deviations from a single-companion model and their analysis is described in Sections~\ref{sec:hd224016_indiv} to~\ref{sec:HD115557_indiv}.  Among them, we detected an additional RV signal for HD224016 and HD160216, as well as anomalies in the fit of the astrometry assuming a single component. For the other three, BD+124499, HD26421, and HD115557, while astrometry displayed inconsistencies with the single-companion model, no additional signals were detected in RV.  
    
\subsubsection{HD224016}
    \label{sec:hd224016_indiv}

\begin{figure}[hbt]
        \centering
        \includegraphics[width=1\linewidth]{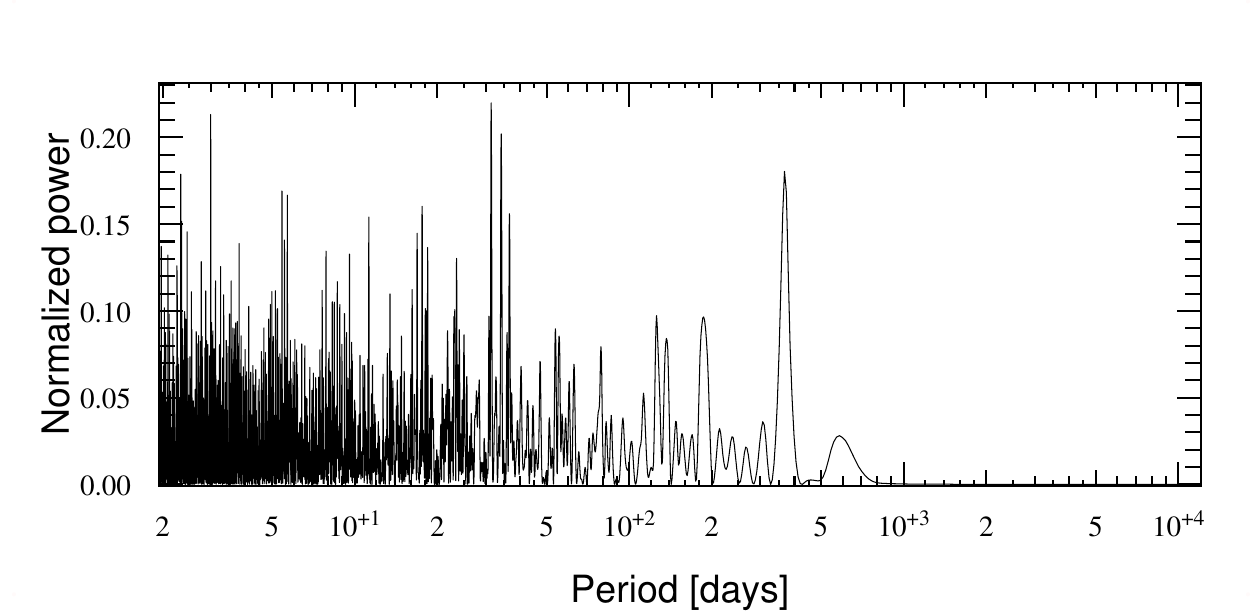}
        \includegraphics[width=1\linewidth]{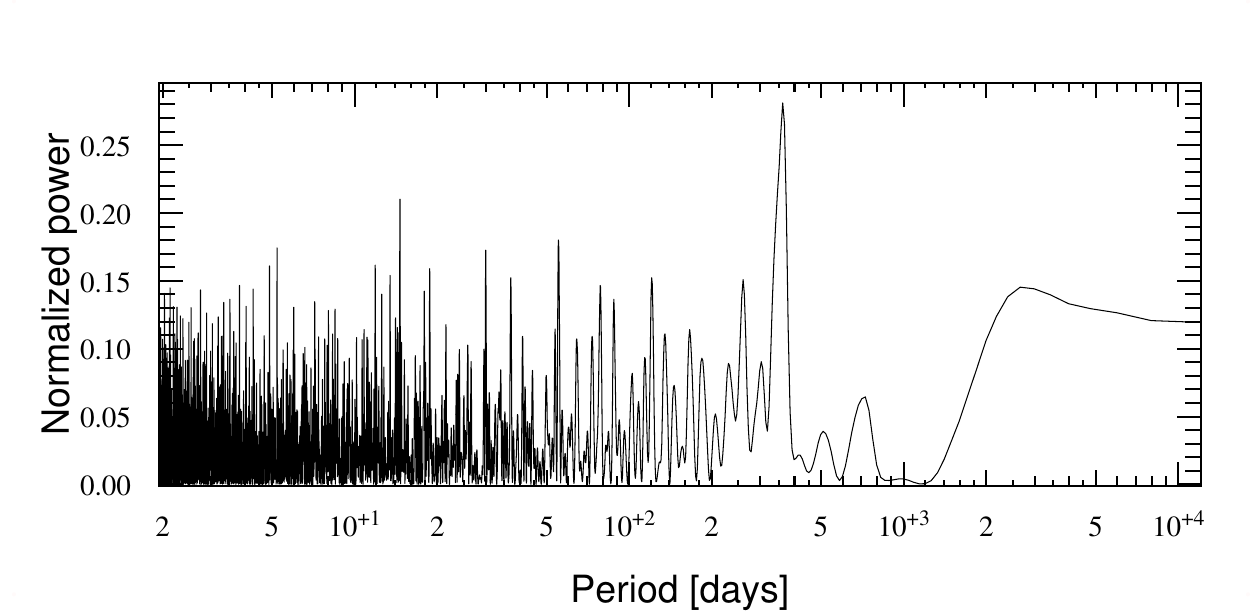}
        \caption{Periodograms of the O-C residuals of HD224016 RV time series once the two components were fitted out (top), and of the simultaneous FWHM time series (bottom).}
        \label{fig:HD224016_periodo}
    \end{figure}

    The RV analysis on the data of this G-type star led us to discover two companions, a priori planets or brown dwarfs. One (component b) has an orbit fully covered with a period of 2.18\,yr and an $M\sin i$ of 3\,M$_{\rm J}$, and the other (component c) only shows a long accelerating drift which suggests a period of at least 20\,yr.  
    An additional signal was present in the periodogram of RVs about 365\,days, that was also present in the periodogram of the FWHM time series, as shown in Fig.~\ref{fig:HD224016_periodo}.  We used the DACE tools~\citep{Delisle2016} to detrend a signal correlated with FWHM. It effectively removed the 365-day signal, most likely related to yearly variations in transmission through the Earth atmosphere.  We neglected this signal in the rest of the analysis given that the detected periods of components b and c are both larger than one year. 

\begin{figure}[hbt]
        \centering
        \includegraphics[width=75.mm]{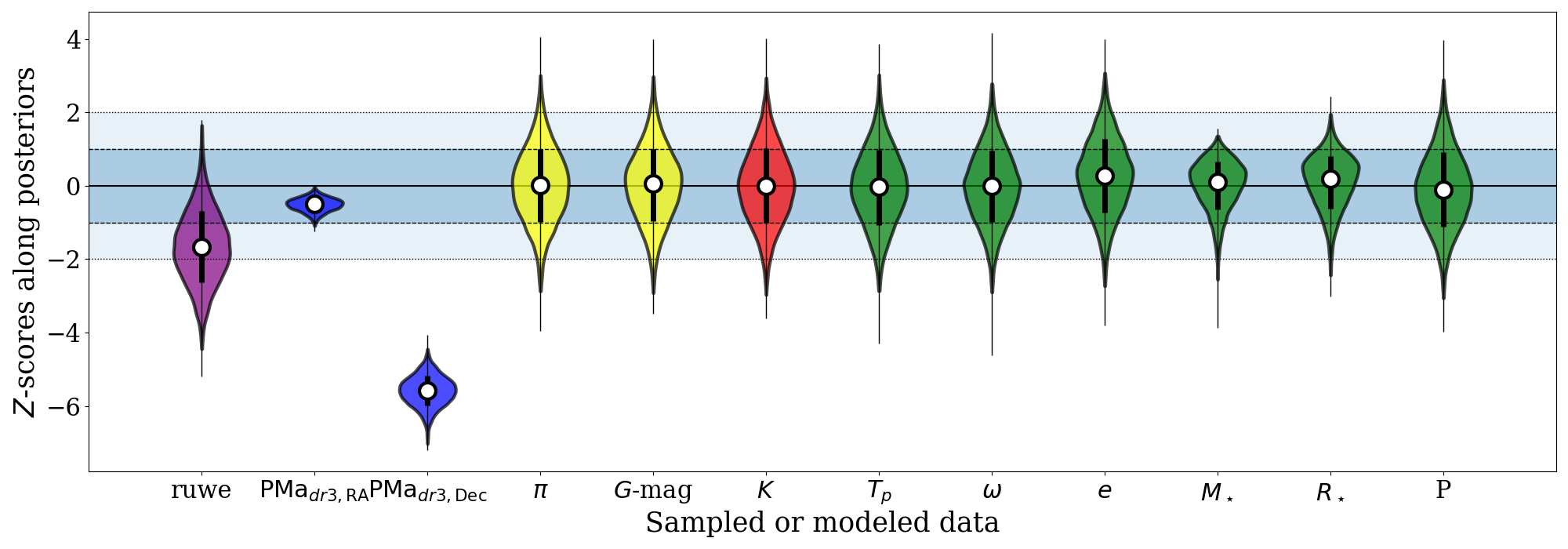}
        \caption{GaiaMCMC O-C residuals for HD224016, as in Fig.~\ref{fig:BD+700503_mcmc_solution}, when considering only component b.}
        \label{fig:HD224016_Zscores}
    \end{figure}

    Using RV only, the exact period of the second signal was not well determined beyond 20 years. The astrometric data from Gaia and Hipparcos were sensitive to at least planet b, while they may moreover help in constraining companion c.
    We thus started by running GaiaMCMC on component b. The agreement between the model and the data was poor, the $Z$-score of PMa$_{\rm Dec}$  being smaller than -4 for most set of solutions in the posterior sample, as shown in Fig.~\ref{fig:HD224016_Zscores}. Nevertheless, the RUWE and the rest of data were well modeled, leading to $M_B$=8.8$^{+2.6}_{-3.5}$\,M$_{\rm J}$. 
    This showed that the Gaia--Hipparcos PMa astrometry was affected by the additional component in this system. 
    
\begin{figure}[h!t]
        \centering
        \begin{subfigure}[t]{1\textwidth}
        \centering
        \caption{Sample of MCMC posteriors}
         \includegraphics[width=0.24\linewidth,clip=true,trim=0 40 0 40]{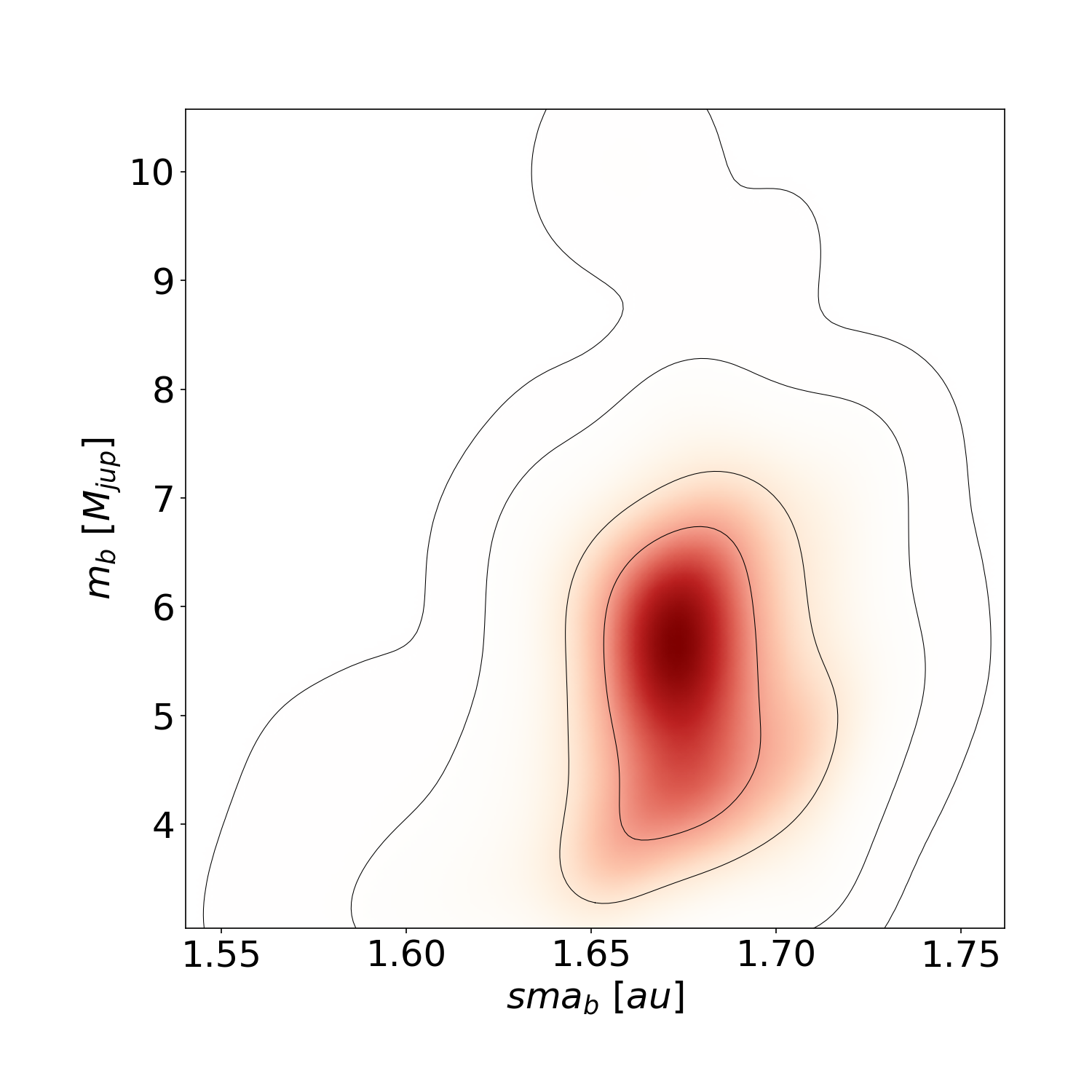}
         \includegraphics[width=0.24\linewidth,clip=true,trim=0 40 0 40]{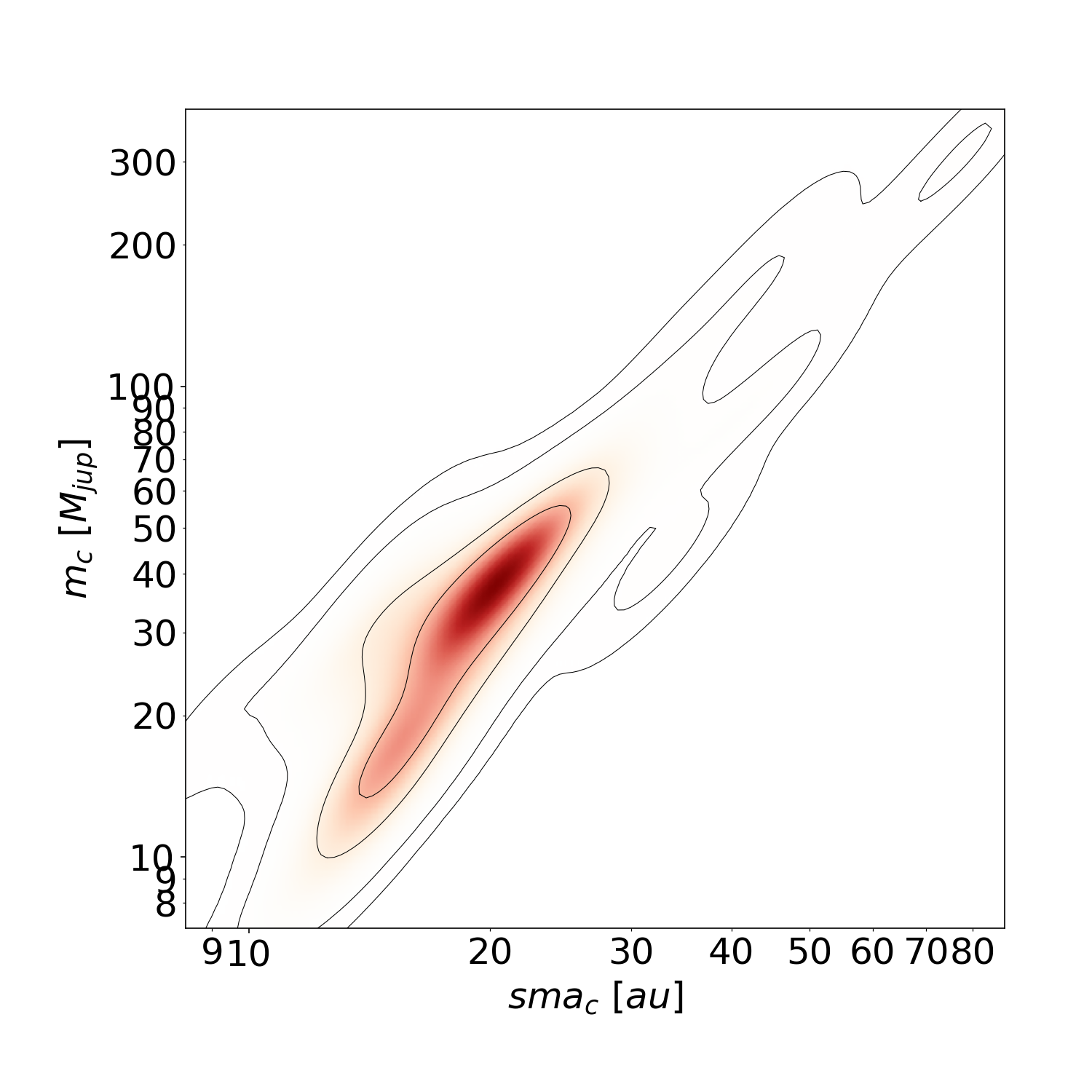}
         \includegraphics[width=0.24\linewidth,clip=true,trim=0 40 0 40]{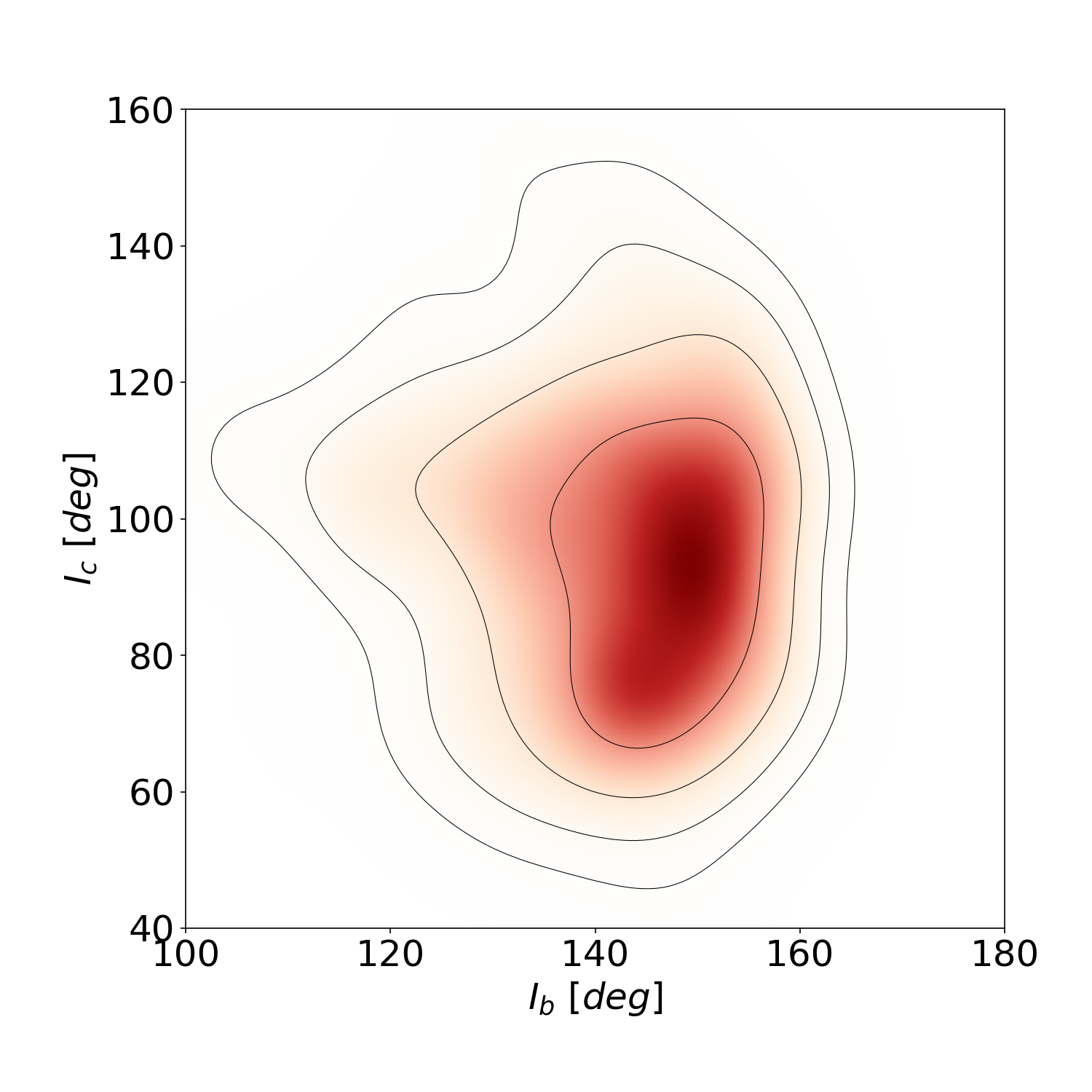}
         \includegraphics[width=0.24\linewidth,clip=true,trim=0 40 0 40]{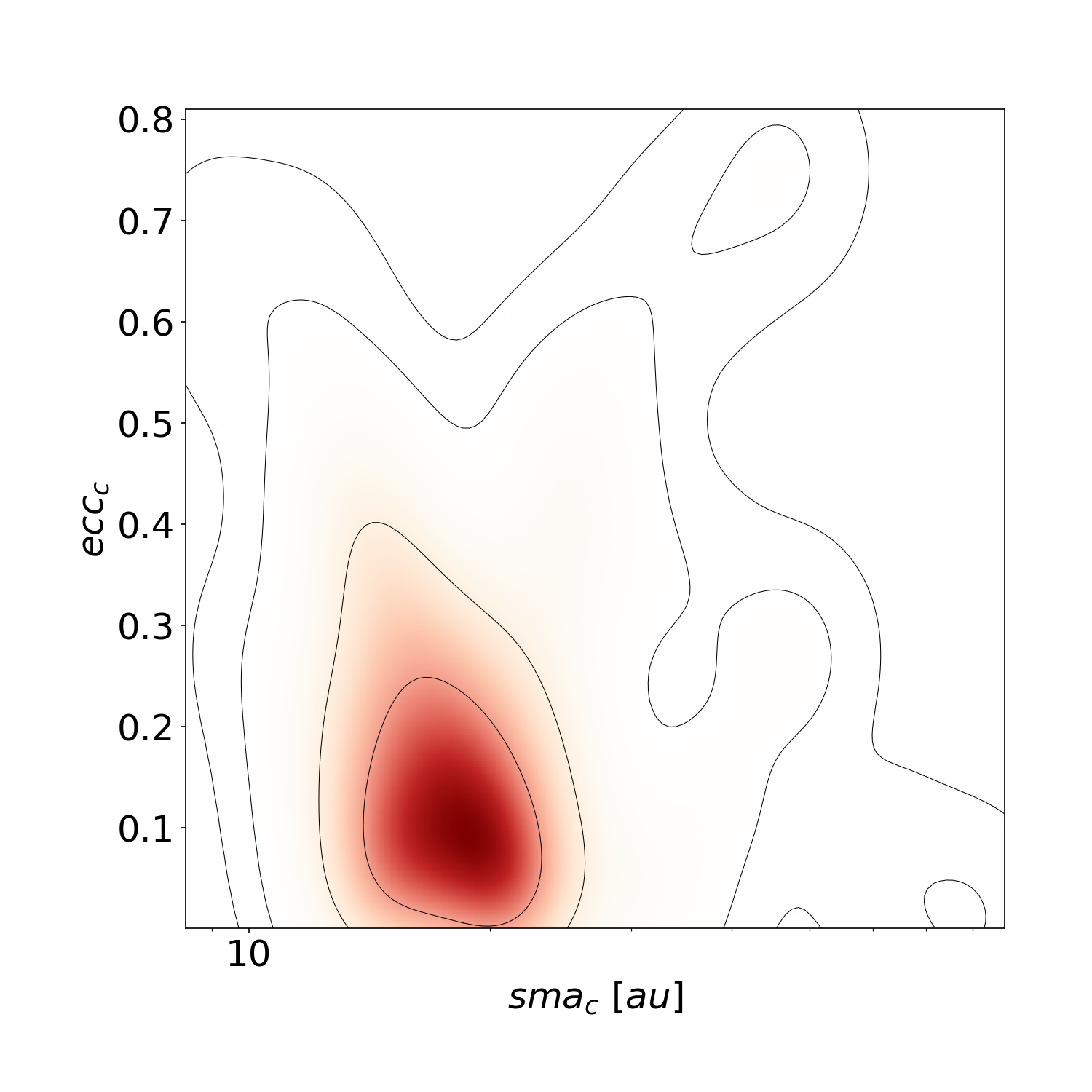}
        \end{subfigure}
        \begin{subfigure}[t]{1\textwidth}
        \centering
        \caption{Best solution compared to RV}
        \includegraphics[width=0.32\linewidth,clip=true,trim=0 0 150 0]{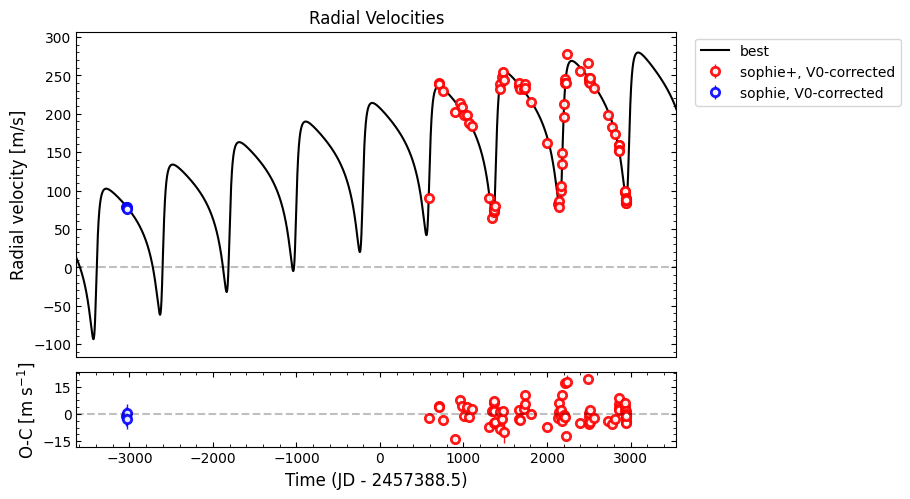}
        \includegraphics[width=0.32\linewidth,clip=true,trim=0 0 150 0]{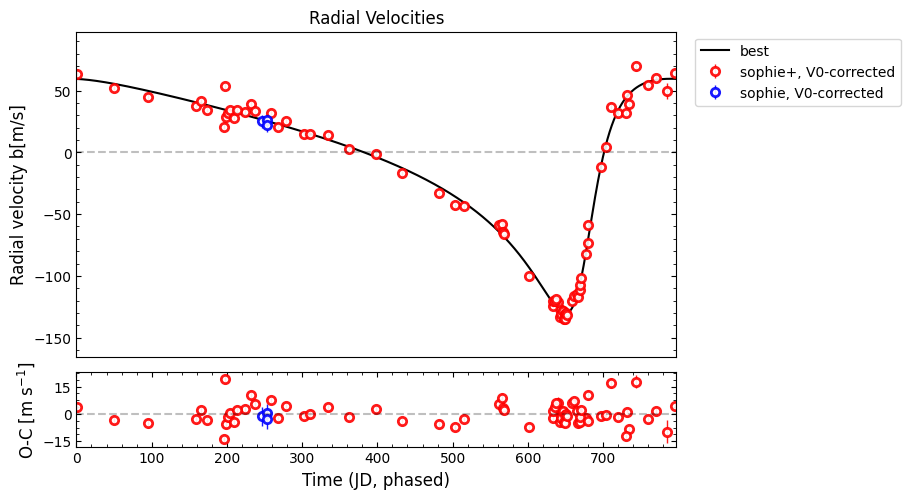}
        \includegraphics[width=0.32\linewidth,clip=true,trim=0 0 150 0]{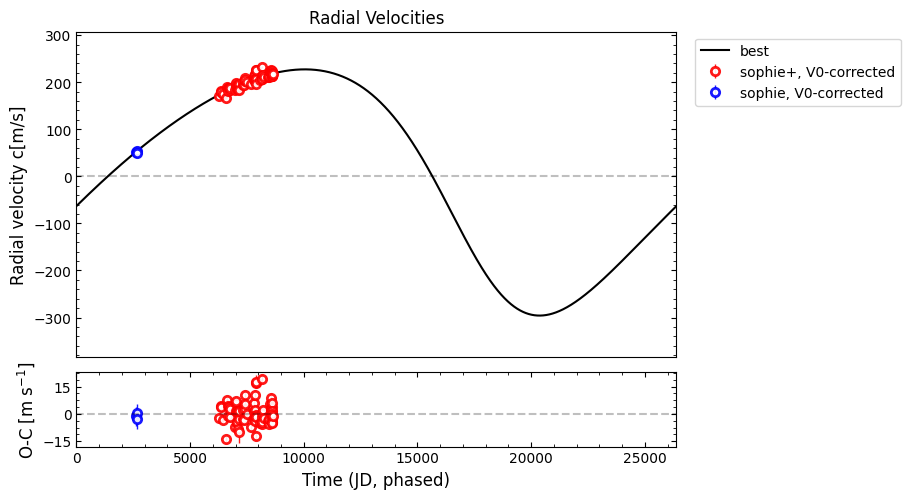}
        \end{subfigure}
        \begin{subfigure}[t]{1\textwidth}
        \centering
        \caption{Best solution compared to Gaia and Gaia-Hipparcos data}
        \includegraphics[width=0.24\linewidth]{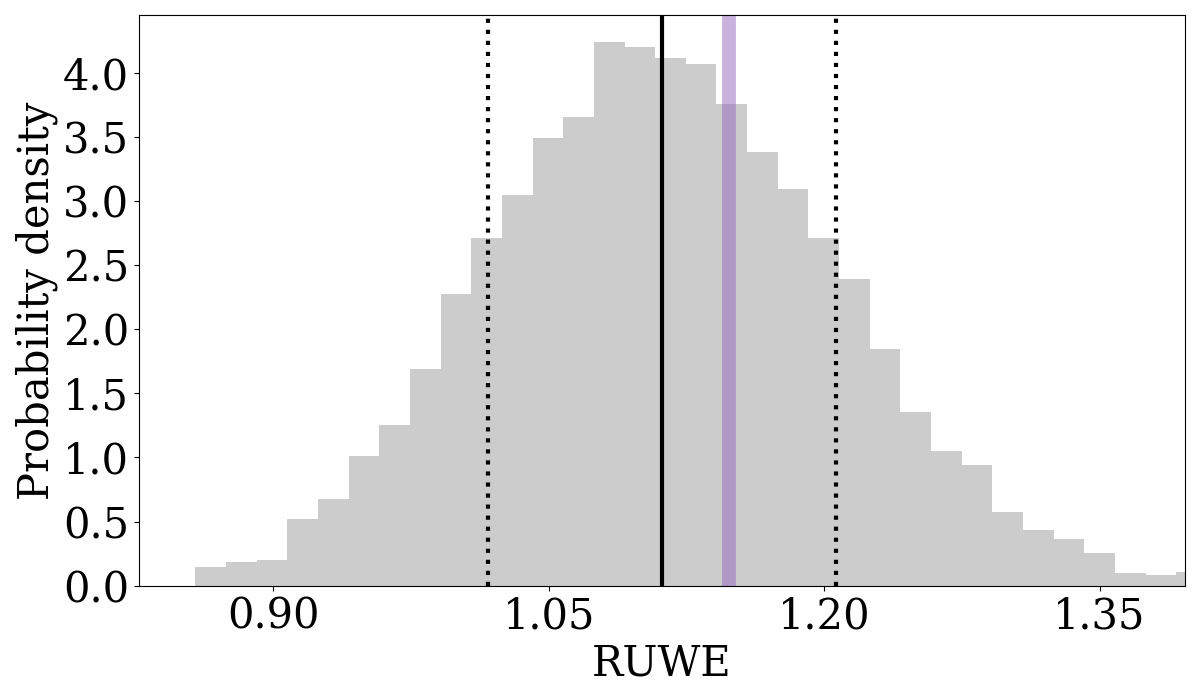}
        \includegraphics[width=0.24\linewidth]{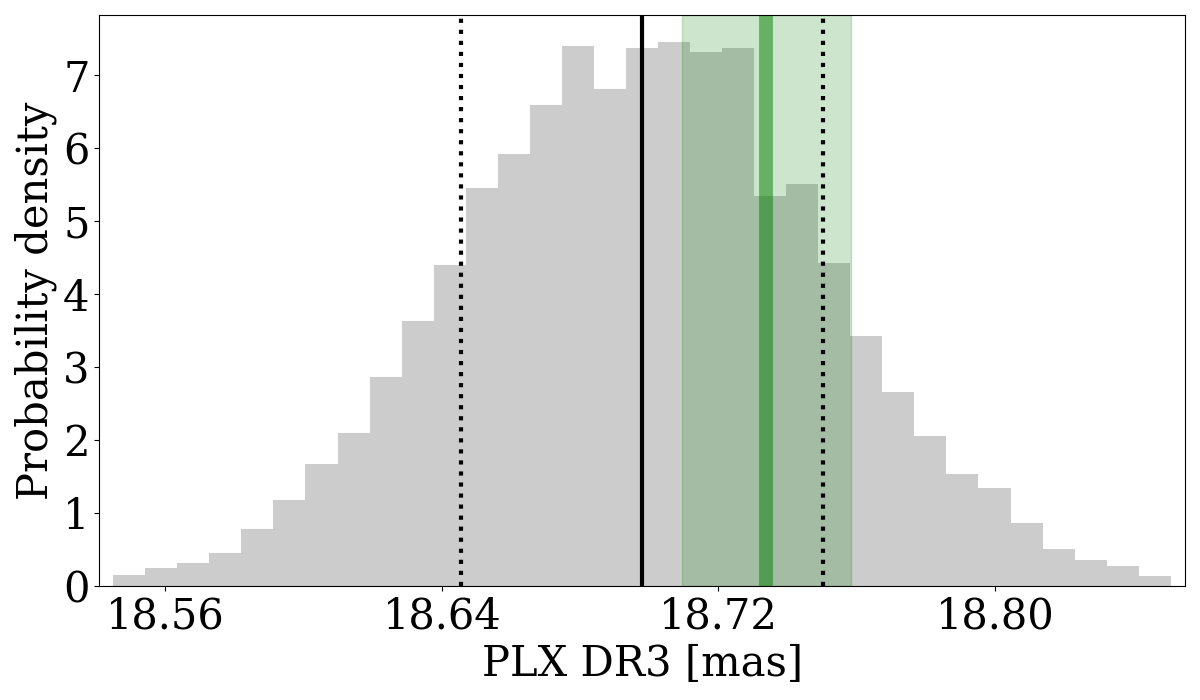}
        \includegraphics[width=0.24\linewidth]{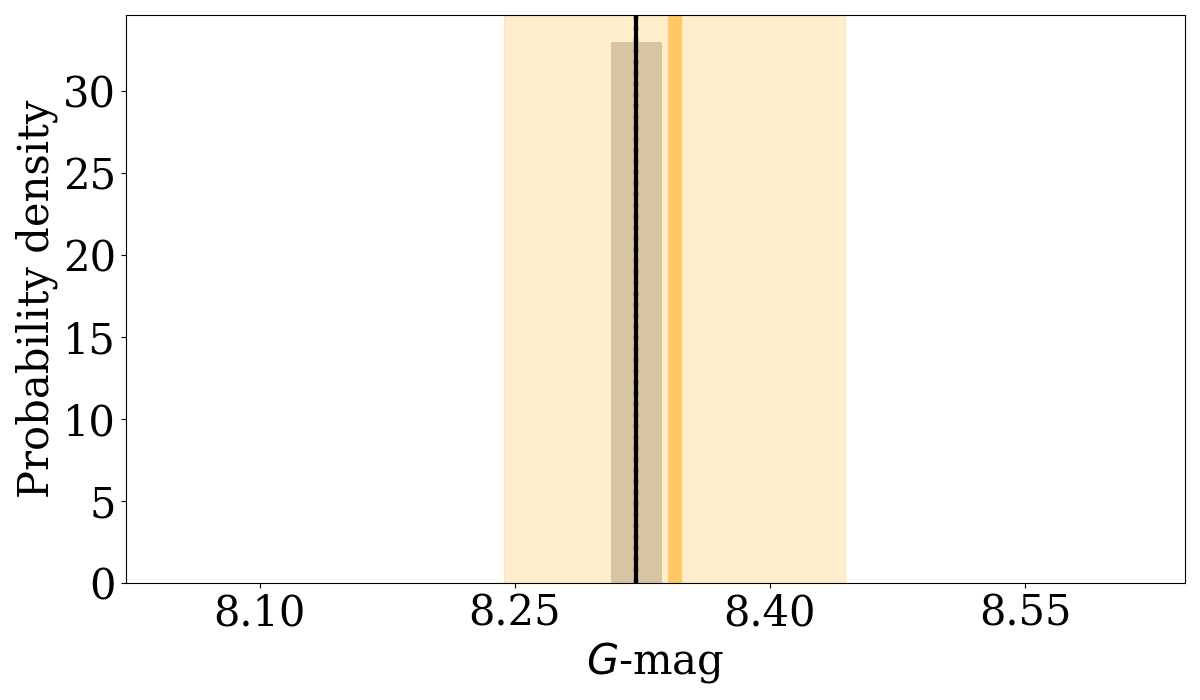}
        \includegraphics[width=0.24\linewidth]{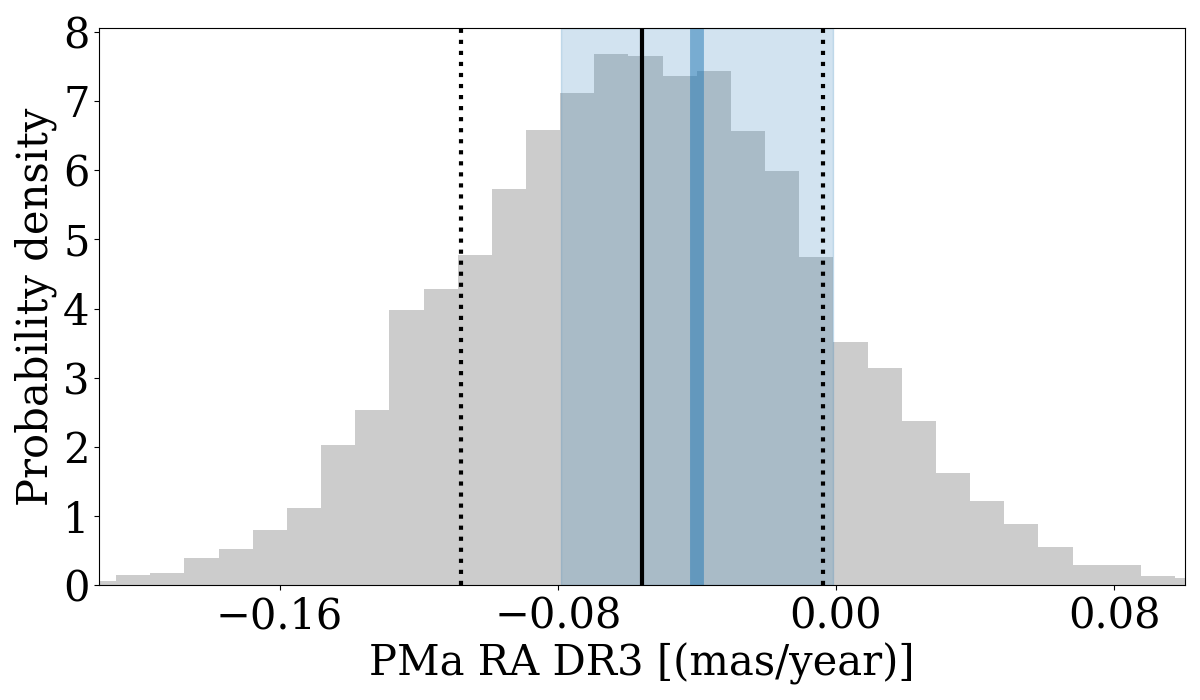}
        \includegraphics[width=0.24\linewidth]{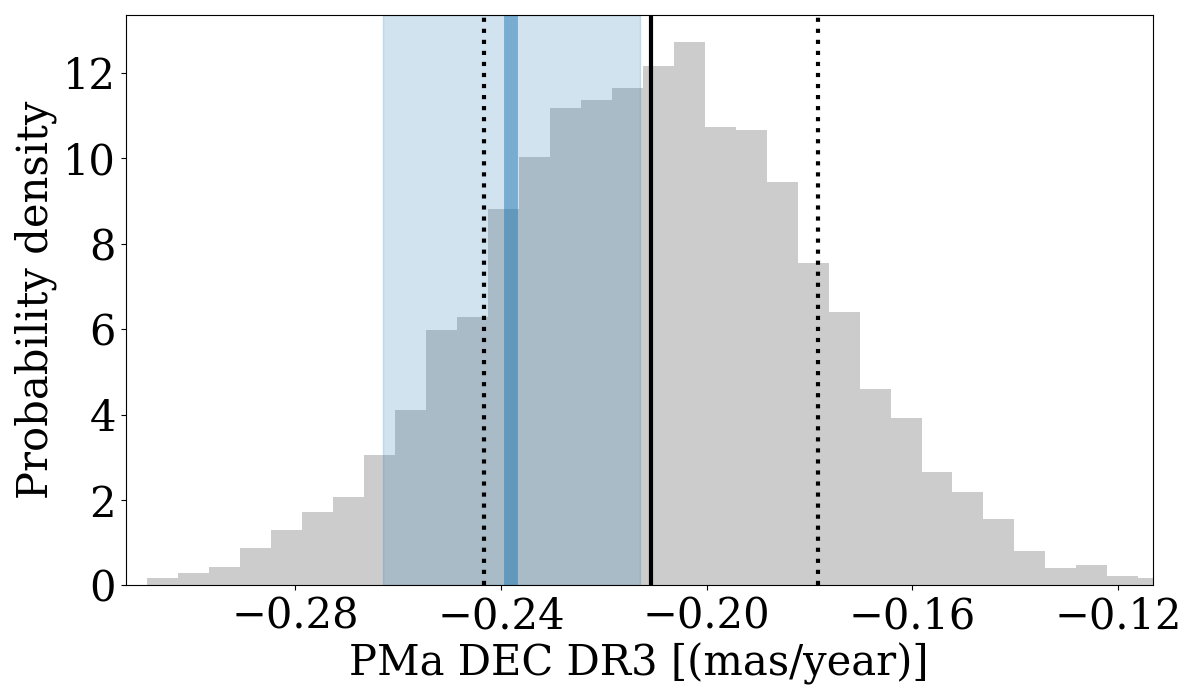}
        \includegraphics[width=0.24\linewidth]{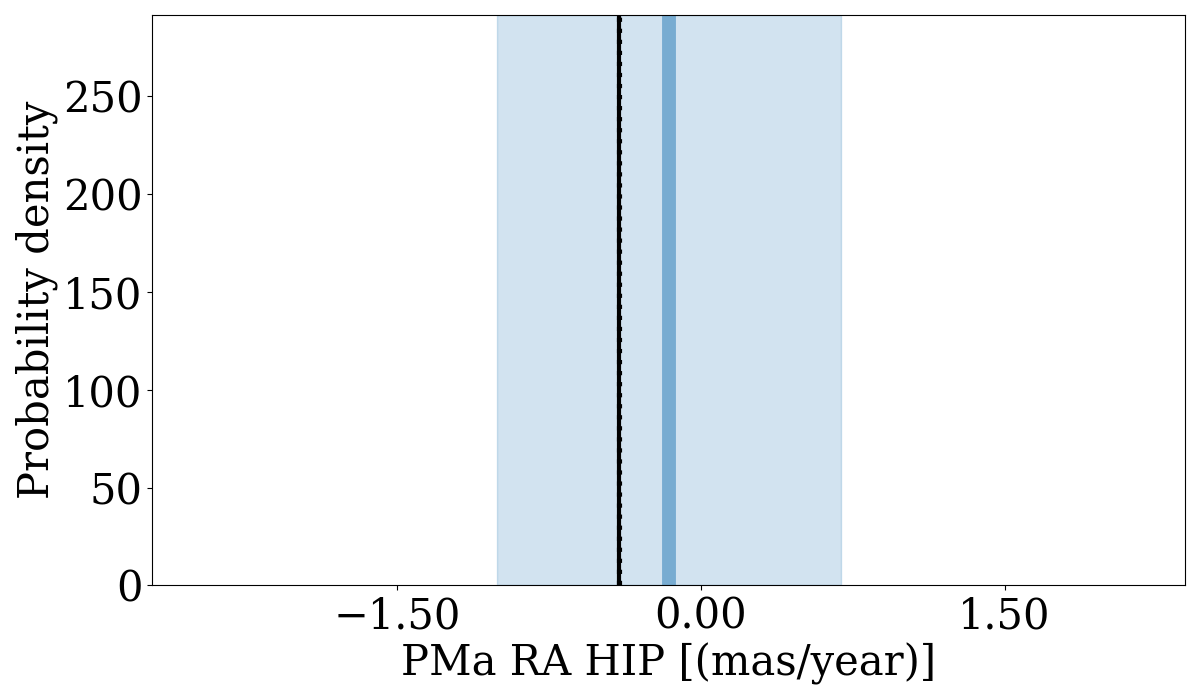}
        \includegraphics[width=0.24\linewidth]{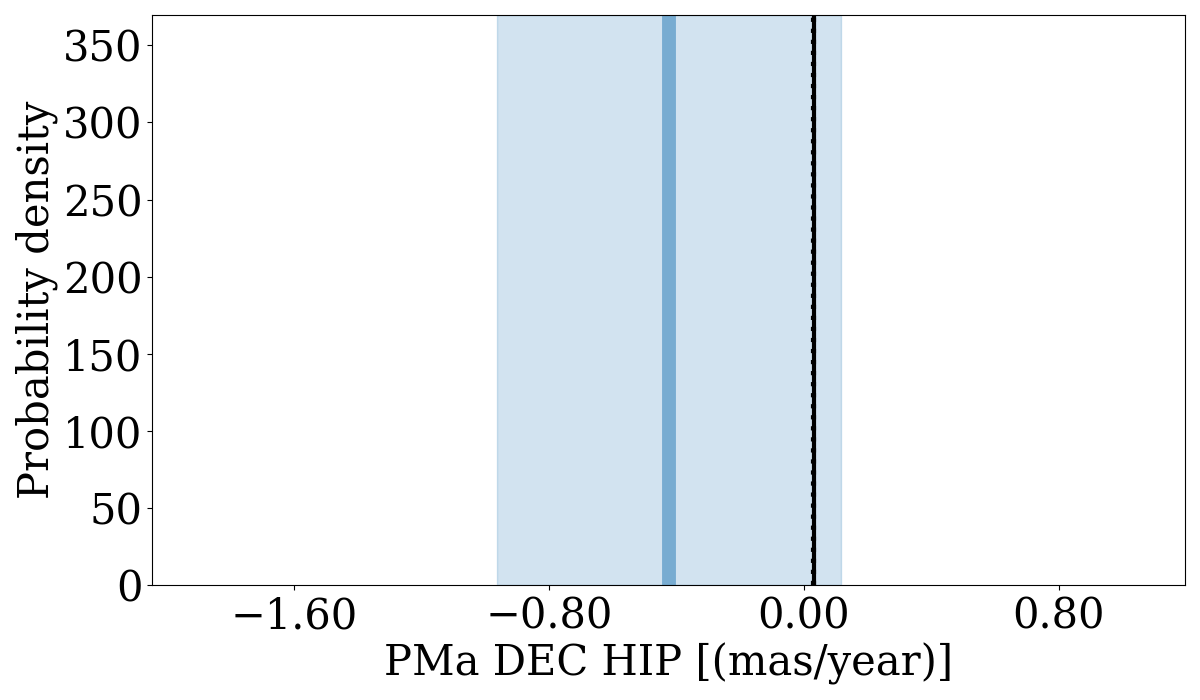}
        \end{subfigure}
	    \begin{subfigure}[t]{0.28\textwidth}
        \centering
        \caption{Top view of orbits}
        \includegraphics[width=1\linewidth,clip=true,trim=0 0 0 20]{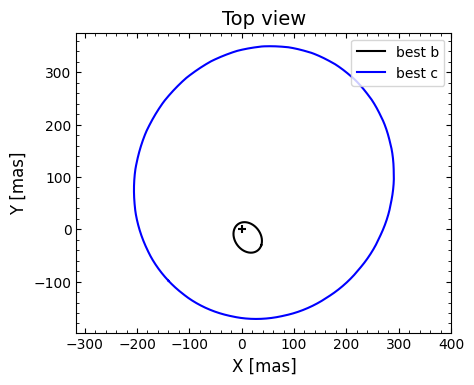}
        \end{subfigure}
        \begin{subfigure}[t]{0.60\textwidth}
        \centering
        \caption{Predicted photocenter observations: Hipparcos (red), Gaia (blue)}
        \includegraphics[height=0.35\textwidth,clip=true,trim=0 0 0 0]{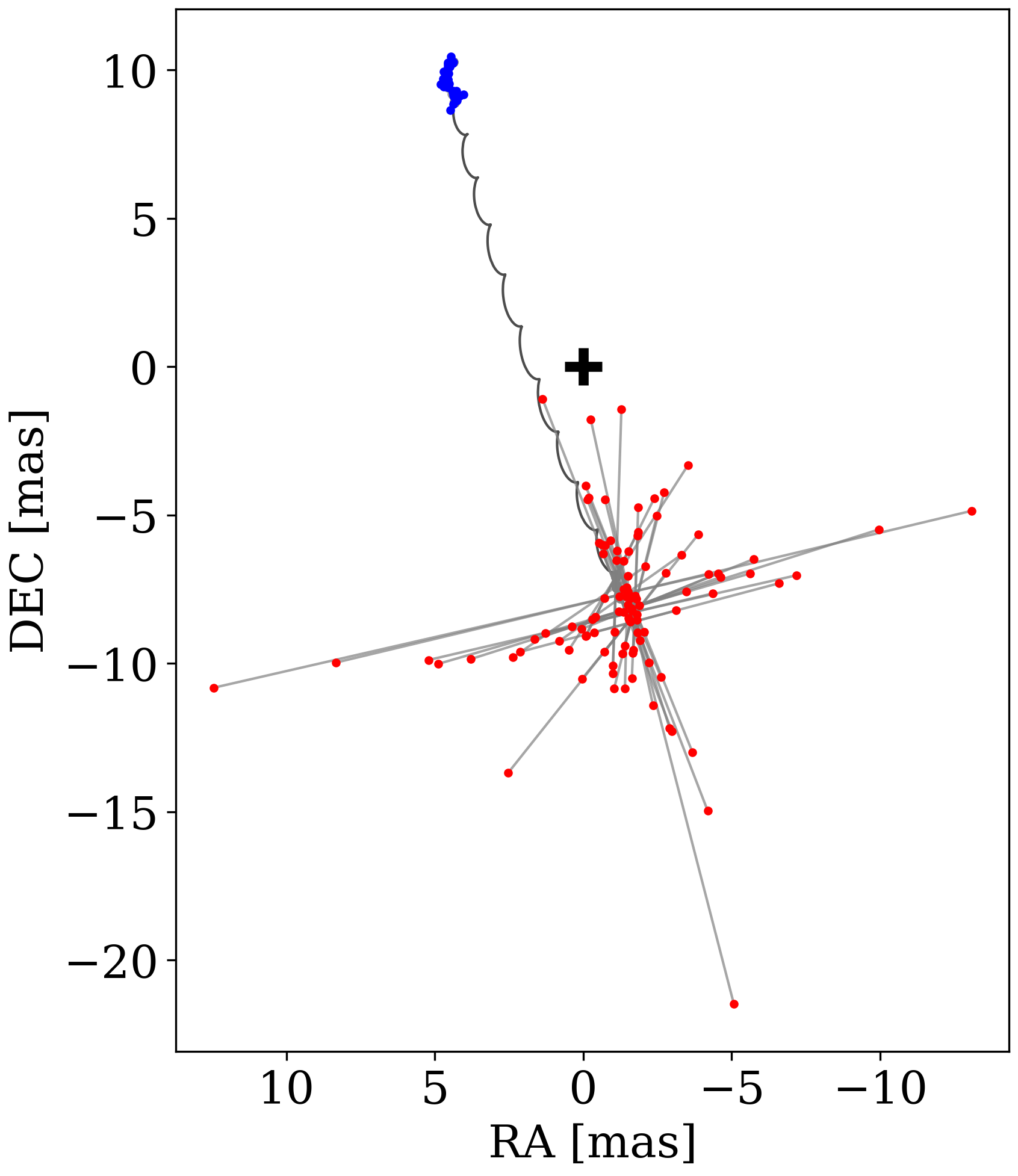}~~~
        \includegraphics[height=0.35\textwidth,clip=true,trim=0 0 0 0]{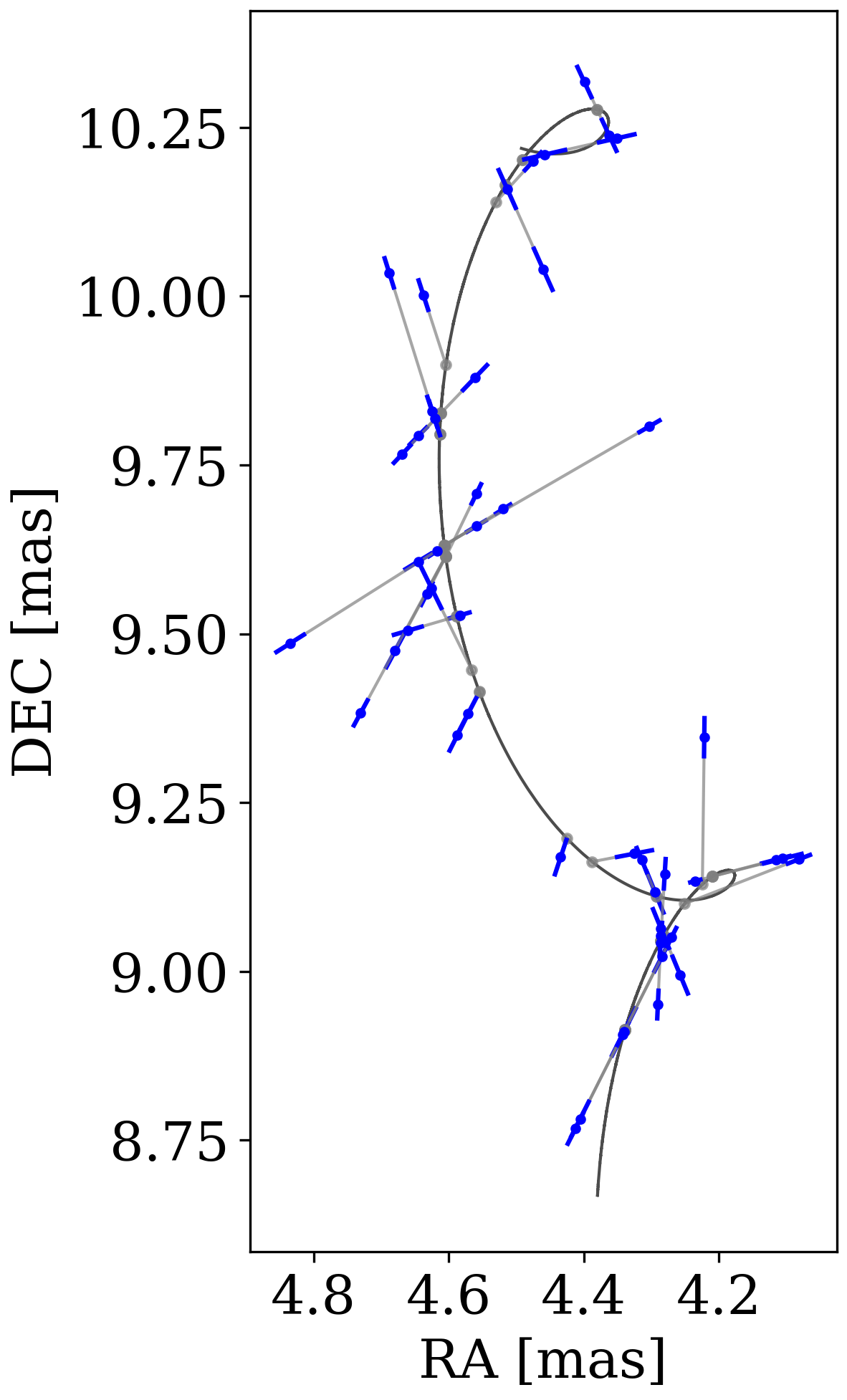}
        \end{subfigure}
        \caption{Solutions for HD224016 b and c. The top four panels (a) show the posteriors and correlations in mass, sma, inclinations for both components, and the eccentricity of component c. The three middle top panels (b) show the best solution along RV, as well as the phase-folded individual contributions of components b (middle) and c (right). The three middle bottom panels (c) show the simulated distributions of RUWE, PMa, parallax and $G$-mag at the best solution (right). Given that masses are fixed, the modeled $G$-mag is a single value, but  within $\pm$0.1 from the observed value in Gaia. The bottom left panel (d) shows the sky-view of the orbits of b and c, and panel (e)  shows the predicted observations of Gaia and Hipparcos along the modeled photocenter orbit. The MLE corresponds to $M_B=6.31$\,M$_{\rm J}$ at $P_B=2.18$\,years and $e_B=0.623$, as well as, $M_C=38$\,M$_{\rm J}$ at $P_C=72$\,yr and $e_C=0.22$. The best mass of the G-dwarf is 0.970\,M$_\odot$ with a best radius of 1.068\,R$_\odot$.}
        \label{fig:HD224016_2comp_mass_sma}
    \end{figure}

\begin{figure}[h!t]
    \centering
    \includegraphics[width=1\textwidth,clip=true,trim=0 0 0 0]{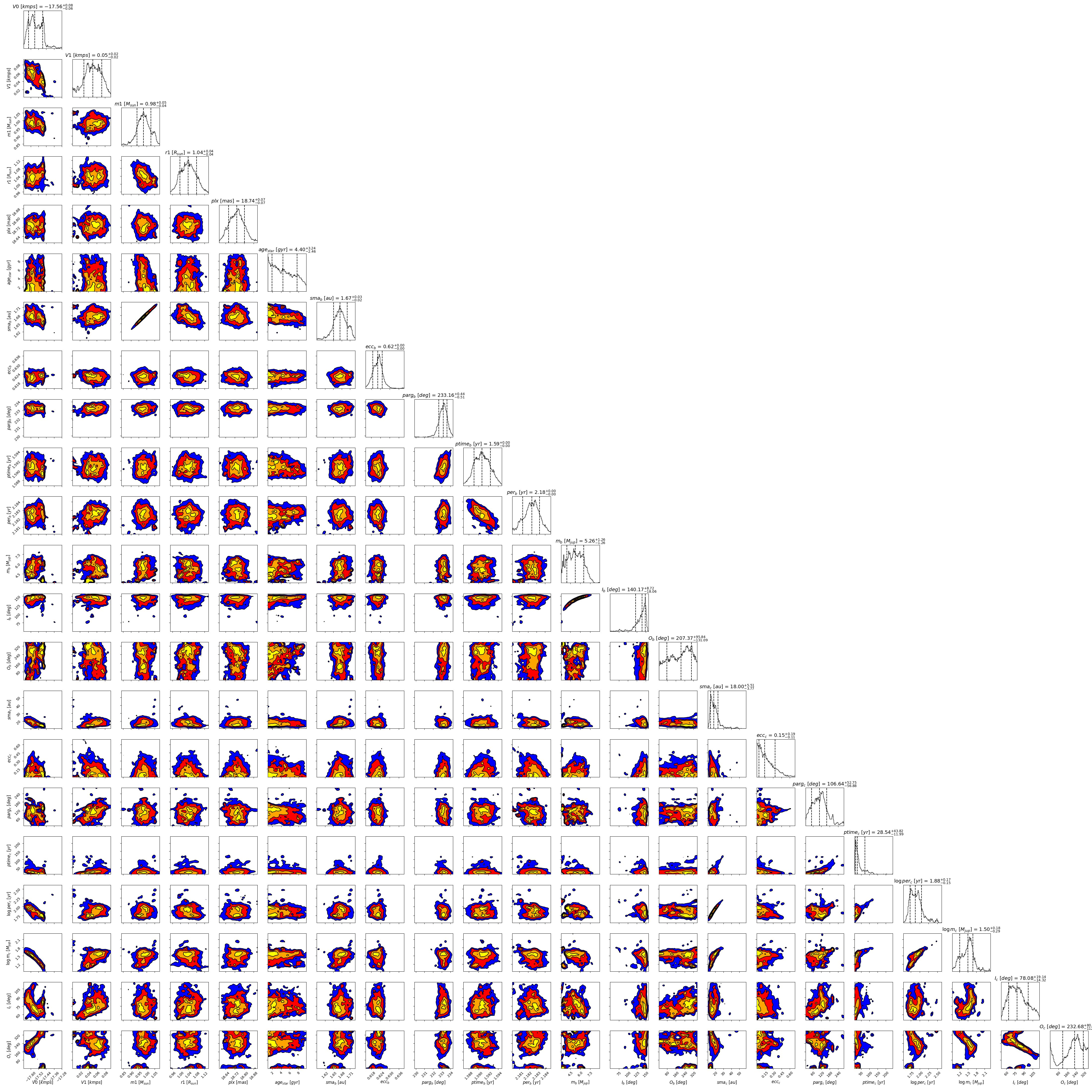}
    \caption{Corner plot of HD224016's posteriors with two orbiting companions.}
    \label{fig:HD224016_corner}
    \end{figure}

    We thus ran a full two-component MCMC sampling accounting for RV, astrometry (including Hipparcos PMa) and $G$-mag photometry, using \verb+emcee-fit+. It converged to a well-behaved solution with excellent compatibility between model and data. It led to a planet "b" and a candidate planet "c" with $M_b$=5.25$\pm$1.25\,M$_{\rm J}$ at $P_b$=2.1825$\pm$0.0010\,yr and $a_b$=1.675$\pm$0.025\,au, and $M_c$ within 11--110\,M$_{\rm J}$ at $P_c$ of 43--240\,yr and $a_c$ of 12--40\,au at 1$\sigma$. The sma--mass corner plots of the two components b and c, as well as their respective inclinations and the eccentricity--mass distribution of component c are shown in Fig.~\ref{fig:HD224016_2comp_mass_sma} and the full corner plots are shown in Fig.~\ref{fig:HD224016_corner}. Planet b and candidate planet c may be strongly mutually inclined by at most $\sim$150$^\circ$. Candidate outer planet c was found with an eccentricity likely $<$0.6, while, as per the RV solution, the inner planet b was found with $e_b$=0.621$\pm$0.003. 
    A comparison of these results with the initial GaiaPMEX maps on the separated contributions from RUWE and PMa is plotted in Fig.~\ref{fig:HD224016_pmex_bc}. This showcased an interesting situation, where the RUWE was mainly sensitive to the inner planet b and the PMa was mainly sensitive to the outer component c. 
    \begin{figure}
        \centering
        \includegraphics[width=0.48\linewidth]{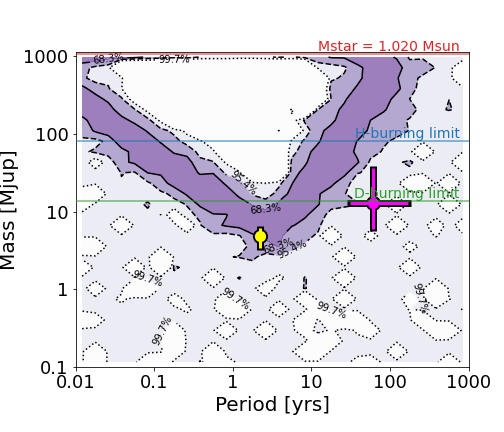}
        \includegraphics[width=0.48\linewidth]{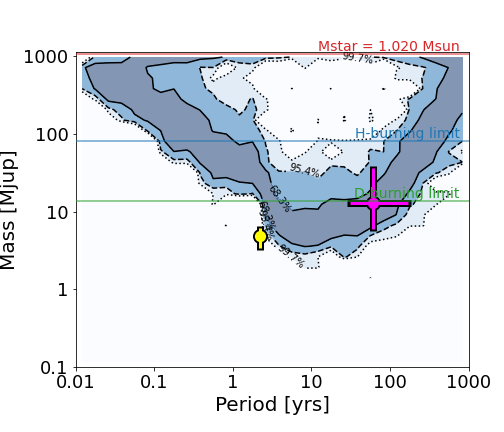}
        \caption{GaiaPMEX maps of HD\,224016 showing the individual contributions from RUWE (left) and PMa (right). The yellow and pink points show the 2-components MCMC solution (see text).}
        \label{fig:HD224016_pmex_bc}
    \end{figure}
    
    We thus confirmed the discovery of HD224016 as a new planetary system, harboring one planet HD224016\,b, perhaps two, with HD224016\,c, but whose nature could not be fully assessed to be either planet, brown dwarf or low-mass star.

    \subsubsection{HD160216}
	\label{sec:HD160216_indiv}
    The analysis of the RV variations of this G0-F8 star showed the existence of two components in its system. One, component B, had a short 18--day period and a stellar M$\sin i$ of 305$\pm$10\,M$_{\rm J}$. The other one, component C, would have a much longer period $>$7\,yr, and an M$\sin i$ possibly overlapping with the BD domain. 
    
\begin{figure*}[h!t]
    \centering
    \caption{GaiaPMEX maps showing the prediction on mass and sma of candidate companions in these systems based on the constraints from the Gaia DR3 \texttt{ruwe} and the Gaia-Hipparcos PMa (Section~\ref{sec:pmex}). The darkest colors correspond to the highest likelihoods, with the dark, less dark, light, and white regions delimitating the 68.3\%, 95.4\%, 99.73\%, and 100\% confidence regions, respectively. The companions detected and characterized with RVs in Section~\ref{sec:RVs} are shown as colored yellow circles. In systems with more than one companion, only the well determined orbits were shown. }
    \includegraphics[height=214mm]{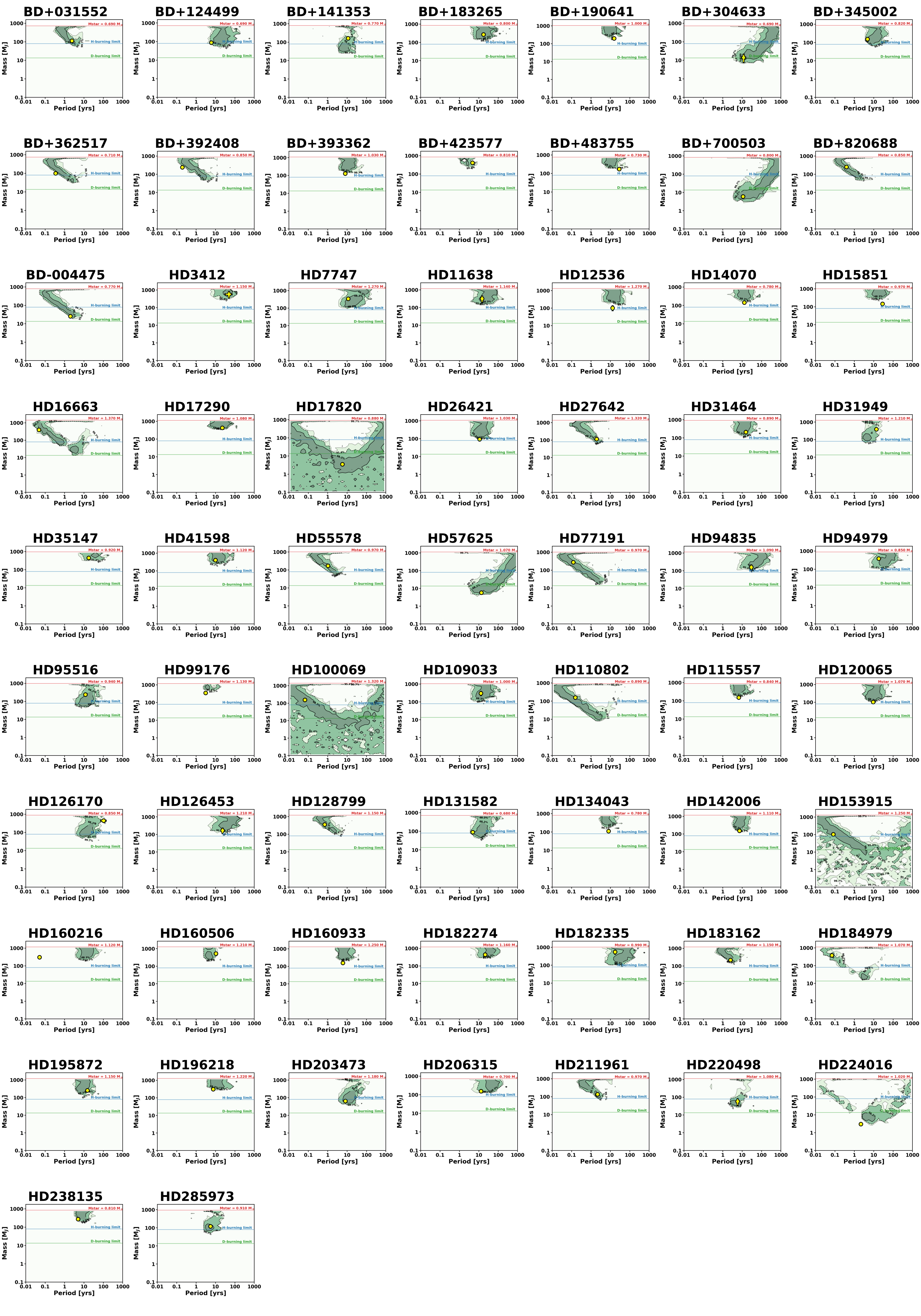}
    \label{fig:pmexmaps}
\end{figure*}

\begin{figure}[hbt]
        \centering
        \includegraphics[width=75.mm]{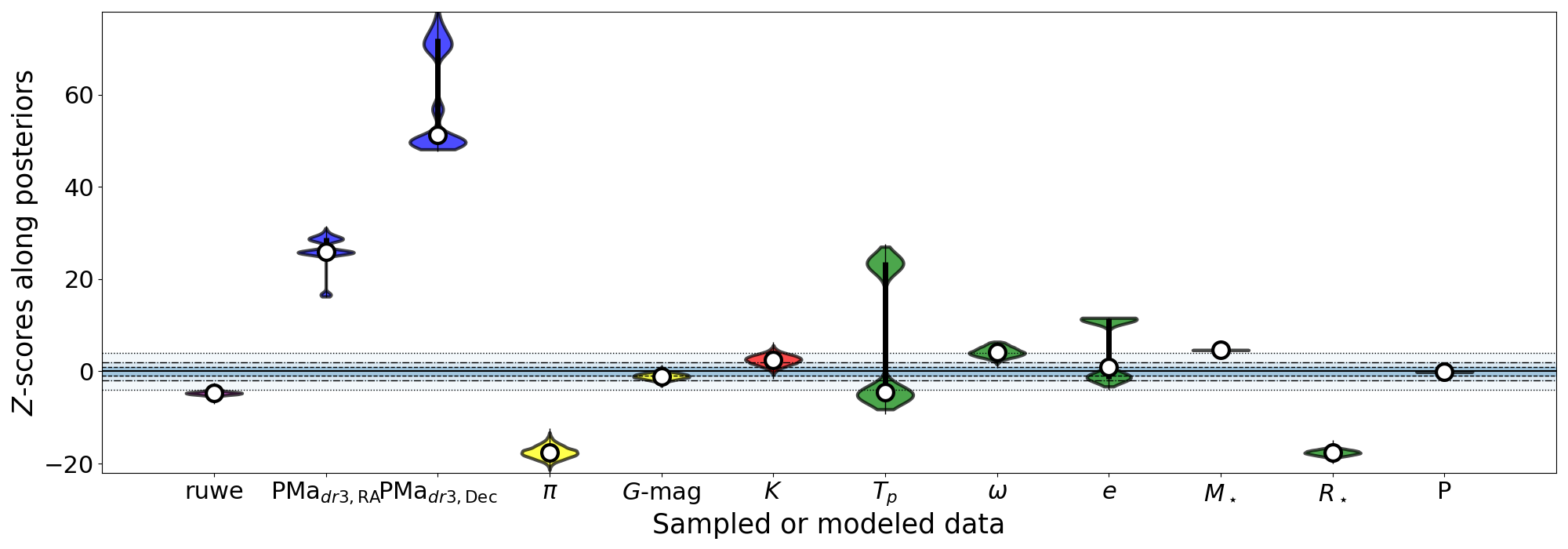}
        \caption{GaiaMCMC O-C residuals for HD160216, as in Fig.~\ref{fig:BD+700503_mcmc_solution}, when considering only component b, and merging both prograde and retrograde solutions.}
        \label{fig:HD160216_Zscores}
    \end{figure}

   The GaiaPMEX map of HD160216 (Fig.~\ref{fig:pmexmaps}) led to infer the existence of a stellar-mass component beyond 5-yr period. Thus, a priori the Gaia-Hipparcos astrometric signals were not compatible with HD160216\,B, as also shown from running GaiaMCMC accounting for only component B in Fig.~\ref{fig:HD160216_Zscores}.  
    In order to solve the system, as for HD224016, we ran two-components fit. 
    Given the large scatter $>$30\,m\,s$^{-1}$ of radial velocities residuals once removing the contributions of the two components, we included a stellar jitter freely varying within 10--200\,m\,s$^{-1}$. 
The best fit of the RV-only data, using DACE, was obtained at $P_c\sim 38\pm15$\,yr with a jitter of $\sim 40$\,m\,s$^{-1}$ for this active ($\log R'_{\rm HK} \sim -4.6$) G0-F8 star. However, this corresponded to a poorly fitted astrometry. 

\begin{figure}[h!t]
        \centering
        \begin{subfigure}[t]{1\textwidth}
        \centering
        \caption{Sample of MCMC posteriors}
         \includegraphics[width=0.24\linewidth,clip=true,trim=0 40 0 40]{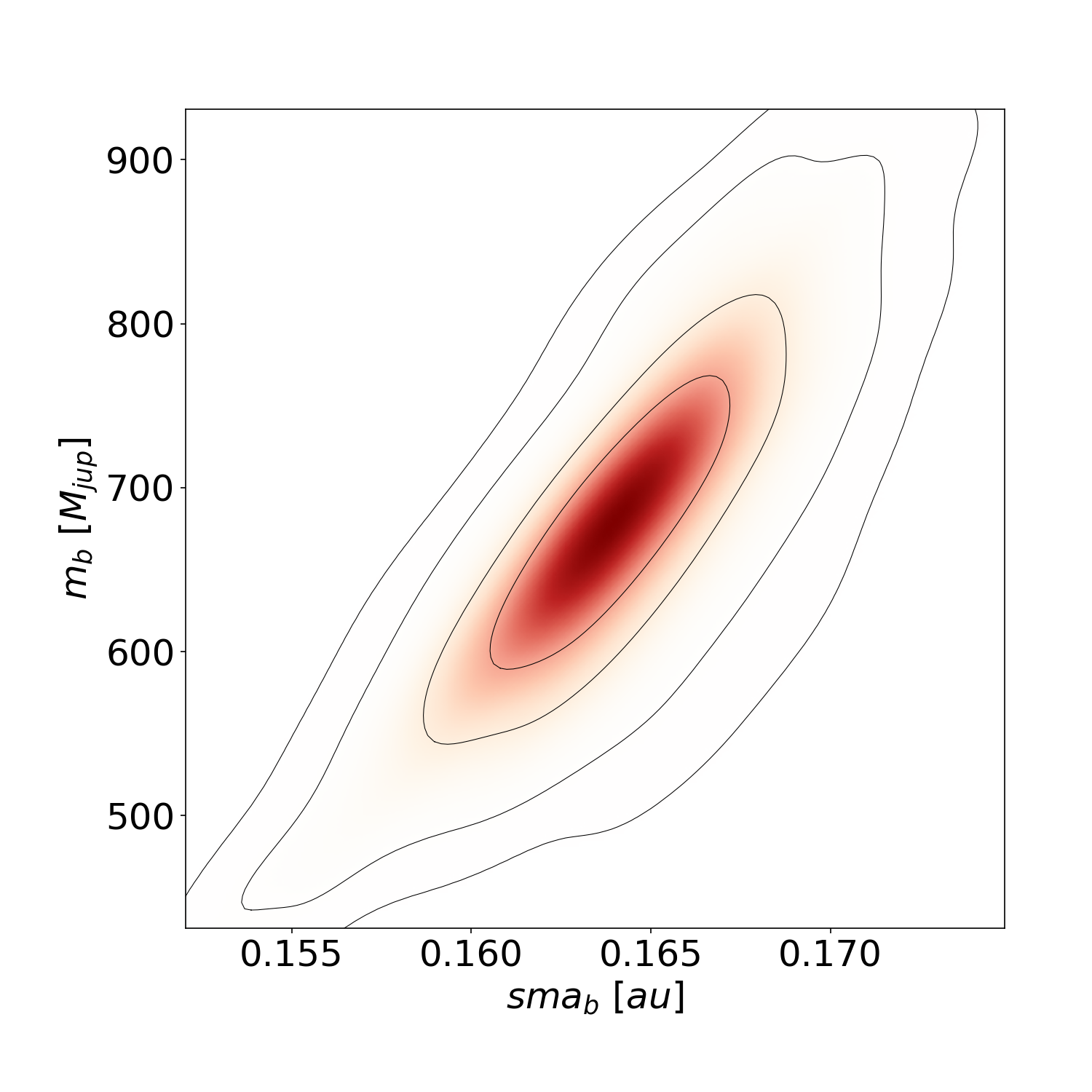}
         \includegraphics[width=0.24\linewidth,clip=true,trim=0 40 0 40]{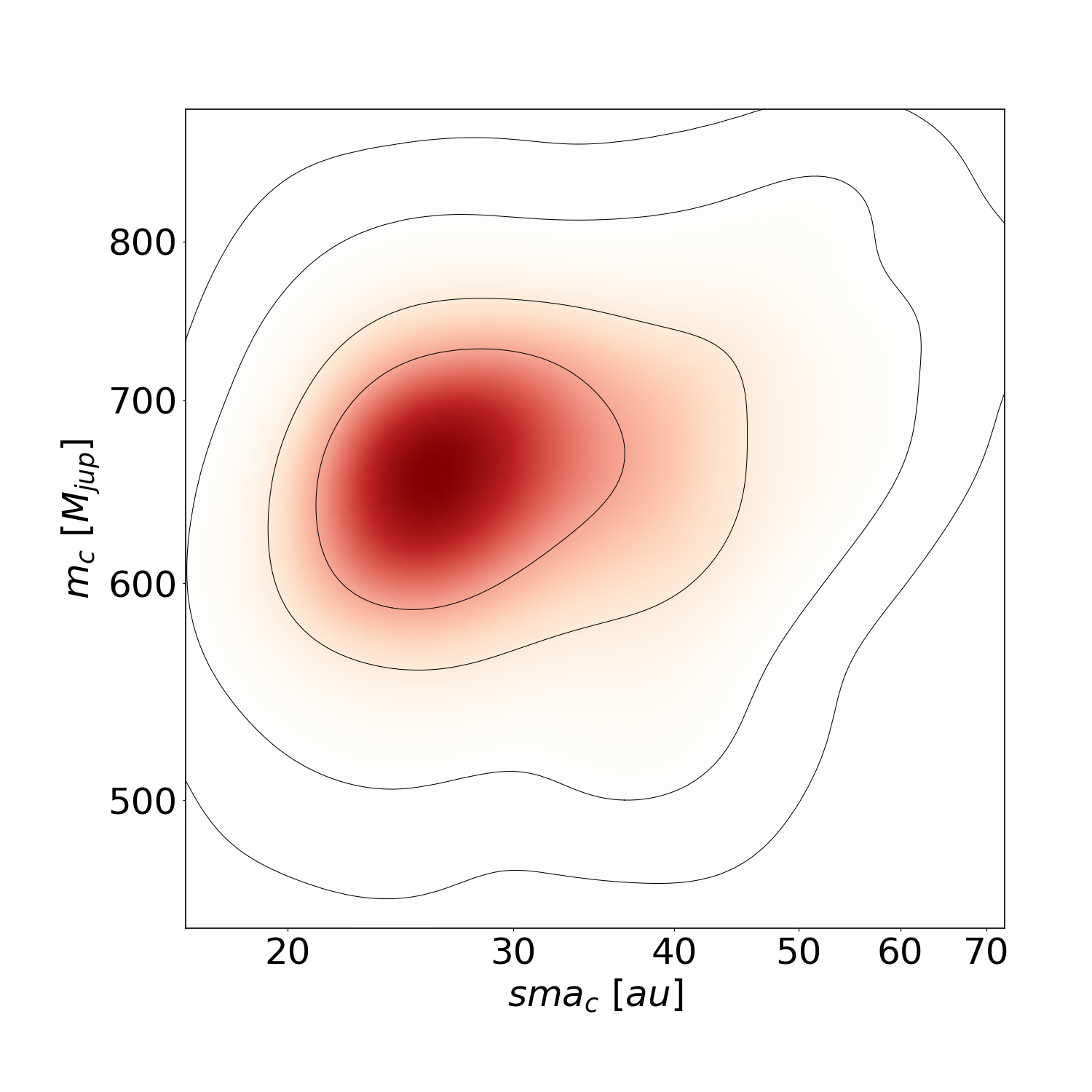}
         \includegraphics[width=0.24\linewidth,clip=true,trim=0 40 0 40]{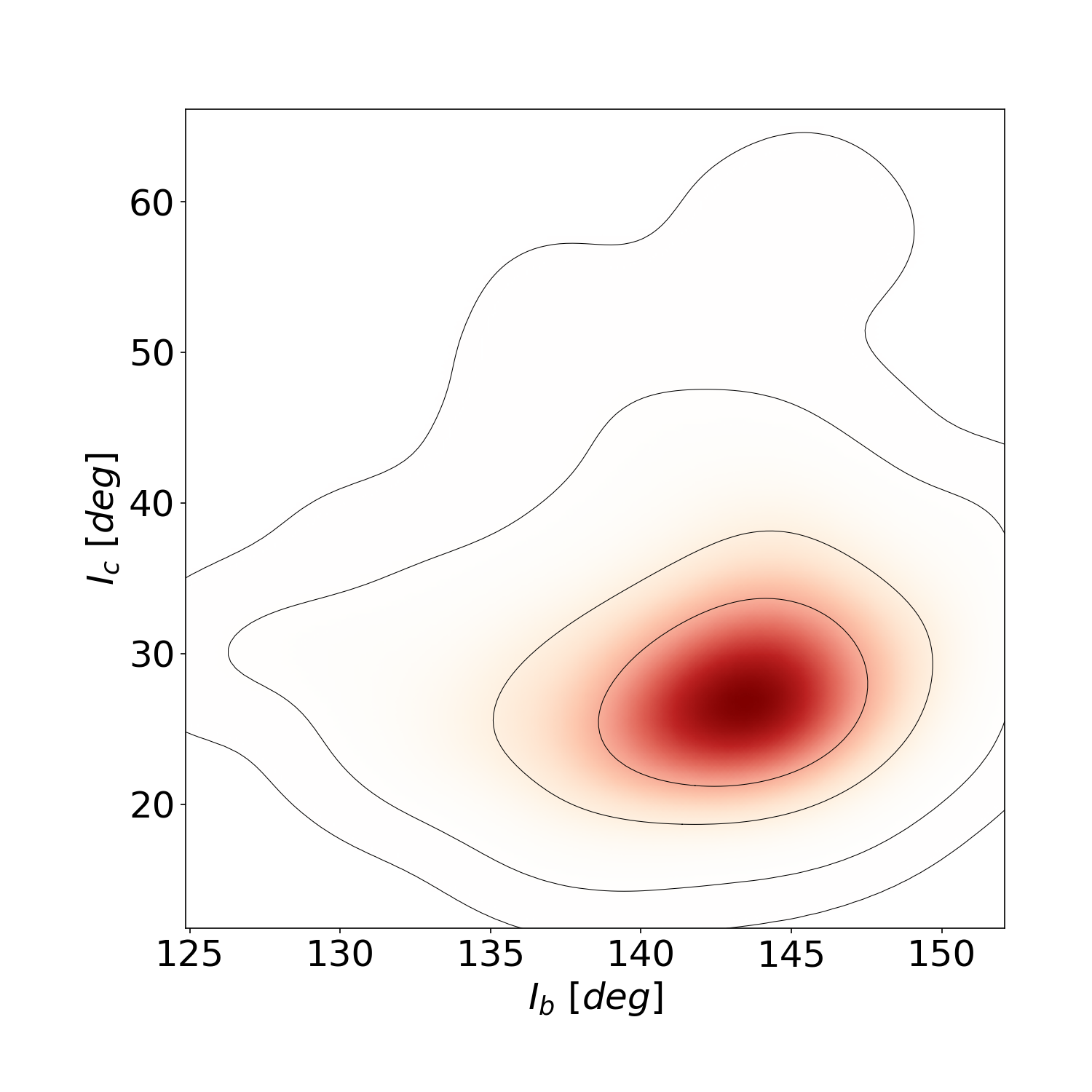}
         \includegraphics[width=0.24\linewidth,clip=true,trim=0 40 0 40]{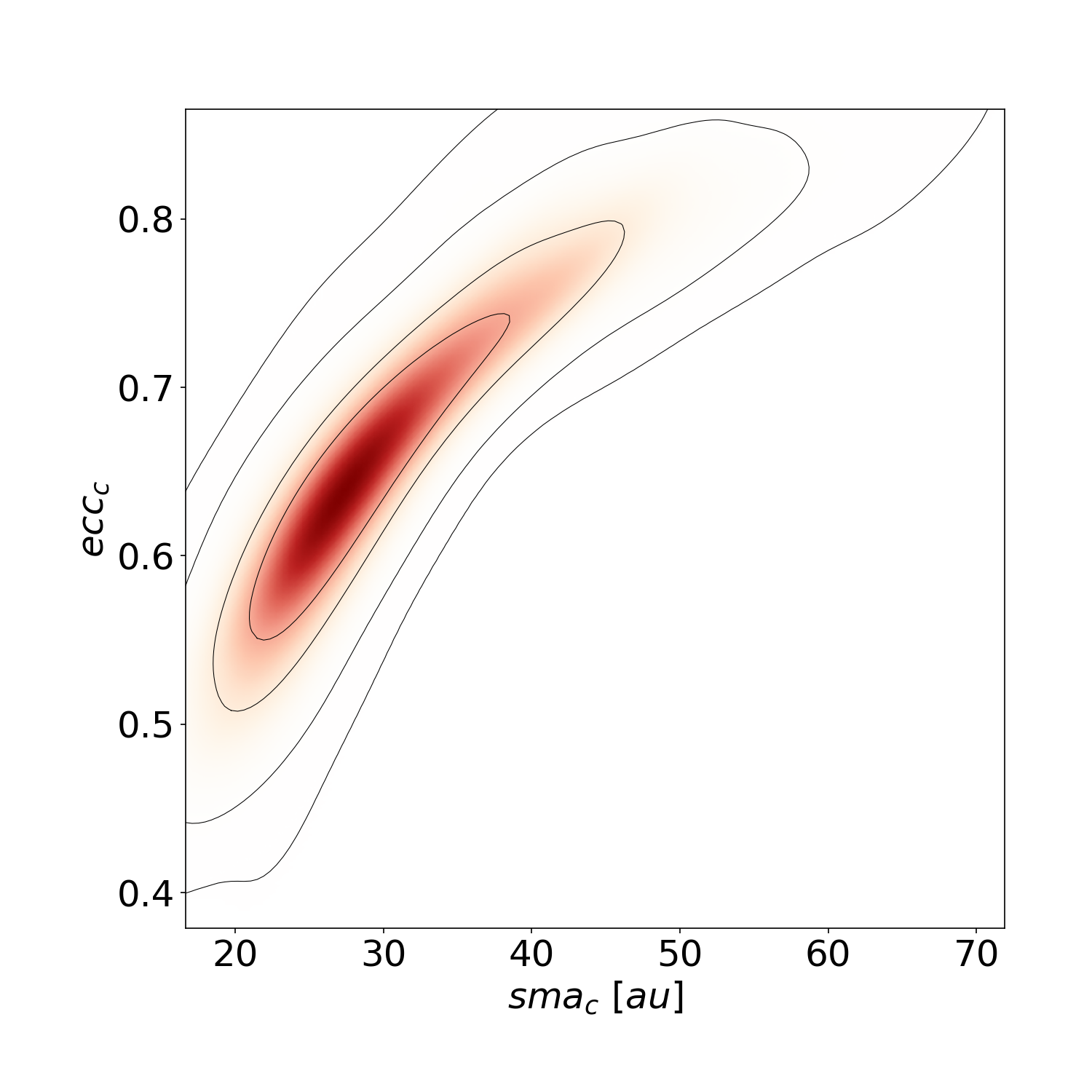}
        \end{subfigure}
        \begin{subfigure}[t]{1\textwidth}
        \centering
        \caption{Best solution compared to RV}
        \includegraphics[width=0.32\linewidth,clip=true,trim=0 0 150 0]{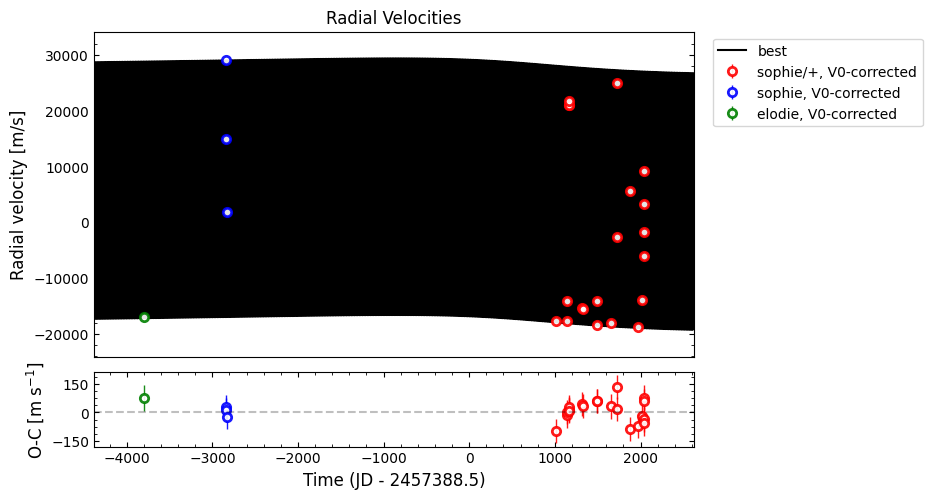}
        \includegraphics[width=0.32\linewidth,clip=true,trim=0 0 150 0]{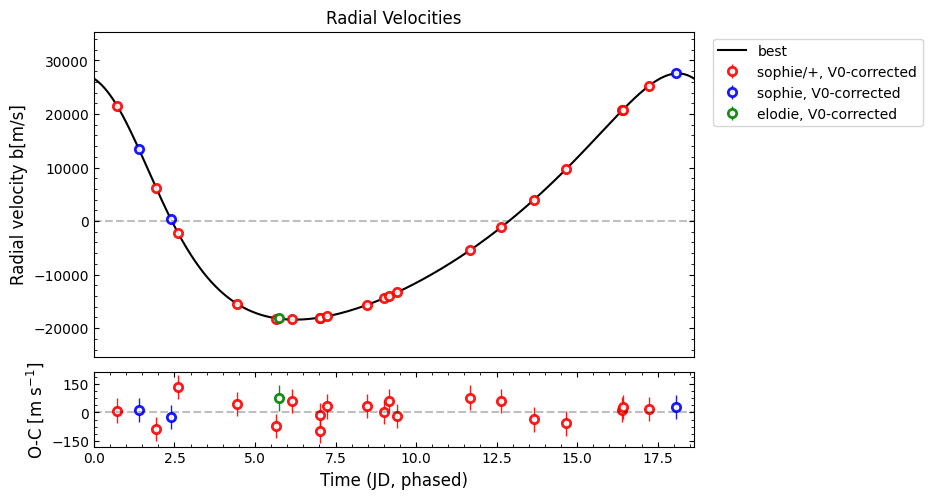}
        \includegraphics[width=0.32\linewidth,clip=true,trim=0 0 150 0]{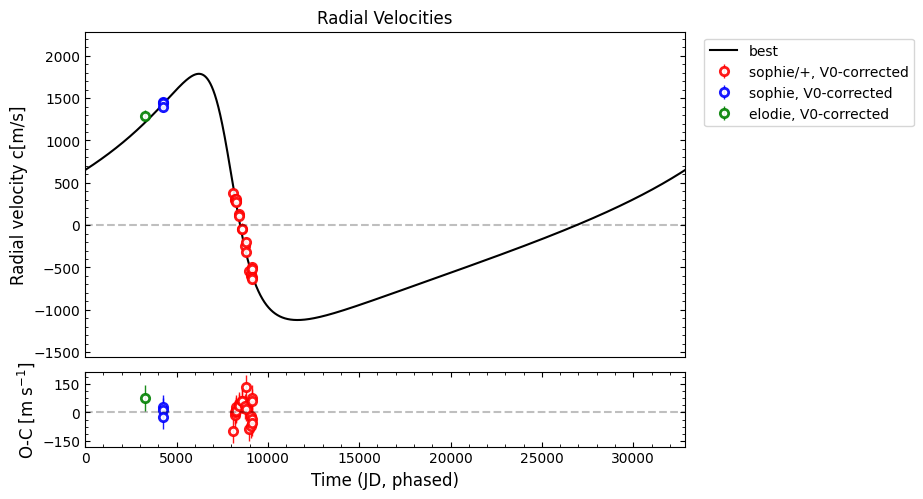}
        \end{subfigure}
        \begin{subfigure}[t]{1\textwidth}
        \centering
        \caption{Best solution compared to Gaia and Gaia-Hipparcos data}
        \includegraphics[width=0.24\linewidth]{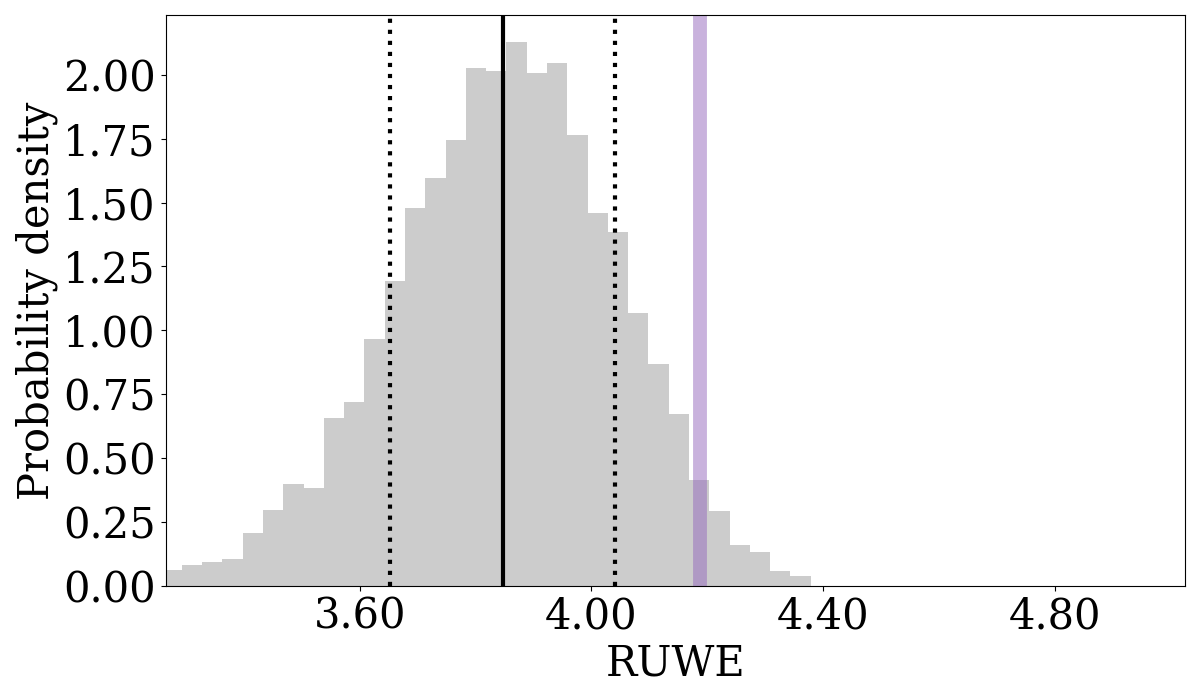}
        \includegraphics[width=0.24\linewidth]{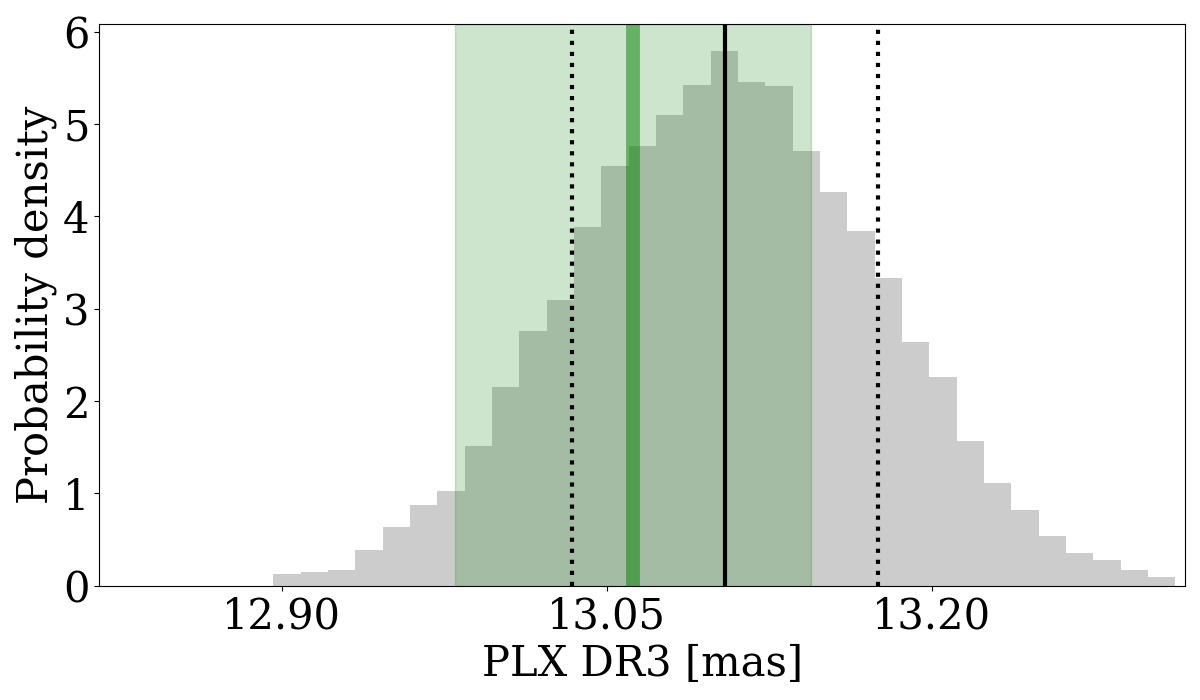}
        \includegraphics[width=0.24\linewidth]{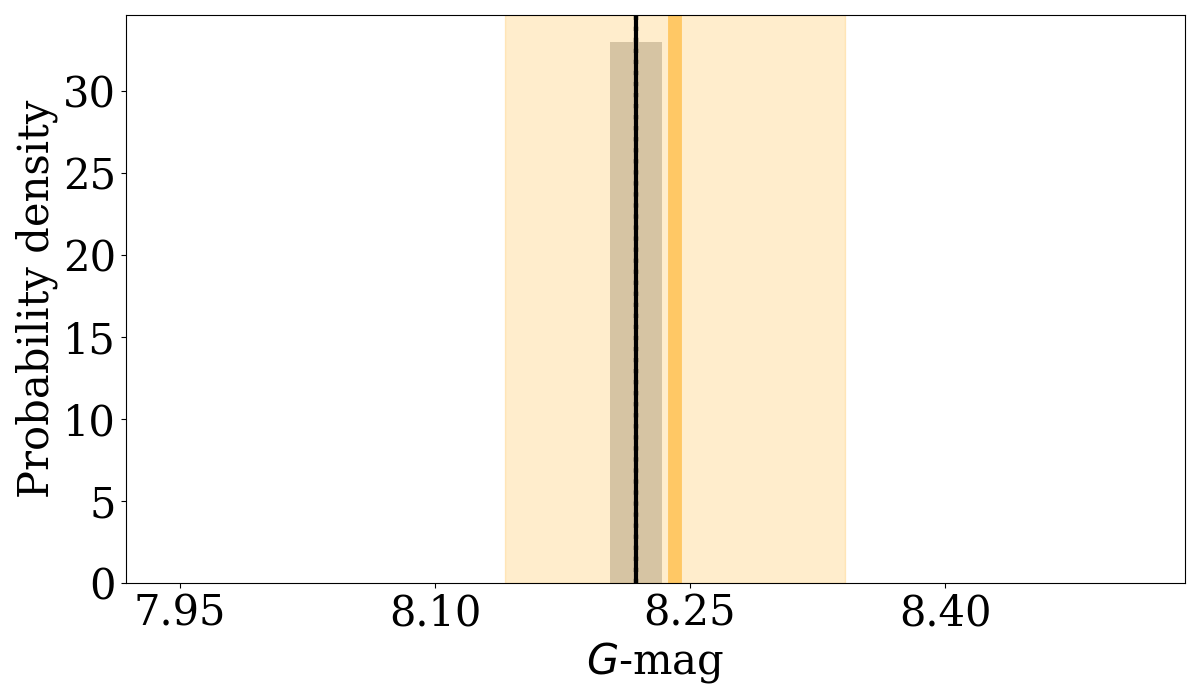}
        \includegraphics[width=0.24\linewidth]{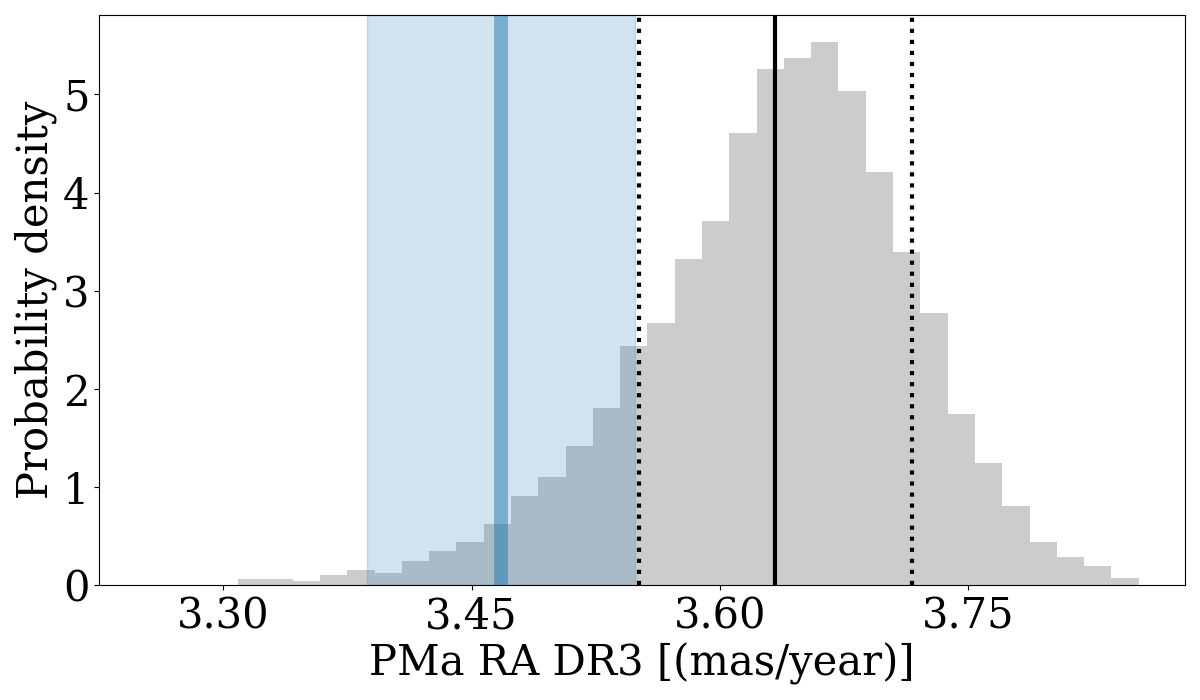}
        \includegraphics[width=0.24\linewidth]{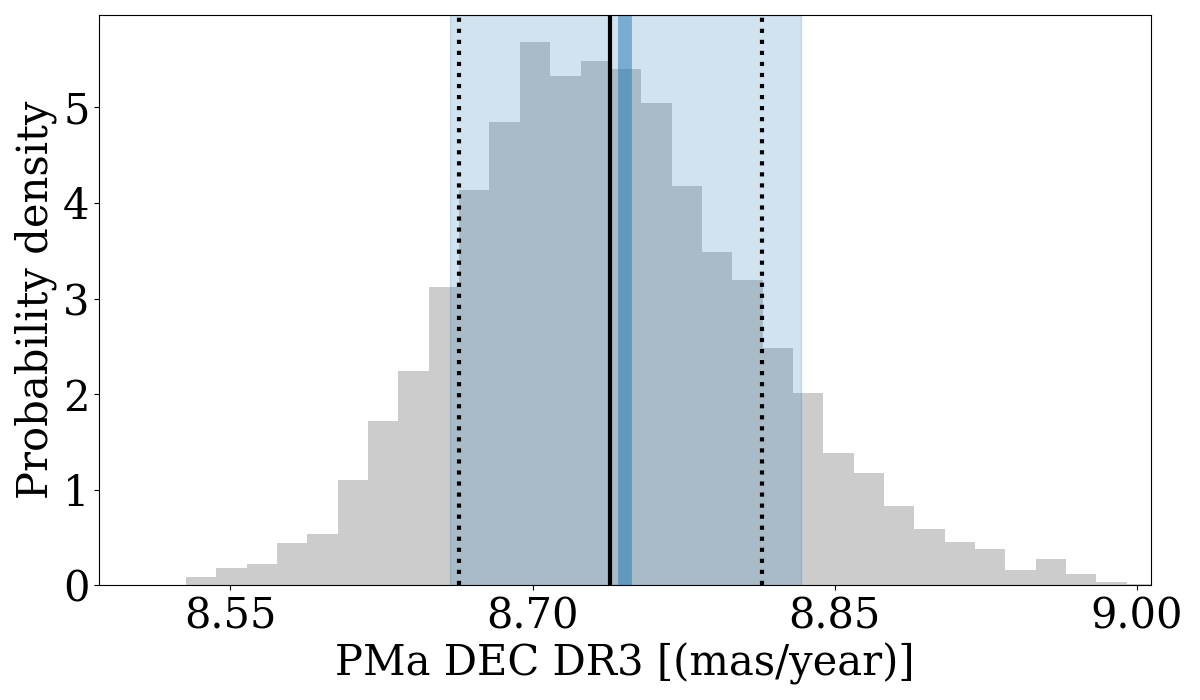}
        \includegraphics[width=0.24\linewidth]{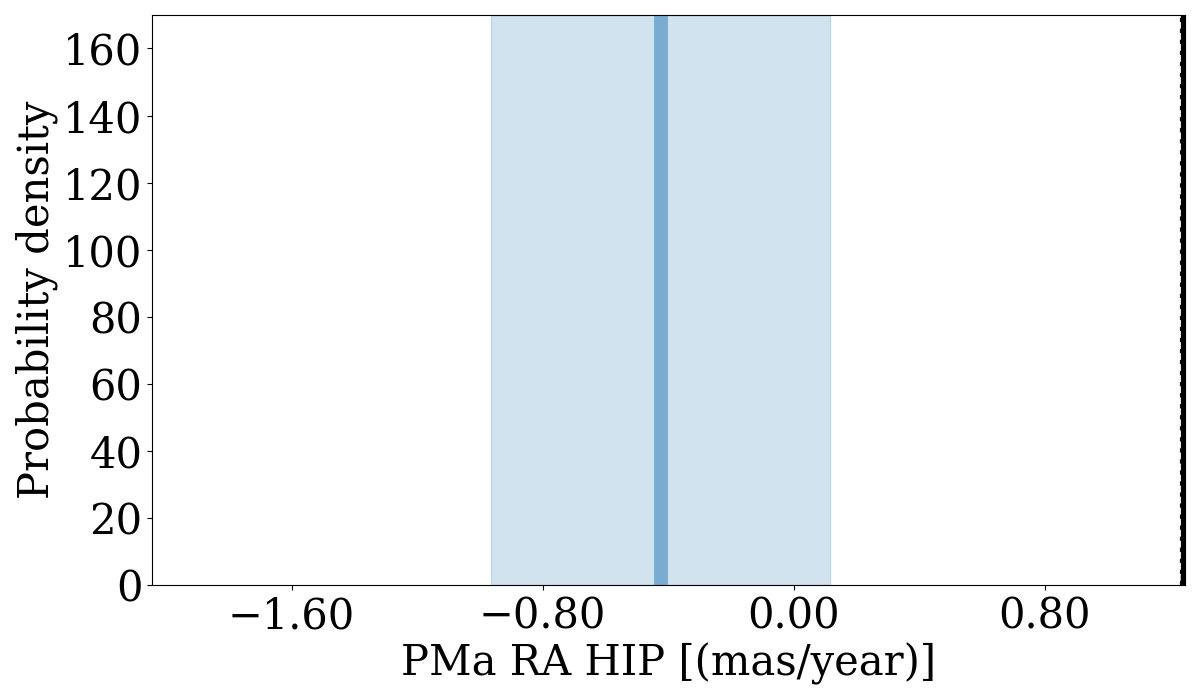}
        \includegraphics[width=0.24\linewidth]{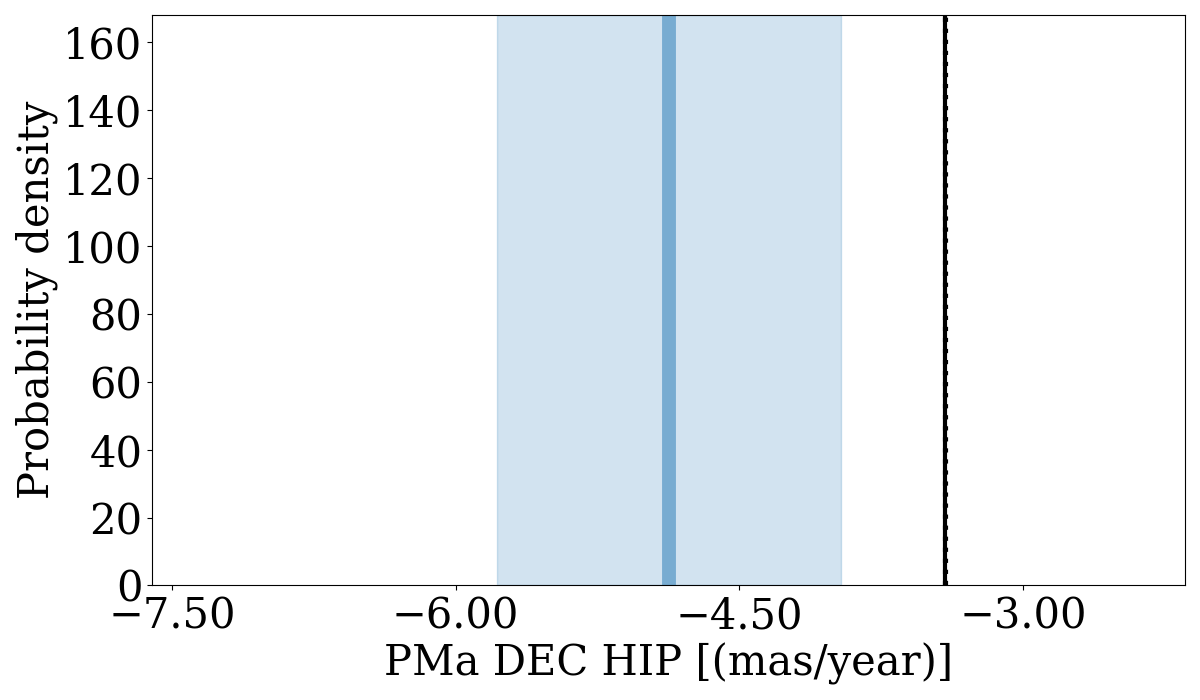}
        \end{subfigure}
	    \begin{subfigure}[t]{0.28\textwidth}
        \centering
        \caption{Top view of orbits}
        \includegraphics[width=1\linewidth,clip=true,trim=0 0 0 20]{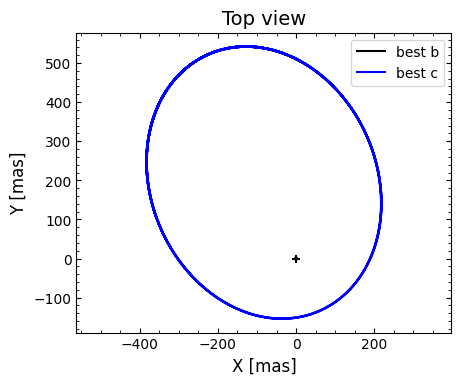}
        \end{subfigure}
        \begin{subfigure}[t]{0.60\textwidth}
        \centering
        \caption{Predicted photocenter observations: Hipparcos (red), Gaia (blue)}
        \includegraphics[height=0.35\textwidth,clip=true,trim=0 0 0 0]{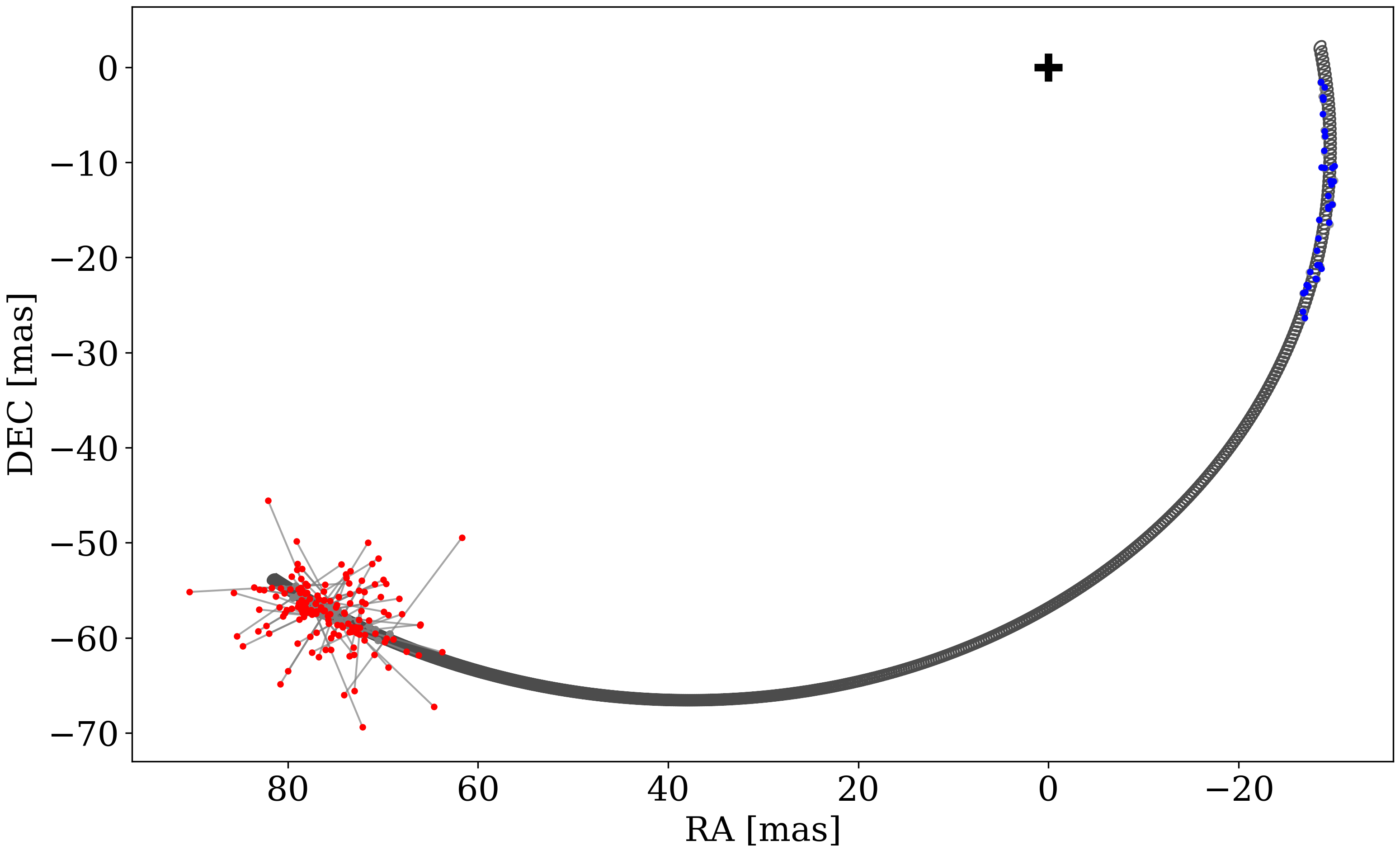}~~~
        \includegraphics[height=0.35\textwidth,clip=true,trim=0 0 0 0]{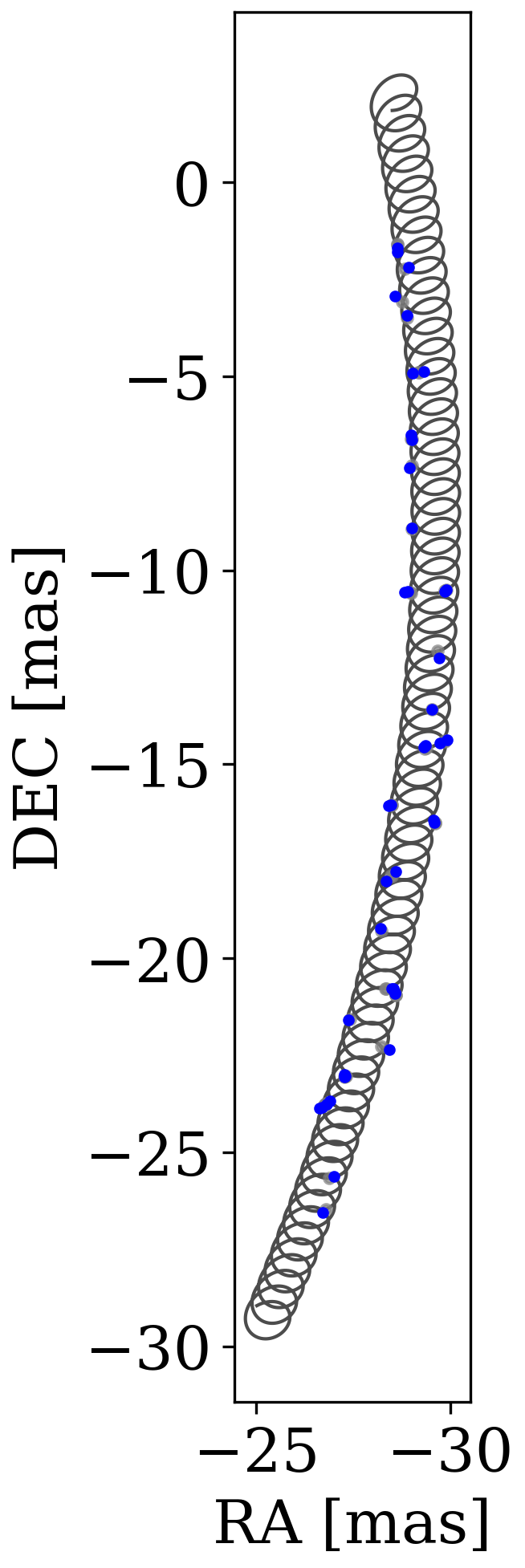}
        \end{subfigure}
        \caption{Solutions for HD160216 B and C, as already shown in Fig.~\ref{fig:HD224016_2comp_mass_sma}. The MLE corresponds to $M_B=710$\,M$_{\rm J}$ at $P_B=18.6265$\,days and $e_B=0.293$, as well as, $M_C=689$\,M$_{\rm J}$ at $P_C=90$\,yr and $e_C=0.59$. The best mass of the G-dwarf is 1.065\,M$_\odot$ with a best radius of 1.368\,R$_\odot$.}
        \label{fig:HD160216_2comp_mass_sma}
    \end{figure}

\begin{figure*}
    \includegraphics[width=1\textwidth,clip=true,trim=0 0 0 0]{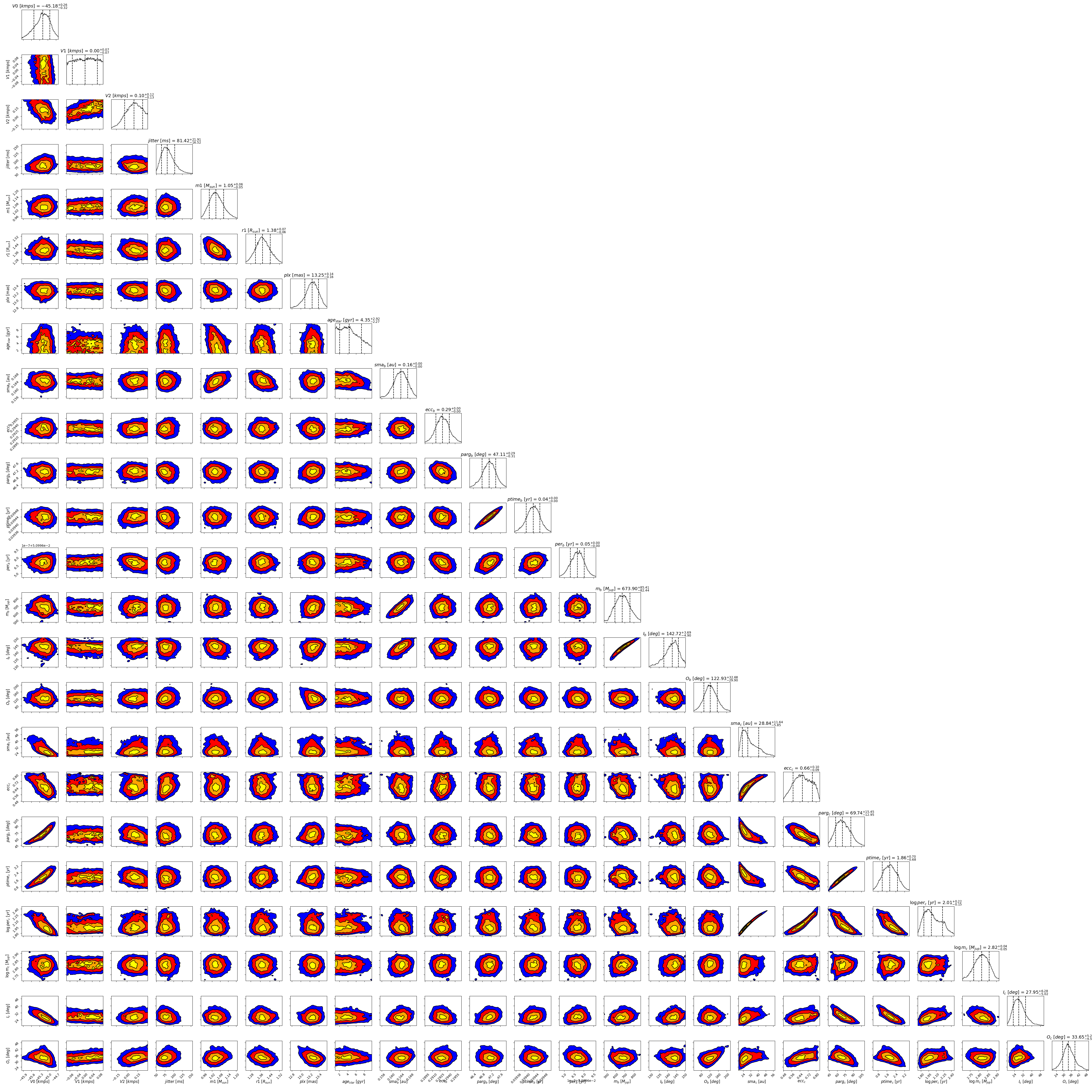}
    \caption{Corner plot of HD160216's posteriors with two orbiting companions. Stellar RV jitter was added to the sampled parameters. }
    \label{fig:HD160216_corner}
    \end{figure*}

We ran \verb+emcee-fit+ with relaxed constraints on $P$, including all combined data, on 300,000 iterations with 100 walkers and 150,000 burn-in. Its results are shown on Fig.~\ref{fig:HD160216_2comp_mass_sma} and \ref{fig:HD160216_corner}. Component C was found at periods ranging from 60 to 240\,yrs within 2$\sigma$, reaching a best fit at $P_c\sim$100\,yr. Masses for companions B and C ranged well within the stellar regime about 500-800\,M$_{\rm J}$. We found however a higher, unrealistic, jitter $\sigma_{\rm jitter}\sim 80$\,m\,s$^{-1}$. Moreover, the Hipparcos PMa were not perfectly fitted with a Z-score at MLE beyond 3$\sigma$ for the component of right-ascension. This possibly indicated the presence of a third component in the system of HD160216, but we did not investigate further here, as stellar higher-mass multiple systems are not in the scope of the current paper.
     Nevertheless, we firmly determined that HD160216 was, to the very least, a triple stellar system.

    \subsubsection{BD+124499}
\label{sec:bd+124499_indiv}
    
    The analysis of the RV of this K-dwarf led us to find a candidate BD on a 6-yr long orbit with an $M\sin i$ at the H/He-burning boundary $\sim$85\,M$_{\rm J}$. It was in fact an already known spectroscopic binary with a true mass initially determined $\sim$90\,M$_{\rm J}$~\citep{Halbwachs2018} and also found in~\citep{Hirsch2021} but with a higher true mass $\sim$99\,M$_{\rm J}$. 
    
\begin{figure}[hbt]
        \centering
        \includegraphics[width=75.mm,clip=true,trim=0 0 0 0]{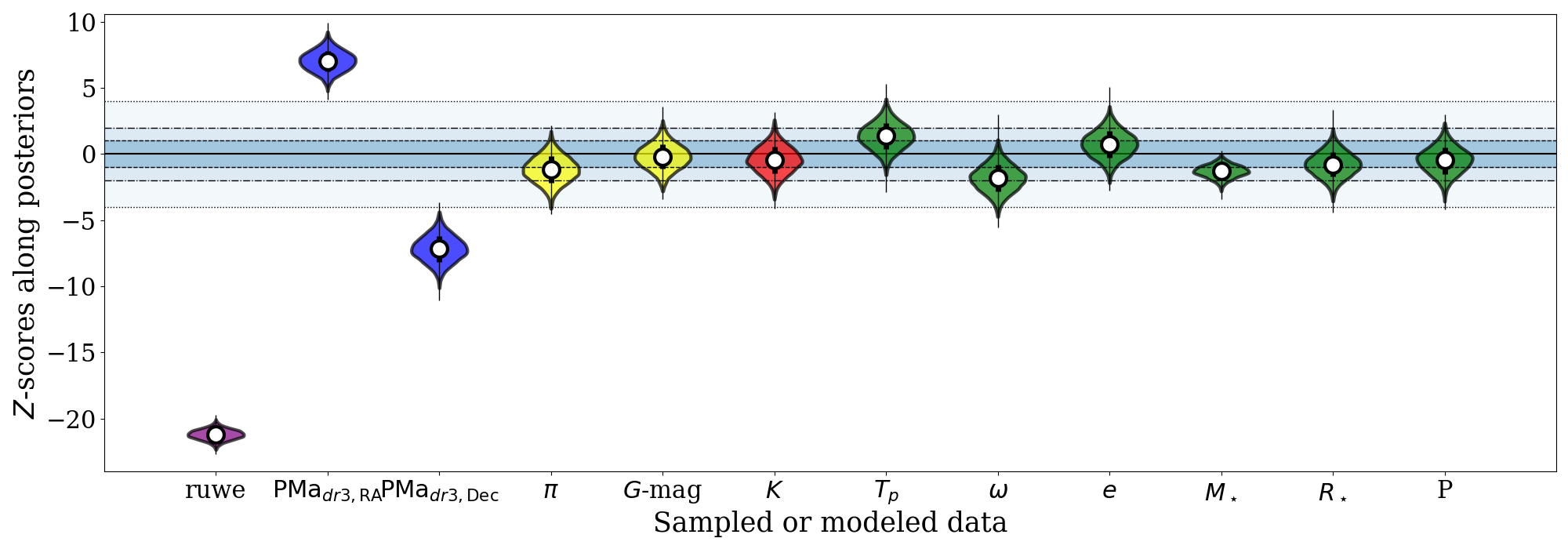}
        \caption{GaiaMCMC O-C residuals for BD+124499, as in Fig.~\ref{fig:BD+700503_mcmc_solution}.}
        \label{fig:BD+124499_Zscores}
    \end{figure}

\begin{figure}[h!t]
        \centering
        \begin{subfigure}[t]{1\textwidth}
        \centering
        \caption{Sample of MCMC posteriors}
         \includegraphics[width=0.24\linewidth,clip=true,trim=0 40 0 40]{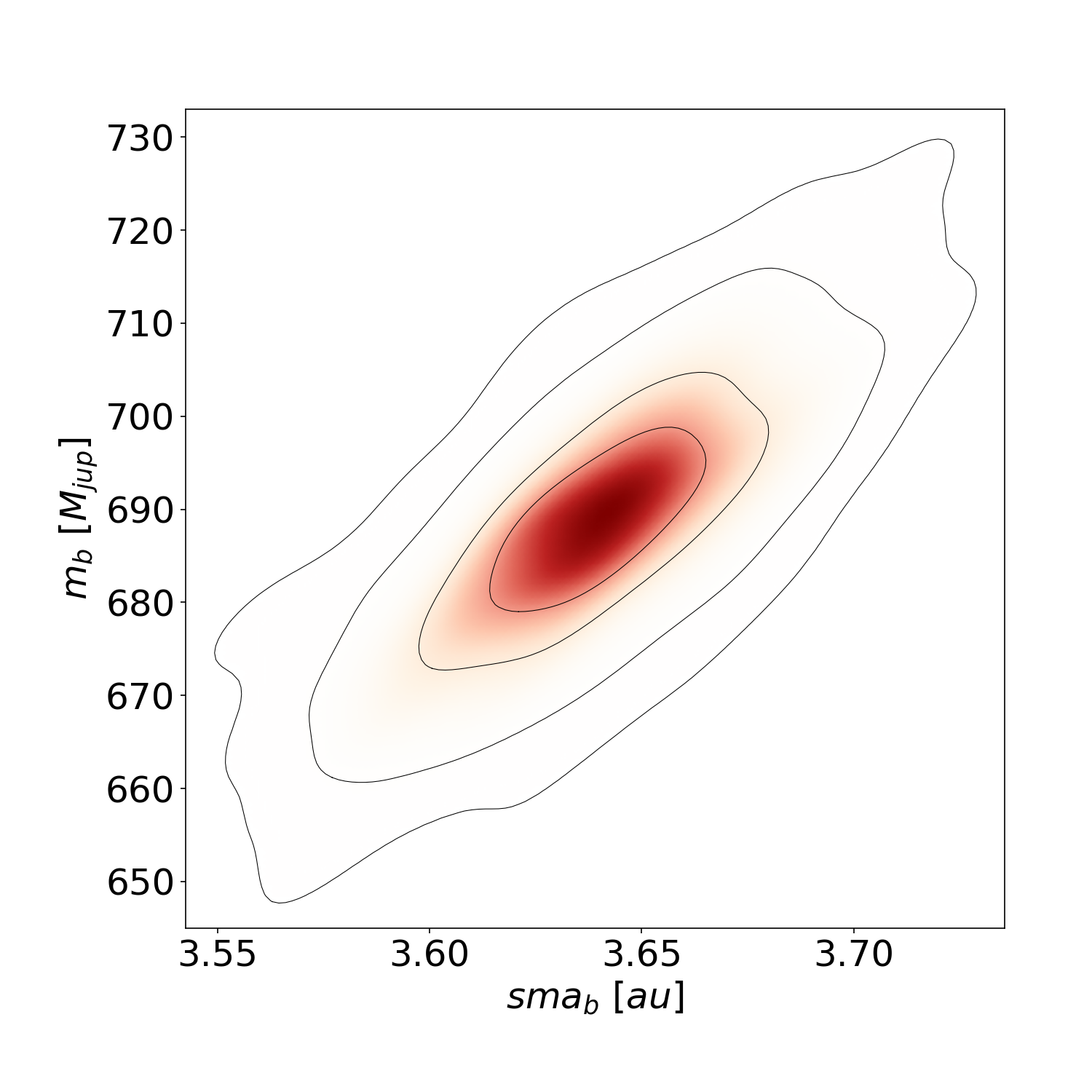}
         \includegraphics[width=0.24\linewidth,clip=true,trim=0 40 0 40]{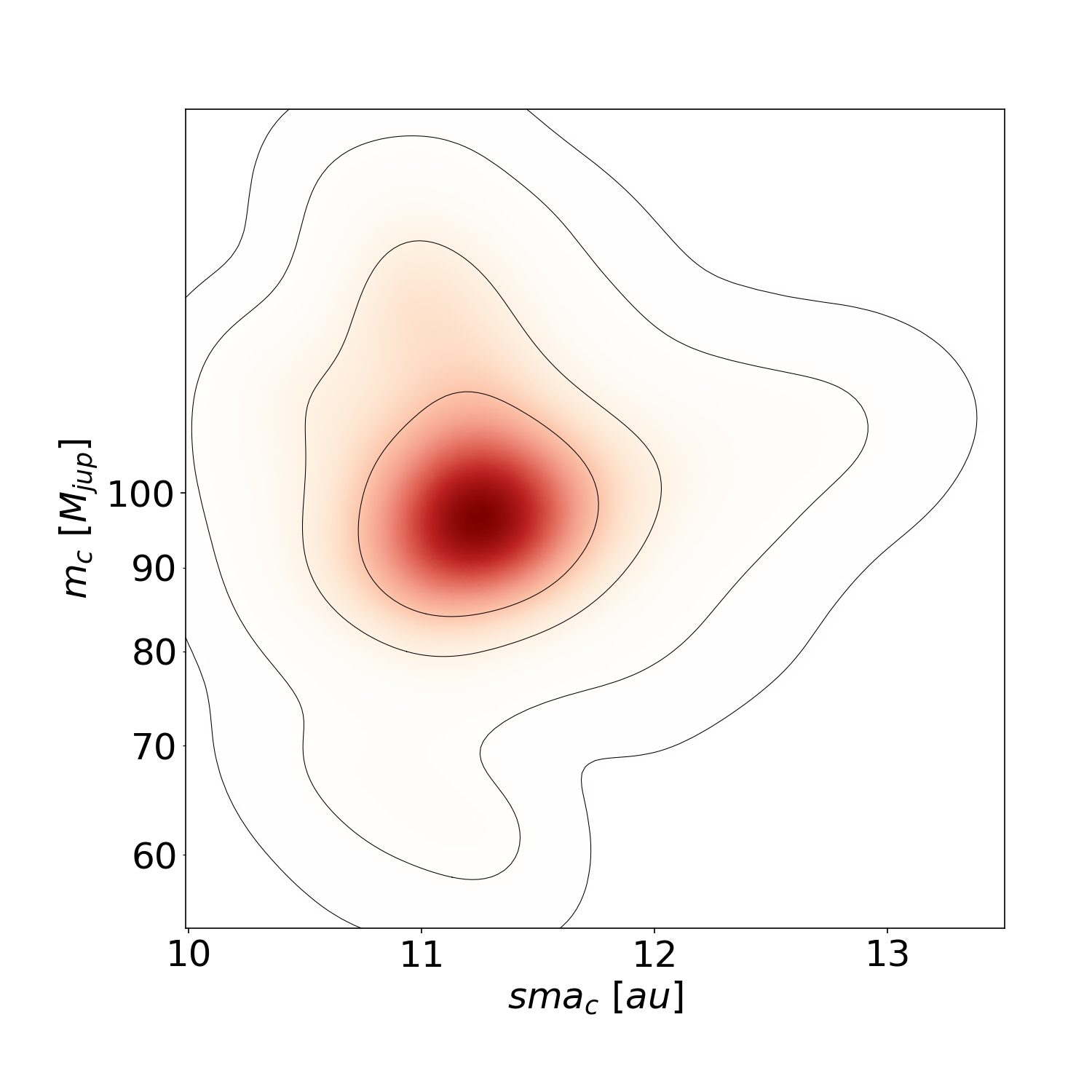}
         \includegraphics[width=0.24\linewidth,clip=true,trim=0 40 0 40]{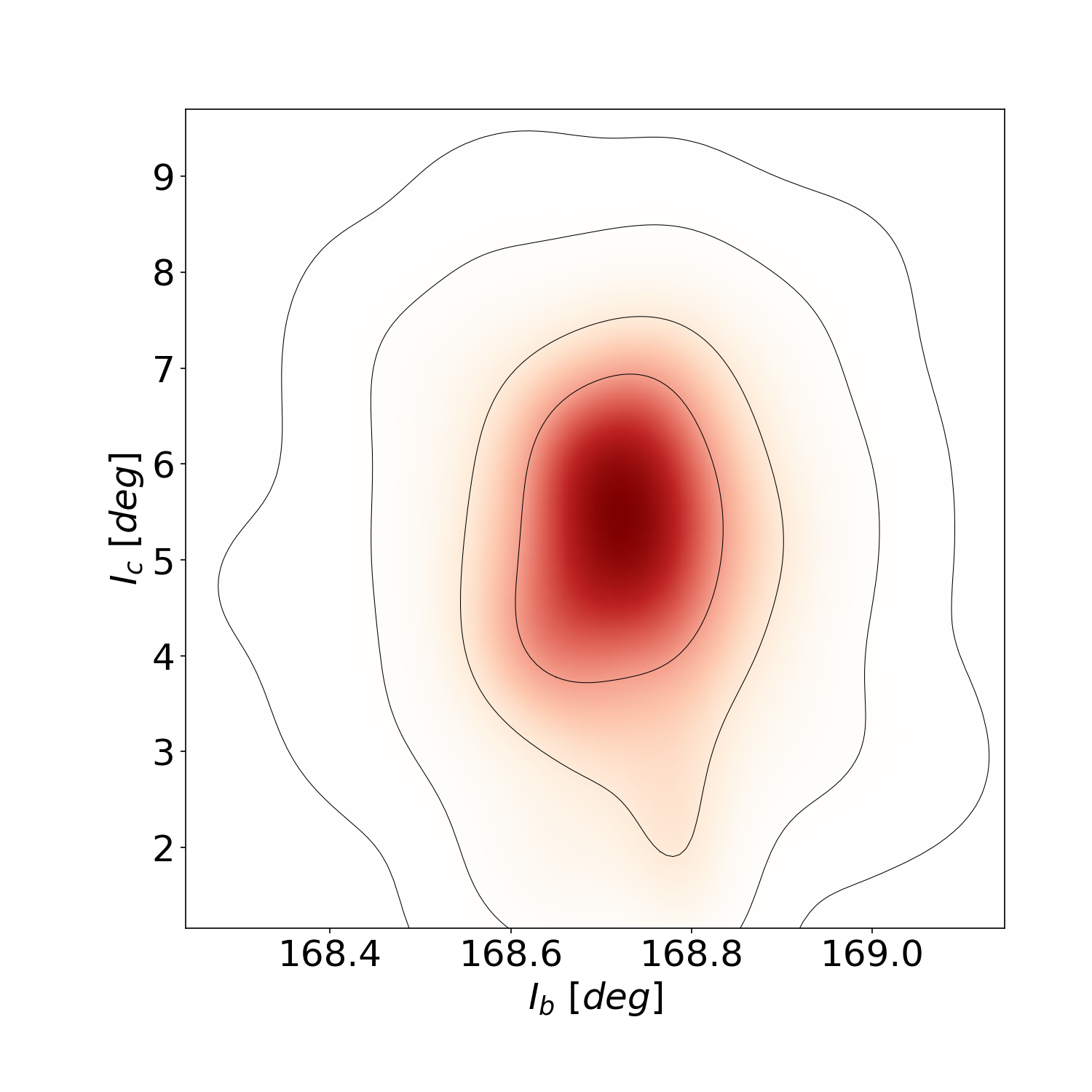}
         \includegraphics[width=0.24\linewidth,clip=true,trim=0 40 0 40]{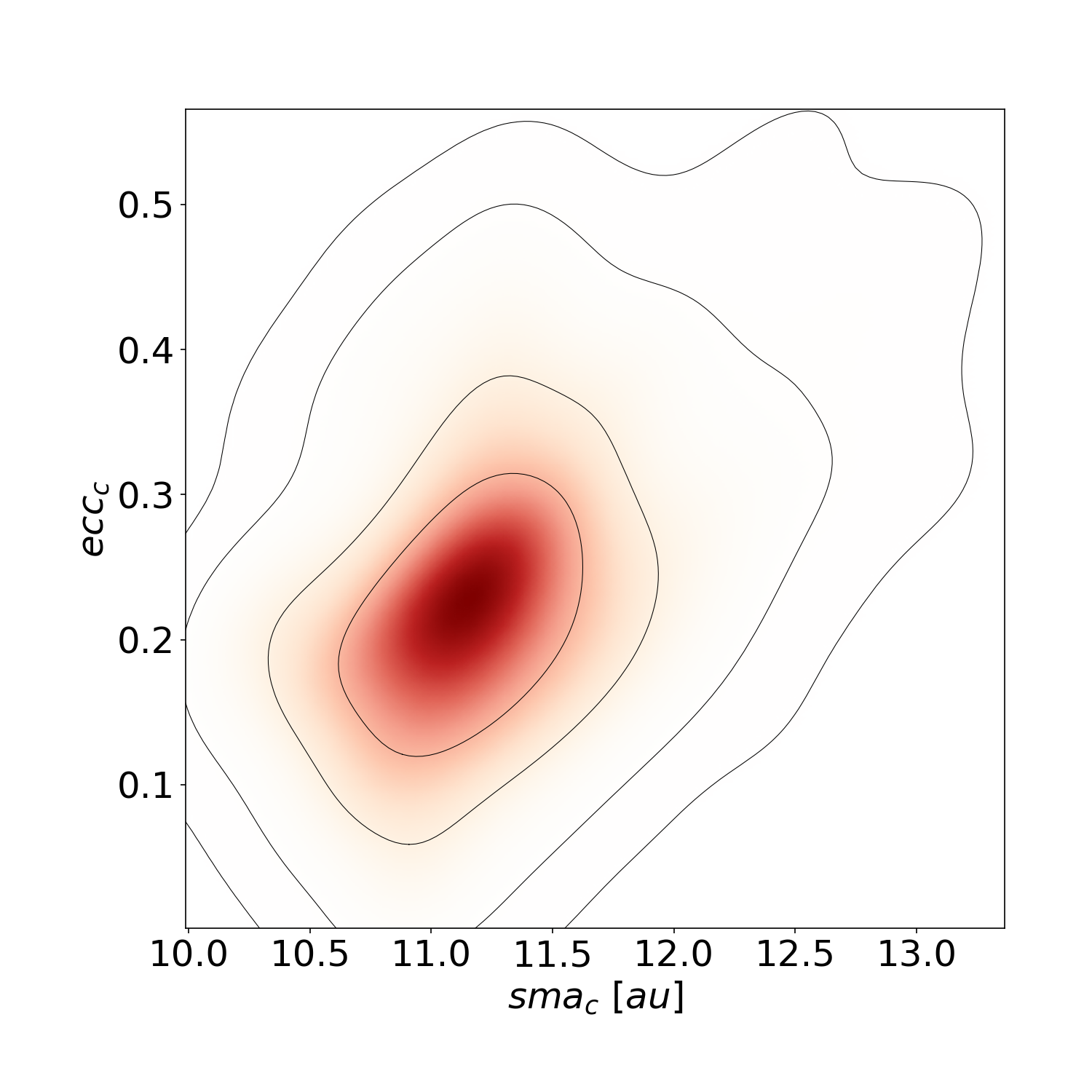}
        \end{subfigure}
        \begin{subfigure}[t]{1\textwidth}
        \centering
        \caption{Best solution compared to RV}
        \includegraphics[width=0.32\linewidth,clip=true,trim=0 0 150 0]{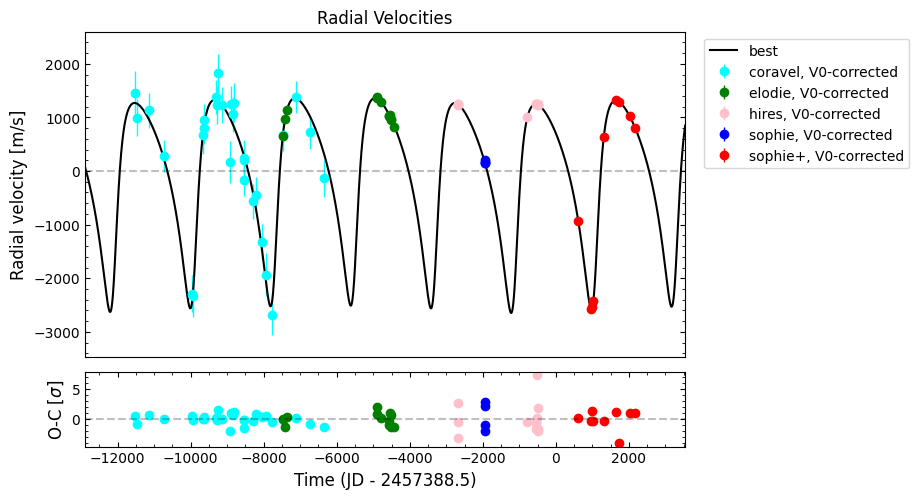}
        \includegraphics[width=0.32\linewidth,clip=true,trim=0 0 150 0]{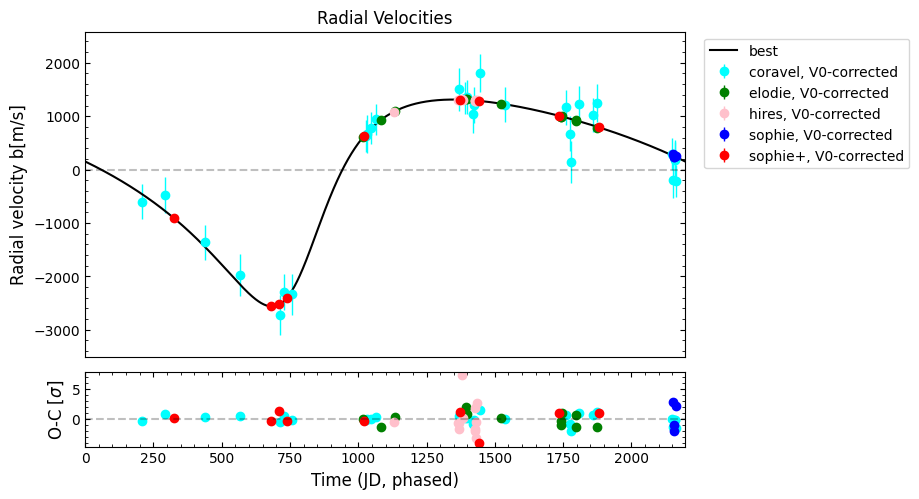}
        \includegraphics[width=0.32\linewidth,clip=true,trim=0 0 150 0]{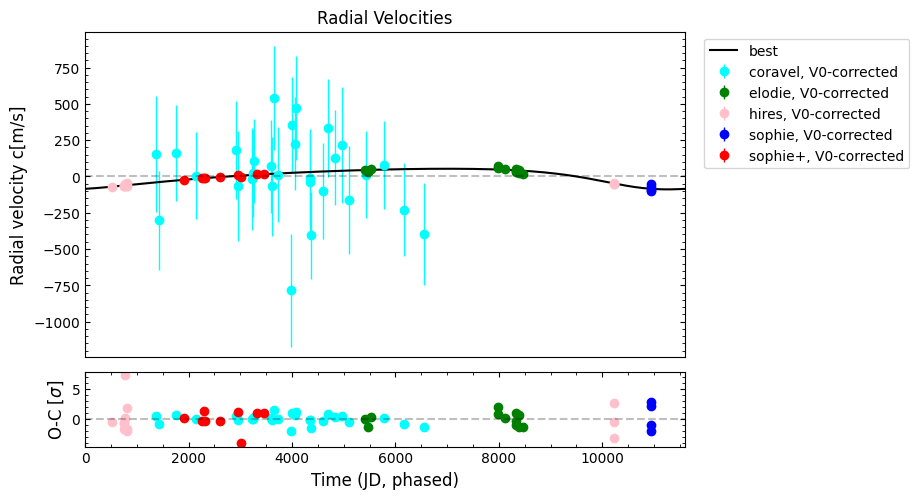}
        \end{subfigure}
        \begin{subfigure}[t]{1\textwidth}
        \centering
        \caption{Best solution compared to Gaia and Gaia-Hipparcos data}
        \includegraphics[width=0.24\linewidth]{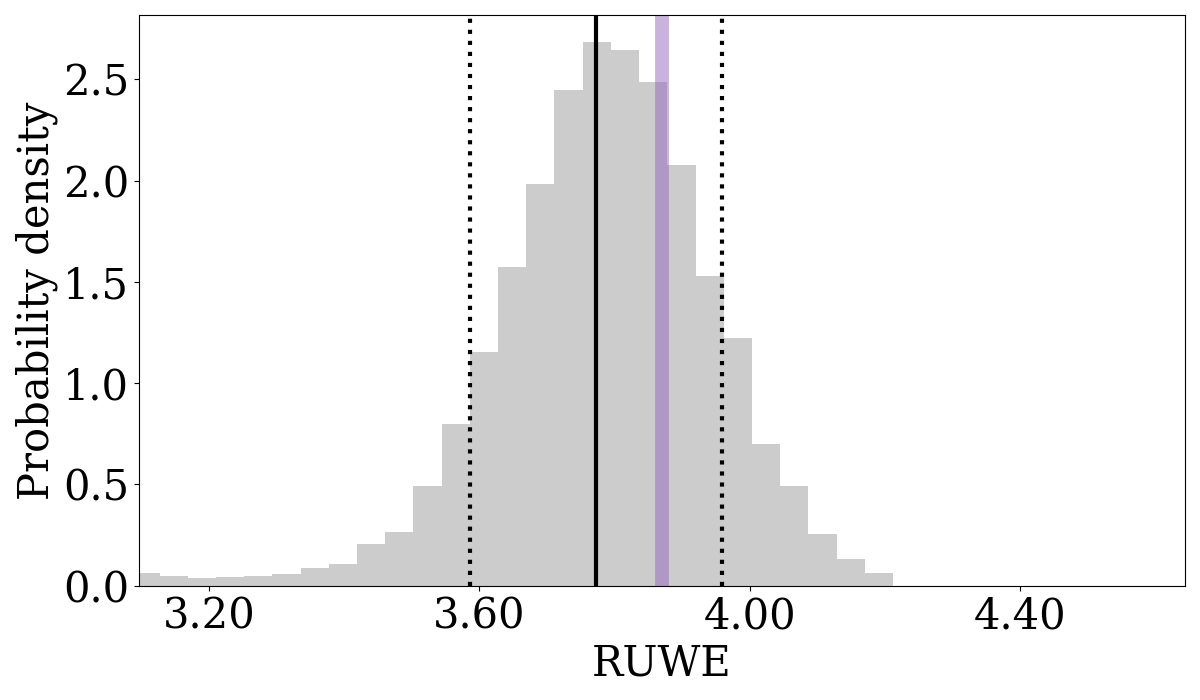}
        \includegraphics[width=0.24\linewidth]{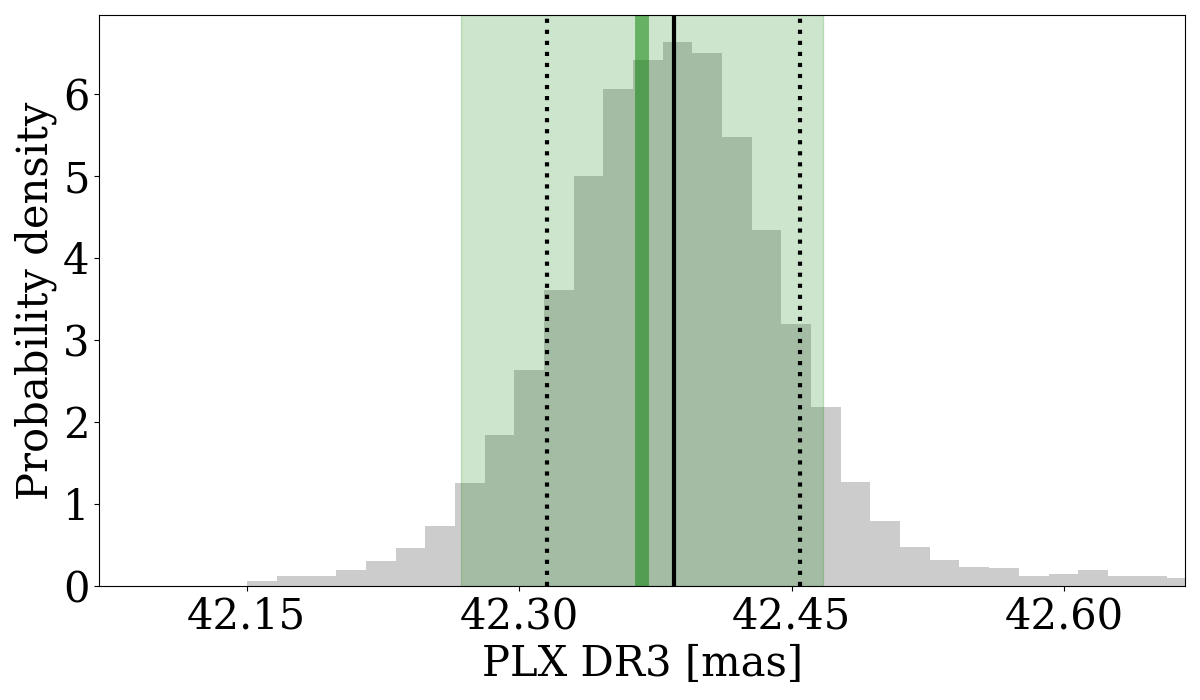}
        \includegraphics[width=0.24\linewidth]{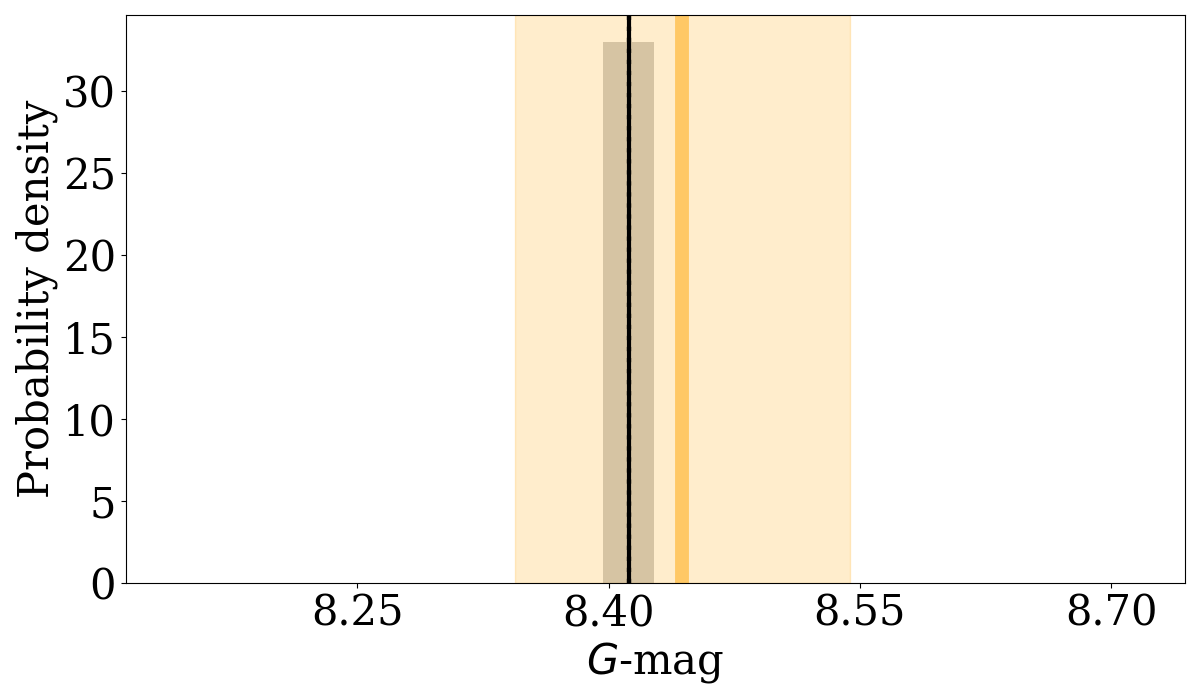}
        \includegraphics[width=0.24\linewidth]{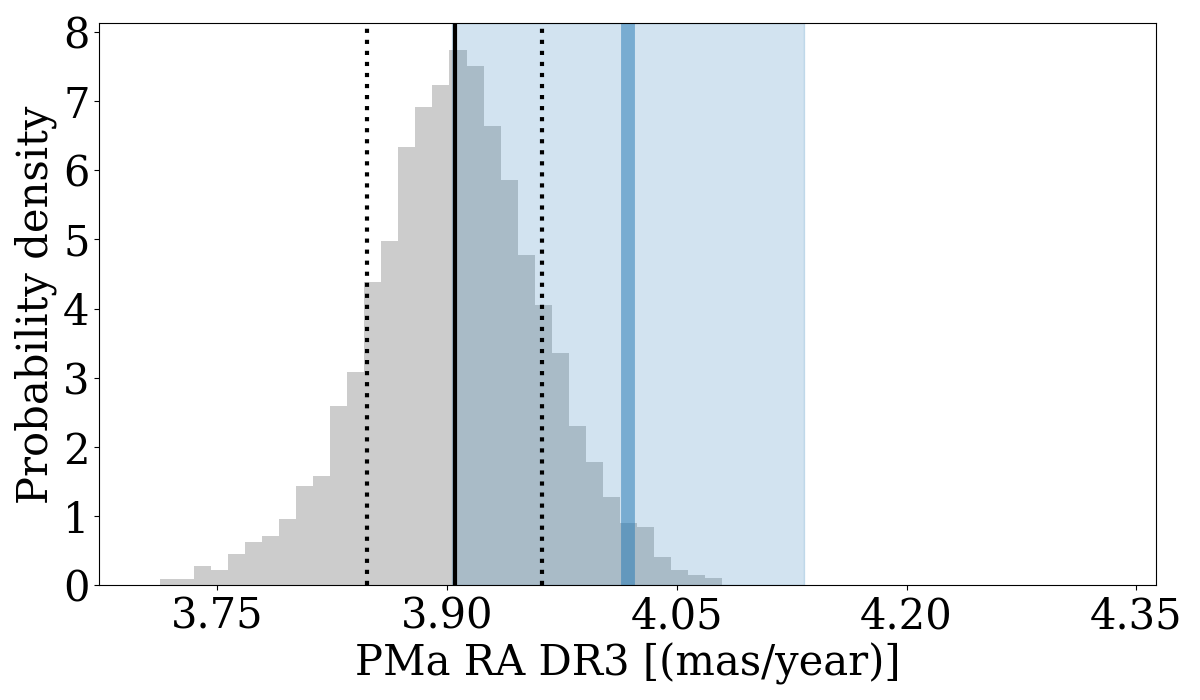}
        \includegraphics[width=0.24\linewidth]{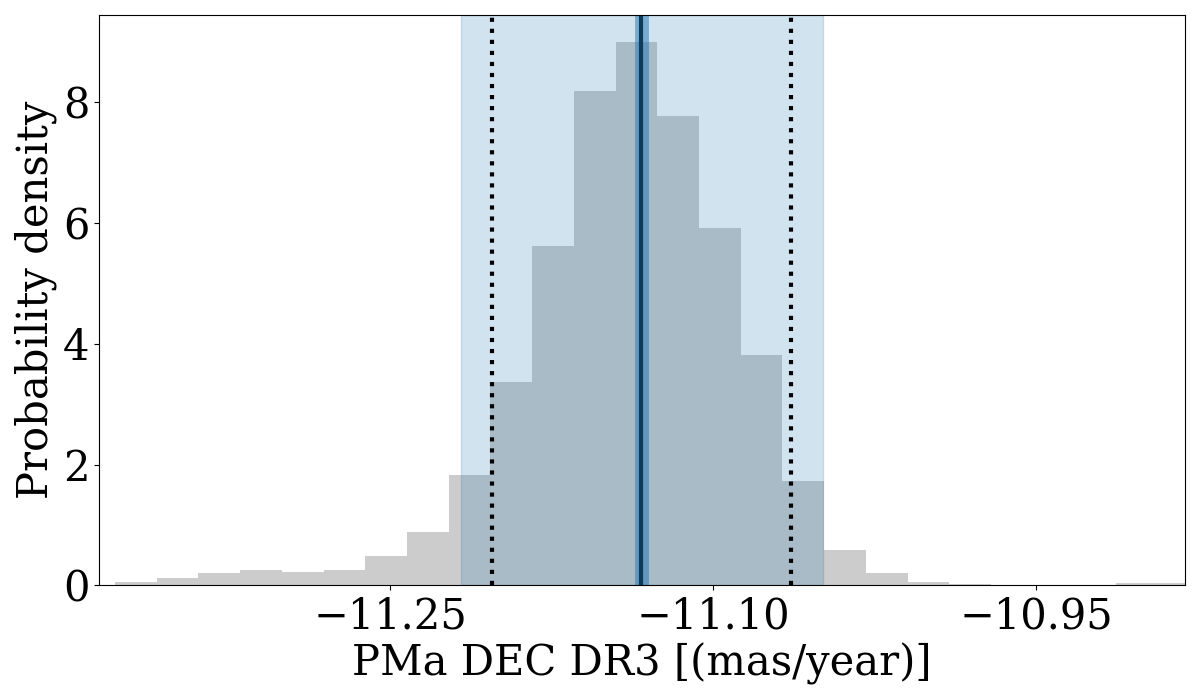}
        \includegraphics[width=0.24\linewidth]{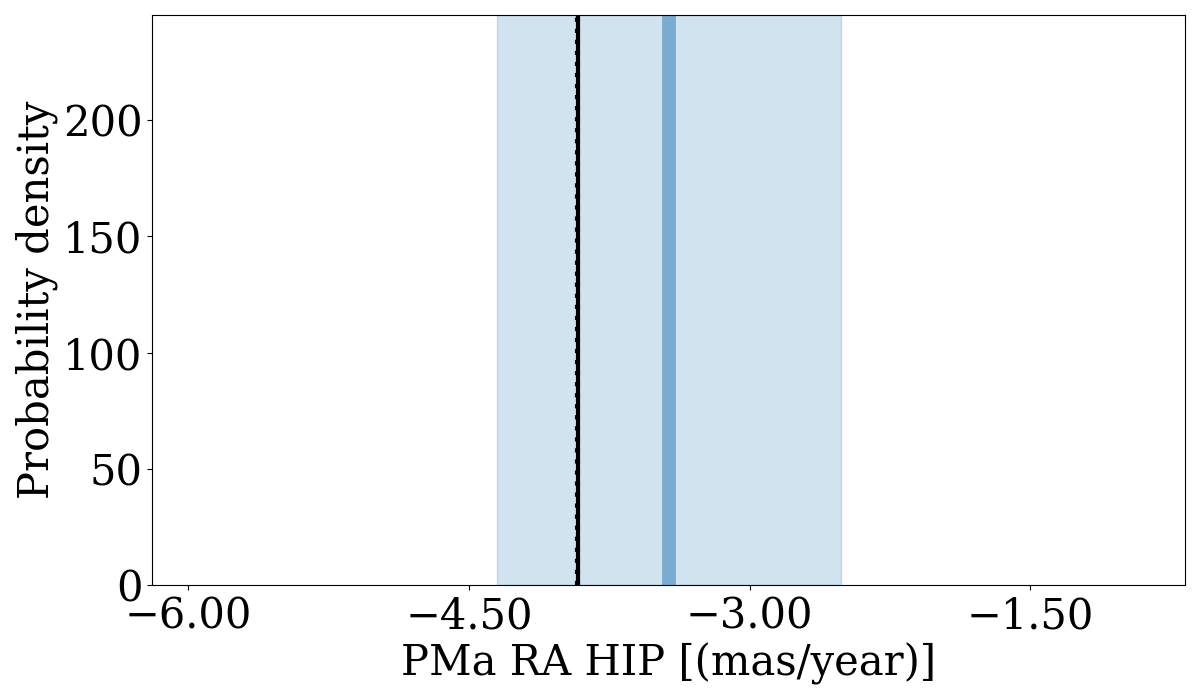}
        \includegraphics[width=0.24\linewidth]{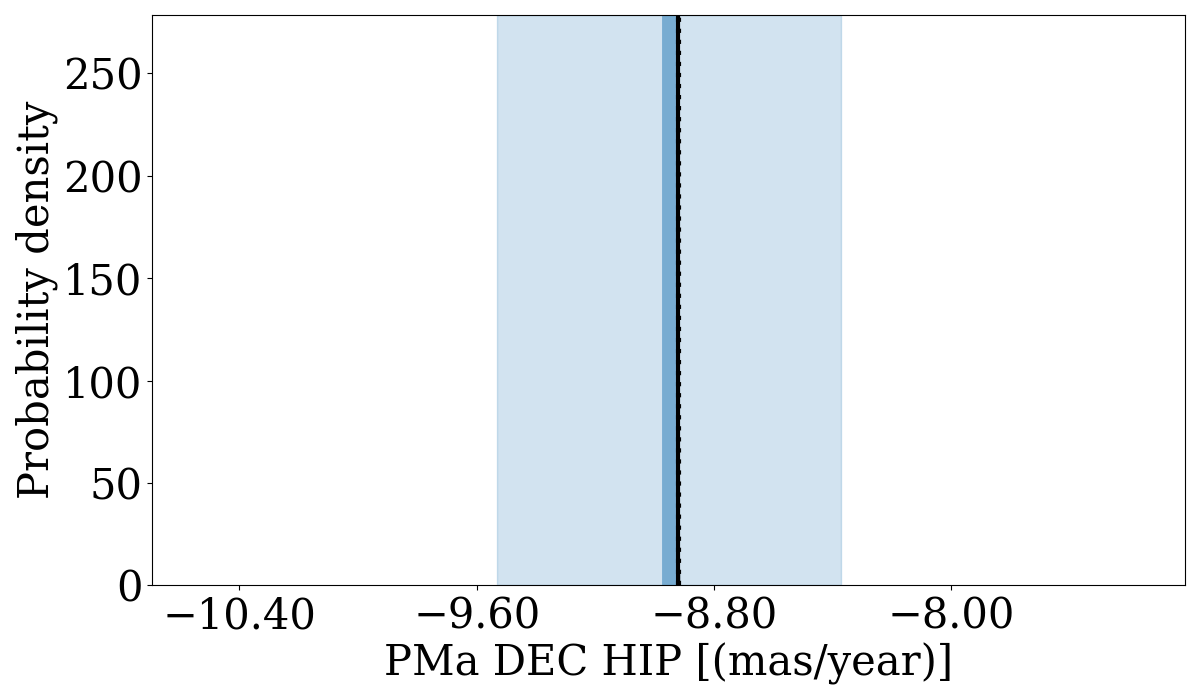}
        \end{subfigure}
	    \begin{subfigure}[t]{0.28\textwidth}
        \centering
        \caption{Top view of orbits}
        \includegraphics[width=1\linewidth,clip=true,trim=0 0 0 20]{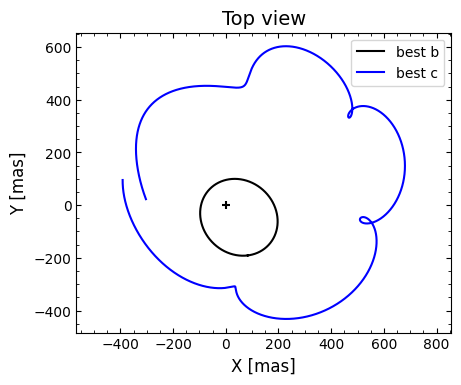}
        \end{subfigure}
        \begin{subfigure}[t]{0.60\textwidth}
        \centering
        \caption{Predicted photocenter observations: Hipparcos (red), Gaia (blue)}
        \includegraphics[height=0.35\textwidth,clip=true,trim=0 0 0 0]{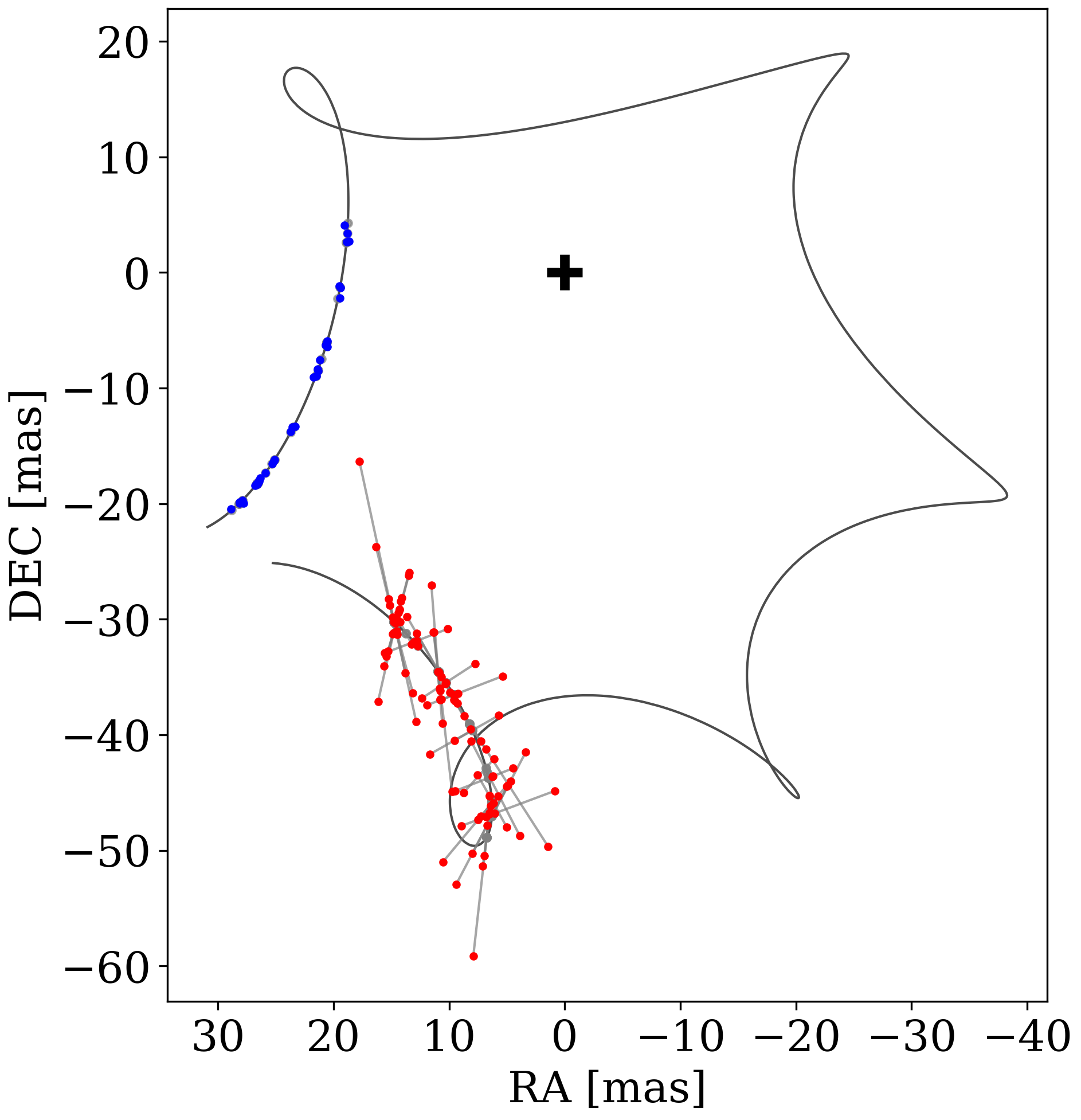}~~~
        \includegraphics[height=0.35\textwidth,clip=true,trim=0 0 0 0]{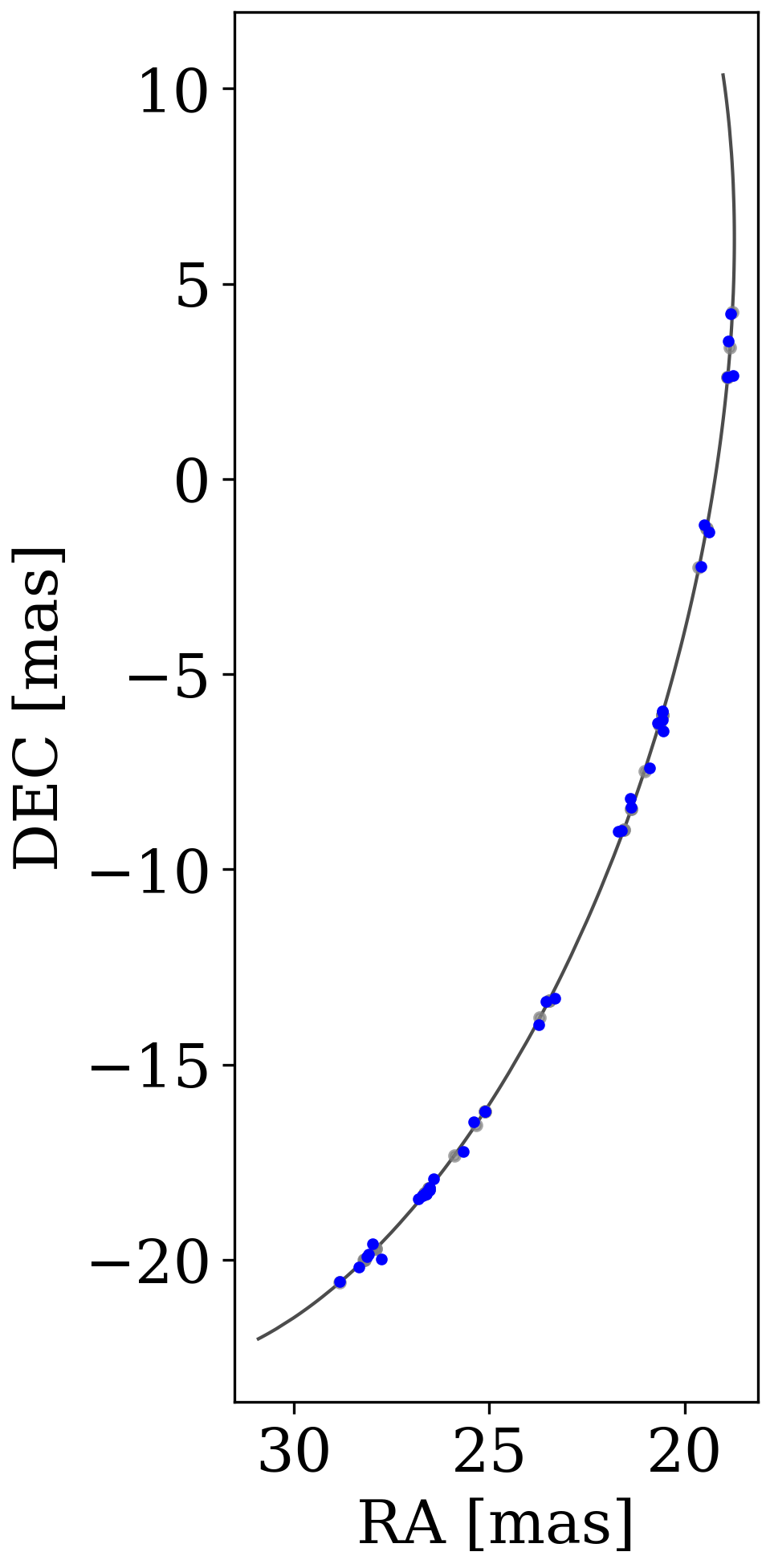}
        \end{subfigure}
        \caption{Solutions for BD+124499 B and C, as in Fig.~\ref{fig:HD224016_2comp_mass_sma}. The MLE corresponds to $M_B=688$\,M$_{\rm J}$ at $P_B=6.02$\,years and $e_B=0.441$, as well as, $M_C=102$\,M$_{\rm J}$ at $P_C=32$\,yr and $e_C=0.33$. The best mass of the K-dwarf is 0.683\,M$_\odot$ with a best radius of 0.641\,R$_\odot$.}
        \label{fig:BD+124499_2comp_mass_sma}
    \end{figure}

\begin{figure*}
    \includegraphics[width=1\textwidth,clip=true,trim=0 0 0 0]{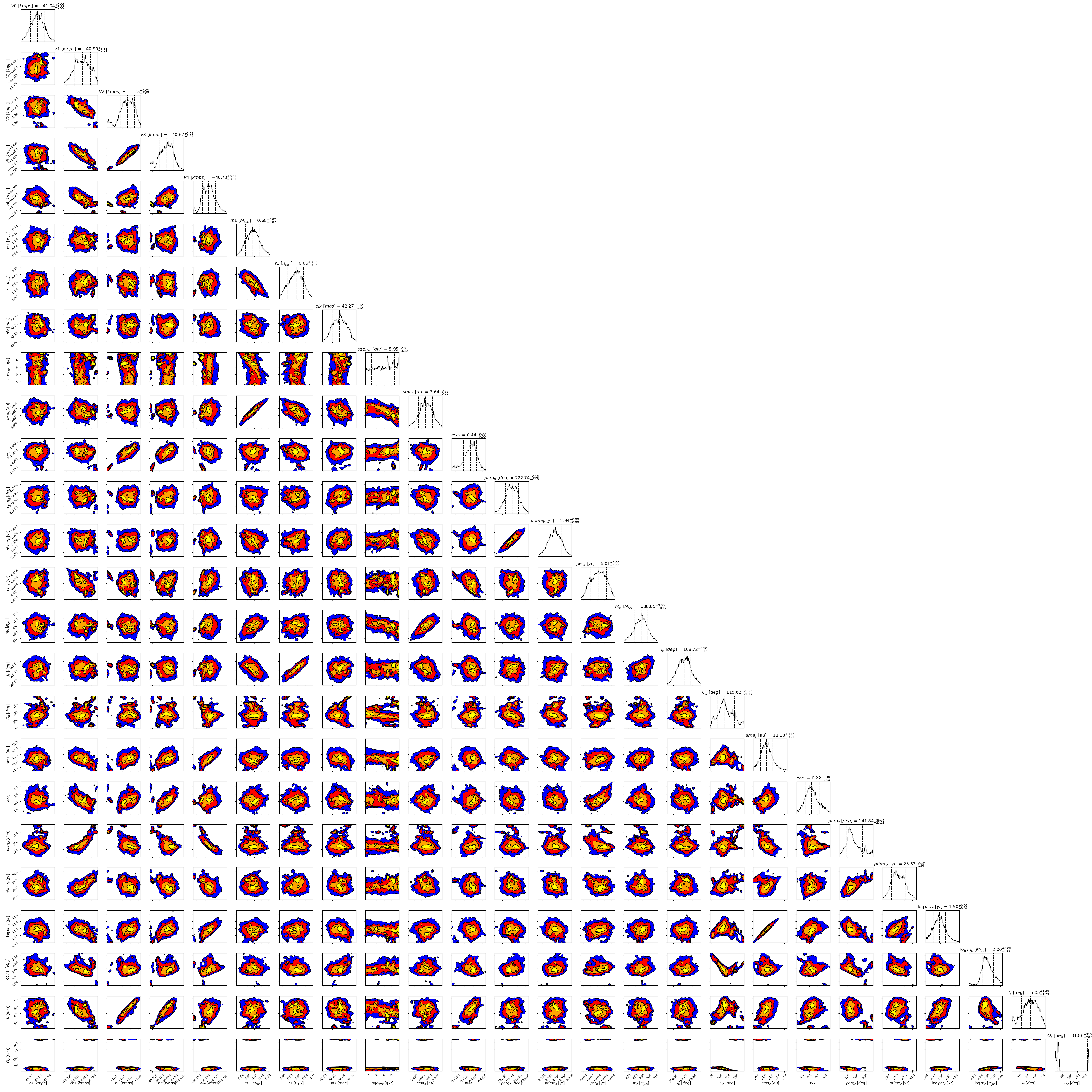}
    \caption{Corner plot of BD+124499's posteriors with two orbiting companions.}
    \label{fig:BD+124499_corner}
    \end{figure*}

    In order to determine the mass of BD+124499\,B using Gaia and Hipparcos, independently of the above estimations, we ran GaiaMCMC on BD+124499. We found it could not properly converge, as can be seen in Fig.~\ref{fig:BD+124499_Zscores}. 
    The  discrepant PMa and \verb+ruwe+ indicated the presence of a supplementary astrometric signal, likely occurring at long-period. Therefore, we considered the possibility of a third component in this system.
    The periodogram of the RV residuals exhibited excess power at periods beyond several thousand days relative to the white-noise level, although its significance remained low (FAP$\approx$0.1).
    Fitting two components to the RV converged to a long-period degenerated eccentric signal with a planetary mass. We thus applied a two-components MCMC sampling using \verb+emcee-fit+. 
    All-in-all, we found an excellent agreement between model and data, leading to constrain a supplementary long-period BD with a period of 20\,yr. The mass-sma solutions for both components are shown in Fig.~\ref{fig:BD+124499_2comp_mass_sma} and the corner plots shown in Fig.~\ref{fig:BD+124499_corner}. Component B was confirmed at the period of 6.0195$\pm$0.0018\,yr  
    at an sma of 3.077$\pm$0.013\,au and with a true mass of $103^{+5}_{-4}$\,M$_{\rm J}$. 
    Component C was determined to have 2$\sigma$ confidence intervals on true mass within 130--350\,M$_{\rm J}$, on period $P_C$ within 20--22\,yrs, and at sma within 7.1--8.1\,au. 
    The inclinations of B and C were measured respectively at 168.72$\pm$0.12$^\circ$ and 1.6--7.6$^\circ$ --an equally good retrograde solution for C exists also $\sim$175$^\circ$.	 
    The eccentricities were found to be $e_B$=0.440$\pm$0.001 and $e_C$=0.07--0.44. 
    
    Thus, we determined that BD+124499 was in fact a triple K+M+M system.

\subsubsection{HD26421}
\label{sec:HD26421_indiv}
\begin{figure}[hbt]
        \centering
        \includegraphics[width=75.mm,clip=true,trim=0 0 0 0]{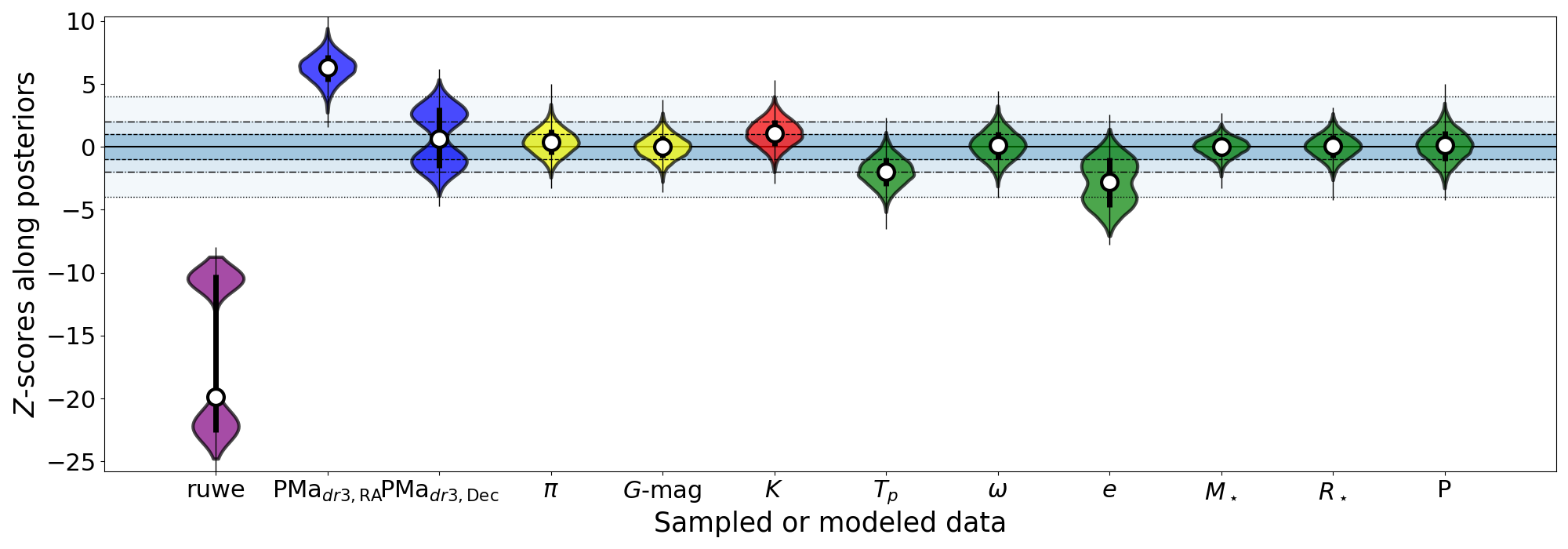}
        \caption{GaiaMCMC O-C residuals for HD26421, as in Fig.~\ref{fig:HD57625_mcmc_solution}, and merging both prograde and retrograde solutions.}
        \label{fig:HD26421_Zscores}
    \end{figure}

    The analysis of the RV of this G-dwarf led us to find a single candidate BD companion on a 11-yr long orbit with an $M\sin i \sim 92$\,M$_{\rm J}$, that is close to the H/He-burning boundary. In order to allow Gaia determining a mass, we ran GaiaMCMC on this target. As for BD+124499, it could not properly converge, as can be seen in Fig.~\ref{fig:HD26421_Zscores}.

The  discrepant PMa and \verb+ruwe+ indicated the presence of a supplementary astrometric signal, likely occurring at long-period. Therefore, as for BD+124499, we considered the possibility of a third component in this system. Here, conversely to BD+124499, the RV periodogram of the 1-component residuals showed no sign, including drift, at longer period. Only relying on these astrometric hints, we applied a two-components MCMC sampling on the combined RV, astrometry (including Hipparcos PMa) and $G$-mag data using \verb+emcee-fit+. 

\begin{figure}[h!t]
        \centering
        \begin{subfigure}[t]{1\textwidth}
        \centering
        \caption{Sample of MCMC posteriors}
         \includegraphics[width=0.24\linewidth,clip=true,trim=0 40 0 40]{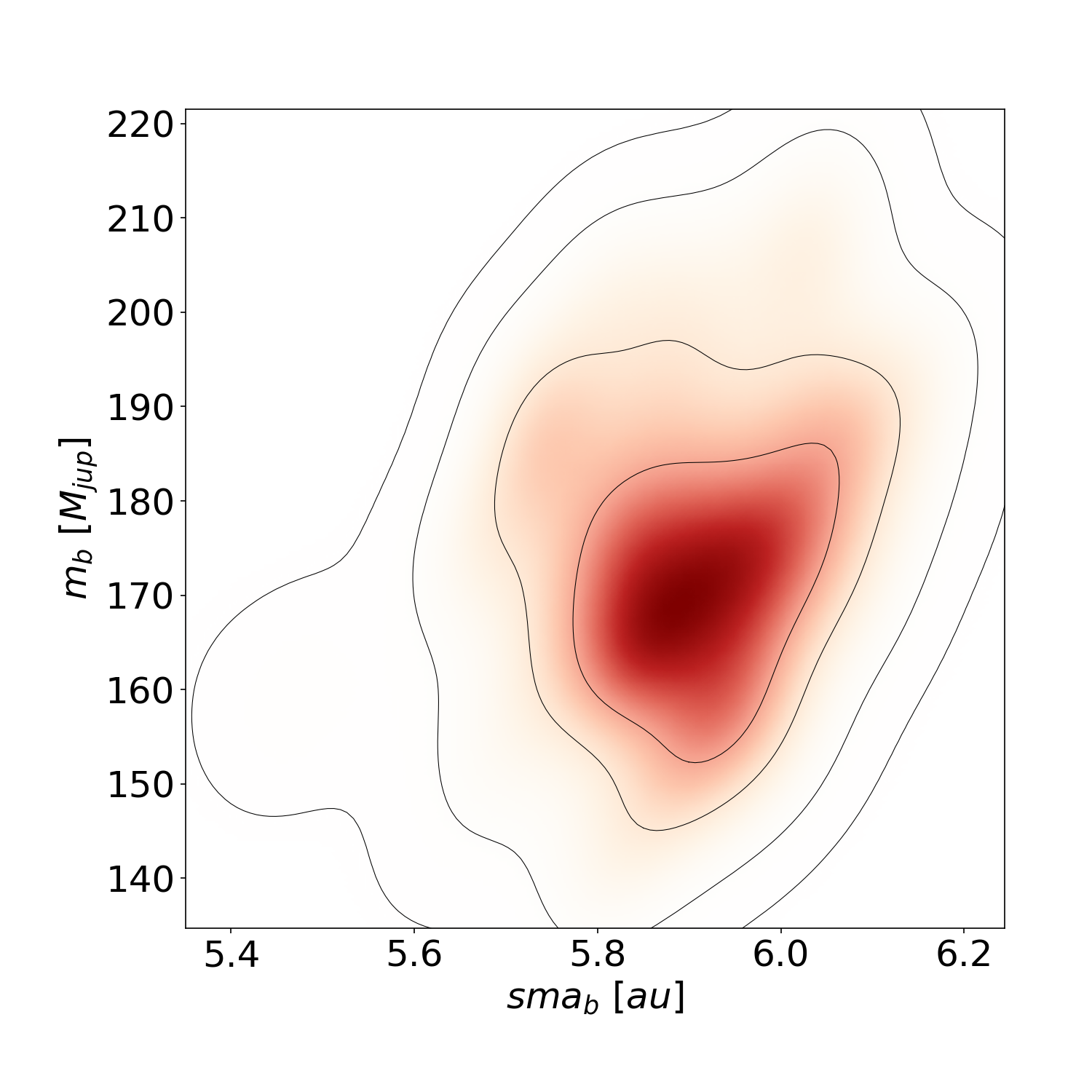}
         \includegraphics[width=0.24\linewidth,clip=true,trim=0 40 0 40]{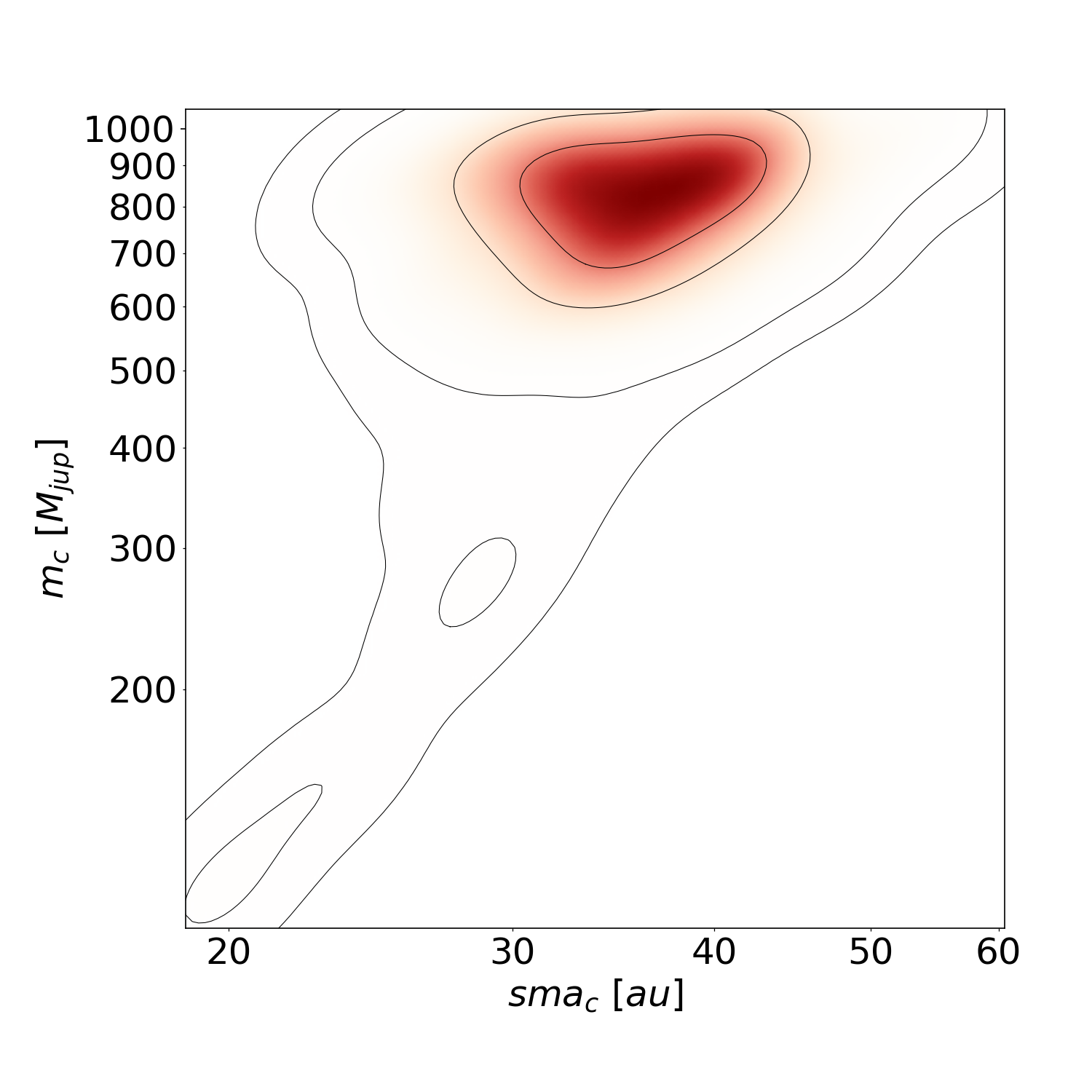}
         \includegraphics[width=0.24\linewidth,clip=true,trim=0 40 0 40]{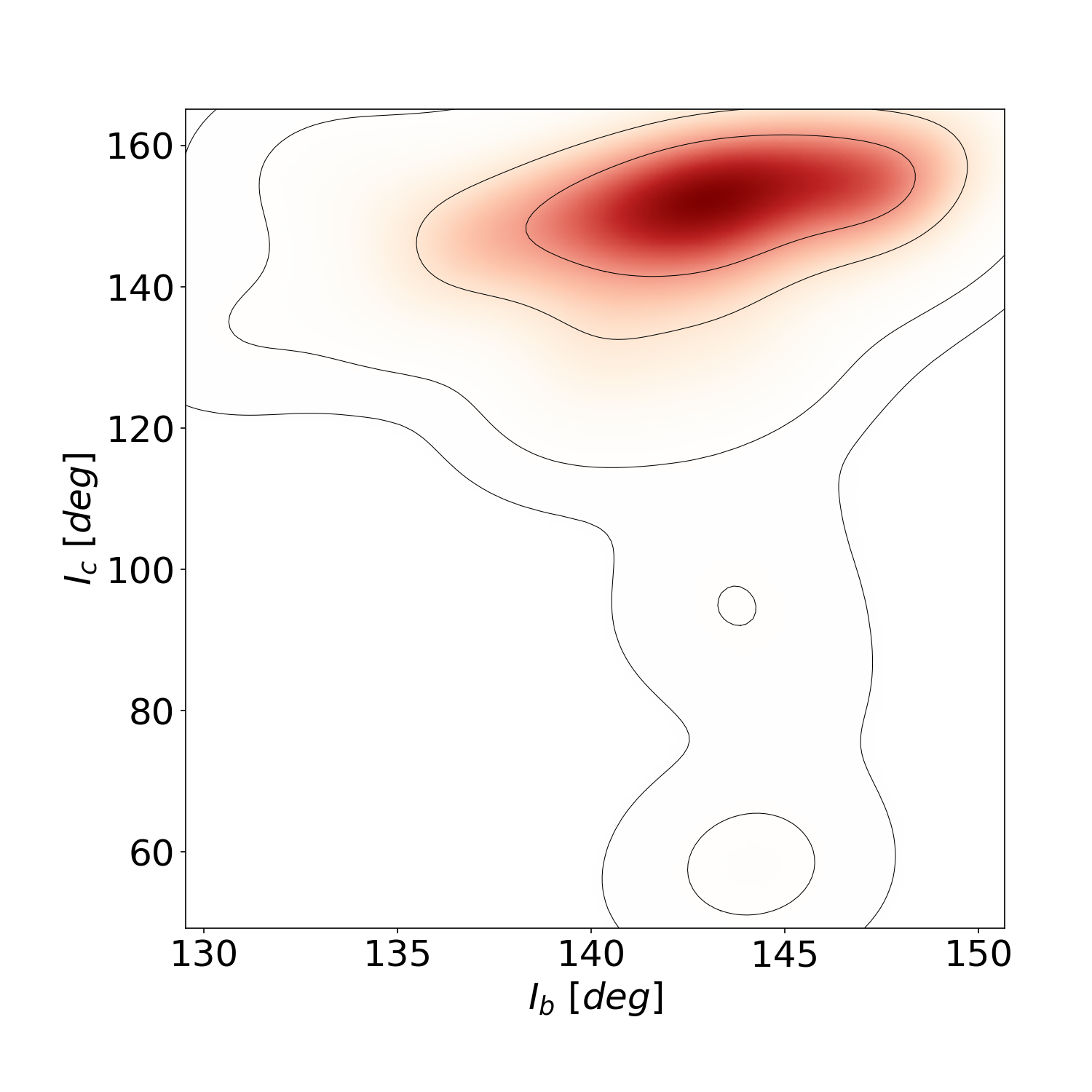}
         \includegraphics[width=0.24\linewidth,clip=true,trim=0 40 0 40]{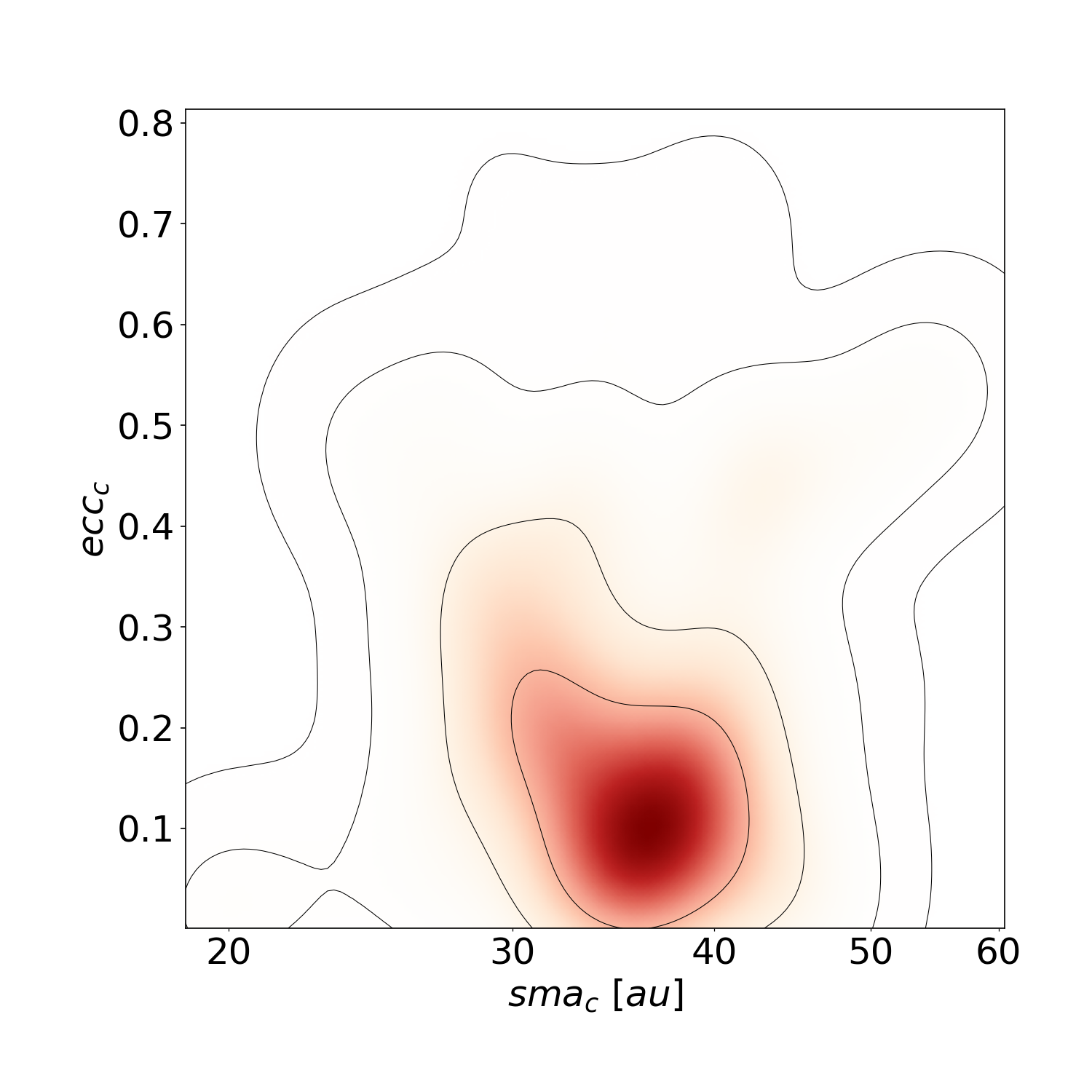}
        \end{subfigure}
        \begin{subfigure}[t]{1\textwidth}
        \centering
        \caption{Best solution compared to RV}
        \includegraphics[width=0.32\linewidth,clip=true,trim=0 0 150 0]{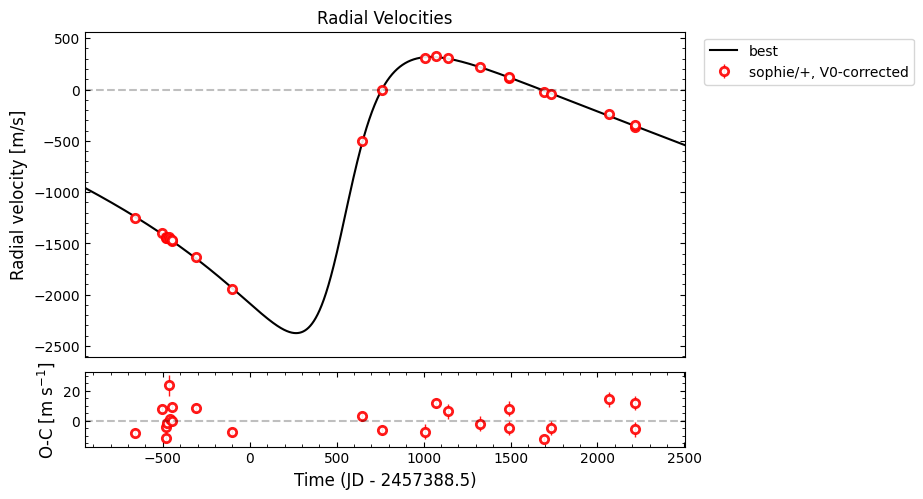}
        \includegraphics[width=0.32\linewidth,clip=true,trim=0 0 150 0]{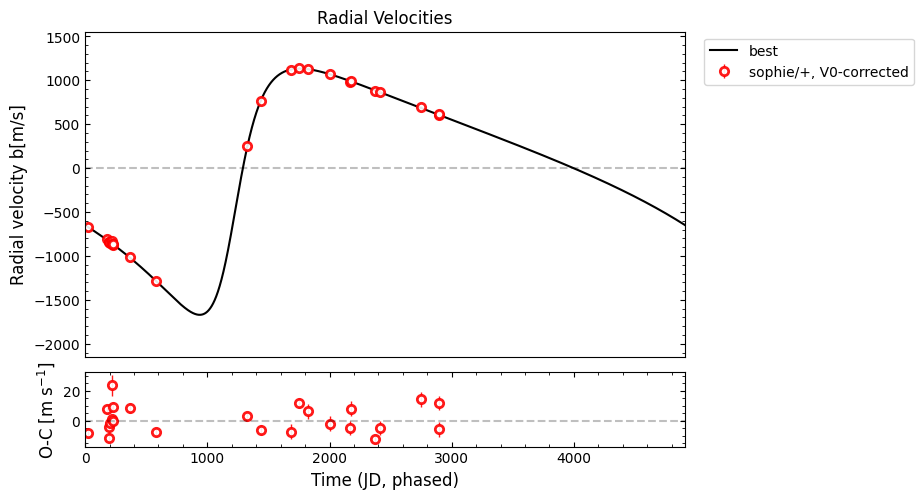}
        \includegraphics[width=0.32\linewidth,clip=true,trim=0 0 150 0]{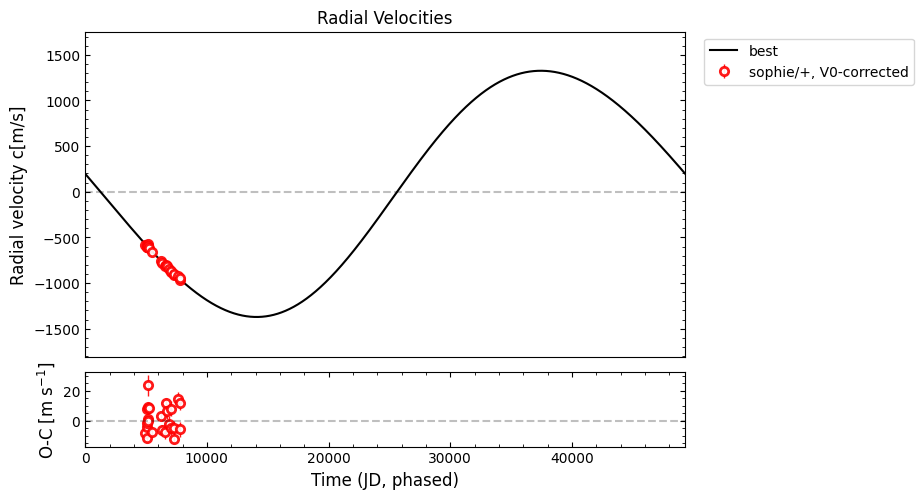}
        \end{subfigure}
        \begin{subfigure}[t]{1\textwidth}
        \centering
        \caption{Best solution compared to Gaia and Gaia-Hipparcos data}
        \includegraphics[width=0.24\linewidth]{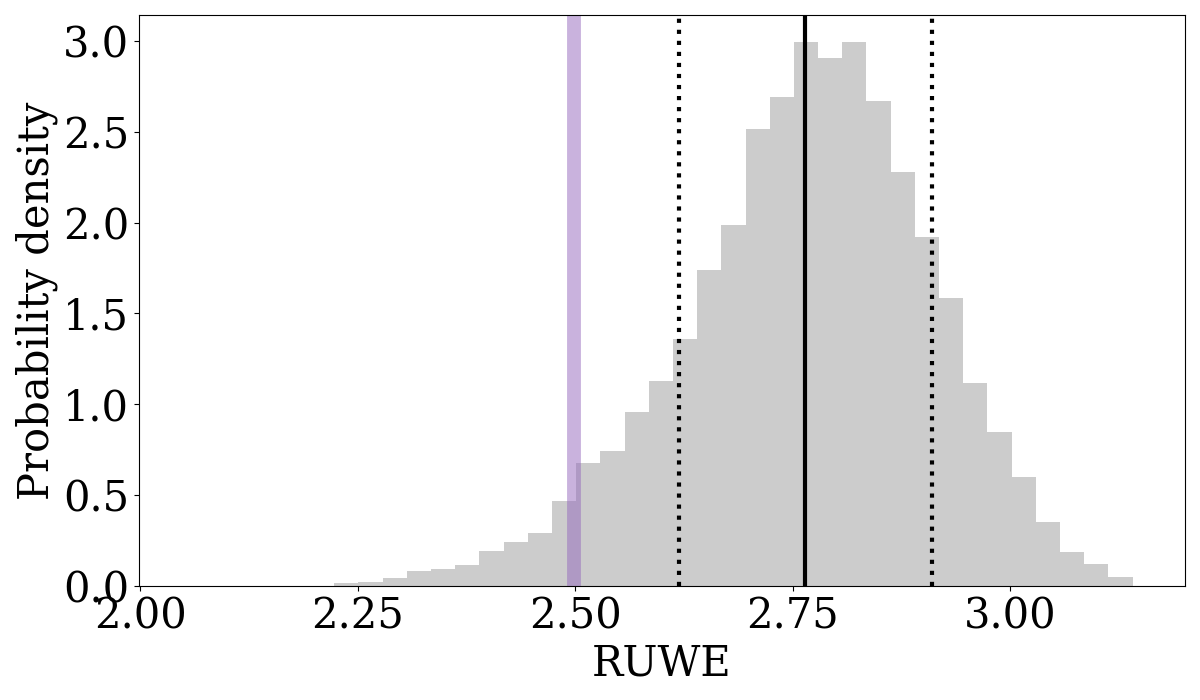}
        \includegraphics[width=0.24\linewidth]{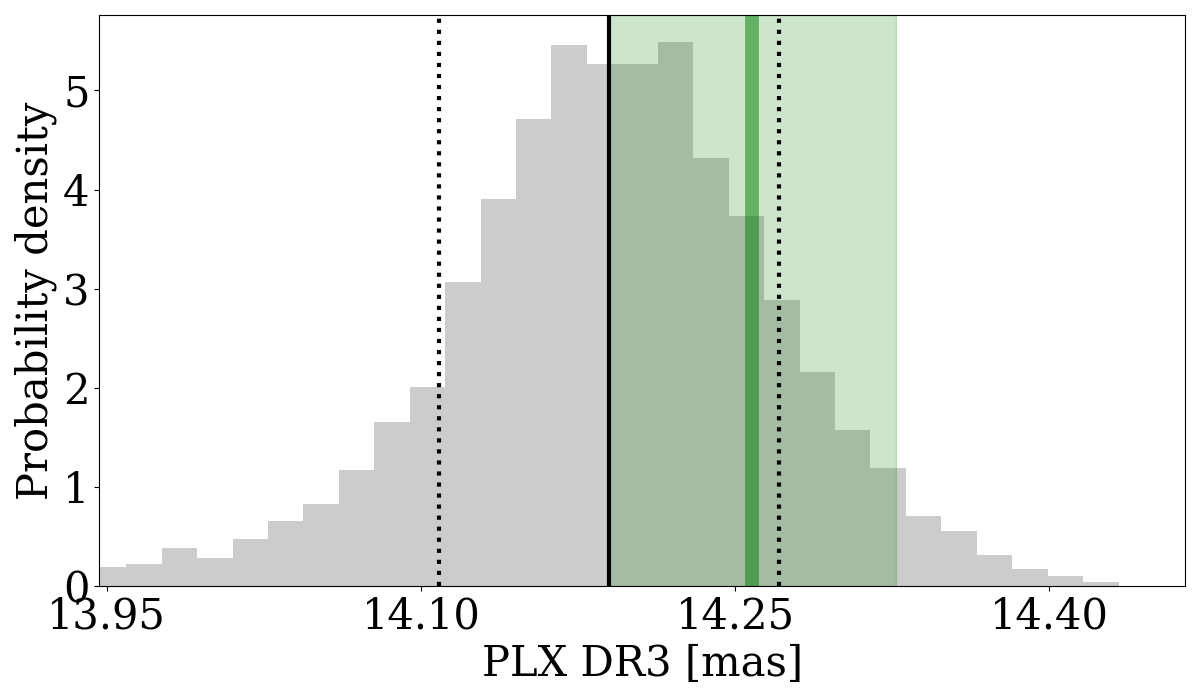}
        \includegraphics[width=0.24\linewidth]{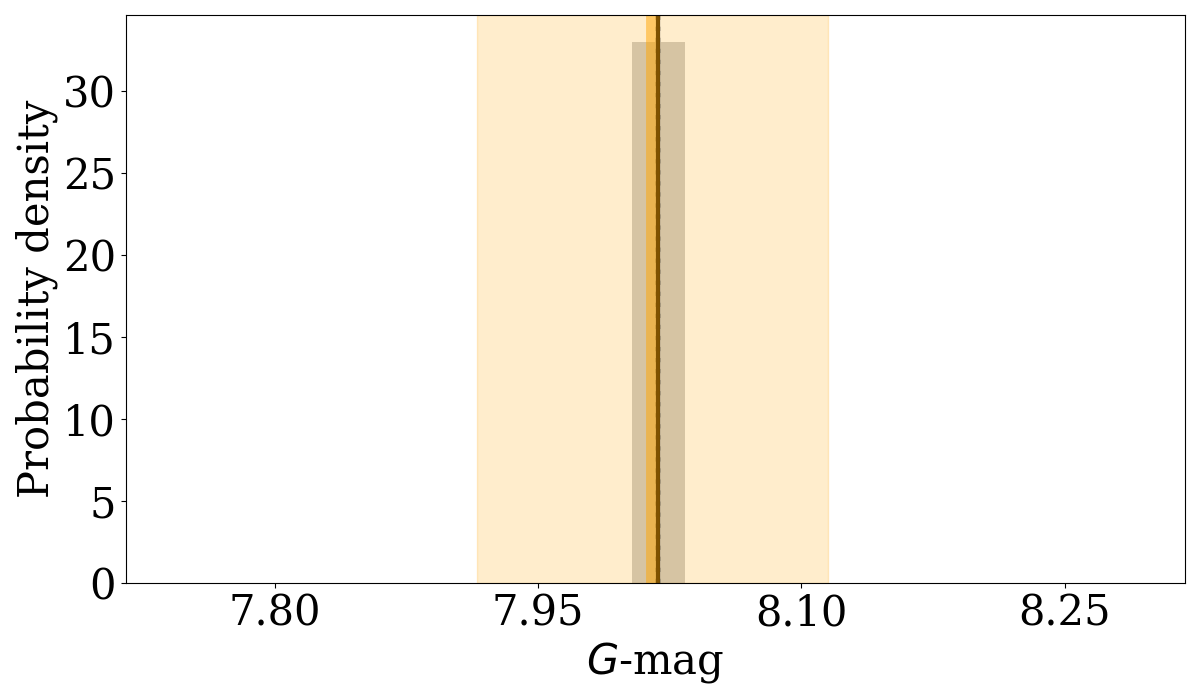}
        \includegraphics[width=0.24\linewidth]{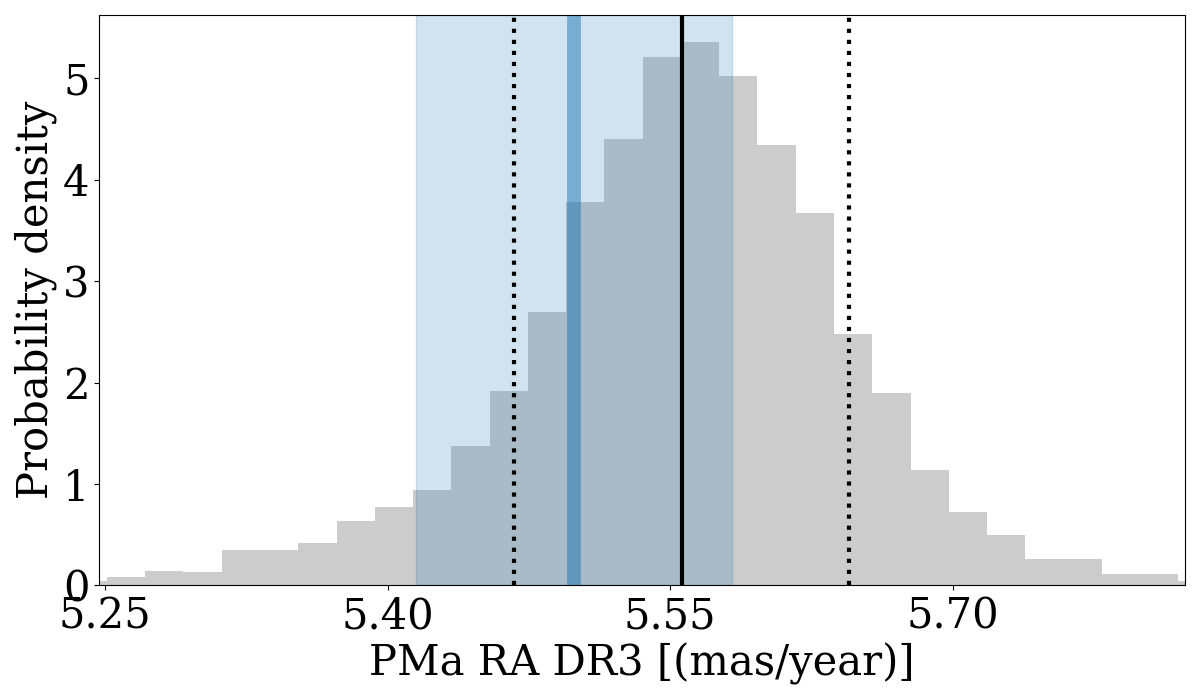}
        \includegraphics[width=0.24\linewidth]{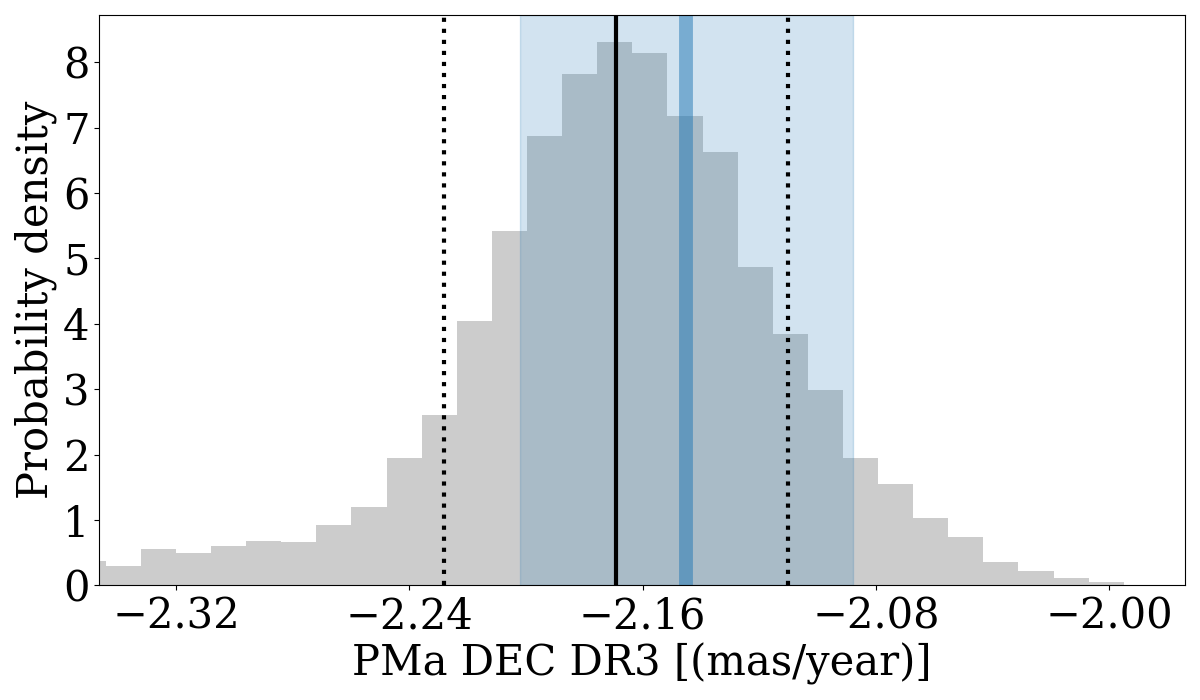}
        \includegraphics[width=0.24\linewidth]{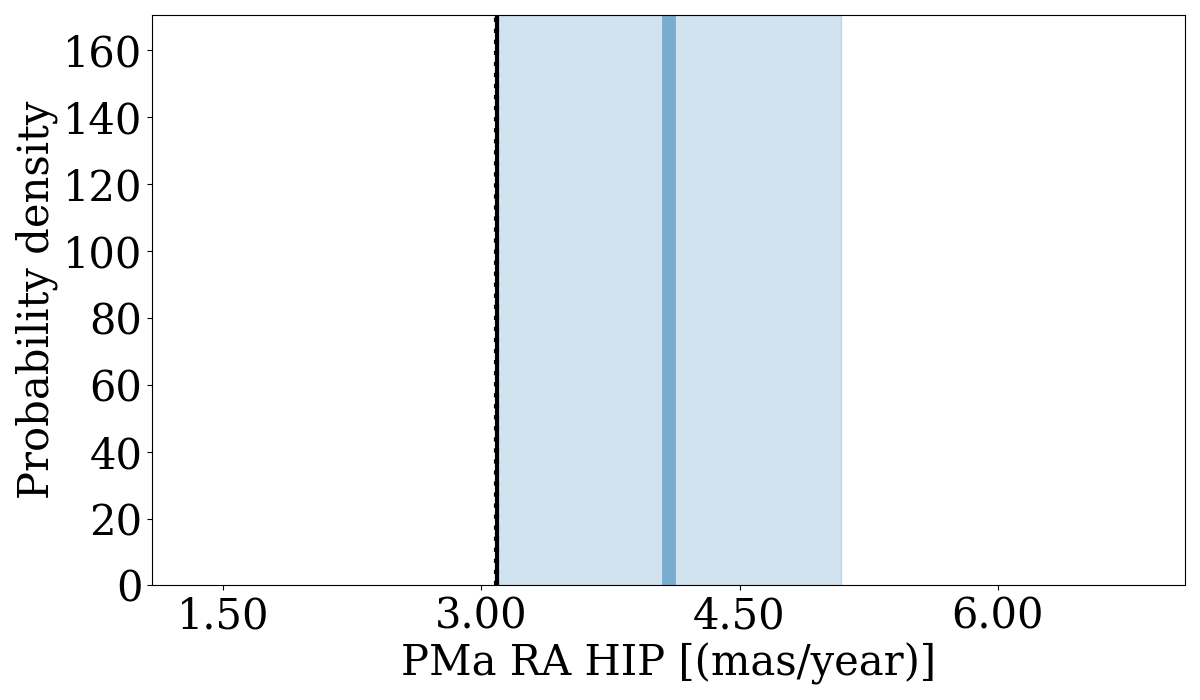}
        \includegraphics[width=0.24\linewidth]{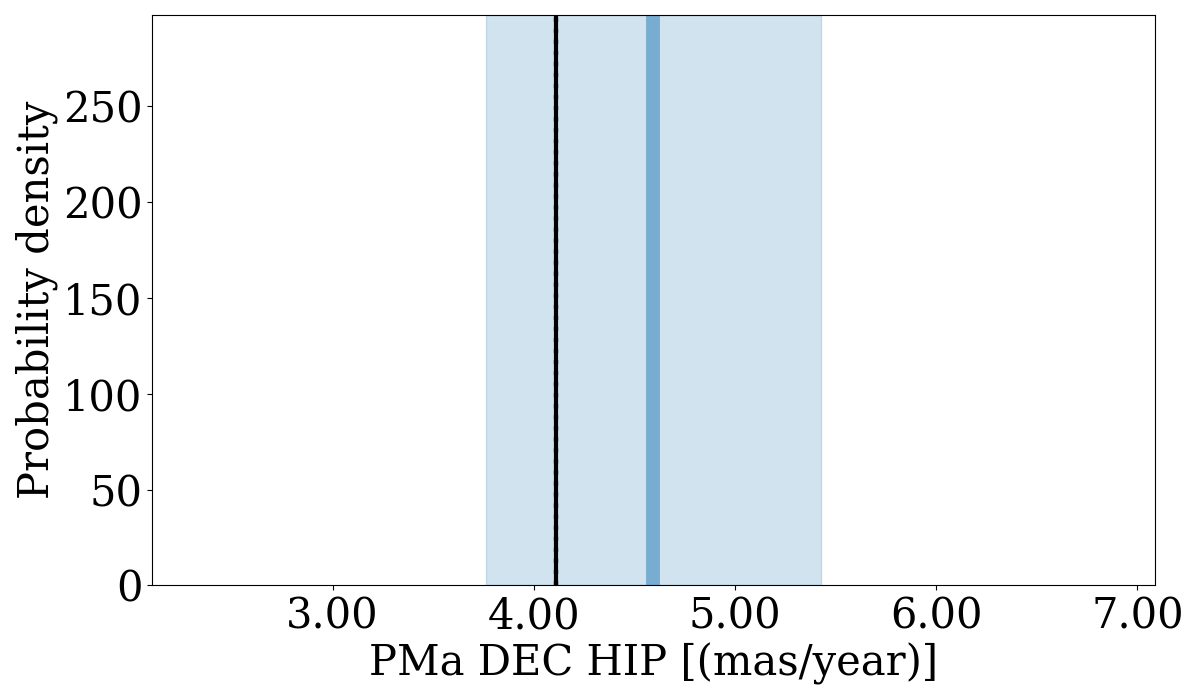}
        \end{subfigure}
	    \begin{subfigure}[t]{0.28\textwidth}
        \centering
        \caption{Top view of orbits}
        \includegraphics[width=1\linewidth,clip=true,trim=0 0 0 20]{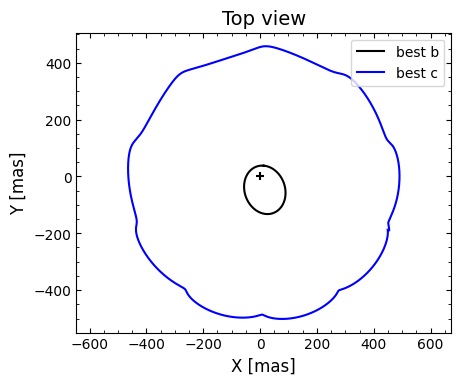}
        \end{subfigure}
        \begin{subfigure}[t]{0.60\textwidth}
        \centering
        \caption{Predicted photocenter observations: Hipparcos (red), Gaia (blue)}
        \includegraphics[height=0.35\textwidth,clip=true,trim=0 0 0 0]{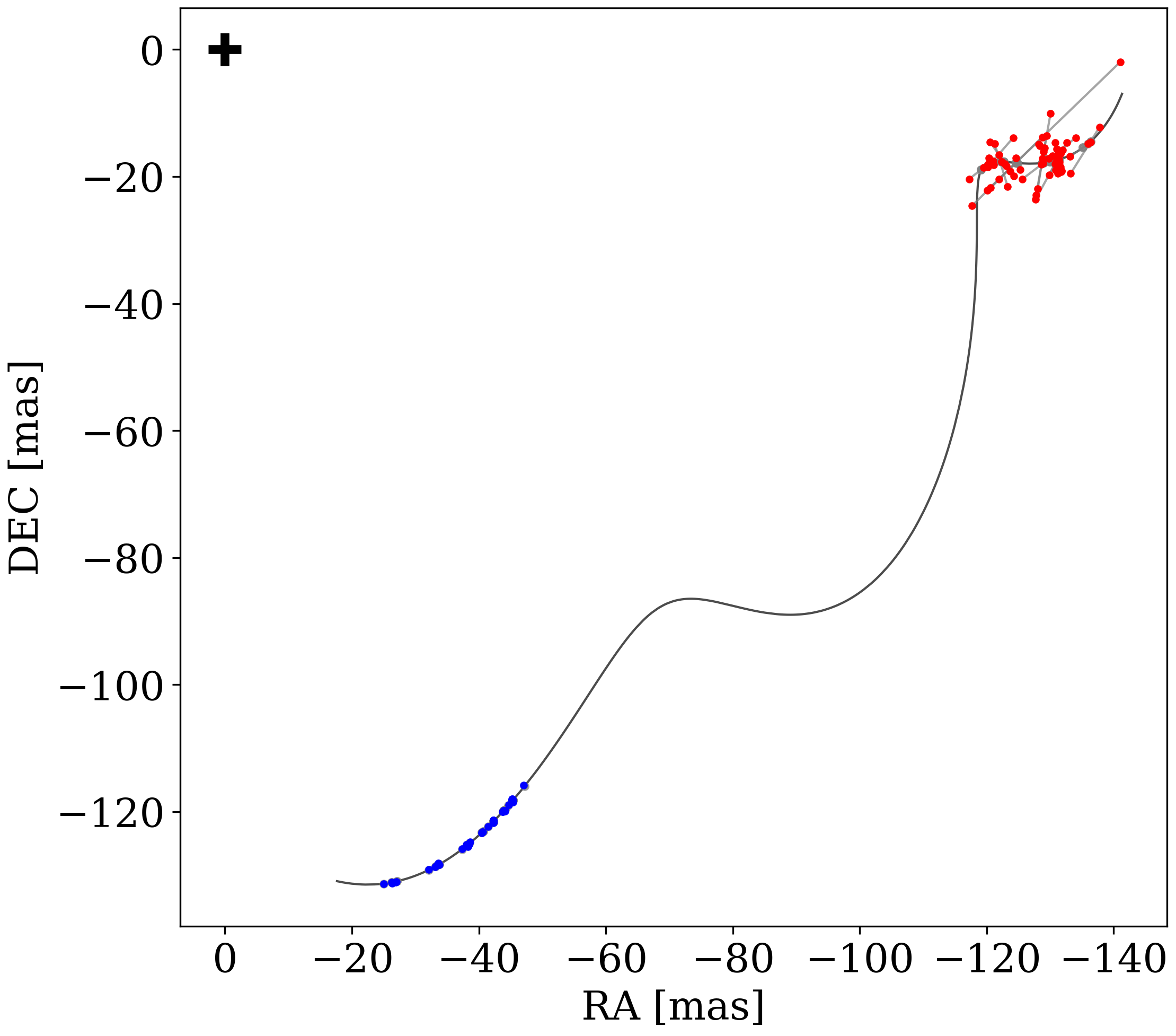}~~~
        \includegraphics[height=0.35\textwidth,clip=true,trim=0 0 0 0]{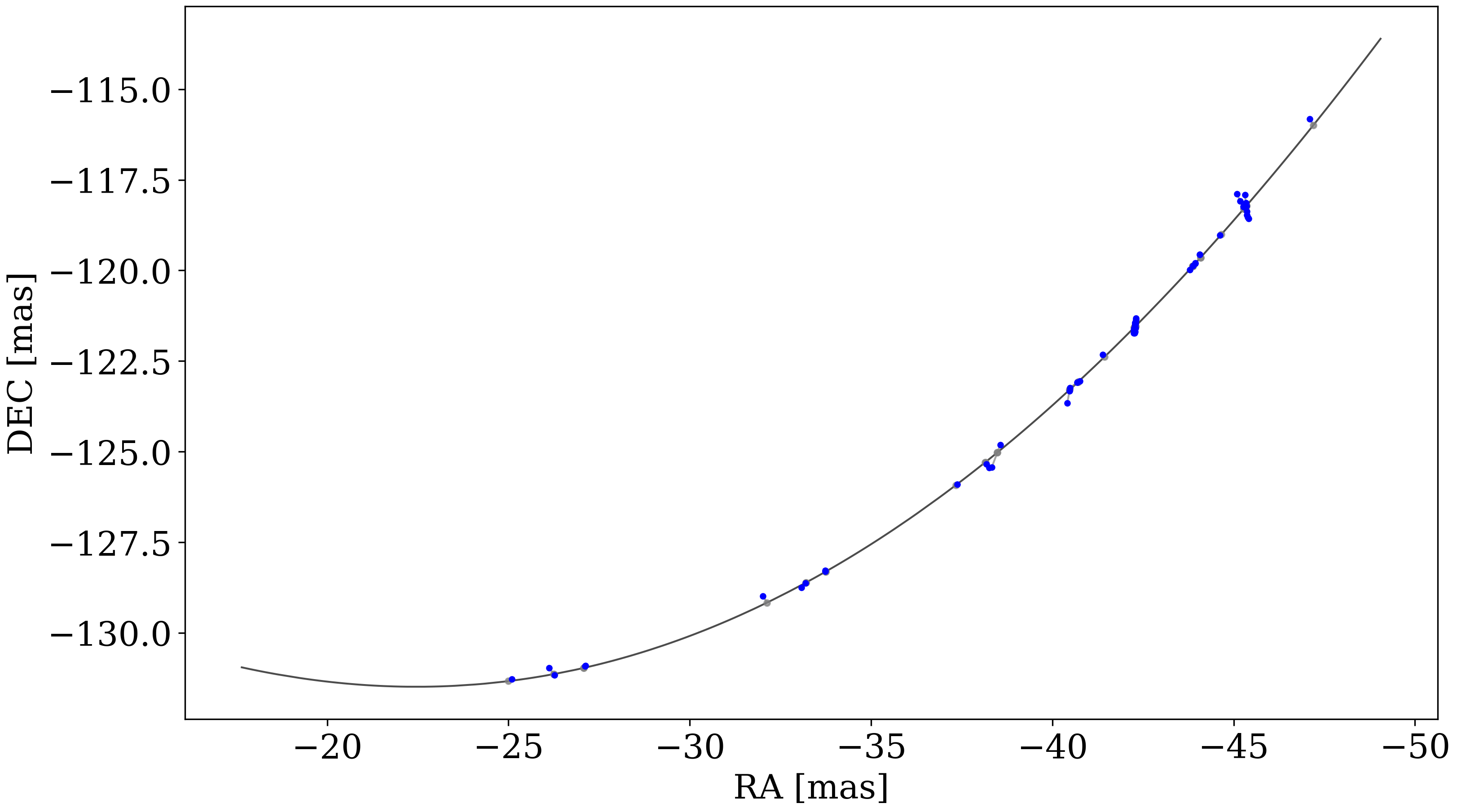}
        \end{subfigure}
        \caption{Solutions for HD26421 B and C, as in Fig.~\ref{fig:HD224016_2comp_mass_sma}. The MLE corresponds to $M_B=176$\,M$_{\rm J}$ at $P_B=13.4$\,year and $e_B=0.576$, as well as, $M_C=719$\,M$_{\rm J}$ at $P_C=135$\,yr and $e_C=0.045$. The best mass of the G-dwarf is 0.991\,M$_\odot$ with a best radius of 1.43\,R$_\odot$.}
        \label{fig:HD26421_2comp_mass_sma}
    \end{figure}

\begin{figure*}
    \includegraphics[width=1\textwidth,clip=true,trim=0 0 0 0]{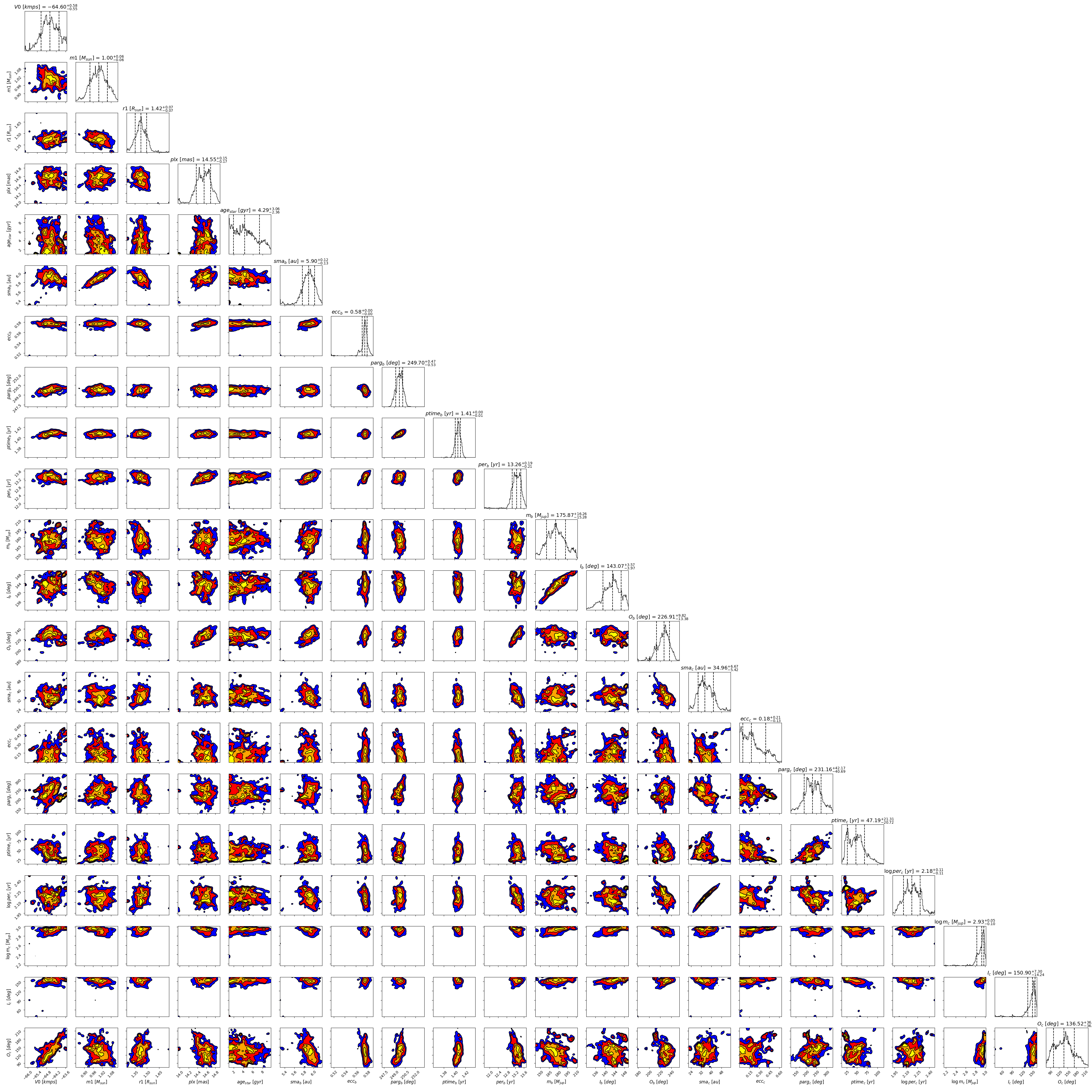}
    \caption{Corner plot of HD26421's posteriors with two orbiting companions.}
    \label{fig:HD26421_corner}
    \end{figure*}

We found an excellent agreement between model and data, leading to constrain a supplementary long-period stellar companion with a period $>$90\,yr. The mass-sma solutions for both components are shown in Fig.~\ref{fig:HD26421_2comp_mass_sma} and the corner plots shown in Fig.~\ref{fig:HD26421_corner}. Component B was confirmed at the period of 13.27$\pm$0.20\,yr, with an sma of 5.89$^{+0.14}_{-0.12}$\,au, a true mass of $175^{+17}_{-16}$\,M$_{\rm J}$, and an eccentricity of 0.576$\pm$0.004. The measured inclination $I_b=143^{+4}_{-5}$\,\!$^\circ$ implied a retrograde orbit for B. 
    Component C was determined to have 2$\sigma$ confidence intervals on true mass within 300--1000\,M$_{\rm J}$, on period $P_C$ within 90--240\,yrs, at sma within 25--48\,au, and a eccentricity of 0--0.53. The inclination within 100--162$^\circ$ also implied a retrograde orbit for C. 
    
 Thus, we discovered a new triple system, HD26421, composed of three components all more massive than 150\,M$_{\rm J}$. 

\subsubsection{HD115557}
\label{sec:HD115557_indiv}
\begin{figure}[hbt]
        \centering
        \includegraphics[width=75.mm,clip=true,trim=0 0 0 0]{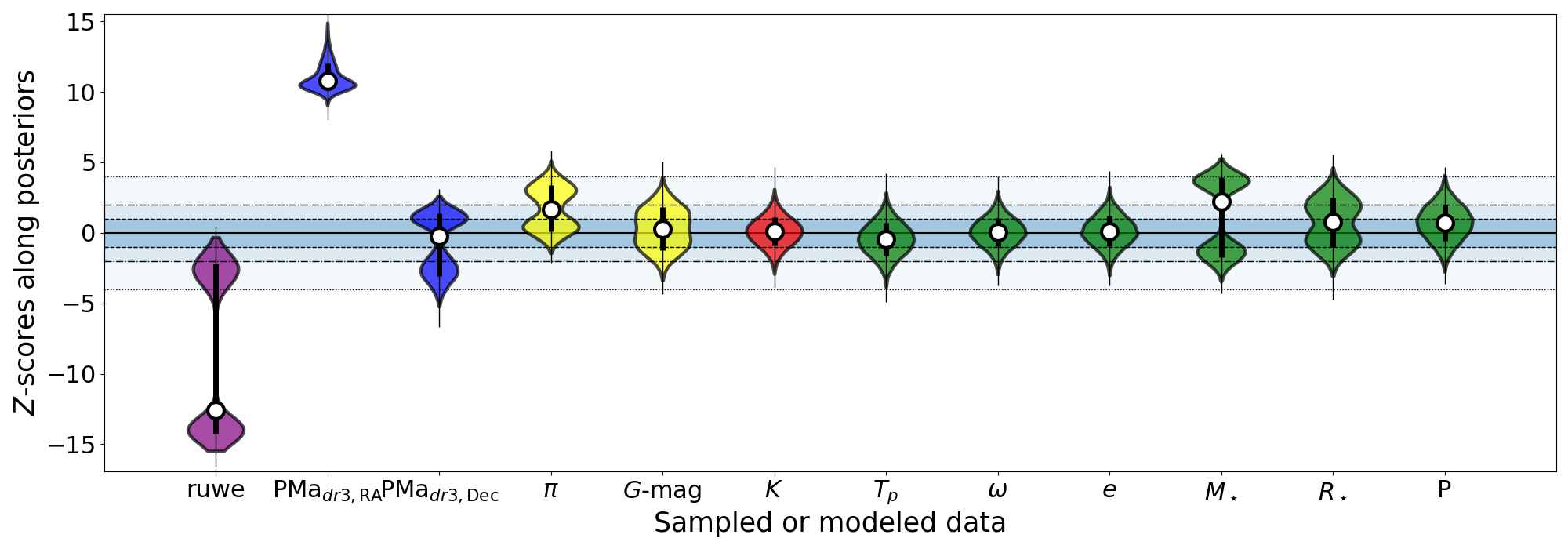}
        \caption{GaiaMCMC O-C residuals for HD115557 as in Fig.~\ref{fig:HD57625_mcmc_solution}, and merging both prograde and retrograde solutions.}
        \label{fig:HD115557_Zscores}
    \end{figure}

    The analysis of the RV of this G9-dwarf led us to find a single candidate VLMS companion on a 6.6-yr long orbit with an $M\sin i \sim 152$\,M$_{\rm J}$. In order to allow Gaia determining a mass, we ran GaiaMCMC on this target. As for the previous cases, it could not properly converge, as can be seen in Fig.~\ref{fig:HD115557_Zscores}.

The  discrepant PMa and \verb+ruwe+ indicated the presence of a supplementary astrometric signal, likely occurring at long-period. Therefore, we considered the possibility of a third component in this system. The RV periodogram of the 1-component residuals showed no sign, including drift, at longer period. Only relying on the astrometric hints, we applied a two-components MCMC sampling on the combined RV, astrometry (including Hipparcos PMa) and $G$-mag data using \verb+emcee-fit+. 

\begin{figure}[h!t]
        \centering
        \begin{subfigure}[t]{1\textwidth}
        \centering
        \caption{Sample of MCMC posteriors}
         \includegraphics[width=0.24\linewidth,clip=true,trim=0 40 0 40]{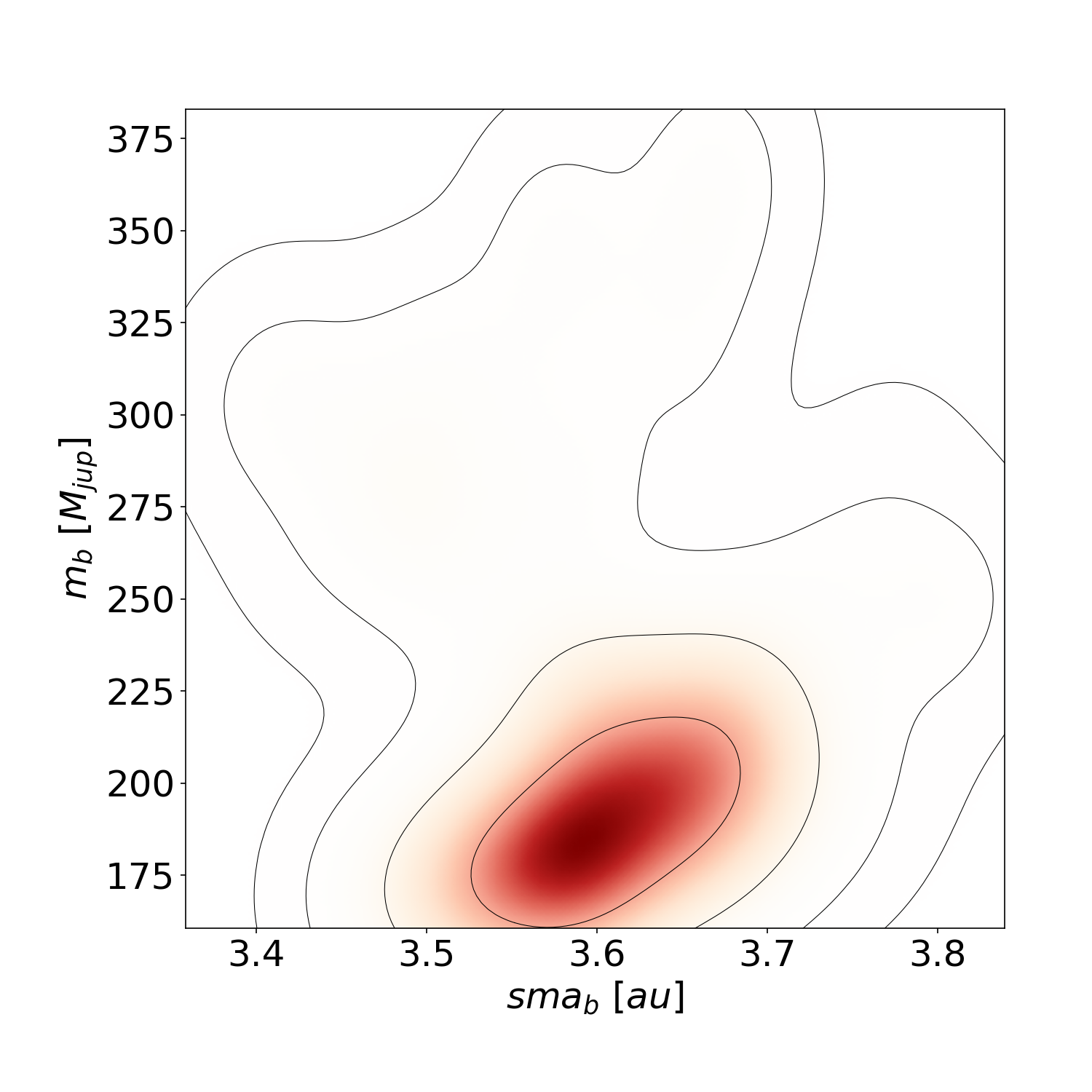}
         \includegraphics[width=0.24\linewidth,clip=true,trim=0 40 0 40]{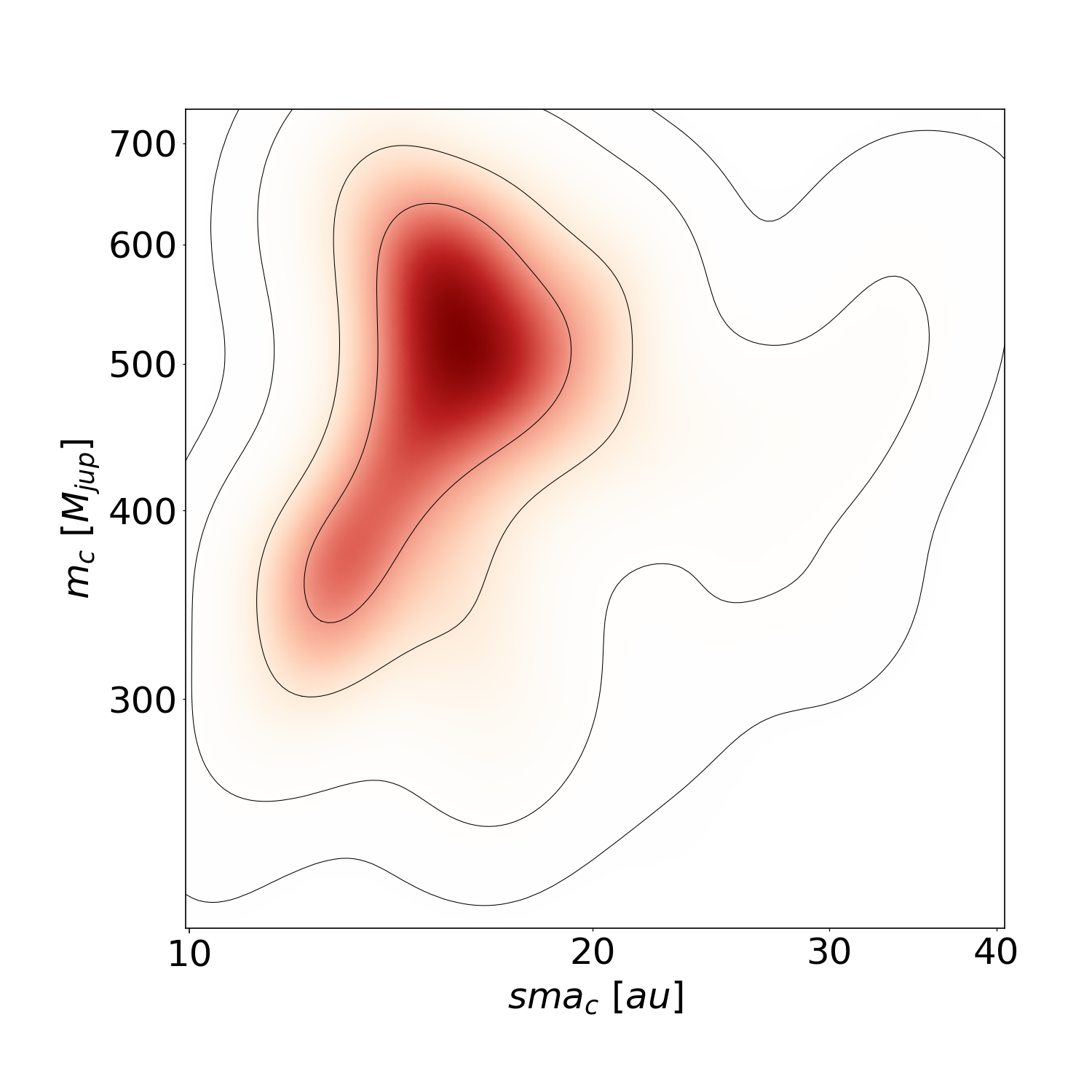}
         \includegraphics[width=0.24\linewidth,clip=true,trim=0 40 0 40]{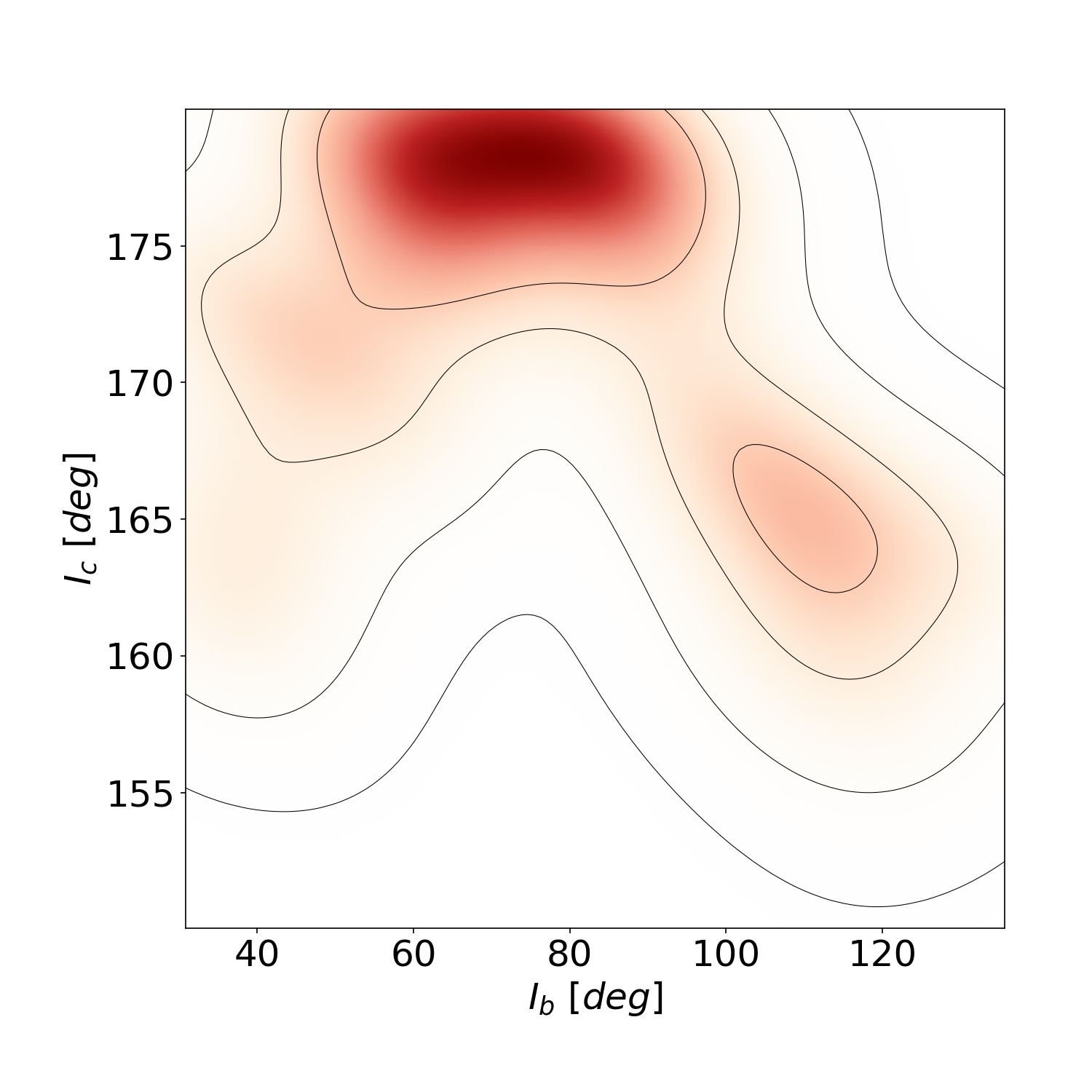}
         \includegraphics[width=0.24\linewidth,clip=true,trim=0 40 0 40]{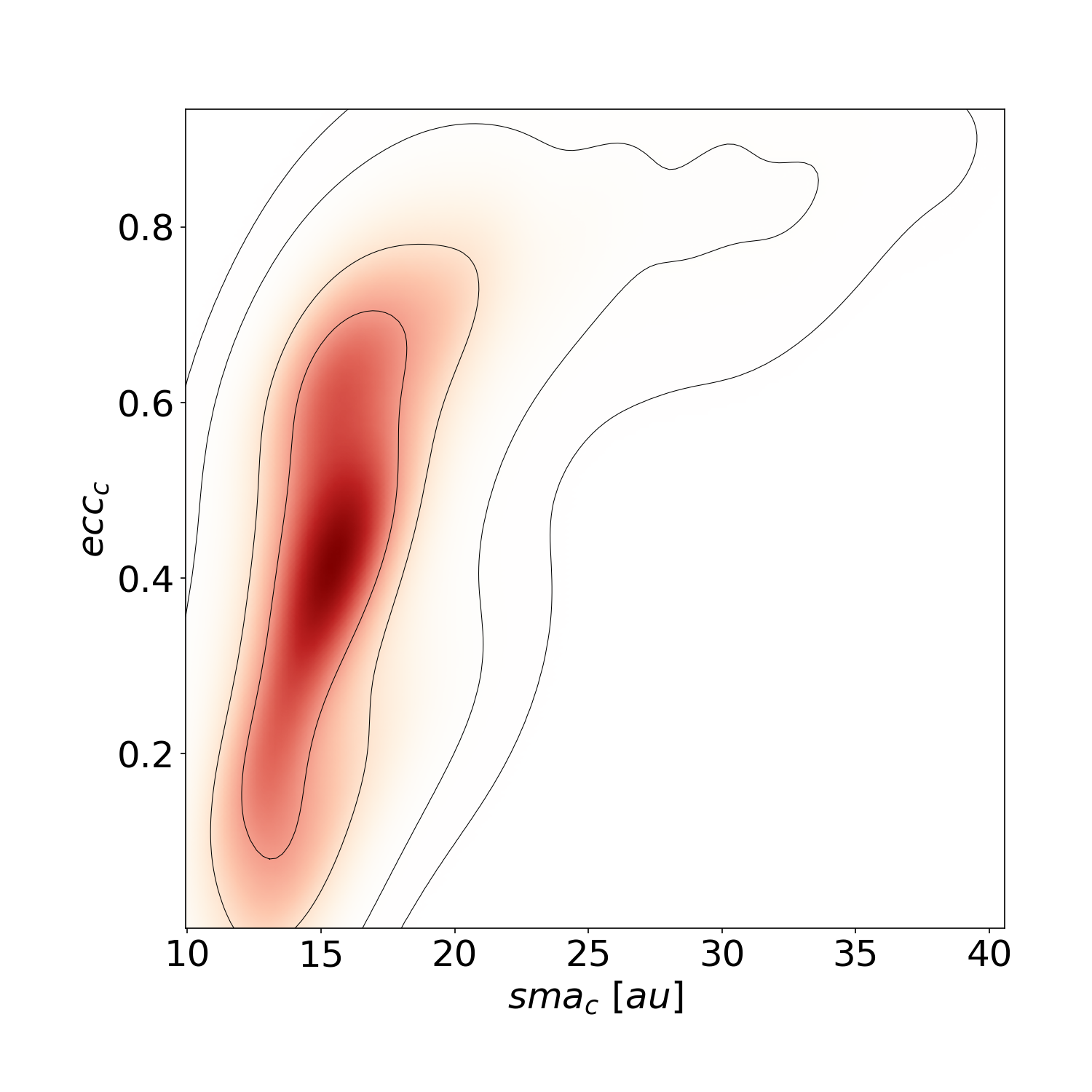}
        \end{subfigure}
        \begin{subfigure}[t]{1\textwidth}
        \centering
        \caption{Best solution compared to RV}
        \includegraphics[width=0.32\linewidth,clip=true,trim=0 0 150 0]{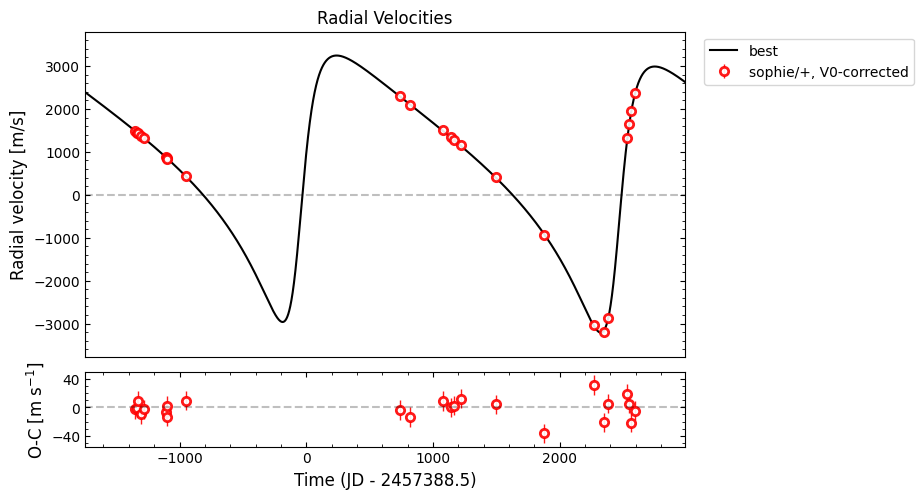}
        \includegraphics[width=0.32\linewidth,clip=true,trim=0 0 150 0]{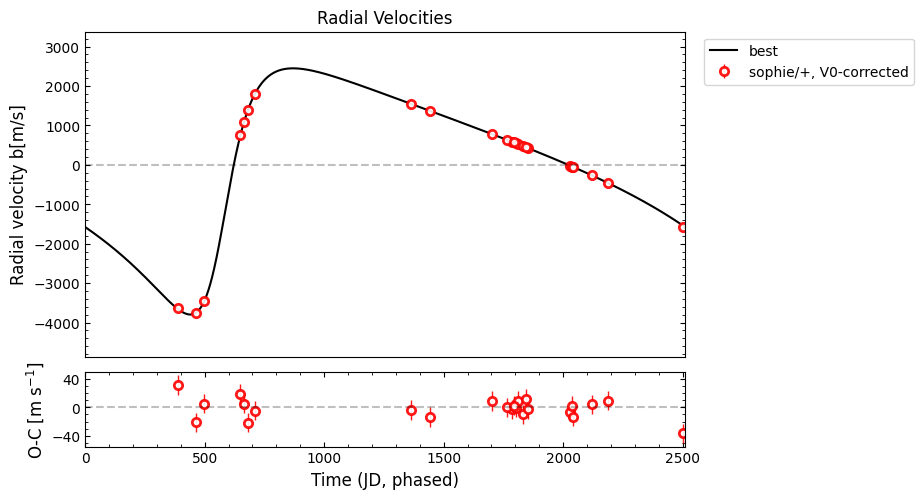}
        \includegraphics[width=0.32\linewidth,clip=true,trim=0 0 150 0]{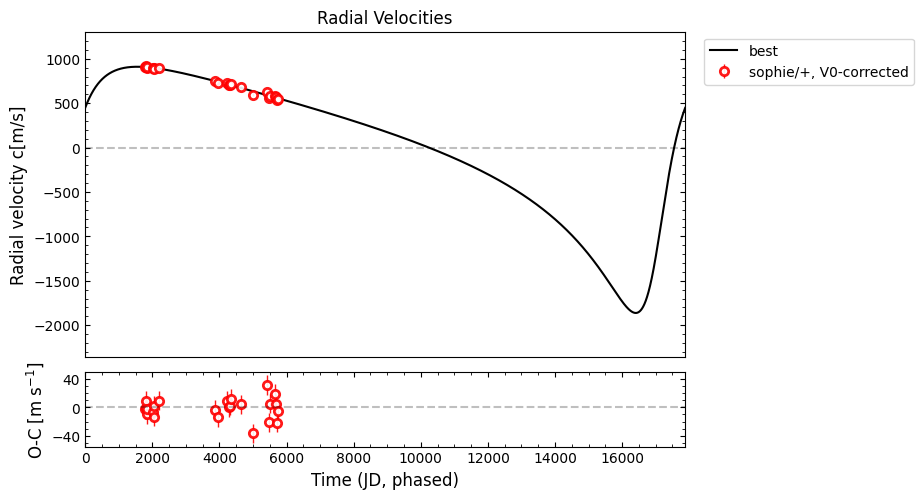}
        \end{subfigure}
        \begin{subfigure}[t]{1\textwidth}
        \centering
        \caption{Best solution compared to Gaia and Gaia-Hipparcos data}
        \includegraphics[width=0.24\linewidth]{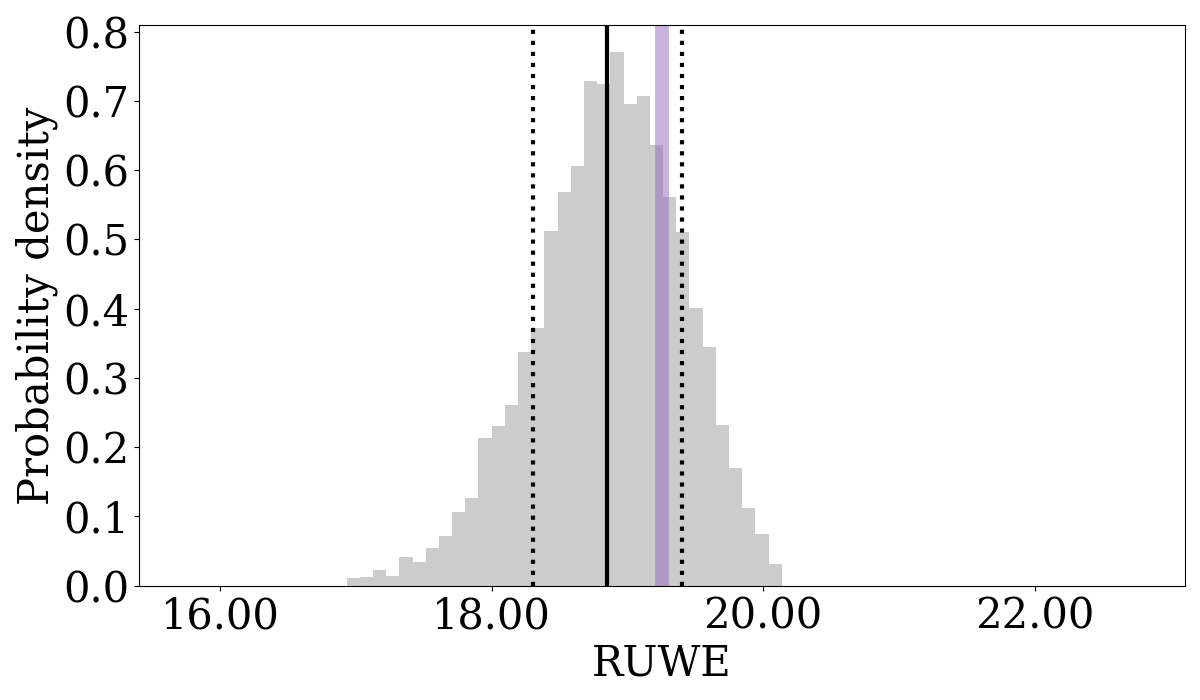}
        \includegraphics[width=0.24\linewidth]{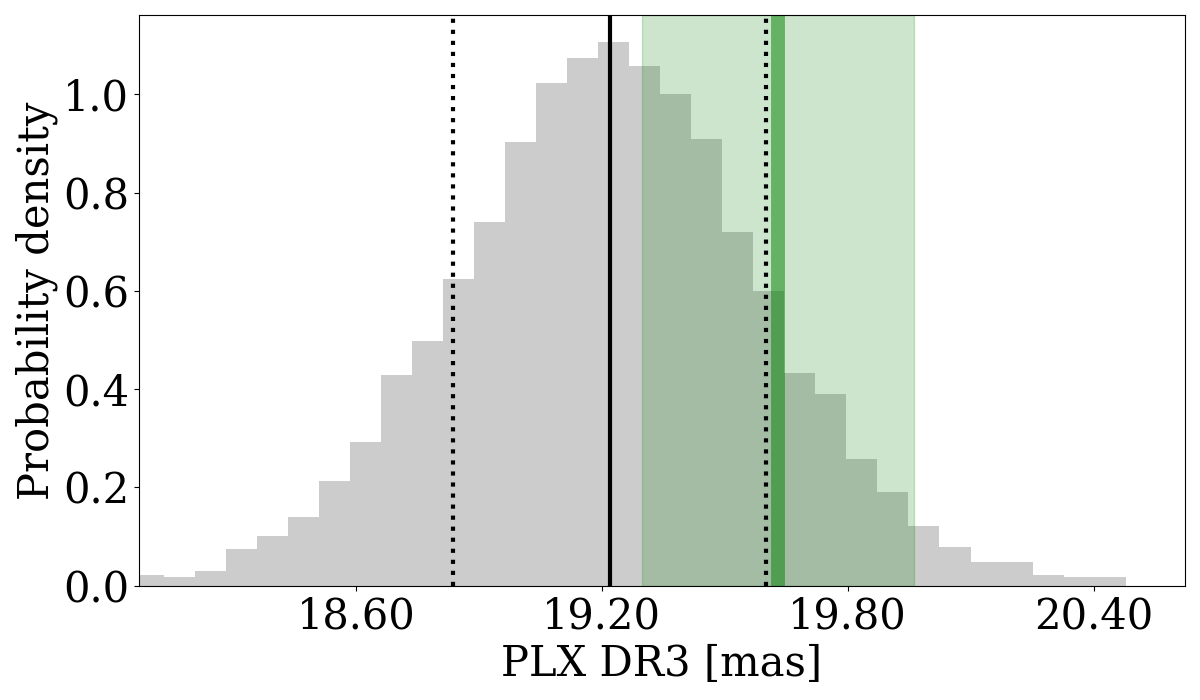}
        \includegraphics[width=0.24\linewidth]{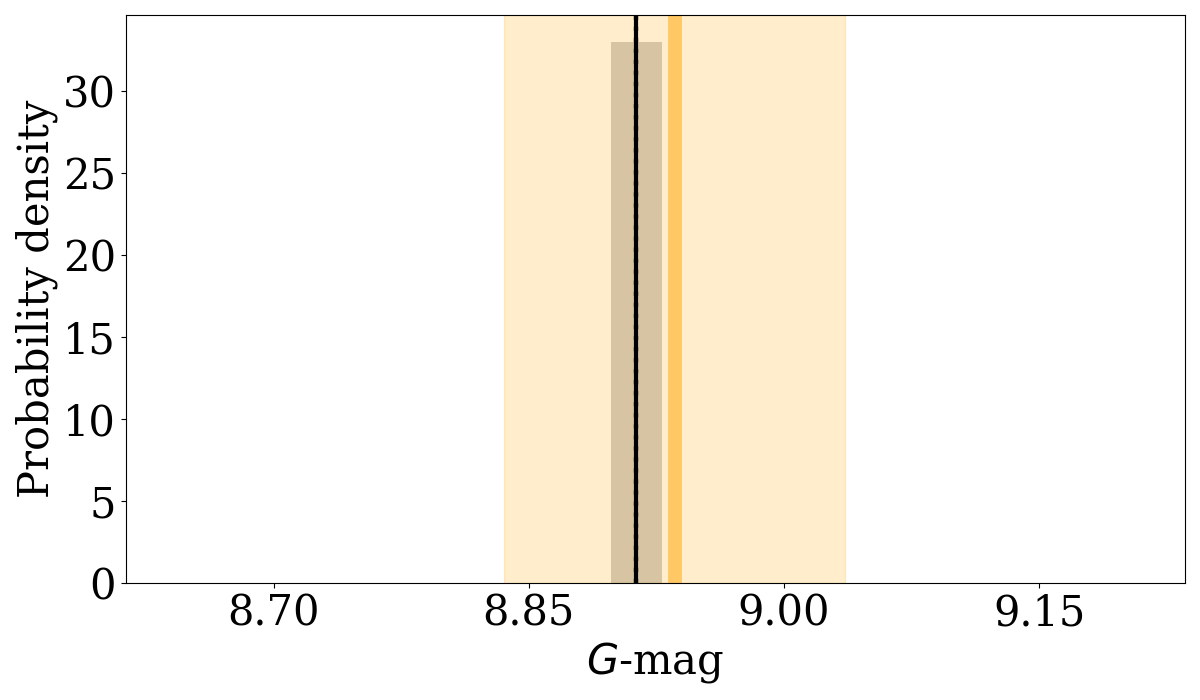}
        \includegraphics[width=0.24\linewidth]{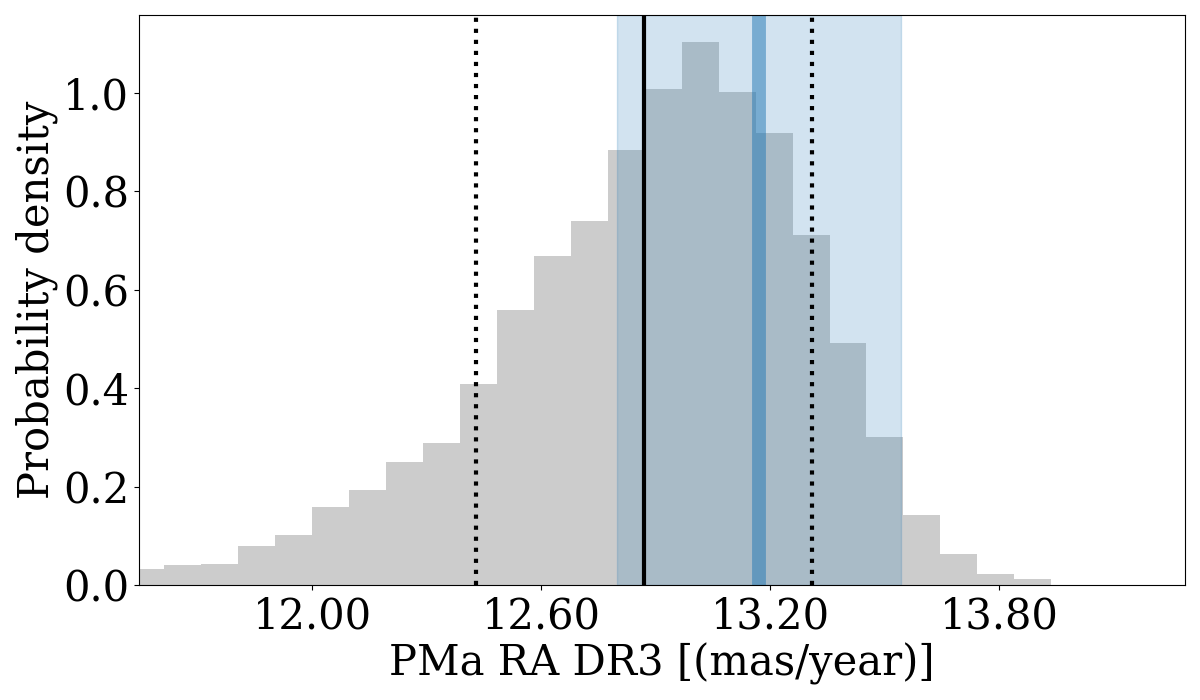}
        \includegraphics[width=0.24\linewidth]{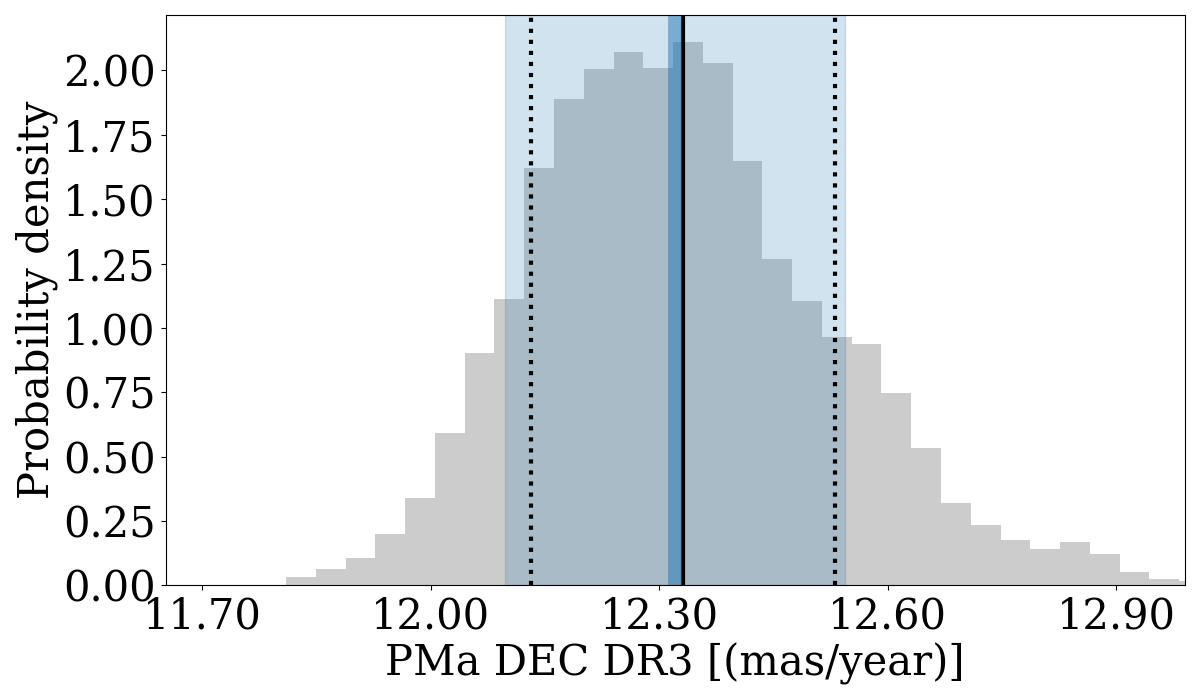}
        \includegraphics[width=0.24\linewidth]{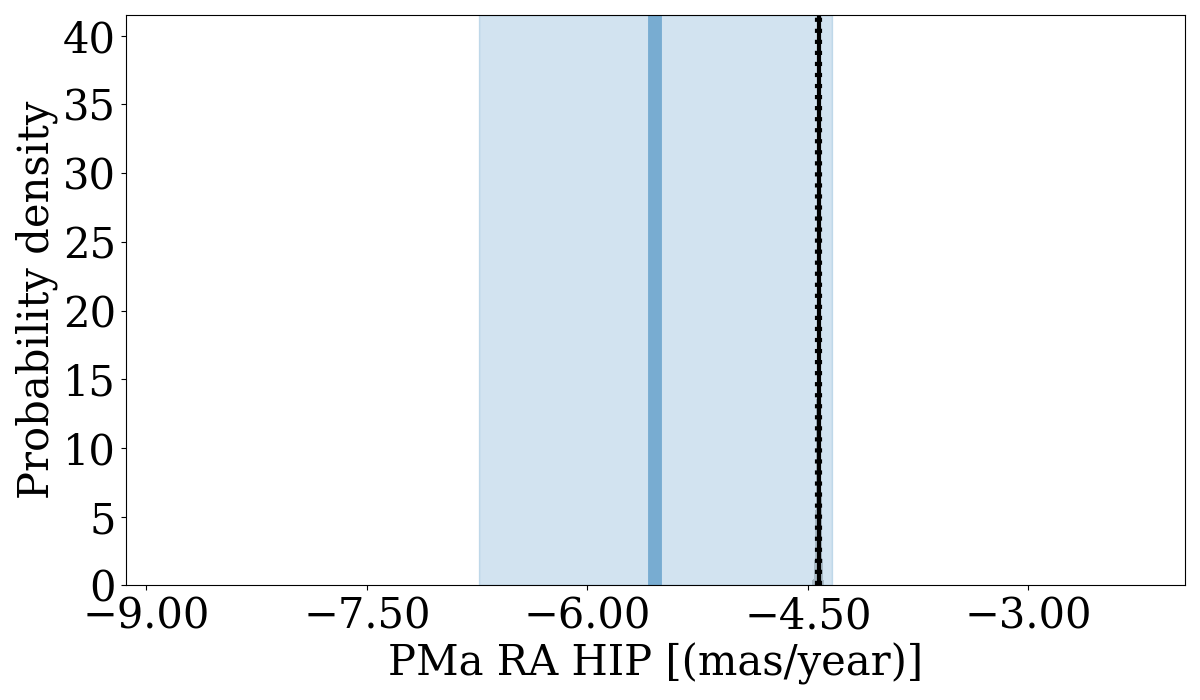}
        \includegraphics[width=0.24\linewidth]{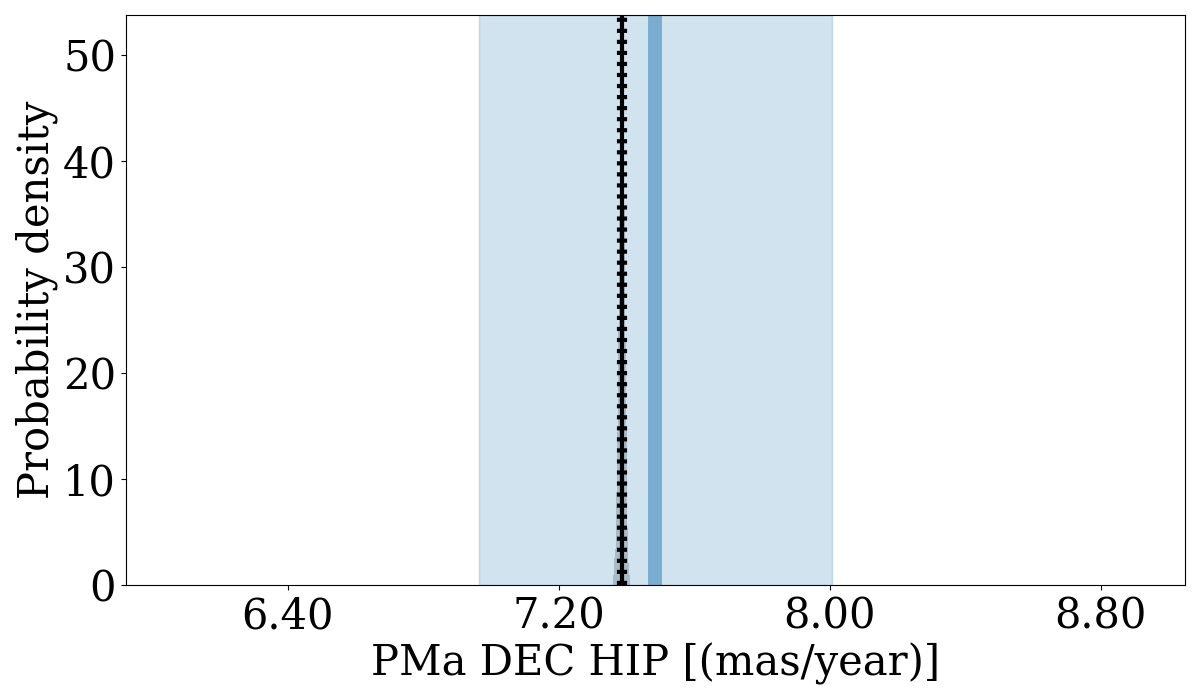}
        \end{subfigure}
	    \begin{subfigure}[t]{0.28\textwidth}
        \centering
        \caption{Top view of orbits}
        \includegraphics[width=1\linewidth,clip=true,trim=0 0 0 20]{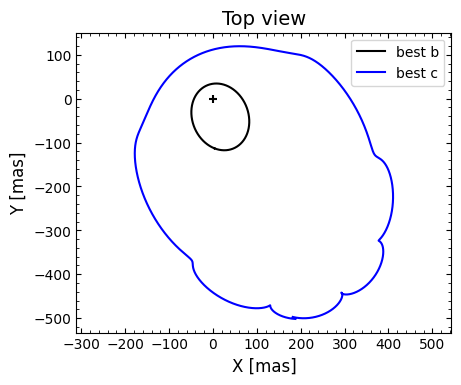}
        \end{subfigure}
        \begin{subfigure}[t]{0.60\textwidth}
        \centering
        \caption{Predicted photocenter observations: Hipparcos (red), Gaia (blue)}
        \includegraphics[height=0.35\textwidth,clip=true,trim=0 0 0 0]{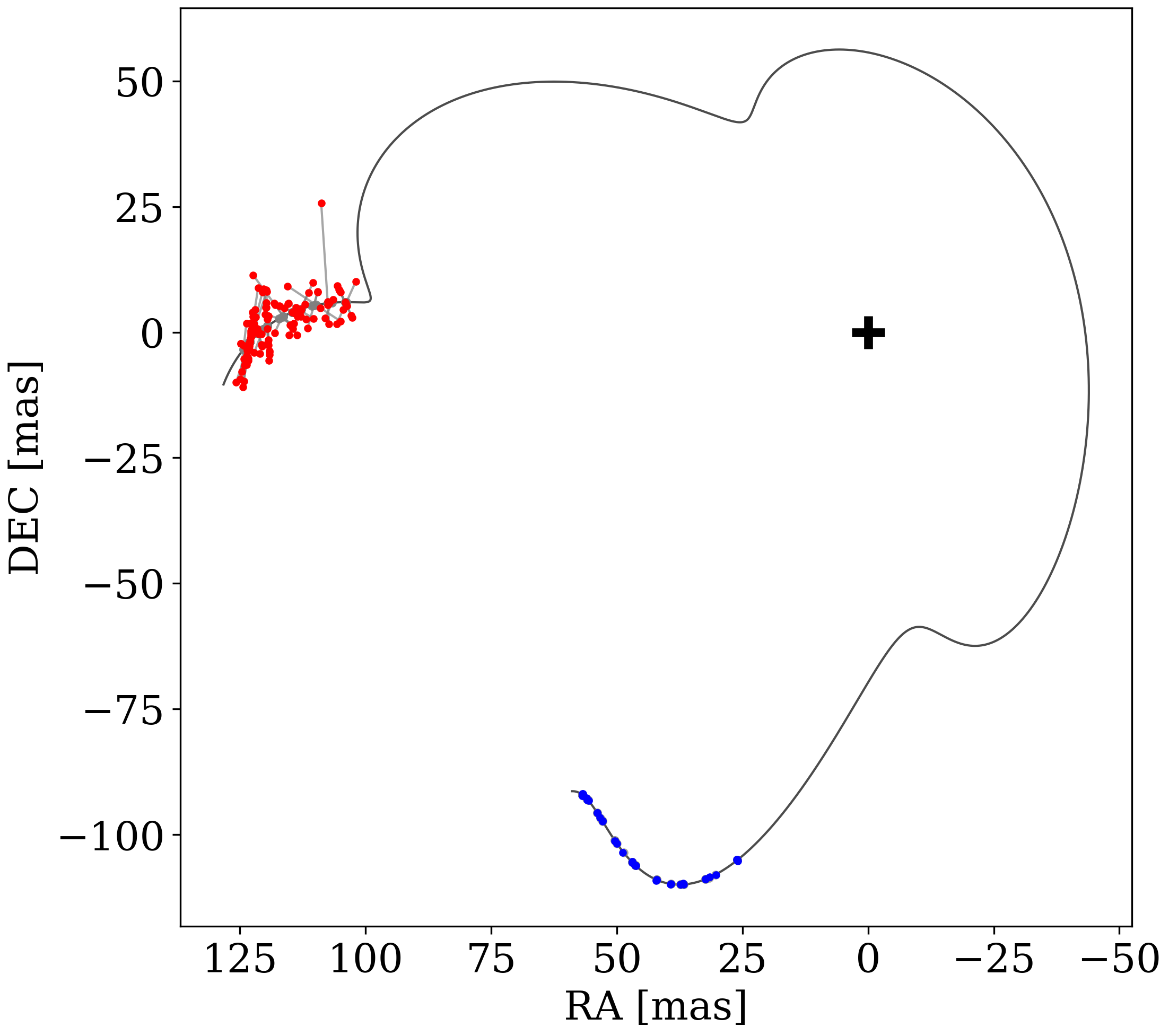}~~~
        \includegraphics[height=0.35\textwidth,clip=true,trim=0 0 0 0]{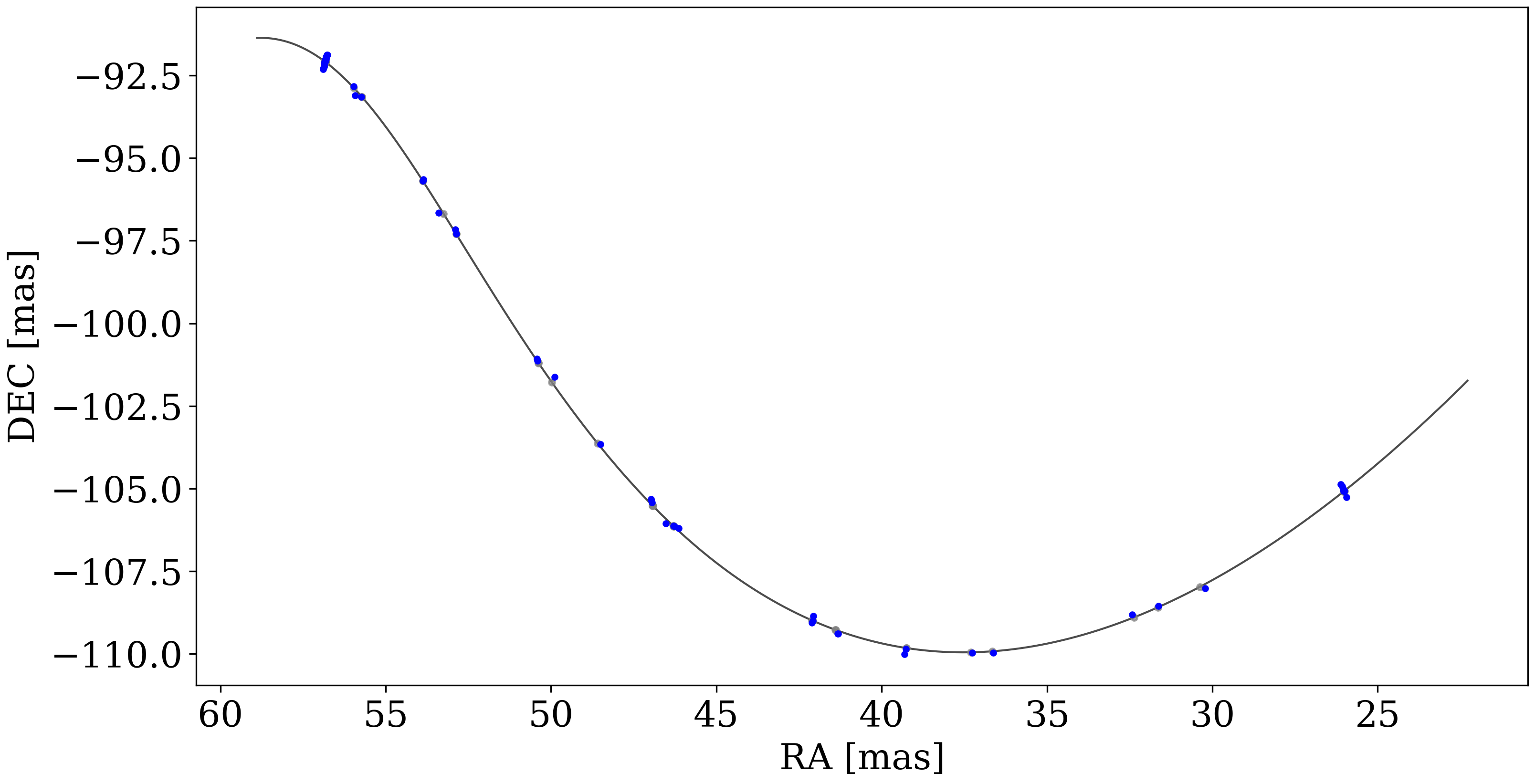}
        \end{subfigure}
        \caption{Solutions for HD115557 B and C, as in Fig.~\ref{fig:HD224016_2comp_mass_sma}. The MLE corresponds to $M_B=204$\,M$_{\rm J}$ at $P_B=6.87$\,year and $e_B=0.574$, as well as, $M_C=576$\,M$_{\rm J}$ at $P_C=49$\,yr and $e_C=0.62$. The best mass of the K-dwarf is 0.876\,M$_\odot$ with a best radius of 0.811\,R$_\odot$.}
        \label{fig:HD115557_2comp_mass_sma}
    \end{figure}

\begin{figure*}
    \includegraphics[width=1\textwidth,clip=true,trim=0 0 0 0]{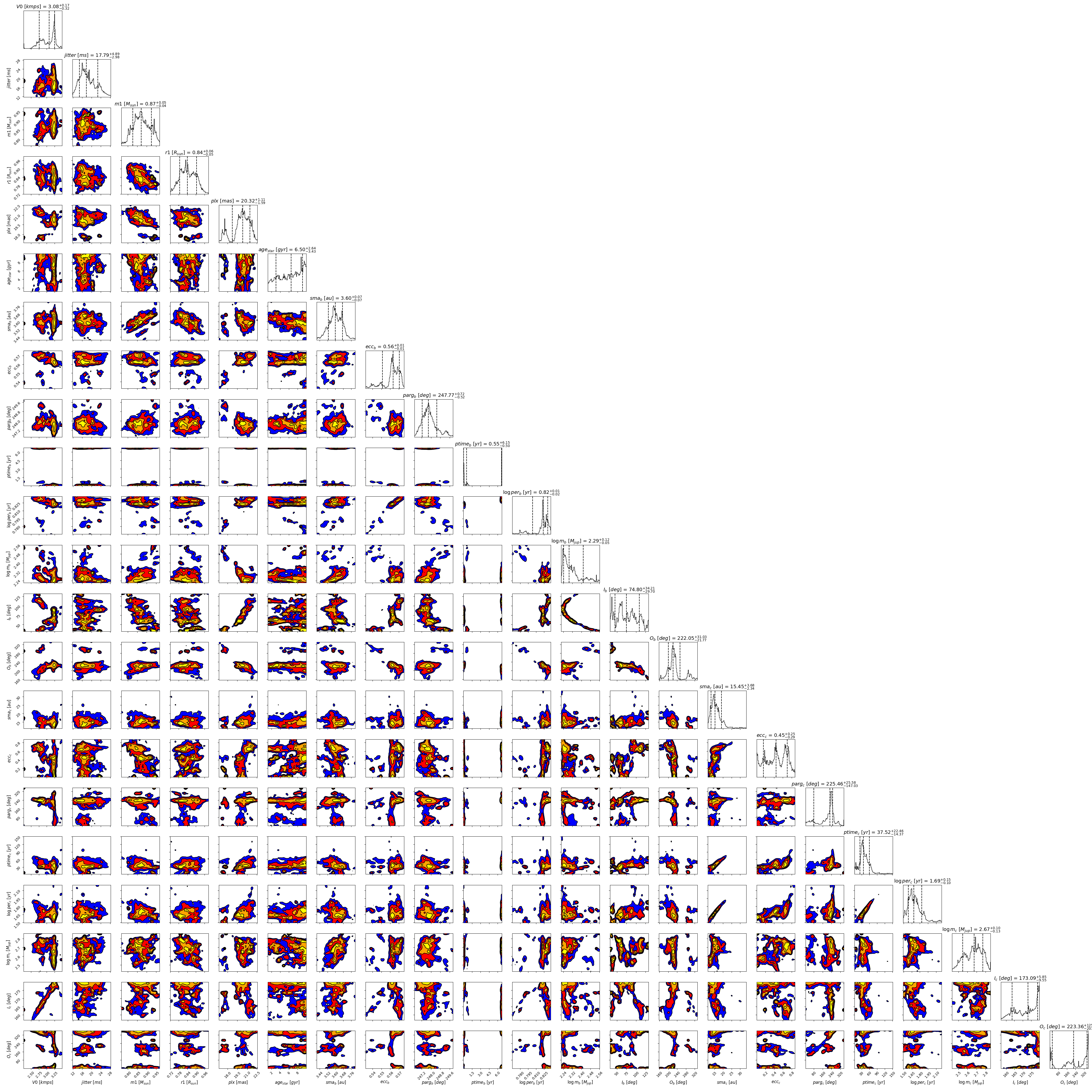}
    \caption{Corner plot of HD115557's posteriors with two orbiting companions.}
    \label{fig:HD115557_corner}
    \end{figure*}

We found an excellent agreement between model and data, leading to constrain a supplementary long-period stellar companion with a period $>$30\,yr. The mass-sma solutions for both components are shown in Fig.~\ref{fig:HD115557_2comp_mass_sma} and the corner plots shown in Fig.~\ref{fig:HD115557_corner}. Component B was confirmed at the period of 6.65$^{+0.10}_{-0.28}$\,yr, with an sma of $3.59\pm 0.7$\,au, a true mass of $205^{+66}_{-30}$\,M$_{\rm J}$, and an eccentricity of 0.56$\pm$0.01. The measured inclination $I_b=65^{+40}_{-20}$\,\!$^\circ$ implied a prograde orbit for B. 

    Component C was determined to have 2$\sigma$ confidence intervals on true mass within 290--670\,M$_{\rm J}$, on period $P_C$ within 30--130\,yrs, at sma within 12--29\,au, and a eccentricity of 0.02--0.83. The inclination within 160--180$^\circ$ implied a retrograde orbit for C. 
    
 Thus, we discovered another new triple system, HD115557, composed of three components all more massive than 150\,M$_{\rm J}$.

\newpage
\clearpage
\onecolumn
\section{Large tables}
\label{sec:large_tables}
\FloatBarrier
\thispagestyle{empty}

\begin{table*}[hbt]
\caption{\label{tab:pub}Published data and public non-SOPHIE data for 25 systems. For the published orbits, we compared the $M\sin i$ of their solutions to the $M\sin i$ derived hereafter for comparison. }
\centering
\begin{tabular}{l@{~~}c@{~~}c@{~~}c@{~~}c@{~~}c@{~~}|cc}
Name 		& Instruments 			&	Reference					& $N_\text{meas}$ 	&  $P_\text{pub}$ & 	$M\sin i\,_\text{pub} $   & $P_\text{here}$ &  $M\sin i \,_\text{here}$\\ 
				&	 							&									&	   (day) &							&	(M$_\text{J}$)		&	(day) & (M$_\text{J}$) \\
\hline
BD+031552	&	Coravel+Vues\tablefootmark{$a$}	&	\citet{Sperauskas2019}	&	19/2		&  875.4$\pm$1.7  &  145$\pm$10\tablefootmark{$c$}   & 879.9$\pm$0.3  &  113$\pm$4 \\     
BD+124499	&	Elodie				&	---						  	&	12		&	 &          &   &   \\ 
            &   Hires				&	\tablefootmark{$h$}\citet{Butler2017}	     	&	12		&	--- &   ---       &   &    \\ 
            &   Coravel\tablefootmark{$a$}				&	\citet{Halbwachs2018}		&	29		& 2173$\pm$36  &	85$\pm$6\tablefootmark{$d$}    & 2197.6$^{+0.9}_{-0.8}$  & 88$\pm$3\\ 
BD+345002	& 	Tillingast+Wyeth\tablefootmark{$a$}    &	\citet{Latham2002} 		&	5/73   	& 1756.0$\pm$7.1  &	153$\pm$3\tablefootmark{$e$}    & 1746.5$\pm$0.6  & 154$\pm$6\\
HD11638 	&	Elodie				&	---							&	14		&   &	      	&   &\\
HD12536 	&	Elodie				&	---							&	2		&   &	      	&   &\\
HD15851 	&	Elodie				&	---							&	5		&   &	      	&   &\\
HD16663 	&	Elodie				&	---							&	2		&   &	      	&   &\\
HD17820 	&	Elodie				&	---							&	1		&   &	      	&   &\\
HD35147 	&	Elodie				&	---							&	1		&   &	      	&   &\\
HD57625 	&	Elodie				&	---							&	1		&   &	      	&   &\\
HD77191  	&	Coravel\tablefootmark{$a$}   			&	\citet{Griffin2005}  		&	14		&  44.32$\pm$0.29 &	277$\pm$3\tablefootmark{$f$}     & 44.2340$\pm$0.0006  & 277$\pm$9 \\ 
HD94835 	&	Elodie				&	---							&	14		&   &	      	&   &\\
HD95516		&	Elodie				&	---							&	1		&   &	      	&   &\\
HD100069	&	Elodie				&	---							&	1		&   &	      	&   &\\
HD153915	&	Elodie				&	---							&	1		&   &	      	&   &\\
HD160216	&	Elodie				&	---							&	1		&   &	      	&   &\\
HD160933	&	Elodie				&	---							&   1		&   &	      &   &\\
HD182274	& 	Coravel+Hermes\tablefootmark{$a$}      &	\citet{Escorza2019}		&	19/11	&  8231$\pm$54 &	327$\pm$24\tablefootmark{$g$}      &  7705$^{+374}_{-345}$ &  438$\pm$40 \\
HD183162    & 	Elodie				&	---							&	1		&   &	      &   &\\
        	& 	Hires				&	\tablefootmark{$h$}\citet{Butler2017}        	&	6		& ---  &   ---      &   &\\
HD184979    & 	Elodie				&	---							&	1		&   &	      &   &\\
HD195872    & 	Elodie				&	---							&	1		&   &	      &   &\\
HD196218    & 	Elodie				&	---							&	1		&   &	      &   &\\
HD203473    & 	Elodie				&	---							&	2		&   &	      &   &\\
        	& 	Hires				&	\tablefootmark{$h$}\citet{Talor2019}         	&	21	    & ---  &    ---     &   &\\
HD220498    & 	Elodie				&	---							&	1		&   &	      &   &\\ 
\hline 
\end{tabular} 
\tablefoot{\\
\tablefoottext{$a$}{Data archived on the SB9 catalog (http://sb9.astro.ulb.ac.be).} \\
\tablefoottext{$b$}{Radial-velocity spectrometer of the Domininon Astrophysical Observatory in Victoria.} \\
\tablefoottext{$c$}{Using the mass-function $f(M)$ from ref. and a primary mass of 0.69\,$M_\odot$ (Table~\ref{tab:star_info_65}). A mass $>$0.2\,M$_\odot$ was published in the same ref.}\\
\tablefoottext{$d$}{$f(M)$ from ref. and a primary mass of 0.69\,$M_\odot$ (Table~\ref{tab:star_info_65}).}\\
\tablefoottext{$e$}{$f(M)$ from ref. and a primary mass of 0.82\,$M_\odot$ (Table~\ref{tab:star_info_65}).}\\
\tablefoottext{$f$}{$f(M)$ from ref. and a primary mass of 0.97\,$M_\odot$ (Table~\ref{tab:star_info_65}).}\\
\tablefoottext{$g$}{$f(M)$ from ref. and a primary mass of 1.16\,$M_\odot$ (Table~\ref{tab:star_info_65}).} \\
\tablefoottext{$h$}{In \citet{Butler2017} and the corrigendum in \citet{Talor2019}, some data were published but no orbit and companion mass were explicitely derived.}
}
\end{table*}

\begin{table}[hbt]
\caption{\label{tab:main_info_65}Main informations on the 65 selected targets.}
\centering
\resizebox*{!}{0.85\textheight}{%
\begin{tabular}{cccccccccccc}
name & RA\tablefootmark{$a$} & DEC\tablefootmark{$a$} & $B$\tablefootmark{$a$} & $V$\tablefootmark{$a$} & $G$\tablefootmark{$a$} & $B-V$ & PLX$^{a}$ & SP\_TYPE\tablefootmark{$a$} & RV timespan\tablefootmark{$b$} & $N_{\rm RV}$\tablefootmark{$b$} & $N_{\rm SOPHIE+}/N_{\rm SOPHIE}$\tablefootmark{$b$} \\
     &    &     &     &     &     &       &(mas)&          & (day)       &           &                                  \\
\hline
BD+031552 & 07:07:09.3248 & +03:26:46.604 & 11.11 & 9.84 & 9.30 & 1.27 & 36.39$\pm$0.45 & K5V & 3507 & 13 & 13/0 \\
BD+124499 & 20:55:07.4692 & +13:10:42.480 & 9.87 & 8.82 & 8.44 & 1.05 & 42.37$\pm$0.10 & K4V & 4124 & 13 & 9/4 \\
BD+141353 & 06:36:33.3374 & +13:59:45.410 & 10.30 & 9.42 & 9.17 & 0.88 & 20.83$\pm$0.09 & K2 & 3582 & 9 & 9/0 \\
BD+183265 & 16:54:24.6647 & +18:44:36.463 & 9.23 & 8.52 & 8.35 & 0.71 & 24.81$\pm$0.08 & K0 & 4895 & 34 & 24/10 \\
BD+190641 & 04:00:39.7010 & +20:22:48.770 & 9.36 & 8.66 & 8.49 & 0.70 & 14.80$\pm$0.15 & G4V & 5024 & 15 & 9/6 \\
BD+304633 & 22:12:05.9858 & +31:33:34.370 & 11.33 & 10.16 & 9.73 & 1.17 & 24.34$\pm$0.01 & K5V & 3098 & 28 & 28/0 \\
\hline
\end{tabular}}
\tablefoot{\\
\tablefoottext{$a$}{Downloaded from CDS/Simbad. The  $V$ and $B$ magnitude when missing on Simbad were retrieved from the Hipparcos database (Johnson-$V$, $B$).} \\
\tablefoottext{$b$}{Determined from our SOPHIE survey }
}
\end{table}

\begin{table}
\caption{\label{tab:star_info_65}Stellar spectroscopic data analysis of the primary stars in the 65 studied systems.}
\centering
\resizebox*{!}{0.95\textheight}{%
\begin{tabular}{lcccccccc}
Name & $T_{\rm eff}$ & $\log g$ & $v_{\rm turb}$ & [Fe/H] & $N_{\rm lines}$(FeI) & $N_{\rm lines}$(FeII) & $M_{\rm Torres}$ & $R_{\rm Torres}$ \\
     &   (K)         &           & (km\,s$^{-1}$) &        &                      &                   &   (M$_\odot$)   &   (R$_\odot$) \\ 
\hline
BD-004475 & 5092$\pm$71 & 4.45$\pm$0.04 & 0.39$\pm$0.14 & -0.14$\pm$0.05 & 98 & 8 & 0.77$\pm$0.01 & 0.86$\pm$0.03 \\
BD+031552 & 4756$\pm$139 & 4.83$\pm$0.09 & 1.12$\pm$0.20 & -0.27$\pm$0.06 & 85 & 5 & 0.69$\pm$0.02 & 0.49$\pm$0.02 \\
BD+124499 & 4655$\pm$98 & 4.57$\pm$0.06 & 0.66$\pm$0.21 & -0.21$\pm$0.05 & 104 & 12 & 0.69$\pm$0.01 & 0.66$\pm$0.02 \\
BD+141353 & 5017$\pm$91 & 4.48$\pm$0.05 & 0.37$\pm$0.24 & -0.04$\pm$0.06 & 87 & 7 & 0.77$\pm$0.01 & 0.88$\pm$0.03 \\
BD+183265 & 5458$\pm$62 & 4.49$\pm$0.03 & 0.51$\pm$0.05 & -0.38$\pm$0.04 & 226 & 30 & 0.80$\pm$0.01 & 0.88$\pm$0.03 \\
BD+190641 & 5649$\pm$65 & 4.27$\pm$0.03 & 1.01$\pm$0.04 & 0.05$\pm$0.04 & 249 & 31 & 1.00$\pm$0.02 & 1.30$\pm$0.04 \\
\hline
\end{tabular}}
\end{table}

\begin{table*}
\caption{\label{tab:activity}Summary table of stellar activity indicators and Spearman correlation coefficients between these indicators and the raw radial velocities. The correlation coefficients were only calculated when the dataset contained $\geq$ 5 valid points, that is, not outliers, not with flux SNR too small, and with both an RV and an indicator value.}
\resizebox{1.\linewidth}{!}{%
\begin{tabular}{lccccccccccccccccc}
Name & $\Delta v_r$ & $\log R'_{\rm HK}$ & $\sigma_{\rm rhk}$ & $S_{H\alpha}$ & $\sigma_{h\alpha}$ & ${\rm BIS}$ & $\sigma_{\rm bis}$ & ${\rm FWHM}$ & $\sigma_{\rm fwhm}$ & $R_{s,{\rm rhk},{\rm RV}}$ & $p_{{\rm rhk},{\rm RV}}$ & $R_{s,{\rm h}\alpha,{\rm RV}}$ & $p_{{\rm h}\alpha,{\rm RV}}$ & $R_{s,{\rm bis},{\rm RV}}$ & $p_{{\rm bis},{\rm RV}}$ & $R_{s,{\rm fwhm},{\rm RV}}$ & $p_{{\rm fwhm},{\rm RV}}$ \\
 & $\mathrm{km\,s^{-1}}$ & $\mathrm{}$ & $\mathrm{}$ & $\mathrm{}$ & $\mathrm{}$ & $\mathrm{m\,s^{-1}}$ & $\mathrm{m\,s^{-1}}$ & $\mathrm{km\,s^{-1}}$ & $\mathrm{km\,s^{-1}}$ &  &  &  &  &  &  &  &  \\
 \hline
\multicolumn{18}{l}{\bf Higher-significance $p\leq 0.001$} \\
BD+190641 & 2.704 & -4.464 & 0.026 & 0.154 & 0.001 & -34.200 & 14.781 & 8.313 & 0.037 &  &  & 0.239 & 1.87\,$\times 10^{-1}$ & -0.918 & 3.21\,$\times 10^{-4}$ & 0.736 & 3.09\,$\times 10^{-3}$ \\
BD+393362 & 3.024 & -4.686 & 0.022 & 0.133 & 0.001 & 13.885 & 2.972 & 7.673 & 0.004 & 0.142 & 2.68\,$\times 10^{-1}$ & 0.119 & 2.61\,$\times 10^{-1}$ & -0.674 & 3.67\,$\times 10^{-4}$ & -0.190 & 1.73\,$\times 10^{-1}$ \\
BD+483755 & 4.431 & -4.801 & 0.034 & 0.137 & 0.002 & -54.067 & 8.904 & 7.207 & 0.021 &  &  & 0.707 & 4.24\,$\times 10^{-3}$ & -0.868 & 5.86\,$\times 10^{-4}$ & 0.392 & 7.21\,$\times 10^{-2}$ \\
BD+700503 & 0.175 & -4.684 & 0.021 & 0.141 & 0.000 & 12.340 & 1.459 & 7.151 & 0.005 &  &  & 0.417 & 3.06\,$\times 10^{-5}$ & -0.018 & 4.34\,$\times 10^{-1}$ & 0.241 & 9.89\,$\times 10^{-3}$ \\
HD14070 & 4.213 & -4.562 & 0.023 & 0.155 & 0.001 & 12.926 & 9.729 & 6.993 & 0.014 &  &  & -0.520 & 3.85\,$\times 10^{-3}$ & -0.889 & 3.54\,$\times 10^{-6}$ & -0.067 & 3.64\,$\times 10^{-1}$ \\
\hline
\end{tabular}%
}
\tablefoot{\\
\tablefoottext{$a$}{Only data points with SNR$>$10 in the first order were used. }\\
}
\end{table*}

\begin{landscape}
\begingroup
\small
\setlength{\tabcolsep}{10pt}
\renewcommand{\arraystretch}{1.5}
\begin{longtable}{@{}lcccccccc@{}}
\caption{\label{tab:solutions}Keplerian orbit parameters derived from the RV in Section~\ref{sec:RVs} for the 65 studied systems, assuming a single companion solution.The solutions were classified by the mass regime (planet, BD, VLMS, or star) of their $M\sin i$ values. Within each class, the systems are ordered alphanumerically.}\\
Name & $P$ & $e$ & $\omega$ & $T_p$ & $K$ & $M\sin i$ & $a$ & $a_\star\sin i$  \\
  & (day) &  & ($^\circ$) & (BJD-24,000,000.5) & (m\,s$^{-1}$) & (M$_{\rm J}$) & (au) & (10$^{-3}$\,au) \\
\hline
\endfirsthead
\caption{Continued.}\\
Name & $P$ & $e$ & $\omega$ & $T_p$ & $K$ & $M\sin i$ & $a$ & $a_\star\sin i$  \\
  & (day) &  & ($^\circ$) & (BJD-24,000,000.5) & (m\,s$^{-1}$) & (M$_{\rm J}$) & (au) & (10$^{-3}$\,au) \\
\hline
\endhead
\hline
\endfoot
\hline
\hline
\multicolumn{9}{@{}c@{}}{%
    \makebox[0pt][c]{%
        \parbox{0.95\linewidth}{%
            \footnotesize
            \textit{Notes.}\par
            $^{(\star)}$ RV multiplanet systems re-analysed 
            with multiple companions (see Sections~6.3 
            and A.5).\par
            $^{(\dagger)}$ Solutions obtained from RV measurements 
            possibly contaminated by a blended SB2 component, 
            as suggested by correlations between RV and FWHM 
            or bisector span (see Table~\ref{tab:activity}). 
            Their RV semi-amplitudes and $M\sin i$ values 
            could be underestimated.
        }%
    }%
}\\
\endlastfoot
\multicolumn{9}{l}{\bf Planet candidates: $M\sin i < 13.6$\,M$_{\rm J}$} \\
BD+304633 & 3998$^{+1087}_{-419}$               & 0.69$^{+0.12}_{-0.19}$          & -4.65$^{+3.98}_{-5.16}$      & 62028$^{+1120}_{-461}$           & 272$^{+265}_{-116}$        & 12.52$^{+7.65}_{-4.40}$  & 4.39$^{+0.76}_{-0.33}$       & 81.9$^{+51.0}_{-33.5}$        \\
BD+700503 & 4033$^{+200}_{-149}$                & 0.375$^{+0.014}_{-0.014}$       & 102.14$^{+4.11}_{-3.75}$     & 61203$^{+214}_{-162}$            & 95.39$^{+3.03}_{-2.48}$    & 5.97$^{+0.34}_{-0.30}$   & 4.62$^{+0.17}_{-0.14}$       & 32.76$^{+2.64}_{-1.86}$       \\
HD17820   & 2098.6$^{+19.3}_{-15.6}$            & 0.445$^{+0.047}_{-0.043}$       & 158.22$^{+7.48}_{-6.90}$     & 60114.3$^{+42.5}_{-34.7}$        & 67.87$^{+6.02}_{-4.69}$    & 3.53$^{+0.26}_{-0.24}$   & 3.080$^{+0.055}_{-0.055}$    & 11.76$^{+0.73}_{-0.64}$       \\
HD57625   & 4946.7$^{+65.7}_{-66.2}$            & 0.558$^{+0.015}_{-0.015}$       & -8.36$^{+1.85}_{-1.86}$      & 58798.6$^{+18.2}_{-18.8}$        & 79.22$^{+2.34}_{-2.29}$    & 5.77$^{+0.24}_{-0.24}$   & 5.82$^{+0.11}_{-0.11}$       & 29.90$^{+0.82}_{-0.82}$       \\
\tablefootmark{$\star$}HD224016  & 795.17$^{+1.83}_{-2.50}$            & 0.665$^{+0.020}_{-0.022}$       & -128.38$^{+2.96}_{-2.98}$    & 59564.32$^{+2.40}_{-2.83}$       & 87.81$^{+2.31}_{-2.31}$    & 3.03$^{+0.14}_{-0.14}$   & 1.691$^{+0.028}_{-0.029}$    & 4.79$^{+0.15}_{-0.15}$        \\
\hline 
\multicolumn{9}{l}{\bf Brown-dwarf candidates: $13.6 < M\sin i < 90$\,M$_{\rm J}$} \\
BD-004475 & 723.50$^{+0.93}_{-0.94}$            & 0.3825$^{+0.0080}_{-0.0081}$    & -94.38$^{+2.49}_{-2.48}$     & 58080.13$^{+3.02}_{-3.03}$       & 740.2$^{+14.1}_{-13.2}$    & 25.40$^{+0.97}_{-0.98}$  & 1.461$^{+0.024}_{-0.024}$    & 45.48$^{+0.89}_{-0.82}$       \\
\end{longtable}
\endgroup
\end{landscape}

\begin{landscape}
\begingroup
\small
\setlength{\tabcolsep}{10pt}
\renewcommand{\arraystretch}{1.5}
\begin{longtable}{lcccccccc}
\caption{\label{tab:star_offsets}Radial velocities offsets of the 65 studied systems as measured with different instruments. Those with a drift-like solution only have their offset undetermined, because the full orbit is not covered and the actual semi-amplitude is possibly underestimated.} \\
Name & $\gamma_{\rm SOPHIE+}$ & $\gamma_{\rm SOPHIE}$ & $\gamma_{\rm Elodie}$ & $\gamma_{\rm Coravel}$ & $\gamma_{\rm Hires}$ & $\gamma_{\rm Hermes}$ & $\gamma_{\rm Tillingast}$ & $\gamma_{\rm Wyeth}$ \\
  & (km\,s$^{-1}$) & (km\,s$^{-1}$) & (km\,s$^{-1}$) & (km\,s$^{-1}$) & (km\,s$^{-1}$) & (km\,s$^{-1}$) & (km\,s$^{-1}$) & (km\,s$^{-1}$) \\
   & $\sigma_{\rm O-C, SOPHIE+}$ & $\sigma_{\rm O-C, SOPHIE}$ & $\sigma_{\rm O-C, Elodie}$ & $\sigma_{\rm O-C, Coravel}$ & $\sigma_{\rm O-C, Hires}$ & $\sigma_{\rm O-C, Hermes}$ & $\sigma_{\rm O-C, Tillingast}$ & $\sigma_{\rm O-C, Wyeth}$ \\
  & (m\,s$^{-1}$) & (m\,s$^{-1}$) & (m\,s$^{-1}$) & (m\,s$^{-1}$) & (m\,s$^{-1}$) & (m\,s$^{-1}$) & (m\,s$^{-1}$) & (m\,s$^{-1}$) \\
\hline
\endfirsthead
\caption{Continued.}\\
Name & $\gamma_{\rm SOPHIE+}$ & $\gamma_{\rm SOPHIE}$ & $\gamma_{\rm Elodie}$ & $\gamma_{\rm Coravel}$ & $\gamma_{\rm Hires}$ & $\gamma_{\rm Hermes}$ & $\gamma_{\rm Tillingast}$ & $\gamma_{\rm Wyeth}$ \\
  & (km\,s$^{-1}$) & (km\,s$^{-1}$) & (km\,s$^{-1}$) & (km\,s$^{-1}$) & (km\,s$^{-1}$) & (km\,s$^{-1}$) & (km\,s$^{-1}$) & (km\,s$^{-1}$) \\
   & $\sigma_{\rm O-C, SOPHIE+}$ & $\sigma_{\rm O-C, SOPHIE}$ & $\sigma_{\rm O-C, Elodie}$ & $\sigma_{\rm O-C, Coravel}$ & $\sigma_{\rm O-C, Hires}$ & $\sigma_{\rm O-C, Hermes}$ & $\sigma_{\rm O-C, Tillingast}$ & $\sigma_{\rm O-C, Wyeth}$ \\
  & (m\,s$^{-1}$) & (m\,s$^{-1}$) & (m\,s$^{-1}$) & (m\,s$^{-1}$) & (m\,s$^{-1}$) & (m\,s$^{-1}$) & (m\,s$^{-1}$) & (m\,s$^{-1}$) \\
\hline
\endhead
\hline
\endfoot
\hline
\hline
\multicolumn{9}{@{}c@{}}{%
    \makebox[0pt][c]{%
        \parbox{0.95\linewidth}{%
            \footnotesize
            \textit{Notes.}\par
            $^{(\star)}$ Without sufficient SOPHIE observations taken before 2011, the offset between SOPHIE and SOPHIE+ was fixed to 0.
        }%
    }%
}\\
\endlastfoot
BD-004475 & 23.596$^{+0.016}_{-0.015}$     & 23.607$^{+0.026}_{-0.026}$     &                                &                          &                               &                          &                             &                          \\
          & 10.92                          & 11.51                          &                                &                          &                               &                          &                             &                          \\
BD+031552 & -15.880$^{+0.030}_{-0.028}$    &                                &                                & -16.09$^{+0.28}_{-0.28}$ &                               &                          &                             &                          \\
          & 30.47                          &                                &                                & 672.39                   &                               &                          &                             &                          \\
BD+124499 & -41.3614$^{+0.0033}_{-0.0034}$ & -41.376$^{+0.011}_{-0.011}$    & -41.5011$^{+0.0092}_{-0.0094}$ & -41.66$^{+0.15}_{-0.15}$ & -1.9419$^{+0.0030}_{-0.0030}$ &                          &                             &                          \\
          & 6.41                           & 14.52                          & 14.69                          & 254.83                   & 7.02                          &                          &                             &                          \\
BD+141353 & -42.6430$^{+0.0042}_{-0.0045}$ &                                &                                &                          &                               &                          &                             &                          \\
\end{longtable}
\endgroup
\end{landscape}

\newpage
\thispagestyle{empty}
\begin{landscape}
\begin{table}[hbt]
\caption{\label{tab:pmexdata}Table of parameters collected from Simbad, Gaia DR3 and Hipparcos catalogs and used with GaiaPMEX for the systems discussed in Section~\ref{sec:individual}}
\centering
\resizebox*{!}{0.9\textheight}{%
\begin{tabular}{lcccccccccccc}
\multicolumn{1}{l}{Parameters}                       & \multicolumn{1}{l}{Units} & \multicolumn{11}{c}{Targets}                                                                                                                                                                                                                                                       \\
\hline
Target name                                          &                        & BD-004475                    & BD+124499                    & BD+304633                    & BD+700503                    & HD17820                    & HD26421                     & HD57625                     & HD160216                     & HD203473                     & HD220498                     & HD224016                     \\
\hline 
\multicolumn{13}{l}{\textbf{Aliases}} \\

HIP ID                                               &                        & HIP 114458                   & HIP 103256                   & HIP 109601                   & HIP 40615                    & HIP 13366                  & HIP 19631                   & HIP 36014                   & HIP 86229                    & HIP 105521                   & HIP 115489                   & HIP 117870                   \\
Gaia DR3 \#                                          &                        & 2651390587219807744 & 1758463038092175232 & 1898472649751867264 & 1097540345162934400 & 28239998382321152 & 225769255180347264 & 989016898234332416 & 4600563981573844096 & 1738397638078725248 & 1992419321278037760 & 2867224032558303744 \\
\hline 
\multicolumn{13}{l}{\textbf{Main parameters}} \\
\hline
\end{tabular}}
\end{table}
\end{landscape}

\begin{landscape}
\begin{table}[hbt]
    \centering
    \caption{Results of the MCMC run combining the RV priors from Table~\ref{tab:main_info_65} and Gaia--Hipparcos astrometry for the candidates with $M\sin i<150$M$_{\rm J}$. We indicate the median Z-scores for $K$, PMa, \texttt{ruwe} and $\varpi$. The other model parameters $P$, $e$, $T_p$, $\omega$, $M_\star$ follow the narrow prior distributions defined in Table~\ref{tab:priors} and are not showed, their median Z-scores are $\sim$0. We always show the best fit between prograde and retrograde inclinations unless both are equivalently good fit.}
    \label{tab:mcmc_results}
    \resizebox*{25cm}{!}{%
\begin{tabular}{lcc|l|ccc|ccc|ccc|ccc|cccccc}
        star & $M\sin i$ (M$_{\rm J}$)  & $P$ (yr)  & type  & \multicolumn{3}{c|}{$M_b$ (M$_{\rm J}$)} & \multicolumn{3}{c|}{$I$ ($^\circ$)} & \multicolumn{3}{c|}{$\Omega$ ($^\circ$)} & \multicolumn{3}{c|}{$\varpi$ (mas)} & $Z_{\rm ruwe}$ & $Z_{\rm PMa, RA}$ & $Z_{\rm PMa, Dec}$ & $Z_{\varpi}$ & $Z_{G}$ & $Z_{K}$ \\
           &       &    &    & median & $\sigma_{\rm C.I. inf}$ & $\sigma_{\rm C.I. sup}$        & median & $\sigma_{\rm C.I. inf}$ & $\sigma_{\rm C.I. sup}$     & median & $\sigma_{\rm C.I. inf}$ & $\sigma_{\rm C.I. sup}$ & median & $\sigma_{\rm C.I. inf}$ & $\sigma_{\rm C.I. sup}$  \\
             & (M$_{\rm J}$) & (yr)  &   & (M$_{\rm J}$)& (M$_{\rm J}$)& (M$_{\rm J}$) & ($^\circ$) & ($^\circ$) & ($^\circ$) & ($^\circ$) & ($^\circ$) & ($^\circ$) & (mas) & (mas) & (mas)   \\
        \hline
\multicolumn{22}{l}{\bf Confirmed or candidate planets} \\
BD+304633                                                                                                                                                            & 12.52                   & 12.7          & edge-on    & 14.4          & 3.8                     & 5.5                     & 77         & 47                      & 55                      & 349        & 151                     & 120                     & 24.335 & 0.062                   & 0.062                   & -0.95          & 0.1               & -0.3               & 0.01         & -0.2    & 0.74    \\
\hline
\end{tabular} }
\end{table}
\end{landscape}

\clearpage
\section{Large figures}
 \label{sec:large_figures}
 \subsection{Radial velocity observations and single-companion models}
 \FloatBarrier
 \enlargethispage{5\baselineskip}
    \thispagestyle{empty}
 \begin{center}
    \captionof{figure}{\label{fig:rvplots}Best RV orbital models compared to the RV data for the 65 targets studied in this work, plotted with respect to time (left figure) and phase (right figure) for each target. We used different colors of symbols for the diverse instruments. Symbol colours are assigned sequentially (red, blue, orange, pink, and purple) to the available instruments, considered in the following order: SOPHIE+, SOPHIE, ELODIE, HIRES, and CORAVEL, skipping any instrument not used.}  
    \includegraphics[width=170.6mm]{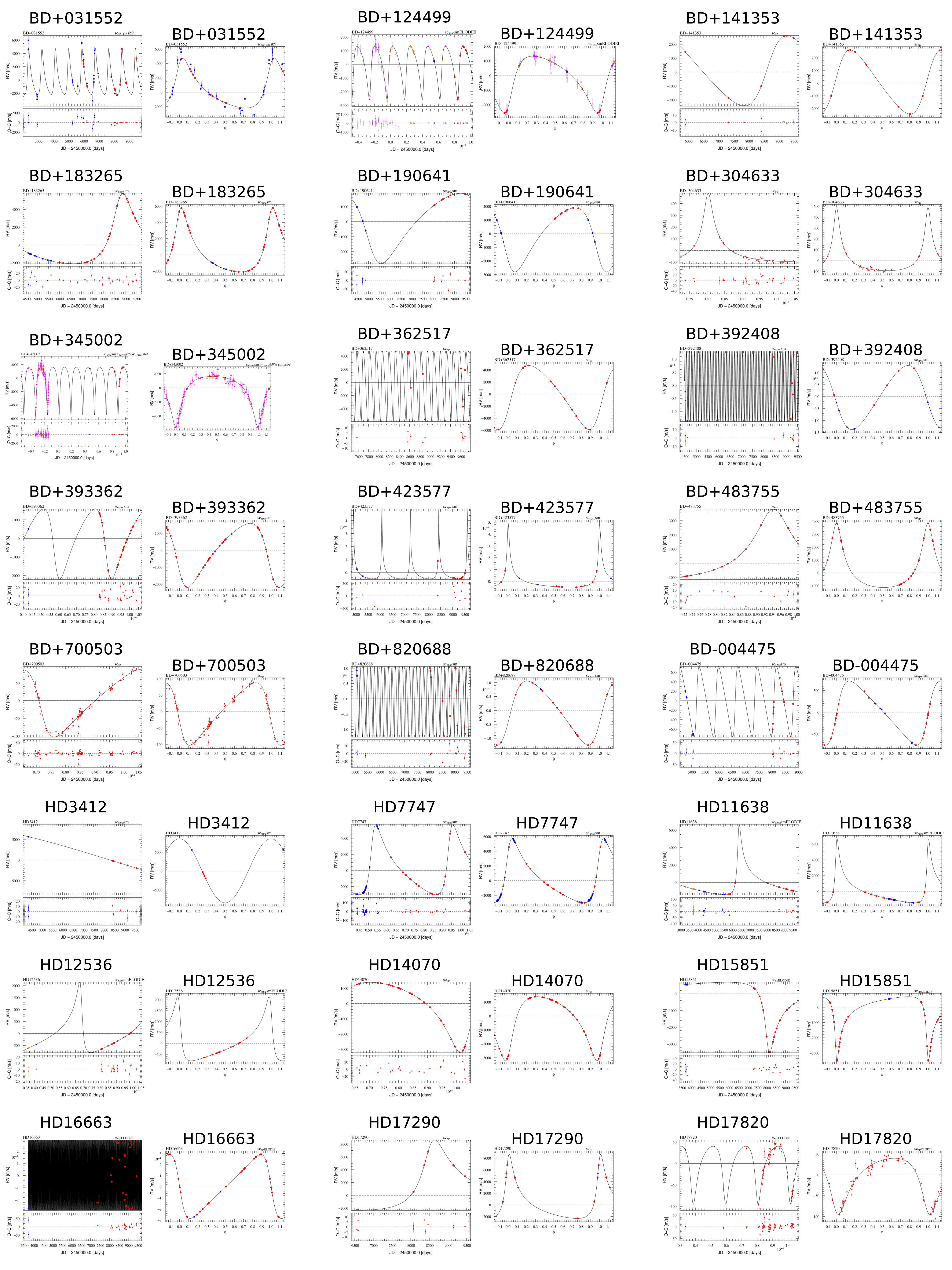}
    \newpage
\end{center}
 \enlargethispage{5\baselineskip}

\begin{figure}[h!t]
\ContinuedFloat
    \thispagestyle{empty}
    \centering
    \caption{Continued.}
    \includegraphics[width=178.6mm]{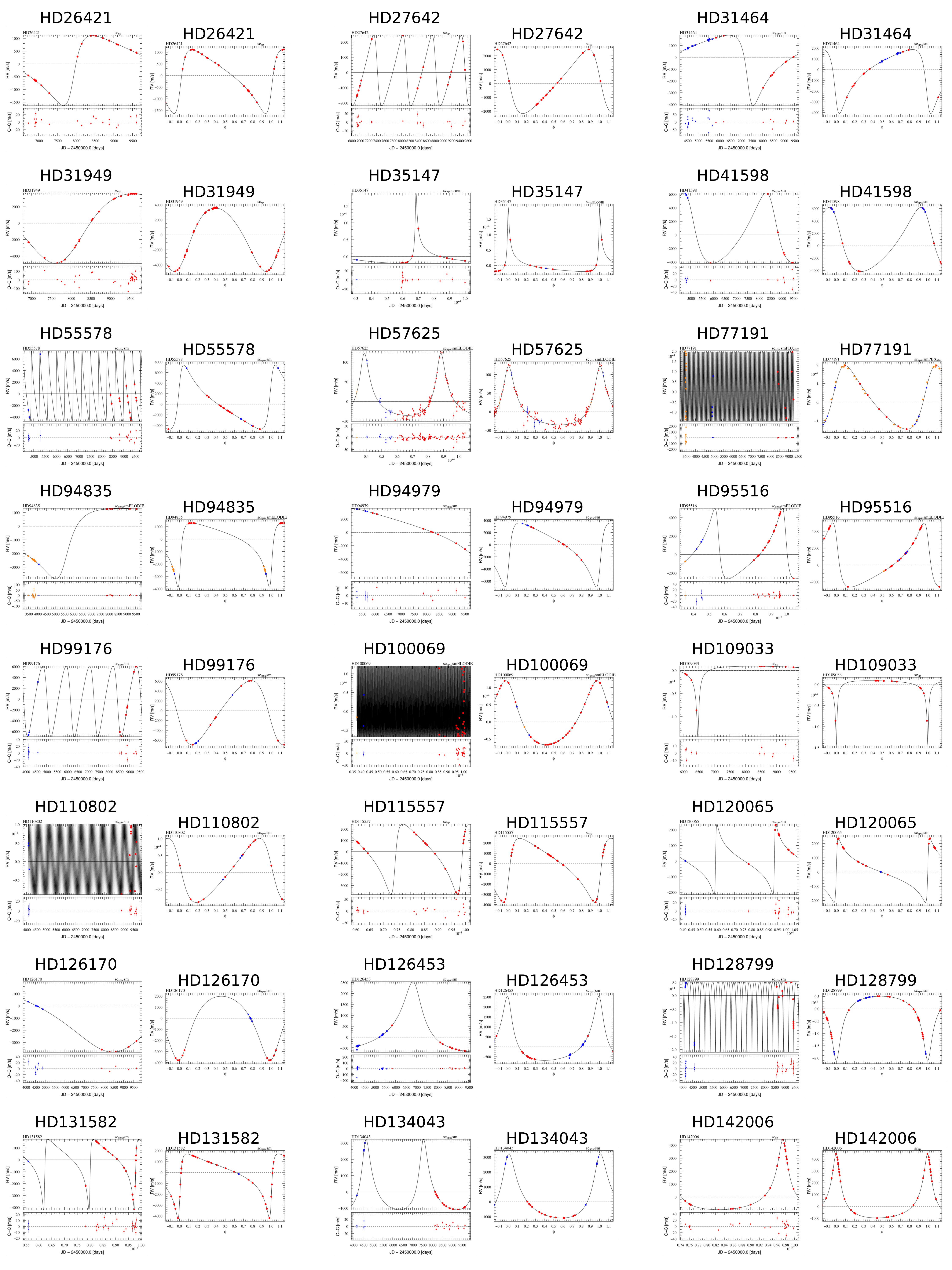}
\end{figure}
    \newpage
 \enlargethispage{5\baselineskip}
\begin{figure}[h!t]
\ContinuedFloat
    \thispagestyle{empty}
    \centering
    \caption{Continued.}
    \includegraphics[width=178.6mm]{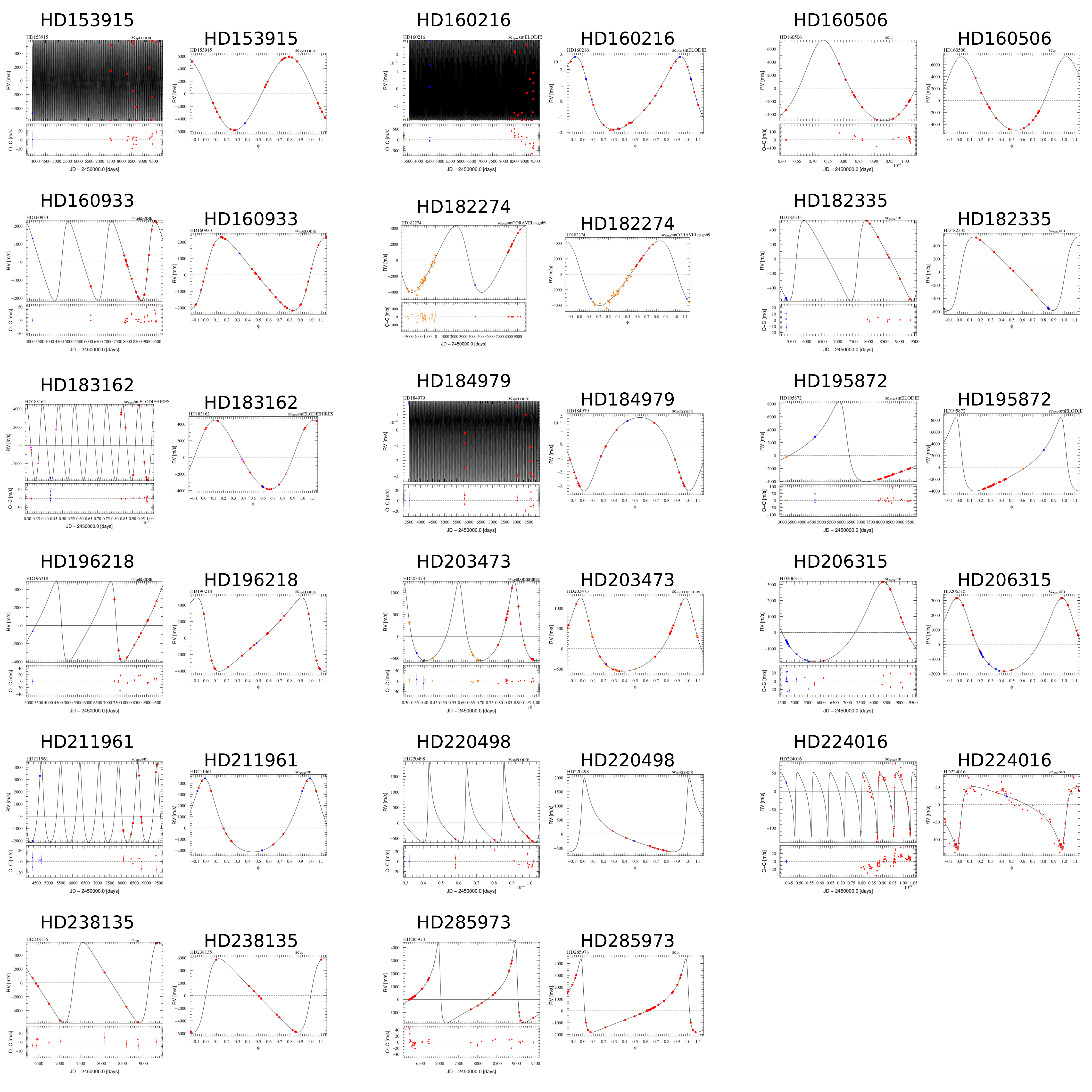}
\end{figure}

\clearpage
 \subsection{GaiaPMEX maps}
\FloatBarrier

\clearpage
\twocolumn
\subsection{GaiaMCMC posteriors and O-C residuals}
\FloatBarrier
\thispagestyle{empty}

\clearpage
\thispagestyle{empty}
    
\onecolumn

\clearpage
\subsection{Emcee-fit posteriors, O-C residuals and orbital models}
\FloatBarrier

    \clearpage
    \subsection{Emcee-fit corner plots}
    \FloatBarrier
    
\end{appendix}

\end{document}